THE UNIVERSITY OF MELBOURNE

# Operationalising Cyber Threat Intelligence in Organisations:
# A Stakeholder-Activity Process Model

**Scott Alexander Ainslie**
ORCID: 0000-0002-7403-2350

A thesis submitted in total fulfilment of the requirements
for the degree of Doctor of Philosophy

*12 December 2026*

School of Computing and Information Systems

Faculty of Engineering and Information Technology

# Abstract

Organisations have invested heavily in cyber threat intelligence, yet the field describes what the practice is composed of far more completely than it explains how those elements are brought together and made to work. This thesis addresses that gap by asking how organisations operationalise cyber threat intelligence. Adopting an interpretive constructivist orientation, and taking the four-phase intelligence cycle as its kernel theory, the research proceeds through a three-phase sequential design: expert consultation to develop a conceptual framework, two in-depth case studies of mature programs at large regulated Australian financial institutions, and practitioner validation through Australian and international focus groups. Thirty-one practitioners contributed across the empirical phases, seventeen senior practitioners through the validation engagements and fourteen participants through the case study fieldwork.

The principal finding is an inverted intelligence model. Contrary to the doctrinal expectation that intelligence requirements descend from leadership through the cycle, Direction is found to originate primarily within the Technology Group, in the cases examined, and to travel outward and upward to consumers who did not request it, so that the cycle operates as a unidirectional production process rather than as an iterative learning system. The inversion is associated with four mutually reinforcing structural drivers: the operational positioning of the function, the semantic boundary between business and technology stakeholders, the amplifying effect of technology platforms, and the systematic absence of feedback. The pattern was observed across both case studies and recognised by practitioners across jurisdictions as faithful to their own experience.

The central contribution is the Stakeholder-Activity Process Model, a practitioner-validated diagnostic framework that maps stakeholder groups against the phases of the intelligence cycle, together with the empirical identification of the inverted intelligence model. In restoring to the intelligence cycle the dimension of the actor, which doctrine leaves unspecified, the model also offers a resource to researchers who would use the cycle to study intelligence as it is practised. Around this contribution the thesis develops three associated concepts: the risk-conversation ceiling, the shadow culture of informal cyber threat intelligence practice, and the capability illusion that arises when activity-layer metrics are permitted to substitute for the assessment of decision value. The account is deliberately bounded to mature regulated financial services, and advances analytically transferable propositions concerning comparable settings rather than statistically generalisable claims about all organisations or sectors.

# Declaration

I declare that:

a) This thesis comprises only my original work towards the degree of Doctor of Philosophy except where indicated in the preface;

b) Due acknowledgement has been made in the text to all other material used; and

c) This thesis is slightly larger than the maximum word limit in length, exclusive of tables, maps, bibliographies and appendices, being approximately 102,500 words.

# Preface

Two publications were produced from the research undertaken during candidature:

Ainslie, S., Thompson, D., Maynard, S., & Ahmad, A. (2023). Cyber-threat intelligence for security decision-making: A review and research agenda for practice. *Computers & Security, 132*, 103352.

Ainslie, S., Ahmad, A., Thompson, D., & Maynard, S. (2026). The practice of cyber-threat intelligence in organizations: A socio-technical case study of a mature financial organization. *Computers & Security, 168*, Article 104930.

No publication, and no part of any publication, has been incorporated into this thesis as text within the meaning of clause 3.11(b); that is, no passage is reproduced from, and no chapter is adapted from, these works. The textual overlap between the thesis and these publications is minimal. Accordingly, they are cited sparingly in the ordinary manner and are retained in the bibliography rather than excluded.

## Work submitted for other qualifications

No work in the thesis has been submitted for another qualification.

## Work carried out prior to enrolment

No work was carried out prior to enrolment.

## Use of generative AI and digital editorial assistance

Generative artificial intelligence tools were used in the preparation of this thesis. Anthropic's Claude was used for assistance falling within Standards D (Language and Illustrations) and E (Completeness and Consistency) of the Australian Standards for Editing Practice: specifically, copy-editing for grammar, spelling, punctuation, and formatting, and checking the completeness and internal consistency of cross-references, terminology, figures, and tables. All decisions concerning the substance and structure of the thesis, and all research design, data collection, coding, analysis, interpretation, and argument, are the candidate's own work. No generative artificial intelligence tool was used to generate, alter, or fabricate research data or participant material, or to determine the substance or structure of the argument. A record of the tools used, together with the dates and nature of their use, has been maintained and is available on request.

## Third-party human assistance

There was none.

## Publication status of incorporated publications

Not applicable, as no publication is incorporated into the thesis. The publication status of the works arising from the research is as recorded in their citations above.

# Acknowledgement of Funding

The candidate was awarded the following financial support by the University for the Doctor of Philosophy – Engineering and IT course:

| Name | Offer No. | Bestowal Year | Start Date | End Date | Status |
| --- | --- | --- | --- | --- | --- |
| Research Training Program Scholarship (Fee offset) | 1 | 2021 | 19/07/2021 | 17/11/2026 | Active |
| Australian Government Research Training Program Scholarship (Stipend) | 1 | 2021 | 19/07/2021 | 21/11/2025 | Completed |
| Engineering and IT Conference Travel Grant | 1 | 2024 | 29/10/2024 | 29/10/2024 | Completed |

**Notes:**

This research was supported by the Commonwealth through an Australian Government Research Training Program Scholarship [DOI: https://doi.org/10.82133/C42F-K220]

# Acknowledgements

As with many who have completed this journey before me, I find it difficult to express my sincere thanks to all who have contributed to this process and, ultimately, to its completion as represented in this thesis. Starting during the COVID-19 pandemic was difficult in itself, and as I struggled through health issues arising from that period, this outcome is a testament to their support, for which I will be eternally grateful.

The list is long, but I would like to call out a few special characters that have made this achievement possible:

- Dr Scott Flower, who, despite any geographic distance, offered encouragement and fantastic, enduring support throughout the entire process of this PhD. His description of a PhD is often used and always well received, especially by those who have undertaken this task.
- Dr Dennis Desmond, for his guidance, understanding, and patience as I struggled through the early stages of the writing process.
- Other members of the academic community who have been most kind in offering support and advice.
- Industry supporters who work in dark and quiet places where security is pervasive, and trust is not an easily achieved commodity.
- My supervisory team of Professors Ahmad, Maynard, and Dr Thompson for their patience, guidance, and support throughout the entire process since its inception in 2021. Their mentoring, friendship, and guidance not only reflect the highest standards of the School, Faculty, and the University of Melbourne but also genuinely demonstrate their commitment to academia and to fostering the pursuit of knowledge. They have become and will remain lifelong friends and colleagues.

Most importantly, I must thank my wife, Joy. Her selfless support, encouragement, and unwavering love throughout the past five years of this journey are the bedrock upon which my survival is steadfastly centred. Her faith in my ambition to improve myself has never wavered, although my sanity has been questioned at the appropriate times when I wavered in this task. Similarly, my ‘kidults’ in Samuel and Carter, who, despite their own life journeys, found time to encourage and support this endeavour, often at their own cost, as my attention was redirected to this task.

It is a profound pleasure to thank the many people who made this thesis possible. The support of friends and colleagues across the globe has been magnanimous. Access to financial institutions and sensitive environments requires trust and friendships that are the bedrock for those seeking to research areas where security is paramount. For those I have not mentioned, this result is a shared achievement for which you can proudly declare that you were a supporter.

To my family, I dedicate this thesis.

# Table of Contents

# List of Tables

# List of Figures

# List of Abbreviations

*Correct as at 05 Sep 2026*

| Abbreviation | Expansion |
| --- | --- |
| ACH | Analysis of Competing Hypotheses |
| ACSC | Australian Cyber Security Centre |
| APAC | Asia Pacific |
| APRA | Australian Prudential Regulation Authority |
| ASD | Australian Signals Directorate |
| ATT&CK | Adversarial Tactics, Techniques, and Common Knowledge |
| Basel | The Basel Committee on Banking Supervision |
| BIS | The Bank for International Settlements |
| CAQDAS | Computer-Assisted Qualitative Data Analysis Software |
| CIO | Chief Information Officer |
| CISM | Certified Information Security Manager (see ISACA) |
| CISO | Chief Information Security Officer |
| CISSP | Certified Information Systems Security Professional |
| CPS | Certified Prudential Standard (see APRA) |
| CREST | Council of Registered Ethical Security Testers |
| CRO | Chief Risk Officer |
| CTI | Cyber Threat Intelligence |
| CTIS | Cyber Threat Intelligence Sharing (see ACSC) |
| CTO | Chief Technology Officer |
| CX | Contextual (Corpus coding) |
| DORA | Digital Operational Resilience Act |
| ECB | European Central Bank |
| ENISA | The European Union Agency for Cybersecurity |
| F | Foundational (Corpus coding) |
| FINORG | Case study financial institution (anonymised) |
| FIRST | The Forum of Incident Response and Security Teams |
| FSB | The Financial Stability Board |
| FS-ISAC | Financial Services-Information Sharing Analysis Center |
| G7 | The Group of Seven |
| GDPR | General Data Protection Regulation |
| ID | Intelligence Doctrine (Corpus coding) |
| IMF | The International Monetary Fund |
| IoC | Indicator of Compromise |
| IODEF | Incident Object Description Exchange Format (global incident report form) |
| ISAC | Information Sharing and Analysis Center (US-based critical infrastructure org) |
| ISACA | Information Systems Audit and Control Association (global cybersecurity org) |
| ISC2 | International Information System Security Certification Consortium (global cybersecurity professional body) |
| JCS | Joint Chiefs of Staff (US military) |
| Kanban Boards | Project management tool using columns and tasks using cards |
| MISP | Malware Information Sharing Platform |
| MITRE | MITRE Corporation (US-based not-for-profit organisation) |
| MT | Methodology (Corpus coding) |
| NATO | North Atlantic Treaty Organisation |
| NIS2 (Directive) | European Union's comprehensive framework for cybersecurity |
| NIST | National Institute of Standards and Technology |
| OpenIOC | Open framework and XML file format used by security teams to share data |
| OREI | Office of Research Ethics and Integrity (University of Melbourne) |

| Abbreviation | Expansion |
| --- | --- |
| PHIA | Professional Head of Intelligence Analysis (UK Government) |
| PLS | Plain Language Statement (UoM) |
| RQ | Research Question |
| RSS readers | Aggregation tool for updates across multiple websites |
| SANS | SysAdmin, Audit, Network, Security (Global cybersecurity training organisation) |
| SIEM | Security Information and Event Management |
| SOAR | Security Orchestration, Automation, and Response |
| SOC | Security Operations Centre |
| SOP (’s) | Standard Operating Procedures |
| SOX | Sarbanes-Oxley Act |
| STIX | Structured Threat Information eXpression |
| TAXII | Trusted Automated eXchange of Intelligence Information (see STIX) |
| TH | Theory (Corpus coding) |
| The Cyber Kill Chain | A cybersecurity framework developed by Lockheed Martin that describes the (seven) sequential stages of a cyberattack |
| The Diamond Model | A cybersecurity framework for mapping and understanding cyberattacks. Four core components: the Adversary, Capability, Infrastructure, and Victim |
| TIBER-EU | Threat Intelligence-Based Ethical Red-teaming – EU (see CREST) |
| TIP | Threat Intelligence Platform |
| TLP | Traffic Light Protocol |
| TTP | Tactics, Techniques, and Procedures |
| UoM | University of Melbourne |
| WEF | The World Economic Forum |
| YARA | An open-source cybersecurity pattern-matching tool |

# List of Third-Party Copyright Material

| Item | Source and copyright holder | Location in thesis | Permission status |
| --- | --- | --- | --- |
| Image | Intelligence is for Commanders. Glass & Davidson (1948).<br>Globe Pequot, | Fig 4.2 | Approved |
| Image | LWD 2-0 Intelligence (2018).<br>Australian DoD, Army | Fig 4.4 | Approved |
| Image | UK MOD JDP 2-00 (2023).<br>Crown Copyright (UK MOD) | Fig 4.5 | Approved |
| Image | Threat Intelligence: Collecting, Analysing, Evaluating. Chismon & Ruks (2015).<br>MWR InfoSecurity | Fig 4.7 | Adapted and redrawn by the author; original not reproduced |

# Chapter 1
# Introduction

> *‘The guidance comes from within the system.’*
>
> Arthur S. Hulnick, ‘What’s Wrong with the Intelligence Cycle’, 2006

## 1.1 Introduction

This thesis examines *how organisations operationalise cyber threat intelligence*. The question is deceptively simple. Cyber threat intelligence, hereafter CTI, has become a prominent term in a threat environment that has outgrown the defensive postures of an earlier age, and the literature surrounding it speaks of operational platforms, operational programs, and operational phases with considerable confidence. Yet the confidence may be misplaced. The field describes what CTI is composed of, namely its technologies, its governance arrangements, and its organisational practices, far more completely than it explains how those elements are brought together and made to work. This is a gap the author has long observed from within the practice itself, from a vantage set out fully in Section 1.6; the present study addresses that omission.

This opening chapter sets the path that the remainder of the thesis follows. It establishes the context within which the research problem arises, states the problem and the gap it represents, and sets out the aim, objectives, and questions that give the study its shape. It then describes the research approach in outline, introduces the intelligence cycle that serves as the study’s theoretical foundation, and discloses the position from which the research is conducted, together with the prior publications that bear upon it. The chapter closes by previewing the contribution the thesis offers and by mapping the structure through which that contribution is developed.

## 1.2 Research Context and Problem Statement

The 2016 edition of The Global Information Technology Report observed that the world had entered a Fourth Industrial Revolution. The report cautioned that, if poorly handled, the rising threat of cyberattacks, the erosion of privacy, and the polarising effects of new technologies would undermine the very benefits the revolution promised (WEF, 2016). Within a decade, that caution had been vindicated, as nation-state actors and organised criminal groups exploited digital disruption for low-risk and low-cost gain (WEF, 2023, 2024). The scale of the consequence is no longer abstract. The World Economic Forum reported that North Korea was alleged to have stolen some two hundred million dollars in cryptocurrencies across eight months of 2023, funds said to support its weapons programs (WEF, 2024). Successive editions of the Forum’s outlook have since described a widening gulf between organisations that are cyber-resilient and those that are not, a condition the Forum terms cyber inequity, and have warned that emerging technologies are as likely to deepen that inequity as to relieve it (WEF, 2024, 2025).

Cyberattacks now arrive with a frequency and sophistication that places persistent demand upon the organisations obliged to withstand them (Johnson et al., 2017). What was once regarded as a technical matter, confined to the parts of an enterprise that operated its systems, is now widely understood as a strategic concern for the enterprise as a whole. A survey of chief executives conducted by PwC found that ninety-five per cent regarded cybersecurity as a leading threat to growth, a marked rise upon the preceding year (PwC, 2021). The Cyber Security Agency of Singapore (CSA) has likewise observed that cybersecurity involves strategic decisions and necessary trade-offs, and that the problem must be owned across the whole of an organisation rather than delegated to its technologists (CSA, 2021). The understanding that cybersecurity is an enterprise responsibility is, however, more readily stated than enacted. A study of cyber intelligence practice across thirty-two United States organisations, conducted for the Office of the Director of National Intelligence, found that leadership in some organisations regarded cyber through a lens of cost avoidance rather than value, and in certain cases did not regard it as a concern of leadership at all (Ettinger et al., 2019).

It is against this background that organisations have turned to intelligence. The practice of threat intelligence is inherited from the military domain, where decision-makers direct the collection, processing, and dissemination of intelligence to those who must act upon it (Barnum, 2012; Ferris, 2004). Cyber threat intelligence is the application of that practice to the cyber domain, and is a subset of the broader field of cyber intelligence concerned specifically with threats and the actors who pose them (Ettinger et al., 2019). For the purposes of this thesis, cyber threat intelligence is taken to mean the knowledge and understanding of actual or potential threats that, produced in answer to the requirements of those who must decide, informs an organisation’s security decision-making. It encompasses a threat actor’s goals, intentions, capabilities, and limitations, and is applied in planning, analysis, situational awareness, and the anticipation of future events. That the practice begins with the articulation of a requirement, the phase the intelligence tradition names Direction, is not incidental to this definition but central to it. The promise of the practice is that it transforms an organisation’s posture from reactive and undirected to proactive, anticipatory, and informed (Shin & Lowry, 2020). The field does not, however, speak with one voice even upon the matter of definition, a plurality whose extent and consequence are examined in Chapter 2.

Despite this promise, the adoption of CTI has been uneven and, where it has occurred, frequently localised within technical operations (Shackleford, 2017). The requirements that govern an organisation’s intelligence effort are, in practice, set predominantly by operational staff drawn from security operations, incident response, and vulnerability management, rather than by the business stakeholders or executives whose decisions the intelligence is ostensibly meant to inform (Brown & Lee, 2021). An implicit assumption persists among business management that CTI is a matter for technologists and bears little relation to the wider enterprise; when the word ‘cyber’ is uttered, ownership turns reflexively toward the technical function. The discourse of the field reflects and reinforces this assumption. The literature is dominated by a technological register and has reached little consensus upon its foundational definitions and principles, while comparatively little of it examines the practice of CTI from the perspective of the organisation as a whole (Kotsias et al., 2022).

The difficulty, stated at the level this introduction permits, is one of integration. The literature has examined the components of operationalisation, namely its technologies, its governance arrangements, and its organisational practices, without examining how they are brought together; and the intelligence cycle, the integrative architecture the field inherited from intelligence studies, sits underused in the very literature that most requires it. The consequence is a field that knows what CTI is composed of but not how it is made to work. Chapter 2 establishes this gap systematically and with precision. It is sufficient here to observe that the question of how CTI is operationalised across the breadth of an organisation, and in particular how it comes to inform decisions beyond the technical function, has not been comprehensively addressed. That question is the one this thesis takes up.

A brief note on terminology will assist the reader. The term cyber, popularised as a general reference to the technologies and conduct associated with the internet, has come to absorb the older vocabulary of information security and information technology security; cybersecurity is used throughout this thesis as the encompassing term for the protection of information, systems, and the networks that connect them. Threat information denotes the raw material of indicators, observed incidents, and adversaries' tactics; threat intelligence denotes information that, once aggregated, analysed, and interpreted, provides the context that decisions require (Johnson et al., 2016).

In this thesis, the term operationalisation denotes the organisational work through which cyber threat intelligence is translated from a technical or informational capability into the repeatable practices, stakeholder routines, decision inputs, governance mechanisms, and feedback processes that support cybersecurity decision-making.

This account of operationalisation carries a quiet irony, one the chapters to come will draw out. Direction is, by the conventional account of the discipline, the phase from which intelligence proceeds; and yet the question of where, within an organisation, Direction actually originates has seldom been asked. This thesis asks it, and finds that the answer is not the one the discipline assumes.

## 1.3 Research Aim, Objectives, and Questions

The aim of this thesis is to develop, apply, and assess a process model that explains how organisations operationalise cyber threat intelligence, organised through the intelligence cycle and the organisational stakeholders who enact its phases. In pursuit of that aim the study sets itself five objectives: to synthesise the existing literature so as to establish, with precision, the gap that the study addresses; to develop a conceptual framework through consultation with experienced practitioners; to investigate the operationalisation of CTI empirically through case studies of organisations in which the practice is established; to explain the structural conditions that shape the observed patterns of operationalisation; and to assess the resulting framework with practitioners drawn from the field.

The principal question the thesis answers follows from its aim:

> *How do organisations operationalise cyber threat intelligence?*

Five subsidiary questions give the inquiry its structure. First, what components, phases, and stakeholder activities constitute the operationalisation of CTI? Second, which organisational stakeholders enact those activities, and with what division of responsibility? Third, how is the intelligence cycle realised, inverted, or left unrealised in organisational practice? Fourth, what structural conditions explain the observed patterns of operationalisation? Fifth, to what extent does the resulting account resonate with practitioners beyond the case organisations, and support analytical transferability? The thesis acknowledges that CTI may inform a wide range of organisational decisions, including those concerning competitive intelligence, legal exposure, and corporate transactions; however, its concern is with the operationalisation of CTI in support of cybersecurity decision-making, and it is to that domain that its questions are addressed.

Although the research question is posed at the level of the organisation, the empirical work is deliberately bounded to mature CTI practices within regulated financial services. The thesis accordingly advances analytically transferable propositions concerning the operationalisation of CTI in comparable settings, rather than statistically generalisable claims about all organisations or sectors. Financial services provides a theoretically instructive setting, for CTI is comparatively mature there, its regulatory setting is exacting, and the consequences of cybersecurity decision-making are organisationally significant.

## 1.4 Research Approach

The study is interpretive and constructivist in its orientation, concerned with how the operationalisation of CTI is understood and enacted by those who practise it rather than with the measurement of variables abstracted from that practice. It adopts a conceptualist approach to process-model development, in which a framework is constructed, examined against empirical material, and refined, and it takes the intelligence cycle as its kernel theory, the established body of thought from which the framework draws its structure.

The inquiry proceeds in three sequential phases. The first consults experienced practitioners in order to develop the conceptual framework. The second examines the operationalisation of CTI within organisations through a case study approach, testing the framework against the conduct of practice. The third submits the refined framework to validation by panels of practitioners, understood interpretively as an assessment of its resonance, plausibility, utility, and transferability rather than as a test of its truth. Because the study is interpretive, its quality is to be judged not by the criteria proper to experimental work but by the trustworthiness criteria of credibility, transferability, dependability, and confirmability. The philosophy, design, and methods of the study, together with the measures taken to satisfy these criteria, are set out in full in Chapter 3.

## 1.5 The Intelligence Cycle

Because the intelligence cycle furnishes the structure of the framework this thesis develops, a brief account of it is given here; its fuller theoretical treatment is reserved for Chapter 4. The cycle is a planned and systematic process by which data and information are converted into intelligence (Australian Army, 2018). Though it has been formulated in many ways since its first formal publication shortly after the Second World War (Glass & Davidson, 1948), this thesis adopts the four-phase formulation of Direction, Collection, Processing, and Dissemination as the most parsimonious and operationally useful structure for the present inquiry. Direction initiates the cycle: stakeholders articulate the questions they require answered, and these requirements are prioritised and translated into a plan for collection. Collection gathers the necessary information from the appropriate sources, whether internal to the organisation, external to it, or held by specialised agencies. Processing, the most demanding of the phases, collates, evaluates, analyses, and interprets that information so as to convert it into intelligence of decision-making value. Dissemination prepares the resulting intelligence and delivers it to those who must act; the feedback of those consumers then informs the Direction of subsequent cycles.

The cycle is depicted as a sequence, but it is in practice iterative and responsive, adjusting as events unfold and as the consumers of intelligence report upon what has served them and what has not. The framework has not gone uncriticised; its adequacy as a description of how intelligence is actually produced has been questioned at length (Evans, 2009). Yet recent assessments affirm its value for the cyber domain. An evaluation conducted for the Office of the Director of National Intelligence, having earlier judged the cycle too linear, concluded that it is well suited to cyber intelligence precisely because it addresses the pervasiveness of cyber and technology across an organisation (Ettinger et al., 2019). This thesis adopts the intelligence cycle as kernel theory. Its four phases provide one dimension of the framework developed in Chapter 4; the organisational stakeholders who enact them provide the other.

## 1.6 The Researcher’s Position

An interpretive study is conducted from a position, and candour about that position is part of its discipline. This thesis is the work of a researcher who came to it after some three decades in the field it examines. Following a long career with the Australian Defence Force, including service in its Intelligence Corps, I entered the commercial information-security environment in 2003. The Corps had furnished a grounding in the practice of intelligence and in the people-centred work through which it is conducted; the commercial world furnished an education of a different kind.

On leaving the military, I moved into a corporate enterprise environment with global operations as an information security specialist. Typical of the role, whilst based in Canberra, Australia, the position required significant global travel. I observed early, and at first hand, the conditions this thesis later examines. Information security was treated as a cost to be contained rather than a capability to be valued, and was the last function to which management wished to attend until something had failed or drawn their attention adversely. Between the business areas of an enterprise, oriented to risk, and the technical areas, oriented to capability, there existed a persistent disconnect, and the language used by each and between them grew more disparate with the years. As my work moved from technical practice to global information-risk management, and as I came to address boards as readily as engineers, it became apparent that the difficulty was confined neither to any one organisation nor to any one region, but recurred wherever the work was done.

A later role, as the Australian and Asia-Pacific (APAC) Regional Director with the Financial Services Information Sharing and Analysis Center (FS-ISAC), drew me into close, collegiate engagement with financial institutions and their regulators across the region and the globe, including Europe, the United Kingdom, and the United States. Within that community, I worked to establish an intelligence network spanning both leadership and technical forums. It was this long immersion, and the professional relationships it produced, that afterwards afforded the access upon which the empirical work of this thesis depends. I resigned that position late in 2019, and during the ensuing period of COVID-19 isolation in Melbourne, resolved to pursue the doctoral study this thesis reports.

That standing is at once the study’s asset and a matter it must manage. It affords access, fluency in the practice, and the trust of those who consent to be studied; it also carries the predispositions of an experienced participant, which an interpretive study must hold in view rather than presume to have escaped. The measures by which the study safeguards the trustworthiness of its findings, and by which the organisations and individuals who participated are protected through anonymisation, are described in Chapter 3.

## 1.7 Prior Publications and Disclosure

Two publications of which I am the first author bear directly upon the work this thesis reports, and a disclosure concerning them is made here so that their later citation may proceed without ambiguity. The first, a research agenda for the study of CTI operationalisation (Ainslie et al., 2023), is an early product of the candidature; its co-authors are members of the supervisory panel. It synthesises the literature as it then stood and articulates the agenda this thesis pursues, though the empirical and conceptual work reported here was developed subsequently and independently of it. The second (Ainslie et al., 2026) arises from the FINORG-2 case study, drawing upon the same body of case data on which Chapter 5 reports though written independently of the thesis, and approaches the operationalisation question from a socio-technical perspective; its co-authors are likewise members of the panel. Neither publication forms part of the systematically coded corpus examined in Chapter 2, since both are products of the present work rather than antecedents to it.

A second disclosure attaches to a study engaged at length in Chapter 2 as the closest antecedent to this thesis (Kotsias et al., 2022). I am not a co-author of that work, though two of its authors are members of the supervisory panel; the relationship is noted here for transparency, and the work is engaged on its merits. A third disclosure, concerning a co-authored work retained within the corpus, is made in Chapter 2, Section 2.2.6. The same conventions of disclosure apply wherever prior work is engaged in the chapters that follow.

## 1.8 Significance and Contribution

The significance of the study follows from the difficulty it addresses. Organisations have invested in CTI in considerable measure, yet they have done so with little systematic guidance as to how the practice is made to work across the enterprise, and the scholarship has not supplied the integrative account such guidance would require. A study that explains how CTI is operationalised, and that does so with the analytical depth the question has long wanted, therefore answers a need felt in practice as keenly as in the literature.

The thesis offers three contributions. Its conceptual contribution, developed in Chapter 4, is the Stakeholder-Activity Process Model, a framework that crosses the intelligence cycle, taken as kernel theory, with the organisational stakeholders who enact its phases, specifying what each category of stakeholder does across each phase of the cycle. Its empirical contribution, developed in Chapters 5 and 6, examines the operationalisation of CTI across organisations rather than within a single case, and assesses the resonance, plausibility, and transferability of the framework with practitioners drawn from the field; the empirical setting, mature CTI programs in regulated Australian financial services, is a demanding one, dense with regulatory obligation, and therefore especially informative for the study of CTI operationalisation where the practice is most developed. Its methodological contribution, developed in Chapter 2, is a procedure for substantiating a claim about the state of a field rather than about a selection of works within it: a corpus of 413 records, coded for perspective, for depth of engagement with the operationalisation question, and for engagement with the intelligence cycle as an analytical architecture, such that the gap the thesis addresses is evidenced by the distribution of the literature rather than asserted from a reading of part of it.

The empirical work yields a finding that the thesis develops as its principal structural insight. Contrary to the doctrinal expectation that intelligence requirements descend from leadership through the cycle, the study finds that the direction of CTI tends to originate within the Technology Group, rather than with Leadership or Business stakeholders, and to travel outward and upward from it, an inversion of the conventional intelligence model whose causes and consequences are examined in the chapters that follow. The thesis advances this and its further claims within deliberately bounded limits: its account is scoped to the domain of CTI, and it does not present its framework as a general theory of organisational intelligence.

The central contribution is thus the Stakeholder-Activity Process Model, together with the empirical identification of the inverted intelligence model. Around that contribution the thesis develops three associated analytical concepts: the risk-conversation ceiling, the shadow-culture account of informal CTI practice, and the capability illusion that arises when activity-layer metrics are permitted to substitute for the assessment of decision value. These associated concepts are developed at length in Chapter 7 as the theoretical and practical implications of the model. In this the thesis shows that formal CTI activity is but part of the account of operationalisation, for much of the work that determines whether CTI acquires organisational value is done in the informal, governance-mediated, and process-management activity that surrounds the formal cycle.

This thesis argues that the operationalisation of CTI in mature regulated financial services is not merely a matter of deploying tools, producing reports, or standing up a CTI function. It is an organisational process in which the intelligence cycle is enacted unevenly across stakeholder groups, its Direction frequently originating within the Technology Group and travelling outward and upward through formal and informal mechanisms alike. The result is an inverted intelligence model, whose causes lie in organisational positioning, semantic boundaries, technology amplification, and the weakness of feedback.

## 1.9 Structure of the Thesis

The thesis proceeds in eight chapters. The present chapter has established the context and problem, stated the aim and questions, and previewed the approach and contribution. Chapter 2 reviews the literature systematically, establishing through a coded corpus the precise gap the study addresses and positioning the thesis against it. Chapter 3 sets out the research philosophy, the three-phase design, the methods of data collection and analysis, the ethical commitments of the study, and the trustworthiness criteria by which it is to be judged. Chapter 4 develops the conceptual framework, documenting its derivation from the intelligence cycle and the stakeholder dimension, and the iterations through which it was settled. Chapter 5 presents the findings of the case studies, examining the operationalisation of CTI within each organisation. Chapter 6 reports the practitioner validation of the framework, presents the final Stakeholder-Activity Process Model, and establishes the model’s boundary conditions, implementation considerations, and transferability. Chapter 7 discusses the findings and draws together their theoretical and practical implications, developing the inverted intelligence model and the structural drivers that produce it, the risk-conversation ceiling, the shadow-culture account of informal CTI practice, and the capability illusion that arises when activity-layer metrics substitute for the assessment of decision value, and situating these within its contributions to intelligence, organisational learning, institutional theory, and process theory. Chapter 8 concludes by returning to the research questions, summarising the contribution, acknowledging the limitations of the study, and identifying the directions in which the work may be carried forward.

# Chapter 2
# Literature Review

## 2.1 Introduction and Chapter Argument

This thesis asks how cyber threat intelligence is operationalised[1] to support cybersecurity decision-making in organisations. Answering such a question places a particular demand on the literature review that supports it. A review serving this question must do more than catalogue what has been written about CTI; it must establish what the field has examined, what depth of examination has been brought to bear, and where the field's existing knowledge falls short of an answer to the question the thesis poses. That third task is the harder one. Identifying a gap is straightforward when the field is silent; identifying a gap when the field is voluble but inattentive to the specific question requires a method that can read across a corpus and characterise its patterns of engagement rather than merely report its contents.

The argument of this chapter is that the CTI literature has examined the components of operationalisation, namely technology, governance, and practice, without examining their integration; and that the intelligence cycle, which is the natural integrative architecture inherited from the kernel discipline of intelligence studies, sits underused in the very literature that most needs it. The consequence is a field that knows what CTI is made of but not how it is made to work. Each of the component literatures, considered in isolation, has matured: the platforms characterised and compared, the governance of information sharing the subject of sustained policy attention, the organisational practices of CTI beginning to attract empirical investigation. What has not matured is the literature on how the three fit together, on how an organisation moves from acquiring a capability to embedding a practice to governing the whole, and on what role the intelligence cycle plays in coordinating that movement.

This claim is not obvious from a casual reading of the field. The CTI literature is large, growing, and rhetorically confident about operationalisation. Vendor reports, practitioner surveys, and academic frameworks all describe CTI as operational; the word itself is everywhere. A reader new to the field would be forgiven for assuming the question thoroughly addressed. Showing why that impression is misleading requires a structured examination of the corpus, capable of distinguishing literature that engages operationalisation deeply from literature that invokes the term while doing analytical work of another kind.

The argument is constructed in two registers, used together throughout. The first is empirical: the chapter draws on a structured coding of 413 records that operates as the evidence base for claims about what the field has and has not done. The scheme, which codes each record for perspective, for depth of engagement with the operationalisation question, and for engagement with the intelligence cycle as an analytical architecture, is set out at Section 2.2; the empirical findings it yields are deployed across Section 2.4 through Section 2.8 as the warrant for the chapter's analytical claims. The second register is interpretive: the chapter reads particular works as theoretical voices, engaging the arguments of named scholars in their own terms rather than allowing the coding categories to substitute for the scholarship. The coding establishes what the field has done at the population level; the interpretive engagement establishes what its most substantial contributors have argued, left implicit, or not yet been able to see. Together they support an argument neither register could carry alone.

Of the 413 records, 240 engage CTI as their substantive subject and are therefore the population on which claims about the CTI literature properly rest; the remaining 173 form a foundational layer of theoretical, methodological, doctrinal, and contextual works surrounding it. The chapter is organised so that this foundational layer is engaged on its own terms in Section 2.3, before the CTI corpus proper is read across Sections 2.4 to 2.8. This ordering reflects a methodological commitment: CTI is a derived discipline, and its literature cannot be fairly assessed without first establishing what it has inherited. The chapter proceeds in nine sections. Following this introduction, Section 2.2 documents the method of the review; Section 2.3 engages the inherited intelligence tradition, establishing the cycle as contested rather than received; Sections 2.4, 2.5, and Section 2.6 read the technology, governance, and socio-technical streams in turn, the last reaching the chapter’s most substantive engagement in the eight records that achieve moderate or deep operationalisation analysis, Kotsias, Ahmad and Scheepers (2022) foremost among them; Section 2.7 examines cycle reference across the corpus and argues that the cycle has been treated as an emblem rather than an architecture; Section 2.8 considers the practitioner-academic divide as a structural feature of the field; and Section 2.9 states the research gap precisely and positions the thesis against it, handing forward to Chapter 3. At four points across these sections, the chapter pauses to state the strongest objection to its argument, and answer it.

[1] The term 'operationalisation' is defined in §1.2 of the Introduction. Throughout this thesis, operationalisation refers to the process by which cyber threat intelligence is translated from information, artefacts, platforms or capability into recurring organisational practices, decisions, roles, governance arrangements and feedback mechanisms.

A note on the author’s contribution to works engaged in this thesis is required at the outset, and serves as the canonical disclosure for the thesis. The author is first author of two publications bearing directly on the work reported here. The first, *A research agenda for studying the operationalisation of cyber threat intelligence* (Ainslie et al., 2023), is an early publication of the doctoral candidature; its co-authors are members of the author's supervisory panel. The paper articulates a research agenda for the field; the empirical and conceptual work this thesis reports was developed subsequently and independently of it, although it pursues that agenda. The second, *The practice of cyber-threat intelligence in organisations: A socio-technical case study of a mature financial organisation* (Ainslie et al., 2026*),* is a publication arising from one of the case studies that constitute the empirical work of this thesis; its co-authors are likewise members of the author's supervisory panel. Neither paper appears in the structured-coded corpus, because both are products of the thesis’s own work rather than antecedents it builds upon; their removal is documented in Section 2.2.2. Both are cited where their published statements are germane, and this disclosure is the canonical reference for that citation throughout the thesis. A separate note attaches to Kotsias et al. (2022), engaged at length in Section 2.6.5 as the chapter’s pivotal antecedent: the author is not a co-author, but its co-authors include a member of the supervisory panel *(Kotsias et al., 2022).* It is noted here for transparency, but does not require the paper to be treated differently from any other work in the corpus; the contribution is engaged on its substantive merits. A third disclosure concerns RN 398 [2] (Alsubaie, Caldwell, et al., 2025) in the corpus, a work of which the author is a co-author but not the first author. The full disclosure relating to that work, including the basis on which it is retained in the corpus rather than excluded, is made in Section 2.2.6.

## 2.2 Method of the Review

### 2.2.1 Approach to the Review

The argument advanced in Section 2.1 places a particular methodological requirement on this chapter. To claim that the CTI literature has examined the components of operationalisation without examining their integration is to make a claim about the field as a whole, not about a selection of works within it. Such a claim cannot be discharged by narrative survey, which proceeds by selection and risks confirming the reviewer's prior view through the choice of works engaged. Nor can it be discharged by bibliometric description, which counts publications without reading them and therefore cannot speak to the depth or character of the engagement those publications represent. The argument requires a method that can examine the corpus in a disciplined way while attending to what individual works actually do.

[2] The reference numbers (RN) used to identify records in this chapter reflect the EndNote library's current internal ordering. The library underwent a substantive edition update during the candidature that re-ordered the document positions; the current RN values therefore do not encode the chronological order in which works entered the library, and should not be read as a lineage signal.

The choice of structured coding requires justification. (Mathiassen et al., 2007), in *A Contingency Model for Requirements Development*, advances the principle that methodological choices in information systems research are properly contingent on the research situation rather than determined by a universal template. The present chapter follows that principle. Three considerations shape the choice. First, the literature bearing on how CTI is operationalised is large, growing, and rhetorically confident, which makes claims about the field’s overall character difficult to substantiate through narrative survey alone. Second, the chapter's argument is comparative across the field rather than meta-analytic across studies, which makes systematic review protocols designed for meta-analytic aggregation, such as PRISMA, poorly suited to the analytical task. Third, the chapter requires a method capable of distinguishing between literature that engages operationalisation deeply, and literature that invokes the term while doing analytical work of a different kind, which requires structured coding against a scheme rather than bibliometric description alone.

The coding scheme developed for this study is therefore an instrument designed for the chapter's specific analytical purpose. It classifies works along three dimensions: the substantive perspective from which a work engages CTI (Technology, Governance, Socio-technical, or Foundational); the depth at which it treats the operationalisation question; and the extent to which it engages the intelligence cycle as an analytical architecture. The scheme draws on the tradition of concept-centric review in information systems research established by (Webster & Watson, 2002) and developed in the systematic-review protocol of Okoli and Schabram (2010), but the specific dimensions, decision rules, and applications described in the remainder of this section are the chapter's own contribution.

### 2.2.2 Search Strategy and Its Limits

The corpus was assembled through a purposive search of Google Scholar, conducted across eleven search strings developed iteratively to identify works relevant to CTI as a substantive field, as a set of practices, and as an object of organisational engagement. The eleven search strings, the volume of results each returned, and the rationale for their inclusion are presented in Table 2.1.

**Table 2.1 - Search strings applied to Google Scholar**

| Ser | Search string | Results | Rationale |
| --- | --- | --- | --- |
| 1 | cyber threat intelligence | 202,000 | Prime search parameters |
| 2 | cyber and threat and intelligence | 194,000 | Boolean variant of prime |
| 3 | cyber threat intelligence sharing | 132,000 | Information-sharing focus |
| 4 | cyber threat intelligence sharing standards | 77,800 | Standards focus |
| 5 | cyber threat intelligence feeds | 27,200 | Feed and source focus |
| 6 | cyber threat intelligence framework | 148,000 | Framework literature |
| 7 | cyber threat intelligence information | 206,000 | Information-centred treatments |
| 8 | cyber threat intelligence analysis | 178,000 | Analytical practice |
| 9 | cyber threat intelligence model | 150,000 | Model-based treatments |
| 10 | cyber threat intelligence integration centre | 72,900 | Operational integration |
| 11 | cyber threat intelligence organisation structure | 40,300 | Organisational structure |
| | **Total** | 1,428,200 | |

The decision to use Google Scholar as the primary search engine warrants explicit justification. Its strengths, as Haddaway, Collins, Coughlin and Kirk (2015) argue, include breadth across academic and grey literature and the capacity to return citation chains; its limits are opaque indexing, unstable result ordering, and the absence of controlled-vocabulary searching. It cannot claim the reproducibility of a Scopus or Web of Science search, but those databases would exclude the practitioner, vendor, and policy literature that is itself part of the field this chapter must characterise.

This weakness is acknowledged rather than disguised, and three compensating measures were applied. First, the eleven search strings triangulated across substantive emphases, reasoning that a topic returned by several strings is more reliably indexed than one returned by a single query. Second, the corpus was narrowed to the first string once comparison showed the other ten returning predominantly the same works in different orderings, adding fewer than five percent unique results. Third, snowballing through citation chains from anchor works captured material that keyword search alone would miss, particularly the foundational intelligence-studies literature engaged in Section 2.3.

The corpus assembly proceeded in four steps after the search-string selection. Articles returned by Search String 1 were screened by title and abstract for substantive relevance to CTI; articles whose principal subject was unrelated to CTI, even where the term appeared incidentally, were excluded. Articles were then read in full and entered into an EndNote library for coding. The coding was conducted sequentially through the library once calibration had settled. Articles initially included that proved, on full reading, to be tangential to the research question were removed at this stage; sixty-five such articles were excluded as non-cyber threat intelligence works that the title and abstract had appeared to suggest were relevant.

The final corpus comprises 413 records. This reflects the corpus state at the most recent coding pass, after the exclusions described above, the removal of duplicates, and the exclusion of the two works of which the present author is first author, whose inclusion would conflate the literature under review with the thesis that reviews it. A third work, of which the author is a co-author but not the first, is retained on the grounds that its substantive contribution is to the field rather than to this thesis. The canonical disclosure at the close of Section 2.1 and the further disclosure at Section 2.2.6 state the basis of each.

The CTI-substantive corpus was closed to new admissions on 28 May 2026, the date of the final coding pass. Fixing a census date, rather than extending the corpus to the point of submission, reflects two considerations. The first is methodological: an analysis whose evidence base shifts continuously cannot be finalised or reproduced. The second, and more substantive, is that the coding indicated analytical saturation. By the final pass the distribution across the four categories had stabilised, the candidate Hybrid category had resolved to zero, and further technical-stream platform papers served only to confirm the broad and shallow distribution already evident rather than to disturb it. The census applies to the CTI-substantive categories (Technology, Governance, and Socio-technical), which constitute the structured-coded evidence base on which the chapter's analytical claims rest. The Foundational layer, which functions as the intellectual scaffolding of the thesis rather than as its structured sample, is not subject to the census and continues to develop as the thesis's framing requires. Works published after the census date that bear materially on the chapter's findings are engaged in the discussion of Chapter 7, where they are treated as the continuing conversation beyond the boundary of the structured corpus, and are identified as postdating the census so that the boundary between the coded sample and the wider literature remains visible.

### 2.2.3 The Four-Category Coding Scheme

Each record in the corpus was coded against a four-category scheme that classifies works by their primary contribution to CTI as an organisational practice. The categories are Technology (T), Governance (G), Socio-technical (S), and Foundational (F). The first three categories distinguish the perspective from which a work engages CTI; the fourth identifies works whose primary contribution is to the broader theoretical, methodological, intelligence-doctrinal, or contextual scaffolding within which CTI sits. The four-category scheme replaces an earlier five-category scheme in which a fifth category, Hybrid, was reserved for works combining substantial elements of two or more perspectives. Hybrid was retired during the coding pass when consistent application of the decision rules described in Section 2.2.4 resolved every candidate hybrid record to one of the three primary categories or to Foundational. The retirement of Hybrid is recorded here as a methodological finding in its own right: the CTI literature does not, in practice, produce works that resist categorisation, because works that might appear to combine perspectives in fact privilege one perspective with the others as context. Once the boundary cases had been resolved through the decision rules, the scheme achieved a clean partition of the corpus: every record sits in exactly one of the four categories, and no record requires dual classification. This partition is not an assumption built into the scheme but an outcome of its application, and it provides a measure of assurance that the categories capture real distinctions in the literature rather than imposing arbitrary ones.

The four categories, and the four subtypes into which Foundational works are further divided, are set out in Table 2.2.

**Table 2.2 - The four-category coding scheme**

| Code | Category | Principal contribution |
| --- | --- | --- |
| T | Technology | Platforms, tools, formats, feeds, and computational techniques through which CTI is produced, processed, exchanged, and consumed. |
| G | Governance | Policies, standards, sharing arrangements, regulatory contexts, and inter-organisational structures that surround the practice of CTI. |
| S | Socio-technical | Integration of CTI into the working life of an organisation, including the roles, practices, decision-making processes, and organisational arrangements through which CTI is operationalised. |
| F | Foundational | Contribution is not to the CTI literature directly but to the intellectual resources on which it draws or against which it can be situated. Subdivided into the four subtypes below. |
| F-TH | Theory | Principal contribution is theoretical, and informs the conceptual framework of this thesis. |
| F-MT | Methodology | Principal contribution is methodological, and informs the research design of this thesis. |
| F-ID | Intelligence Doctrine | Articulates the intelligence tradition that the CTI literature has inherited. |
| F-CX | Contextual | Supplies the cybersecurity, organisational, and threat-landscape context within which CTI operates, without itself contributing to the CTI literature. |

For works coded T, G, or S, two further codes were applied, both of which are set out in Table 2.3. The first is operationalisation depth, scored on a four-point scale from 0 to 3. The second further code, applied to T, G, and S records, is the intelligence cycle reference. The intelligence cycle (Direction, Collection, Processing, Analysis, Dissemination, and, in some formulations, Feedback) is the analytical architecture inherited from the kernel discipline of intelligence studies and is the natural framework against which CTI operationalisation might be theorised. For Foundational works, the subtype code (TH, MT, ID, or CX) is the sole secondary code; the depth and cycle scales do not apply, because Foundational works are not in the CTI corpus proper and the questions those scales ask are not questions that should be asked of them.

**Table 2.3 - Secondary codes applied to Technology, Governance, and Socio-technical records**

| Scale | Code | Label | Criterion |
| --- | --- | --- | --- |
| Operationalisation depth | 0 | None | Does not engage operationalisation as a substantive concern, even where the term appears. |
| | 1 | Surface | Engages operationalisation at the level of definition, illustration, or general description, without analysis of how the work of operationalising actually proceeds. |
| | 2 | Moderate | Engages operationalisation analytically, examining specific dimensions of how CTI is brought into organisational use, but without comprehensive treatment. |
| | 3 | Deep | Engages operationalisation as the principal object of analysis, and treats it with theoretical and empirical seriousness across multiple dimensions of organisational practice. |
| Cycle reference | Y | Full | Explicit, substantive engagement with the cycle as an organising framework. |
| | P | Partial | Engagement with one or more phases of the cycle, without treatment of the cycle as a whole. |
| | N | None | Does not engage the cycle at all. |

### 2.2.4 Decision Rules for Boundary Cases

The four-category scheme is straightforward in the central cases. The boundary cases, where a work might plausibly be coded into more than one category, require decision rules that can be applied consistently. Six rules emerged through the coding pass. Each is stated below, together with a worked example from the corpus that illustrates the rule in operation. The examples serve a dual purpose: they discipline the rule by anchoring it in a specific decision, and they make the coder's reasoning open to inspection by a reader who wishes to test the consistency of the scheme.

Six decision rules govern the boundary cases: a subject test, a displacement test, a venue tiebreaker, a theory-versus-methodology discriminator, an argument-versus-report discriminator following Robson-Morrow, (2022), and a CTI-specificity filter. Each rule is set out with a worked example drawn from the corpus and the resulting code in Table 2.4, and the full statement of each, including its boundary reasoning, is reproduced in Appendix 1.

Two conventions complete the rule set. The first concerns practitioner survey instruments produced by industry bodies such as the SANS Institute. These works are retained as CTI-substantive (coded S in most cases) on the grounds that their subject is CTI practice, notwithstanding their methodological limitations as academic sources. To exclude them would impoverish the chapter's account of how the field is being lived in operating organisations. The second concerns vendor threat reports and consultancy publications. Vendor threat reports, including the CrowdStrike Global Threat Report series (RN 374, RN 375, RN 376), are coded F-CX, on the grounds that they inform context but do not contribute to the CTI literature in the analytical sense; the same applies to cybersecurity strategy publications produced by major consulting firms. The six rules and their worked examples are summarised in Table 2.4.

**Table 2.4 - Decision rules for boundary cases, with worked examples from the corpus**

| Rule | Test | Example record | Resolution |
| --- | --- | --- | --- |
| 1 | Subject test | Crossan et al. (1999), An Organizational Learning Framework (RN 282) | F-TH; principal subject is organisational learning |
| 2 | Displacement test | DiMaggio & Powell (1983), The Iron Cage Revisited (RN 421) | F-TH; predates the field; CTI applications do not constitute the work |
| 3 | Venue tiebreaker | Robson-Morrow. (2022), Private Sector Intelligence (RN 209) | F-ID; published in Intelligence and National Security |
| 4 | TH vs MT | Mathiassen (2017) RN 326 vs Gregor (2006) RN 448 | F-MT informs Ch 3; F-TH informs Ch 4 |
| 5 | Argument vs report | Peretti (2014), To Share or Not to Share (RN 25) vs NIST SP 800-150 (RN 4) | G argues; F-CX reports |
| 6 | CTI-specificity filter | NIST IR 8286A, Cybersecurity Risk for ERM (RN 357) | F-CX; analytical but not CTI-specific |

### 2.2.5 Corpus Snapshot

The 413 records of the corpus are distributed across the four categories as shown in Table 2.5. Within the Foundational category, the four subtypes are distributed as shown in Table 2.6.

**Table 2.5 - Corpus distribution across the four categories**

| Category | Records | Percentage |
| --- | --- | --- |
| Foundational (F) | 173 | 41.9 |
| Technology (T) | 113 | 27.4 |
| Socio-technical (S) | 111 | 26.9 |
| Governance (G) | 16 | 3.9 |
| **Total** | 413 | 100.1 |

**Note.** Percentages may not sum to 100.0 due to rounding.

**Table 2.6 - Foundational subtype distribution**

| Subtype | Records | Percentage of F |
| --- | --- | --- |
| Contextual (F-CX) | 57 | 32.9 |
| Methodology (F-MT) | 46 | 26.6 |
| Intelligence Doctrine (F-ID) | 38 | 22.0 |
| Theory (F-TH) | 32 | 18.5 |
| **Total** | 173 | 100.0 |

The CTI-substantive subset of the corpus, comprising the T, G, and S categories together, contains 240 records. This is the population on which the chapter's claims about the CTI literature properly rest. The depth and cycle distributions within this subset, which carry the chapter's central empirical findings, are presented in Sections 2.6 and 2.7 respectively, where they perform their analytical work.

### 2.2.6 Contribution Disclosures and Reflexive Position

The author's prior contribution to the field requires explicit disclosure at two levels. The first, made in the canonical disclosure at the close of Section 2.1, concerns two publications of which the present author is first author: the agenda paper *A research agenda for studying the operationalization of cyber threat intelligence* (Ainslie et al., 2023) and the case-study paper *The practice of cyber-threat intelligence in organizations: A socio-technical case study of a mature financial organization* (Ainslie et al., 2026). Both are excluded from the corpus as publications arising from the thesis's own work. The second disclosure concerns Alsubaie, M.; Caldwell, A.; Pitruzzello, S.; Li, J.; Akram, N.; Maynard, S.; Ahmad, A.; Ainslie, S. (2025) (RN 398 in the corpus), a co-authored work retained within the CTI-substantive corpus rather than excluded. Alsubaie et al. is retained because it contributes to the CTI field independently of the thesis: the present author’s contribution to it concerned shared development of its socio-technical framing, not the empirical work this thesis reports, whereas the two first-authored works arise from the thesis’s own contributions and are therefore excluded. Retaining the paper acknowledges its place in the field; the disclosure here ensures the reader can see the author's interest in its inclusion.

A wider reflexive consideration applies to the entire review. The present author has worked professionally in the CTI field for some years before commencing doctoral candidature, and has formed views about the field's strengths and limits that necessarily shape what the review notices and how it characterises what it finds. This is true of any doctoral literature review and is not, in itself, a methodological defect; it is the condition under which doctoral research is conducted. The compensating discipline applied here is that every analytical claim about the field is anchored in the coding of the corpus, so that a reader who disagrees with the chapter's characterisations can examine the underlying coding and locate the basis of the disagreement. The coding is therefore both an analytical instrument and a transparency device: it discloses the empirical basis of the chapter's claims and makes them open to challenge.

The single-coder execution of the structured coding is addressed through the trustworthiness criteria the thesis adopts in Chapter 3. Inter-rater agreement is the credibility instrument of the positivist tradition; for an interpretive review, the analogous instrument is credibility through transparency, by which a second reader given the coding scheme, the decision rules, the worked examples and the released workbook can trace each coding judgement and form their own view of it. Three measures support this transparency in the present chapter: first, the decision rules documented in Section 2.2.4 and illustrated by worked examples; second, the corpus released alongside the thesis, which allows any reader to inspect every coded record; and third, the iterative development of the coding scheme in consultation with the supervisory panel over the course of the candidature, during which the four-category partition, the depth scale, and the cycle codes were refined through ongoing supervisory scrutiny. The chapter does not claim equivalence to formal inter-rater coding, but that the transparency measures together constitute the appropriate credibility instrument for the interpretive paradigm within which the review is conducted.

## 2.3 The Intelligence Tradition as Theoretical Backdrop

### 2.3.1 Why this section comes first

The CTI literature is a derived literature. Its core construct, the intelligence cycle, was not developed within cybersecurity but inherited from a discipline that has been thinking about intelligence as an organised practice since the middle of the twentieth century. To assess what the CTI literature has done with the cycle, the chapter must first establish what the cycle was taken to be in the discipline from which it came. A claim that CTI has underused the cycle, which Section 2.7 develops, requires a prior reading of what fully using the cycle would have looked like; this section therefore engages the foundational intelligence-studies literature in its own voice. Thirty-eight records in the corpus are coded F-ID, marking works whose primary contribution is to the intelligence tradition rather than to CTI directly. These works fall into three strata: the field-defining scholarship that has articulated what intelligence as a discipline takes itself to be; the cycle-critical scholarship that has interrogated the intelligence cycle as a descriptive and prescriptive device; and the doctrinal stratum, which records how the intelligence cycle has been institutionalised in operational practice across Western military and security communities. The section reads the first stratum closely, the second analytically, and the third as background. The argument advanced here, against which Section 2.7 will then read the CTI corpus, is that the intelligence cycle is neither a settled framework nor a discredited one. It is a contested architecture that has been argued over within intelligence studies for at least two decades, and the substance of that contest is methodologically rich. The CTI literature has, with rare exceptions, inherited the cycle as an emblem without inheriting the debate that surrounds it.

### 2.3.2 The definition problem

Before the cycle can be examined, an older question requires acknowledgement. Intelligence as a discipline has long struggled to define its own subject. Warner (2002), in an essay whose title states the difficulty plainly, ‘*Wanted: a definition of intelligence’*, observes that for a practice as old as recorded history, the field's failure to settle on a working definition is striking. Each author who addresses the matter, Warner notes, proposes a definition anew without reference to previous attempts, with the consequence that the literature accumulates definitions without converging on one. Breakspear (2013) returns to the question a decade later, proposing intelligence as a corporate capability to forecast change in time to do something about it. The definition is notable for two moves: it locates intelligence in capability rather than in product, and it admits opportunity as well as threat as the proper object of intelligence work. Both moves are at odds with prevailing usage. The CTI literature, by contrast, has tended to treat threat intelligence as if the qualifier threat settled the definitional question rather than narrowing it. That the foundational discipline has not closed the definitional debate is, in part, why the CTI literature inherits a construct (the intelligence cycle) without inheriting the conversation in which that construct sits. A literature that has not asked what intelligence is finds it difficult to assess whether a particular framework adequately describes the work of producing it.

### 2.3.3 The intelligence cycle as an inherited construct

The intelligence cycle, in its conventional formulations, comprises between four and six phases, and in some doctrinal expressions as many as eight, typically including: Direction (or Requirements), Collection, Processing (or described as including Exploitation), Analysis (sometimes combined with Processing), Dissemination, Evaluation, and, in some formulations, Feedback. The variation in phase count is not arbitrary; it tends to reflect the size and operational complexity of the institution articulating the cycle, with the more elaborate eight-phase formulations characteristic of large-organisational doctrine. The phases are arranged in a notional sequence in which intelligence priorities set by decision-makers drive the collection of raw information, which is processed and analysed into intelligence products that are then disseminated to those same decision-makers, whose subsequent priorities close the loop. The cycle has been a fixture of intelligence training and doctrine since at least the mid-twentieth century. Kent's (1964) writings on strategic intelligence and on words of estimative probability presuppose it; Lowenthal's (2020) widely-used textbook *Intelligence: From Secrets to Policy*, now in multiple editions, organises its account of intelligence work around it; and the doctrinal publications of Western military and security communities, including the US Army's FM 2-0, (2010), and ATP 2-33.4, (2020), the US Joint Chiefs of Staff's JP 2-0, (2013), the UK Ministry of Defence's JDP 2-00, (2023) and the Australian Defence Force's LWD 2-0, (2018), codify it as the organising framework for intelligence operations. The cycle's institutional presence should not, however, be mistaken for analytical consensus.

The intelligence-studies literature has produced an extended and serious critique of the cycle as a descriptive model. Phythian's (2013) book-length treatment *Understanding the Intelligence Cycle* opens by observing that the cycle has constituted a vital thread, one running through all social-science approaches to the study of intelligence and constituting a staple of professional training courses, and then proceeds to argue that the concept neither describes the actual work of intelligence production nor adequately captures the relationships between its phases. Phythian's diagnosis is not that the cycle is wrong but that it has been treated as a model when it is, at best, a heuristic.

The most influential critique remains Hulnick's (2006) paper *What's wrong with the Intelligence Cycle*, published in Intelligence and National Security. Hulnick's argument operates on two levels. At the level of description, he advances three specific objections to the cycle as a model of how intelligence work actually proceeds. First, policy officials rarely give collection guidance, with the consequence that the cycle's Direction phase is empirically anaemic; intelligence managers themselves drive the collection process, working from their understanding of gaps in the data base rather than from priorities delivered by consumers. Second, collection and analysis, which the cycle represents as operating in sequence, in fact operate in parallel; raw reporting frequently reaches policy consumers and analysts at about the same time, and the two processes proceed independently rather than waiting on each other. Third, decision-makers do not pause for intelligence products to be delivered before making policy decisions, but reach decisions on their own timelines and recruit intelligence to support those decisions where it does so; Hulnick observes drily that policy consumers often want intelligence to support policy rather than to inform it. At the level of structure, he advances a more consequential objection: the cycle, even taken on its own terms, fails to consider two of the four principal functions of intelligence work. Counter-intelligence and covert action sit entirely outside the cycle's frame, and Hulnick devotes the larger part of his paper to proposing alternative models for each that bear no resemblance to the cyclical pattern. The cycle is, in his concluding judgment, a flawed vision, and thus poor theory; one need only ask, he writes, those who have toiled in the fields of intelligence.

Loch Johnson (1986) makes a related argument in *Making the intelligence 'Cycle' work*, where the scare quotes around Cycle signal his position: the cycle is a stylisation that requires interpretive work to apply, not a description of an observable process. Evans (2009), writing in Defence Studies, takes a partially contrary position. His paper *Rethinking military intelligence failure - putting the wheels back on the intelligence cycle,* accepts that the cycle does not describe what happens in practice, but argues that its prescriptive value as a framework for organising intelligence work survives its descriptive limitations. The debate between Hulnick and Evans is, in this sense, a debate about what kind of object the cycle is: a model that should be evaluated by its fit with practice (Hulnick), or a framework whose value lies in the discipline it imposes on the work it organises (Evans). Both positions are defensible, and the disagreement between them is the kind of substantive debate the CTI literature would benefit from importing. Hulnick is, in addition, an instructive precedent in a second sense: having diagnosed the cycle as inadequate, he proceeds to develop alternative architectures that retain what the cycle does well while addressing what it does poorly. The thesis's approach in Chapter 4, which uses the cycle as kernel theory while crossing it with a stakeholder dimension, is in this tradition.

### 2.3.4 The cycle critique and what the thesis takes from it

Three implications follow from the cycle critique that bear directly on this thesis's use of the intelligence cycle as kernel theory in Chapter 4. The first is that the cycle is best understood as a framework for organising the analysis of intelligence work rather than as a description of how intelligence work actually proceeds. This is the position the thesis adopts: the four-phase stakeholder-activity model developed in Chapter 4 uses the cycle to discipline analytical attention across phases (Direction, Collection, Processing, Dissemination), without assuming that these phases occur in observed practice in the linear order the canonical cycle implies. The cycle, in this reading, is a heuristic for asking complete questions about operationalisation, not a model of what operationalisation does.

The second implication is that the cycle, used as a framework, must be paired with attention to the actors who do the work the cycle describes. Hulnick's descriptive critique is, in substance, an argument that the cycle abstracts away from the people and roles that make intelligence happen, and that the abstraction is what causes the cycle's poor descriptive fit. The thesis's response is to cross the intelligence cycle with a stakeholder dimension, producing the three-by-four matrix that organises Chapter 4. Whether this response succeeds is for Chapter 4 to answer; what is established here is that the cycle alone, as the foundational discipline bequeathed it, is insufficient for the work of explaining operationalisation in organisations. That insufficiency is something the intelligence-studies literature has known for two decades. The distinction between the diagnosis and its remedy should be marked here, since the thesis claims only the second. That the cycle abstracts away from the actor is Hulnick’s observation and not this thesis’s; what the intelligence-studies literature has not supplied is an instrument in which the actor dimension is specified rather than merely called for, and against which practice can be read. Chapter 4 constructs that instrument, and Chapter 7, Section 7.8.1 states what follows from it for research that would use the cycle in the same way.

The third implication concerns scope. Hulnick's structural objection, that the cycle omits counter-intelligence and covert action altogether, has an instructive parallel in the CTI case. CTI as practised in commercial organisations does not extend to covert action, but it has clear connections to defensive deception, attribution work, offensive measures where legally permitted and organisationally authorised, and the broader counter-intelligence posture of the organisation. A literature that inherits the cycle without inheriting the awareness that the cycle does not exhaust the field is at risk of treating its inherited framework as a complete account of the work to be done. The thesis's response in Chapter 4 is to bound its claims explicitly to the four-phase cycle, treating that bounding as a methodological choice rather than as a claim that the cycle covers everything that CTI work entails. The boundary is named so that what falls outside it remains visible.

### 2.3.5 What intelligence studies has learnt about its own practice

The intelligence-studies literature has not confined itself to critique of the cycle. A parallel body of work has examined the analytical practice of intelligence professionals and the epistemic standards by which that practice is judged. Heuer's (1999) *Psychology of Intelligence Analysis*, written for internal use in the CIA Directorate of Intelligence and subsequently published openly, established a research program on cognitive biases in intelligence work that has continued to develop. Pherson and Heuer's (2021) *Structured Analytic Techniques for Intelligence Analysts*, ($3^{rd}$ ed.), catalogues sixty-six techniques designed to discipline analytical work against the biases Heuer identified. Marrin (2011, 2018, 2020), across a series of papers in Intelligence and National Security, has examined the scholarship-practice gap in intelligence analysis (2011), the state of intelligence theory as a body of scholarship (2018), and the standards of analytic objectivity that the US Intelligence Community has inherited from idealised conceptions of scientific method (2020). Marrin's argument across these works is that intelligence analysis has been under-theorised in its scholarly literature, with the consequence that analytical practice has developed without the kind of theoretical foundation that other applied disciplines have built. Two further voices warrant explicit engagement. Gill and Phythian (2016), in *What is Intelligence Studies?*, propose that the field has matured into a recognisable discipline, with its own publishing venues, training pathways, and contested foundational questions, but that what intelligence studies is or should be remains internally contested even among its practitioners. Pili (2023), in *Deciphering intelligence analysis*, advances the provocative argument that intelligence analysis is more synthesis than analysis: that the core intelligence function consists of structuring the collection and reduction of sensory data rather than performing analysis in the conventional sense. Pili's argument is a recent one and has not yet shaped the CTI literature, but its implications for how CTI work is conceptualised are substantial. The cumulative picture is of a field that has developed substantial scholarly resources for thinking about intelligence as an analytical practice, has debated the limits of its central framework, and has theorised its own standards of judgement, resources the CTI literature has yet to draw on in any sustained way.

### 2.3.6 The professionalisation of private-sector intelligence

A final stratum of the intelligence-studies literature bears directly on the CTI case: the emerging body of work on the professionalisation of private-sector intelligence. Robson-Morrow (2022), in *Private sector intelligence: on the long path of professionalization*, examines the development of intelligence practice in the private sector against five established pillars of professionalisation: a shared identity, knowledge advancement, training and education, a code of ethics, and certification. Her conclusion is that private-sector intelligence is on the path toward professional status but is some way from arriving; the destination, she notes, remains uncertain. Ard (2022), in *Lessons Learned for the Private-Sector Intelligence Analyst*, draws on lessons from public-sector intelligence practice that might be ported to private-sector contexts.

The professionalisation literature is significant for the present thesis because CTI sits squarely within the territory it describes. The CTI practitioner, working in an organisation that has begun to invest in CTI as a capability, occupies precisely the position that Robson-Morrow's framework analyses: a role that draws on the techniques and traditions of intelligence work without yet having the institutional infrastructure of an established profession. The argument that the CTI literature has examined the components of operationalisation without examining their integration takes on additional weight when read against this professionalisation literature: the integration the CTI literature has not examined is, in part, the integration that professionalisation in the broader intelligence tradition has come to recognise as constitutive of mature practice.

### 2.3.7 What the thesis inherits and what it must do

The section has established three claims the chapter builds on: that the intelligence cycle is a contested but methodologically rich framework within the discipline from which CTI inherited it; that intelligence studies has developed parallel scholarship on analytical practice, standards of judgement, and private-sector professionalisation that CTI engages only sparingly; and that the inheritance is more emblematic than substantive, the cycle invoked but the conversation around it not imported. The subsequent sections argue that this thin inheritance is part of why the CTI literature has been unable to account adequately for how CTI is operationalised. A further consequence should be recorded, because it governs the shape of the thesis rather than of this chapter alone. The intelligence tradition supplies the framework through which operationalisation can be examined, but it does not supply the resources with which the resulting observations can be explained. Doctrine can say that a phase is performed, and by which group; it cannot say why the group performs it, why an interface fails, or why a practice persists that no policy prescribes. Explanation of that kind must be sought outside the tradition, and the thesis seeks it in three bodies of work that the CTI literature has engaged sparingly or not at all: boundary theory, which accounts for what happens where two knowledge communities meet; organisational learning theory, which accounts for the conditions under which experience does and does not become institutional knowledge; and institutional theory, which accounts for the pressures that make organisations converge upon forms whose usefulness is not itself examined. None of these is introduced to supplement the framework. Each is introduced at Chapter 7 to explain what the framework, once populated, revealed.

## 2.4 Technology Without Organisation

### 2.4.1 The largest of the substantive streams

The Technology stream of the CTI literature is, by a substantial margin, the most populous of the three CTI-substantive categories in the corpus. One hundred and thirteen records, or roughly forty-seven percent of the CTI-substantive subset, are coded T. The category captures works whose principal contribution concerns the platforms, tools, formats, feeds, and computational techniques through which CTI is produced, processed, exchanged, and consumed. It is the literature of CTI as a technical artefact, written largely by computer scientists and security engineers, published largely in technical conference proceedings and journals, and addressed largely to the question of how the artefact might be improved.

The size of this literature might be taken as evidence that CTI has been thoroughly examined. The argument advanced in this section, against which the empirical evidence is then assembled, is that the size of the Technology stream conceals an unusual depth distribution. Among the 113 T-coded records, only sixteen reach a depth of one or higher on the operationalisation scale, and only two reach a depth of two. The literature is broad and shallow. It has produced a profusion of artefacts and very few sustained examinations of how those artefacts come to be used in organisations. The section reads the Technology stream's principal contributors with the aim of characterising why this is so.

### 2.4.2 The standardisation move

The most influential single move in the Technology stream is the project of standardising the representation of CTI so that it might be exchanged automatically between organisations. The canonical statement of this project is Barnum's (2012) *Standardizing Cyber Threat Intelligence Information with the Structured Threat Information Expression (STIX*), published as a MITRE technical report and subsequently widely cited. Barnum's argument proceeds from an observation that has shaped the Technology stream ever since. Organisations facing immense volumes of complex cybersecurity information, he writes, have a foundational need for standardised, structured representations of CTI; without such representations, information sharing between organisations cannot be automated, and without automation, the volume of information defeats the analytical capacity available to use it.

STIX has, in the years since, become the dominant exchange format, joined by TAXII as the corresponding transport mechanism. Burger, Goodman, Kampanakis and Zhu (2014) extended the standardisation project to its logical next step in T*axonomy Model for Cyber Threat Intelligence Information Exchange Technologies*, where they argued for an ontological foundation beneath the proliferation of exchange formats; their reading of the field was that ontology developers had been collecting threat indicators on the basis of their experiential usefulness, with the consequence that the formats had multiplied without converging. For automation to succeed, Burger et al. wrote, it must handle tomorrow's attacks, not just yesterday's. The line is worth quoting because it captures, with unusual clarity, the assumption that grounds the standardisation move: CTI is fundamentally a problem of representational adequacy, to be solved by improving the representations. The platform literature that has accumulated around the standardisation move is voluminous. González-Granadillo, Faiella, Medeiros, Azevedo and González-Zarzosa (2021), in *ETIP: An Enriched Threat Intelligence Platform*, add open-source intelligence correlation and visualisation to existing platforms, and represent an entire genre that proposes a platform, demonstrates it on a corpus of indicators, and reports performance metrics. Riesco, Larriva-Novo and Villagrá (2020) propose a blockchain foundation for CTI exchange, Rantos, Spyros, Papanikolaou, Kritsas, Ilioudis and Katos (2020) examine interoperability across the ecosystem, and Adebayo and AbdulAziz (2014) extend signature-based detection. Each contributes a technical artefact; none engages organisational practice in any sustained way.

### 2.4.3 The cycle's near-absence

The pattern is sharpest when the Technology stream is examined against the intelligence cycle. Of the 113 T-coded records, eight engage the cycle fully (Y on the cycle reference scale), nine engage it partially (P), and ninety-six do not engage it at all (N). The roughly seven percent of T records that engage the cycle fully is the lowest proportion of any of the three CTI-substantive streams; the Socio-technical stream, by comparison, engages the cycle fully in a quarter of its records. The Technology stream's relationship to its kernel construct is therefore not merely thin but conspicuously thinner than the surrounding literature's.

Two T-stream works engage the cycle directly enough to be worth recovering. Sauerwein, Fischer, Rubsamen, Rosenberger, Stelzer and Breu (2021), in *From Threat Data to Actionable Intelligence: An Exploratory Analysis of the Intelligence Cycle Implementation in Cyber Threat Intelligence Sharing Platforms*, examine how the canonical phases of the intelligence cycle are or are not implemented in the platforms they survey. Their analysis finds that platforms differ significantly in their functional support for cycle phases, with strong support for Collection and Processing, partial support for Dissemination, and minimal support for Direction and Feedback. Sauerwein et al.'s diagnosis is the most explicit acknowledgment within the Technology stream that the field's tooling has developed without uniform reference to the cycle that, in principle, ought to organise it. de Melo e Silva, Costa Gondim, de Oliveira Albuquerque and García Villalba (2020), *in A Methodology to Evaluate Standards and Platforms within Cyber Threat Intelligence*, develop an evaluation framework that has cycle-phase coverage as one of its dimensions; their results are consistent with Sauerwein et al.'s observation. These two works are the exception that confirms the rule. The other ninety-six N-coded T records do not engage the cycle, and the great majority do not engage organisational practice either. The Technology stream has, with rare exceptions, developed as if the artefact were the unit of analysis and the organisation were a recipient of the artefact rather than a participant in its production and use.

### 2.4.4 The lone substantive treatment

The two T-stream records at depth two on the operationalisation scale are both versions of the same work. Bodeau, McCollum and Fox (2018), *Cyber Threat Modeling: Survey, Assessment, and Representative Framework*, was published in two near-identical forms: a MITRE technical paper (RN 93) and a Department of Homeland Security report version (RN 139). The work surveys cyber threat modelling frameworks, performs a comparative assessment across them, and extends an existing framework as a basis for cyber threat modelling for multiple purposes. It is the most substantial treatment of CTI as an integrated representational practice in the entire T-coded subset of the corpus.

What is notable about Bodeau et al. is what it does not do. The work is deeply technical, careful, and analytically self-aware about the limitations of existing frameworks; it carries the depth-two coding because it engages threat modelling as a representational practice rather than as a set of artefacts. But it does not engage the intelligence cycle (the work is coded cycle N), and it does not examine the organisational conditions under which threat models are constructed, validated, used, or updated. The single substantive T-stream treatment of operationalisation is therefore one that operates within representational practice without extending outward to the organisational context in which representational practice happens. This is not a criticism of Bodeau et al.'s work in its own terms, which discharges what it set out to do with competence. It is an observation about what the most substantive T-stream contribution in the corpus does not attempt.

### 2.4.5 Self-critique from within

The Technology stream is not without internal critics. Villalón-Huerta, Ripoll-Ripoll and Marco-Gisbert (2022), in *Key Requirements for the Detection and Sharing of Behavioral Indicators of Compromise*, advance an argument that is, in substance, a self-critique of the field's principal product. Atomic and computed indicators of compromise, they observe, can be useful when dealing with non-advanced actors, but they are easily avoided by skilled adversaries, and their usefulness is very limited, especially in terms of time of life. The indicators that the Technology stream has so substantially invested in producing and exchanging are, on this reading, of declining value against the adversaries the literature most needs to address. Villalón-Huerta et al. propose behavioural indicators as a more durable alternative, but the deeper observation embedded in their paper is that the standardisation move that has organised the Technology stream may have optimised for the wrong objects.

Sakellariou, Fouliras, Mavridis and Sarigiannidis (2022), in *A Reference Model for Cyber Threat Intelligence (CTI) Systems*, make a parallel observation. As a new field, they write, there is a lack of a conceptual framework with corresponding definitions. The paper's response is to propose such a framework, an eight-layer reference model for CTI systems. The substantive observation is that, two decades after the CTI literature began to accumulate, the field still lacks the conceptual scaffolding that more mature technical disciplines take as foundational. Schlette, Vielberth and Pernul (2021), *in CTI-SOC2M2: The Quest for Mature, Intelligence-Driven Security Operations and Incident Response Capabilities,* develop a maturity model for the integration of CTI into security operations centres; their framing is that everyday information security is essentially defined by the maturity of security operations and incident response capabilities, but that this maturity has developed without sustained attention to the CTI inputs that should inform it. The choice of word, maturity, recurs across the self-critical wing of the Technology stream and is not accidental.

### 2.4.6 The definitional vacuum and the unit of analysis

Underlying the Technology stream's characteristic failure is a condition the field has not resolved and has only recently begun to name explicitly. CTI has no authoritative, field-wide definition of what it is and what it comprises. There is no equivalent, for CTI, of the definitional anchoring that a standards body such as the National Institute of Standards and Technology (NIST) provides for adjacent areas of cybersecurity practice. Sakellariou et al. (2022), in the paper recovered in the previous subsection, state the difficulty directly: the lack of precise definitions of key concepts of CTI leads in many cases to misunderstanding and confusion when authors use different terms for the same concept. Their response is to propose a set of definitions for six key concepts, namely the threat intelligence process, the CTI source, the CTI product, the CTI producer, the CTI consumer, and the CTI system, on the grounds that these terms are used inconsistently across the literature.

What makes the definitional vacuum particularly striking is that it persists despite the existence of a substantial body of CTI-related standards. Sakellariou et al. (2022) catalogue seventeen such standards, among them YARA, MITRE ATT&CK, STIX and TAXII, the Cyber Kill Chain, and the Diamond Model. Their analysis yields the observation that most CTI-related standards do not define CTI concepts useful for the development of a reference model, but standardise particular procedures instead. The dense standards landscape, in other words, sits atop a definitional vacuum: the field has agreed extensively on how to represent and exchange particular kinds of CTI artefacts, while leaving the prior question of what CTI is and what it comprises substantially unsettled. The absence is consequential because, in the absence of an agreed definition of the object, the field cannot agree on the unit of analysis that intelligence work should take.

The disagreement surfaces most clearly in the treatment of indicators of compromise (IOC). One position within the literature, implicit in much of the platform and feed literature, treats indicators of compromise, internet protocol addresses, file hashes, and similar machine-readable artefacts as the proper objects of analyst attention; on this view, CTI is substantially the business of collecting, exchanging, and acting on these indicators at scale. A second position, articulated by Villalón-Huerta et al. (2022) among others, treats these same artefacts as atomic indicators of limited and declining value, the noise rather than the signal of intelligence work, and locates the proper object of analysis at a higher level of abstraction in the behaviours, intentions, and campaigns the atomic indicators only imperfectly reveal. The disagreement is not merely technical; it is a disagreement about what CTI is for. The cycle-based framing this thesis adopts entails the second position, because atomic indicators are properly understood as outputs of the Collection phase rather than as intelligence in the sense the Processing and Dissemination phases produce; to treat the Collection-phase artefact as the terminal product is to mistake a phase for the cycle.

The evolution of the field's tooling tracks the expansion of the problem rather than its resolution. The security information and event management platform emerged to aggregate and correlate the outputs of a security estate generating more alerts than any analyst could monitor; the threat intelligence platform emerged as a further stage when data volumes outgrew what event correlation could organise. Each stage answered a volume problem with a technical instrument, and none resolved the prior question of what the instruments were for, so organisations have acquired increasingly capable tooling without a corresponding clarification of the purpose it is to serve. The organisational dimension of this problem, namely whether organisations understand the purpose of CTI beyond what vendors advise is best practice, and how the CTI function is positioned relative to the security operations centre, is examined in Section 2.6, where the Socio-technical literature provides the evidence the present section's technical focus cannot.

### 2.4.7 What the T stream has and has not produced

The Technology stream has produced a sophisticated body of work on CTI as a representational and exchange problem. The standardisation project initiated by Barnum and extended by Burger and others has yielded operational formats that are now widely deployed; the platform literature has examined dozens of specific platform designs; the indicator literature has examined the lifecycle, utility, and limitations of the artefacts the platforms exchange. This is not a thin literature. It is a deep literature on a narrow object. What the Technology stream has not produced, in any sustained way, is an examination of the organisations into which the artefacts it studies are inserted. The literature describes the platforms but not the security operations centres that deploy them. The literature describes the indicators but not the analysts who decide which indicators warrant action. The literature describes the exchange protocols but not the inter-organisational relationships those protocols presuppose or fail to support. The cycle, where it appears at all, is mentioned more often than it is applied; the organisational stakeholders implicit in any cycle phase are typically absent from the analysis. The pattern is recognised within the field's own self-critical commentary.

Shin and Lowry (2020) observe that CTI research has largely been the purview of computer science from an algorithmic perspective, with organisational and behavioural perspectives lagging behind; Tounsi and Rais (2018), in their widely cited survey of technical threat intelligence, frame the dominant literature as a survey of technical instruments rather than of organisational practice; and Alsubaie, Ahmad and Maynard (2025) restate the position directly, characterising the discourse on CTI operationalisation as heavily dominated by the technology perspective. The Technology stream's characteristic limitation, recurring across these and other accounts, is capability examined without the organisational context of its use. The argument that the CTI literature has examined the components of operationalisation without examining their integration finds its first and clearest evidence in this section. The Technology stream has examined a particular component with care and at scale, has produced artefacts whose technical quality is in many cases substantial, and has done so largely without the analytical apparatus that would let it ask how those artefacts are operationalised in the organisations they are designed for. The next section examines whether the Governance stream, which might in principle have supplied that analytical apparatus, has done so.

### 2.4.8 Objection 1: An objection considered - platform-as-operationalisation

The chapter tests its argument at four points. The objections are numbered as a set, and each is placed where it bears most directly on the argument underway, so the numbering does not follow the order in which they are read: Objection 1 here, Objection 4 at Section 2.6.6, Objection 3 at Section 2.7.7, and Objection 2 at Section 2.8.6.

***Objection 1*** holds that the Technology stream's treatment of platforms, indicators, automation, and exchange formats already constitutes a form of operationalisation. On this reading, platforms such as STIX, TAXII, and MITRE ATT&CK, together with the broader infrastructure of threat-intelligence platforms and SOAR ecosystems, translate CTI into organisational capability through embedded automation, regardless of whether the literature surrounding them engages organisational practice analytically.

The objection has force in a specific sense. Where automated platforms genuinely embed CTI into organisational workflows, such as the automatic ingestion of indicators of compromise into a security operations centre's tooling, the platforms perform real operationalisation work. The chapter does not deny this. What it denies is that the embedded automation the platforms provide is the operationalisation question this thesis addresses. The platforms operationalise specific technical capabilities without operationalising the broader organisational question of how those capabilities articulate with stakeholder decisions, governance, and the intelligence cycle as a whole. The platform literature is necessary scaffolding for the thesis's question; it is not its answer.

## 2.5 Governance Without Practice

### 2.5.1 The smallest of the substantive streams

If the Technology stream is the most populous of the three CTI-substantive categories, the Governance stream is by far the least. Sixteen records, fewer than seven percent of the CTI-substantive subset, are coded G. The category captures works whose principal contribution concerns the policies, standards, sharing arrangements, regulatory contexts, and inter-organisational structures that surround the practice of CTI. As the decision rules set out in Section 2.2.4 made clear, the Governance category is deliberately disciplined: works that report or describe governance arrangements without analysing them are coded F-CX rather than G, and works whose analytical contribution is to broader cybersecurity governance rather than to CTI specifically are likewise excluded. The sixteen records that survive these filters are the works that argue, propose, or analyse the governance of CTI as a practice. The smallness of this stream is itself a finding. The governance of CTI, in the sense of how organisations should arrange, oversee, and account for their CTI activity, has attracted remarkably little sustained scholarly attention. What governance literature exists clusters around a single concern, and that concern is not governance within the organisation but the conditions under which intelligence may be shared between organisations. The argument of this section is that the Governance stream, like the Technology stream, has examined a particular component of operationalisation while leaving its integration into organisational practice substantially unexamined. Where the Technology stream produced capability without context, the Governance stream has produced process without practice.

### 2.5.2 The cycle's complete absence

One observation must be stated before the stream is read, because it is the most striking single fact about the Governance literature in the corpus. Of the sixteen G-coded records, not one engages the intelligence cycle. Every record in the stream is coded N on the cycle reference scale. The Technology stream, for all its thinness of cycle engagement, at least contained eight records that engaged the cycle fully; the Governance stream contains none. The literature that concerns itself with how CTI should be governed has developed in complete isolation from the analytical framework that defines what CTI is. Governance, in this literature, is governance of an information-sharing transaction, not governance of an intelligence process. The distinction is consequential and the section returns to it.

### 2.5.3 Information sharing as the governing concern

The dominant frame of the Governance stream is information sharing. The majority of the sixteen records address, in one form or another, the question of how organisations can or should share CTI with one another, and the legal, regulatory, commercial, and trust-related conditions that govern such sharing. Johnson, Feldman and Witte (2017), in *Cyber-Threat Intelligence and Information Sharing*, frame CTI governance substantially as a sharing problem: the value of CTI increases as it is shared, but sharing exposes the sharing organisation to risks that governance arrangements must manage. Wagner, Mahbub, Palomar and Abdallah (2019), in *Cyber Threat Intelligence Sharing: Survey and Research Directions*, survey the state of the sharing literature and characterise CTI sharing as a novel weapon in the arsenal of cyber defenders; their research-directions agenda is concerned predominantly with the automation of sharing and the challenges that automation raises, rather than with the governance of CTI as an organisational function.

The sharing literature divides along the question of what kind of problem sharing is, in three framings. The first treats it as a legal and privacy problem: Albakri, Boiten and De Lemos (2019) examine CTI sharing under the General Data Protection Regulation (GDPR), and Nweke and Wolthusen (2020) the legal issues attending sharing among critical-infrastructure entities; both locate the problem in the regulatory terrain and implicitly accept that, were the legal obstacles removed, sharing would proceed. The second treats it as a trust and commercial-risk problem: Peretti (2014), established in Section 2.2.4 as the exemplar of the argument-versus-report distinction, frames the question around the concerns that condition organisational willingness to participate, reputational risk and commercial sensitivity as much as legal exposure, which on Peretti’s reading cannot be regulated away. The third treats it as an inter-organisational coordination problem: Dandurand and Serrano (2013) locate the limitations of current practice in the absence of interoperable standards, of mechanisms to govern the use of sensitive information, and of means to validate data quality.

The three framings agree on sharing’s importance and difficulty but disagree on what the difficulty fundamentally is, locating it respectively in the regulatory terrain, in behavioural and commercial incentives, and in technical interoperability. They are not mutually exclusive, but they imply different remedies, and the stream’s failure to settle which should dominate, or how the three articulate, is itself a sign of its analytical immaturity. More consequentially for this thesis, none of them looks inside the organisation: all three frame governance at the boundary where CTI passes from one party to another, leaving the internal governance of the CTI function a question the stream does not pose.

Their shared object of governance is thus the inter-organisational transaction: a genuine concern, but governance of the space between organisations rather than the activity within them. How an organisation should oversee, resource, structure, and account for its own CTI function, before any question of sharing arises, is largely absent from the stream.

### 2.5.4 The financial-services governance sub-cluster

A small sub-cluster within the Governance stream bears directly on the empirical setting of this thesis, which examines CTI operationalisation in Australian financial services institutions. Two works in particular establish the regulatory context within which financial services CTI governance must operate. Arner, Castellano and Selga (2022), argue that finance has become, in a strong sense, a data activity: financial transactions are transfers of data, financial infrastructures are data networks, and the governance of finance has correspondingly become substantially a matter of data governance. Their argument matters for the present study because it situates CTI governance within a broader financial data governance apparatus that financial institutions already operate, raising the question of whether CTI is governed as part of that apparatus or as something separate from it.

Sutton, Shah, Harris and Lim (2022), in a practitioner analysis of the final reforms to Australia's critical infrastructure laws, document the passage of the Security Legislation Amendment (Critical Infrastructure Protection) Act 2022 and its imposition of security obligations on entities in designated critical-infrastructure sectors, financial services among them. The Australian regulatory context this work describes is the immediate governance environment within which the thesis's case-study organisations operate, and it establishes that CTI governance in Australian financial services is not a matter of organisational discretion alone but of statutory obligation. The sub-cluster is small, and neither work engages the intelligence cycle or the operationalisation question directly; but together they establish that the governance environment for the thesis's empirical setting is dense, regulated, and data-centred, which is context that the later empirical chapters draw on.

### 2.5.5 The analytical sharing literature at the organisational boundary

The Governance stream is supplemented, at its boundary, by a body of Foundational-Contextual work that analyses CTI sharing without meeting the CTI-specificity test that would admit it to the Governance category proper. The most substantial of these is Skopik, Settanni and Fiedler (2016), *A Problem Shared Is a Problem Halved: A Survey on the Dimensions of Collective Cyber Defence Through Security Information Sharing*. Skopik et al. survey the dimensions of collective cyber defence and provide one of the more analytically developed treatments of information sharing in the literature. The work is coded F-CX rather than G because its analytical contribution is to collective cyber defence broadly rather than to CTI governance specifically, but it is engaged here because it exemplifies, in its more sophisticated form, the same boundary the Governance stream exhibits. Even Skopik et al.'s developed analysis stops at the inter-organisational sharing relationship; the internal governance of the CTI function, the arrangements by which an organisation directs, resources, and oversees its own intelligence activity, is not the object of the analysis.

This pattern, in which even the most analytically capable governance-adjacent work addresses the sharing relationship rather than the internal practice, is the Governance stream's characteristic limitation. It is worth noting that the question of how CTI is integrated into organisational practice is not absent from the corpus altogether; it is the explicit concern of the Socio-technical stream examined in the next section, and it is there that works such as Baskerville, Spagnoletti and Kim (2014), which examines the relationship between incident-centred and intelligence-centred approaches to organisational security, do their analytical work. The point is that this concern sits in the Socio-technical stream and is largely absent from the Governance stream, where one might have expected the governance of the internal function to be examined.

### 2.5.6 Process without practice

The Governance stream's failure mode is the counterpart of the Technology stream's. Where the Technology stream produced sophisticated treatments of CTI capability without examining the organisational context of capability use, the Governance stream has produced treatments of CTI process, in the specific sense of the inter-organisational sharing process, without examining the organisational practice that process is meant to serve. The governance literature knows a great deal about the conditions under which intelligence can be shared safely and lawfully across organisational boundaries. It knows very little about how an organisation should govern the intelligence activity that produces something worth sharing in the first place. The complete absence of cycle engagement across the stream is the analytical signature of this limitation. A literature that governed CTI as an intelligence process would have reason to engage the framework that defines the phases of that process; a literature that governs an information-sharing transaction has no such reason, because the transaction is visible without reference to the cycle that produced the thing being transacted. The Governance stream's silence on the cycle is therefore not an oversight but a consequence of where the stream has located the object of governance. It has governed the boundary and left the interior ungoverned. The argument that the CTI literature has examined the components of operationalisation without examining their integration now has its second body of evidence: the Technology stream examined capability, the Governance stream the sharing process, and neither examined the organisational practice within which the two must be integrated. The next section examines the one stream that has taken that practice as its explicit object.

## 2.6 Socio-Technical Practice and Its Limits

### 2.6.1 The stream that takes practice as its object

The Socio-technical stream is the one body of CTI literature that takes organisational practice as its explicit object. Where the Technology stream examines the artefact and the Governance stream examines the inter-organisational transaction, the Socio-technical stream examines how CTI enters the working life of an organisation: the roles through which it is produced and consumed, the decision processes it informs, the structures within which it is positioned, and the human and organisational factors that condition its use. One hundred and eleven records in the corpus carry a Socio-technical coding, making the stream comparable in size to the Technology stream and far larger than the Governance stream. If the integrative account of operationalisation that the Technology and Governance streams did not provide is to be found anywhere in the CTI literature, it is to be found here.

This section is organised in two tiers, reflecting a sharp internal division within the stream. The first tier, examined in Section 2.6.2, is the broad body of Socio-technical work that engages organisational practice at the level of definition, illustration, or general description without sustained analytical depth. The second tier, examined in Section 2.6.3 through Section 2.6.5, is the small minority of works that engage operationalisation with analytical seriousness. The division between the two tiers is stark, and characterising it precisely is the central empirical task of this section. The argument it supports is the third of the chapter's three characteristic-gap framings: where the Technology stream produced capability without context and the Governance stream produced process without practice, the Socio-technical stream has produced, in its overwhelming majority, practice without depth.

### 2.6.2 The broad and shallow majority

The depth distribution within the Socio-technical stream tells the essential story. Of the 111 Socio-technical records, eighty-eight are coded at depth zero on the operationalisation scale, meaning they do not engage operationalisation as a substantive analytical concern even where they touch organisational practice. A further seventeen are coded at depth one, engaging operationalisation at the level of definition or general description. Only six records reach depth two or above. The stream that takes organisational practice as its object engages that practice with analytical depth in fewer than six percent of its records. The cycle distribution within the stream is more encouraging than that of the Technology or Governance streams, though it remains modest. Twenty-seven Socio-technical records engage the intelligence cycle fully, eighteen partially, and sixty-six not at all. The stream's fuller engagement with the cycle, relative to the other two, is consistent with its orientation toward practice: a literature concerned with how intelligence is used in organisations has more occasion to reference the process framework that organises intelligence work than a literature concerned with artefacts or transactions. But the correlation between cycle engagement and analytical depth, examined in detail in Section 2.7, reveals that cycle engagement alone does not produce depth; many of the cycle-engaging Socio-technical records remain at depth zero or one. The broad majority of the Socio-technical stream, in short, gestures at organisational practice without examining it closely: it describes the existence of CTI functions, asserts their importance, and recommends their adoption, but does not, for the most part, investigate how those functions actually come to work within the organisations that host them.

This is not a worthless literature; description and advocacy have their place in an emerging field. But it is not the integrative analytical literature that the operationalisation question requires, and the question of whether such a literature exists at all turns on the six records that reach depth two or above.

### 2.6.3 The deep minority

Eight records in the entire CTI-substantive corpus reach depth two or above on the operationalisation scale. Two of these are the single Bodeau, McCollum and Fox (2018) work, coded Technology and engaged in Section 2.4, which examines threat modelling as a representational practice without extending to organisational context. The remaining six are Socio-technical, and they constitute the analytical core of the CTI literature on operationalisation. They are set out in Table 2.7.

**Table 2.7 - Cyber threat intelligence-substantive records at operationalisation depth two or above**

| RN | Code | Authors (year) | Contribution |
| --- | --- | --- | --- |
| 15 | S-3-P | Kotsias, Ahmad & Scheepers (2022) | Adoption and integration of CTI in a commercial organisation |
| 9 | S-2-N | Berndt & Ophoff (2020) | The value of a CTI function, examined across organisations |
| 89 | S-2-N | Ahmad, Maynard & Shanks (2015) | Incident response and security learning in a financial organisation |
| 91 | S-2-Y | Gibson, Gundert, Liska et al. (2020) | Practitioner account of security intelligence as an integrated practice |
| 123 | S-2-N | Baskerville, Spagnoletti & Kim (2014) | The strategic balance between prevention and response paradigms |
| 386 | S-2-Y | Brown & Sfakianakis (2025) | Practitioner survey of the maturing CTI field |

That the analytical core of an entire field's operationalisation literature comprises six records is the single most consequential finding of this chapter. It is the empirical foundation of the claim that the CTI literature has examined the components of operationalisation without examining their integration. The components are examined across hundreds of records; the integration is examined, with depth, in six. The remainder of this section reads those six, beginning with the five that frame the question and culminating in the one that comes closest to answering it.

### 2.6.4 Framing the operationalisation question

Five of the six deep records frame the operationalisation question without resolving it, each illuminating a different facet of the problem. Read together, they establish the dimensions of operationalisation that an adequate account would need to integrate.

Berndt and Ophoff (2020), in *Exploring the Value of a Cyber Threat Intelligence Function in an Organization*, take as their starting point an observation that recurs across the deep records: CTI is understood and experienced differently across organisations. Using a socio-technical framework and a qualitative study of South African organisations, they find that the CTI function is interpreted and implemented differently in each organisation they examine, that its tasks tend to be manual and resource-intensive, and that only larger organisations have the resources to operate the function as it is conceived in the literature. The significance of Berndt and Ophoff's work lies in its demonstration that there is no single thing called a CTI function whose operationalisation could be described once and for all; the function is constituted differently by each organisation that adopts it.

Ahmad, Maynard and Shanks (2015), in *A Case Analysis of Information Systems and Security Incident Responses*, examine an Australian financial organisation, the same sector this thesis studies, and identify systemic shortcomings in the relationship between incident response and security management. Their central finding is that organisations accumulate considerable experience through their incident response teams but fail to translate that experience into improved security management, because of a distinct lack of communication and collaboration between the two functions. CTI, if it is operationalised at all, must move between organisational functions; Ahmad, Maynard and Shanks document the conditions under which such movement fails.

Baskerville, Spagnoletti and Kim (2014), in *Incident-Centered Information Security: Managing a Strategic Balance Between Prevention and Response*, advance the conceptual distinction that the previous section reserved for engagement here. They distinguish a prevention paradigm, aimed at managing predicted threats, from a response paradigm, aimed at managing unpredicted threats, and argue through a comparative case study of three European organisations that effective information security requires managing the balance between the two rather than allowing prevention to dominate. The distinction bears directly on the operationalisation of CTI, because CTI sits awkwardly across the prevention-response divide: it is partly an instrument of prevention, anticipating threats before they materialise, and partly an instrument of response, informing the handling of threats already encountered.

The two practitioner works among the deep records contribute the view from inside the practice. Gibson, Gundert, Liska and colleagues (2020), in *The Security Intelligence Handbook*, advance an outcomes-centric conception of security intelligence that fuses internal and external threat, security, and business insights across an organisation, and that scales to the organisation's size, maturity, and needs. The handbook is a commercial publication and carries the orientation that origin implies, but it is coded at depth two and engages the cycle fully, its account of security intelligence as an integrated organisation-wide practice being more developed than most of the academic Socio-technical literature manages. Its observation that most people understand security intelligence only partially, having encountered only one aspect of it, is in effect a practitioner statement of the integration problem this thesis addresses. Brown and Sfakianakis (2025), in the S*ANS 2025 Cyber Threat Intelligence Survey*, provide the most current practitioner view in the corpus, and their headline characterisation is directly germane to the chapter's argument: the CTI field is, they report, steadily maturing, with more organisations establishing dedicated CTI teams, increasingly integrating automation, and moving toward standardised frameworks such as MITRE ATT&CK. That a 2025 practitioner survey still frames the field in terms of incomplete maturation confirms, from inside the practice, the immaturity the academic literature has been slower to name.

Read together, these works partition the operationalisation problem along complementary axes, each carrying a limit. Berndt and Ophoff (2020) establish that the CTI function is constituted differently by each organisation, so operationalisation must be understood as situated practice, but document variation without explaining what produces it. Ahmad, Maynard and Shanks (2015) locate a specific pathology, the failure of intelligence generated in incident response to flow into security management, showing that operationalisation requires examining the relationships between functions, but do not theorise the conditions under which the flow succeeds. Baskerville, Spagnoletti and Kim (2014) supply the strategic frame, showing that CTI sits across the prevention-response divide and cannot be operationalised by either paradigm alone, but address information security at the strategic level rather than CTI at the practice level.

Kotsias, Ahmad and Scheepers (2022), examined in detail in the next subsection, take the operationalisation question furthest of any work in the corpus, contributing a longitudinal case study of how CTI becomes embedded in a single financial organisation; their analytical limits are examined in Section 2.6.5, but the relevant point here is that even the deepest work in the stream is the deep work of one organisation, not of a comparison across organisations that would reveal what produces the variation Berndt and Ophoff document. The four works do not contradict one another; they address different facets of an operationalisation question that none of them, individually, answers in full. What they leave unresolved, taken collectively, is the question of how the facets connect, which is the integrative question this thesis is positioned to address.

### 2.6.5 The work that comes closest: Kotsias, Ahmad and Scheepers (2022)

One record in the entire corpus reaches depth three on the operationalisation scale. Kotsias, Ahmad and Scheepers (2022), *Adopting and Integrating Cyber-Threat Intelligence in a Commercial Organization*, published in the European Journal of Information Systems, is the only work in the CTI literature to examine the adoption and integration of CTI in an organisation as its principal analytical object and to treat that examination with sustained theoretical and empirical depth. It is, for that reason, the single most important antecedent to the present thesis. Kotsias and colleagues begin from a diagnosis of asymmetry: cyber-attacks are increasingly perpetrated by organised and persistent entities, commercial firms in full compliance with best-practice standards cannot cope with military-style attacks, and the key avenue to resolving the asymmetry is for organisations to leverage CTI to direct their cyber-defence. The framing is significant because it positions CTI not as one security capability among many but as the means by which an organisation directs the whole of its defensive effort. This is operationalisation conceived at the level of organisational strategy, not at the level of platform or feed.

The central contribution of Kotsias and colleagues, for the purposes of this thesis, is their identification of what the field does not yet know. There is, they write, limited know-how on how to package CTI to inform the practices of enterprise-wide stakeholders. The observation is doubly important. It names the gap precisely, the difficulty lying not in acquiring CTI but in rendering it usable by the organisational actors whose practices it must inform; and it introduces the stakeholder dimension explicitly, in recognising that the packaging of intelligence for stakeholders in the plural is the unresolved problem. That recognition is the point of departure for the present thesis, whose conceptual framework in Chapter 4 develops precisely the stakeholder dimension that Kotsias and colleagues identify as underexamined. Yet for all its depth, Kotsias and colleagues' work is coded as engaging the intelligence cycle only partially. The work examines adoption and integration with great care, and it recognises the stakeholder dimension, but it does not organise its analysis around the full intelligence cycle; the phases of the cycle are not the structuring device through which the adoption and integration are examined. This is the precise location of the opening the present thesis occupies. Kotsias and colleagues established that CTI integration in a commercial organisation can be studied with depth, that the stakeholder dimension is central, and that the field lacks know-how on packaging intelligence for enterprise-wide stakeholders.

What remained was to cross the stakeholder dimension they identified with the full intelligence-cycle architecture that the foundational discipline provides, and to do so across more than the single organisation their clinical study examined. The gap that the present thesis fills is, in this sense, the gap between the depth-three, partial-cycle work that Kotsias and colleagues produced and the depth-three, full-cycle, multi-stakeholder account that the operationalisation question requires.

### 2.6.6 Objection 4: An objection considered - the closest work as a sufficient answer

***Objection 4*** holds that Kotsias, Ahmad and Scheepers (2022) already constitute a substantial answer to the question the thesis poses, and that the gap the chapter identifies is therefore smaller than the chapter claims. If the deepest work in the corpus has, in substantial part, addressed the question, then the thesis's contribution is one of extension rather than the addressing of a genuine gap.

Kotsias, Ahmad and Scheepers do indeed advance the operationalisation question further than any other work in the corpus, and the preceding analysis acknowledged this and identified the stakeholder dimension that their work leaves unresolved as the constructive opening the thesis occupies. The argument is not that they failed to address the question but that they addressed part of it, the adoption and integration of CTI within a single commercial organisation, and that the part they did not address, the stakeholder-activity articulation across the cycle, is the part an integrative account requires. The objection is partially right: the gap is smaller because Kotsias and colleagues have closed part of it, and the remainder is what the thesis addresses.

### 2.6.7 Practice without depth

The Socio-technical stream has taken organisational practice as its object and has, in a small number of works, examined that practice with real analytical seriousness. Berndt and Ophoff established the variation that operationalisation must explain; Ahmad, Maynard and Shanks located a specific pathology of inter-functional intelligence transfer; Baskerville and colleagues situated CTI within the prevention-response balance; the practitioner works supplied the view from inside a maturing practice; and Kotsias, Ahmad and Scheepers came closest of all, examining adoption and integration with depth and identifying the stakeholder dimension as the unresolved problem. These are genuine contributions, and the chapter's argument does not diminish them. But six records, one of them reaching full depth and none combining full depth with full cycle engagement across multiple organisations, cannot constitute an adequate account of operationalisation for an entire field. The overwhelming majority of the Socio-technical stream describes practice without examining it; the analytical minority examines it but, with the partial exception of Kotsias and colleagues, does not integrate the dimensions that an account of operationalisation must bring together.

The stream's characteristic limitation is practice without depth: a literature oriented toward organisational practice that has not, in the main, developed the analytical depth to explain how that practice is constituted. With this section, the chapter's three characteristic-gap framings are complete. The Technology stream produced capability without context; the Governance stream produced process without practice; the Socio-technical stream produced practice without depth. No stream produced the integrative account, and the deepest single work in the corpus, while identifying the stakeholder dimension that integration requires, engaged the intelligence cycle only partially.

The next section examines the cycle dimension across the whole corpus directly, and asks what the patterns of cycle engagement reveal about why the integrative account has not been produced. Before proceeding, Table 2.8 consolidates the chapter's reading of the three substantive streams, summarising for each the dominant focus, the representative examples engaged in the preceding sections, the substantive contribution the stream has made, what the stream has left underdeveloped, and the link to the gap the chapter is constructing.

**Table 2.8 - Synthesis of the three cyber threat intelligence-substantive streams**

| Technology (T) | |
| --- | --- |
| Dominant focus | Cyber threat intelligence as platforms, feeds, standards, indicators, automation, and exchange formats |
| Representative examples engaged | Bodeau et al. (2018); Sauerwein et al. (2021); Burger et al. (2014); Villalón-Huerta et al. (2022); standards literature; (STIX, TAXII, MITRE ATT&CK) |
| Contribution | Strong treatment of technical artefacts, data formats, threat models, automation mechanisms, and sharing platforms |
| Underdeveloped | Treats the organisation as a recipient of cyber threat intelligence capability rather than as an active setting in which cyber threat intelligence is interpreted, governed, and used; limited engagement with stakeholders, with organisational decision-making, and with the intelligence cycle as an analytical architecture |
| Link to the gap | Capability without context: the stream explains the instruments of cyber threat intelligence without explaining how those instruments become embedded organisational practice |
| Governance (G) | |
| Dominant focus | Cyber threat intelligence sharing as a legal, regulatory, trust, commercial-risk, or inter-organisational coordination problem |
| Representative examples engaged | Johnson, Feldman and Witte (2017); Wagner et al. (2019); Albakri, Boiten and De Lemos (2019); Peretti (2014); Dandurand and Serrano (2013); Arner et al. (2022); Sutton et al. (2022); Skopik et al. (2016) as a boundary case |
| Contribution | Establishes the institutional, legal, and regulatory terrain within which cyber threat intelligence sharing occurs; identifies the conditions under which inter-organisational sharing succeeds or fails |
| Underdeveloped | Locates the object of governance at the inter-organisational boundary rather than within the organisation; the question of how an organisation should govern its own cyber threat intelligence function before any sharing arises is largely absent; no record in the stream engages the intelligence cycle |
| Link to the gap | Process without practice: the stream governs the sharing transaction without examining the organisational practice that the transaction is meant to serve |
| Socio-technical (S) | |
| Dominant focus | Cyber threat intelligence as an embedded organisational practice, including its relationship to incident response, security management, and decision-making |
| Representative examples engaged | Berndt and Ophoff (2020); Ahmad, Maynard and Shanks (2015); Baskerville, Spagnoletti and Kim (2014); Kotsias, Ahmad and Scheepers (2022); Gibson et al. (2020); Brown and Sfakianakis (2025) |
| Contribution | Examines cyber threat intelligence as situated practice; documents organisational variation; locates specific pathologies of inter-functional intelligence transfer; provides strategic framing through the prevention-response balance |
| Underdeveloped | Depth is concentrated in a small minority of works (six of 111); among these, none combines deep operationalisation analysis with full cycle engagement and the stakeholder dimension across multiple organisations |
| Link to the gap | Practice without depth: a literature oriented toward organisational practice that has not, in the main, developed the analytical depth or the integrative architecture to explain how that practice is constituted |

## 2.7 The Cycle as Absent Architecture

### 2.7.1 The cycle across the whole corpus

The preceding three sections examined the CTI-substantive streams one at a time, noting in each the stream's relationship to the intelligence cycle. This section draws those observations together and examines the cycle across the whole CTI-substantive corpus, because the pattern of cycle engagement, viewed at corpus level, is the clearest single piece of evidence for why the integrative account of operationalisation has not been produced. The intelligence cycle is the framework the foundational discipline bequeathed to CTI for exactly the purpose of integrating the phases of intelligence work. If the CTI literature had used it, the integration the preceding sections found missing might have been achieved. The literature has, for the most part, not used it.

Of the 240 CTI-substantive records, thirty-five engage the intelligence cycle fully, twenty-seven partially, and one hundred and seventy-eight not at all. Cycle engagement of any kind is therefore present in around one-quarter of the corpus, and full engagement in fewer than fifteen percent. Almost three-quarters of the literature that takes CTI as its substantive subject makes no reference to the analytical framework that defines what intelligence is and how its phases relate. This is the corpus-level statement of a pattern that Section 2.3 anticipated: the CTI literature has inherited the intelligence cycle as an emblem, invoking it where it is invoked at all as a gesture toward the field's intelligence heritage, without inheriting the cycle as a working architecture for organising the analysis of intelligence work.

### 2.7.2 The distribution of cycle engagement across the streams

The corpus-level figure conceals a sharp variation across the three streams, and the variation is itself instructive. The Governance stream engages the cycle in none of its sixteen records; its cycle engagement is zero. The Technology stream engages the cycle fully in eight of its 113 records, around seven percent, with a further nine partial and ninety-six absent. The Socio-technical stream engages the cycle most fully of the three, in twenty-seven of its 111 records, a quarter of the stream, with eighteen partial and sixty-six absent. The ordering is not accidental. Cycle engagement rises with a stream's orientation toward intelligence as a process: the Governance stream, concerned with the inter-organisational sharing transaction, has least occasion to reference the process framework; the Technology stream, concerned with artefacts, has little more; the Socio-technical stream, concerned with how intelligence is used in organisations, has most. Even in the Socio-technical stream, however, full cycle engagement is a minority practice, present in only a quarter of records. The relationship between cycle engagement and the analytical depth of operationalisation treatment is the most consequential pattern in the corpus, and it requires care to state correctly, because it pulls in two directions at once.

### 2.7.3 Cycle engagement and depth: the general correlation

Across the corpus as a whole, cycle engagement and operationalisation depth are positively associated. Of the thirty-five records that engage the cycle fully, seventeen, just under half, reach a depth of one or higher on the operationalisation scale. Of the one hundred and seventy-eight records that do not engage the cycle, only sixteen, around nine percent, reach a depth of one or higher. A record that engages the cycle fully is therefore more than five times as likely to engage operationalisation with some analytical depth as a record that does not engage the cycle at all. The partial-engagement records sit between the two, with around thirty percent reaching depth one or higher.

The association is not, in itself, evidence of causation, and the direction of any causal relationship is genuinely ambiguous. It may be that engaging the cycle disposes an author toward deeper operationalisation analysis, because the cycle supplies the phases across which operationalisation must be examined and so prompts a more complete treatment. It may equally be that authors who are already disposed toward deep operationalisation analysis are, for that reason, more likely to reach for the cycle as the framework their analysis requires. The two readings are not mutually exclusive, and the cross-sectional coding cannot distinguish them. What the coding establishes is the association itself: the cycle and analytical depth travel together across the corpus, and the literature that ignores the cycle is overwhelmingly the literature that remains at the surface of the operationalisation question. This is consistent with the argument of Section 2.3, that the cycle is a resource for asking complete questions about intelligence work, and that a literature which declines the resource is correspondingly less equipped to ask those questions.

### 2.7.4 The decoupling at the top

The general correlation, however, conceals a reversal at the very top of the depth scale that is the single most important finding for the positioning of this thesis. Among the eight records that reach depth two or above, the relationship between depth and cycle engagement does not hold. Of those eight deepest records, only two engage the cycle fully; one engages it partially; and five do not engage it at all. The sole record to reach depth three, Kotsias, Ahmad and Scheepers (2022), engages the cycle only partially. The works that go deepest into the operationalisation question are not, in the main, the works that engage the cycle most fully. This decoupling is the precise shape of the research gap. Read at corpus level, the cycle and depth are correlated, establishing that the cycle is a resource for depth; read at the top of the depth scale, the correlation breaks, establishing that no existing work has combined the resource with the depth it enables. The space no record occupies is that of deep operationalisation analysis conducted through full engagement with the intelligence cycle. The two records at depth two that do engage the cycle fully are the practitioner works, Gibson and colleagues' handbook and Brown and Sfakianakis' survey, neither of which is an academic analysis of the kind that would theorise operationalisation; the academic works that reach depth two or above, including the sole depth-three work, engage the cycle partially or not at all.

The gap is therefore not that the CTI literature has failed to engage operationalisation, nor that it has failed to engage the cycle, but that it has not done both at once with analytical depth. Kotsias and colleagues came closest, reaching the greatest depth in the corpus and identifying the stakeholder dimension that integration requires, but engaging the cycle only partially. The thesis's conceptual contribution, developed in Chapter 4, occupies exactly the unoccupied space: it brings the full intelligence cycle to bear, as kernel theory, on the operationalisation question, and crosses the cycle with the stakeholder dimension that Kotsias and colleagues identified, thereby combining the depth, the cycle, and the stakeholder dimension that no single record in the corpus has combined.

### 2.7.5 Why the architecture has remained absent

The pattern invites a question that the coding cannot answer but that the foundational literature of Section 2.3 illuminates. Why has the CTI literature, inheriting a framework purpose-built for integrating the phases of intelligence work, so largely declined to use it? Three explanations, none exclusive, are consistent with the evidence.

The first is disciplinary provenance. The Technology stream, which is the largest single body of CTI literature, is written predominantly by computer scientists and security engineers whose training does not include the intelligence-studies tradition in which the cycle is a foundational construct. For these authors the cycle is not a familiar tool declined but an unfamiliar one never encountered; the framework that intelligence-studies scholars treat as gospel, in Hulnick's word, is simply not part of the intellectual equipment the technology literature brings to the field. The cycle's near-absence from the Technology stream is, on this reading, a consequence of who writes that stream.

The second is the thinness of the inheritance itself. As Section 2.3 established, the CTI literature has inherited the cycle as an emblem rather than as the contested, debated, methodologically rich construct that intelligence studies actually developed. A literature that knows the cycle only as a diagram of five or six phases arranged in a loop has inherited too little to use it analytically; the cycle becomes something to cite in an introduction rather than something to think with. The works that engage the cycle fully are disproportionately those that have engaged the intelligence tradition more broadly, which is why full cycle engagement and analytical depth are correlated across the corpus.

The third explanation is the one this thesis's argument has been building toward across the preceding sections, and it returns the chapter to the question of the field's maturity. Hulnick's critique, recovered in Section 2.3, was that the canonical cycle abstracts away from the actors who do the work of intelligence, and that this abstraction is the source of the cycle's poor descriptive fit. A field that inherited the cycle in its abstracted form, without the actors, would find the cycle difficult to apply to the concretely organisational question of operationalisation, because operationalisation is precisely a question about actors: about which organisational stakeholders do what, across the phases of the intelligence process. The CTI literature's difficulty in using the cycle to examine operationalisation may therefore reflect not a failure to reach for the cycle but a limitation in the form of the cycle the field inherited. The cycle as a sequence of phases, absent the stakeholders who enact those phases, is poorly suited to the operationalisation question. The cycle crossed with the stakeholders, which is the construction Chapter 4 undertakes, is the form the question requires.

That this construction has not previously been attempted is, in the end, the gap the thesis fills, and the absence of the cycle as a working architecture across three-quarters of the corpus is the evidence that the gap is real.

### 2.7.6 The evidence assembled

This section has assembled the cycle dimension of the chapter's argument. Almost three-quarters of the CTI-substantive corpus does not engage the intelligence cycle at all. Cycle engagement varies across the streams in proportion to their orientation toward intelligence as a process, from complete absence in the Governance stream to a quarter of the Socio-technical stream. Across the corpus, cycle engagement and operationalisation depth are positively correlated, which establishes the cycle as a resource for the analytical depth the operationalisation question requires. At the top of the depth scale, however, the correlation breaks: the deepest analyses in the corpus were conducted without full cycle engagement, and the fullest cycle engagements were not the deepest analyses. No record in the corpus combines deep operationalisation analysis with full cycle engagement, and the sole record to reach the greatest depth engages the cycle only partially while identifying the stakeholder dimension that an integrative account requires. The unoccupied space, deep operationalisation analysis conducted through the full cycle and crossed with the organisational stakeholders, is the space the thesis occupies. The next section turns from the academic corpus to the practitioner literature, and examines what the divide between the two reveals about the condition of the field.

### 2.7.7 Objection 3: An objection considered - cycle absence as conscious rejection

***Objection 3*** holds that the CTI literature's limited engagement with the intelligence cycle reflects a conscious rejection of the cycle rather than an oversight. On this reading, the literature has examined the cycle, found it wanting for the CTI context, and moved on. The chapter's analytical use of cycle engagement as a marker of integrative seriousness therefore mistakes a methodological choice for a methodological failure.

The intelligence-studies literature engaged in Section 2.3 contains exactly the kind of explicit critique of the cycle the objection envisages. Hulnick and Evans, among others, have argued that the cycle misrepresents how intelligence is actually produced, and the chapter has acknowledged this engagement at length. But the CTI literature, in the main, does not engage the cycle critically. It either invokes the cycle as a passing reference or omits it entirely. Of the 240 CTI-substantive records, 178 are coded N, meaning the cycle is absent rather than rejected, and the 35 coded Y in general use it descriptively rather than critique it. A literature that had consciously rejected the cycle would carry the marks of that rejection in explicit argument against its adequacy for the CTI case; in the main it does not. The cycle’s near-absence is therefore better read as oversight than as principled rejection, though the chapter acknowledges that a small minority of works approach the rejection position. The thesis's reasons for retaining the cycle, despite its critics, are set out in Section 2.3.4.

## 2.8 The Practitioner-Academic Divide

### 2.8.1 A field written from two directions

The CTI literature is written from two directions at once, and the relationship between them is a structural feature of the field rather than an incidental fact about its sources. On one side is the academic literature: peer-reviewed work, published in information-systems, security, and intelligence-studies venues, produced by scholars and subject to the disciplinary conventions of those venues. On the other is the practitioner literature: survey reports, handbooks, white papers, and threat reports, produced by vendors, industry bodies, and the practitioners themselves, addressed to operating organisations and subject to the conventions of professional rather than scholarly publication. The decision rules set out in Section 2.2.4 admitted practitioner survey instruments to the CTI-substantive corpus on the ground that their subject is CTI practice, while excluding vendor threat reports as contextual. The corpus therefore contains a substantial body of practitioner work alongside its academic core, and the divide between the two is the subject of this section.

The argument advanced here is that the divide should be read neither as a deficiency of the practitioner literature relative to the academic, nor as evidence that the academic literature has been overtaken by practice, but as a symptom of the condition the chapter has been characterising throughout: a field that has not yet matured to the point where its practice and its scholarship inform one another. Each side of the divide sees something the other does not, and the absence of a sustained conversation between them is itself a marker of immaturity.

### 2.8.2 What the practitioner literature reveals: the SANS series

The single most valuable practitioner resource in the corpus is the annual Cyber Threat Intelligence Survey conducted by the SANS Institute, which the corpus captures as a near-continuous series from 2015 to 2025. The series is, in effect, a decade-long longitudinal record of the field's self-assessment, conducted by practitioners and addressed to practitioners, and read as a sequence it reveals patterns that no single academic study could capture.

The first observation the series affords is that the practitioners have been naming the field's immaturity for the entire decade. The 2016 survey was titled, in part, *CTI Important and Maturing*; the characterisation of CTI as a discipline in the process of maturing, rather than one that had matured, was thus made explicit by practitioners in 2016 and has recurred in the series ever since. The 2023 survey reported that its feedback highlighted both areas where CTI as a discipline has matured and opportunities where it had not yet done so. The 2025 survey, the most recent in the corpus, characterised the field as steadily maturing, with more organisations establishing dedicated CTI teams and moving toward standardised frameworks. Across a decade, the practitioner self-assessment has been consistent: the field is important, it is maturing, and it has not arrived. That this assessment comes from the practitioners themselves, who have every commercial and professional incentive to present their field as established, lends it particular weight.

The second observation is that the practitioner literature has moved toward the intelligence cycle over the decade in a way the academic literature has not. The earlier surveys in the series, from 2015 through 2018, are coded as engaging the cycle minimally or not at all; the later surveys, from 2019 onward, engage the cycle fully, and the most recent reach the moderate depth of operationalisation analysis that only six records in the entire corpus achieve. The practitioner literature, in other words, has been converging on the cycle as an organising framework precisely over the period in which the academic literature, as Section 2.7 established, has largely continued to ignore it. The convergence is visible in the surveys' increasing use of the cycle's phases to structure their reporting and in their adoption of cycle-derived frameworks such as MITRE ATT&CK. The practitioners have been finding their way back to the intelligence tradition's central construct through the practical demands of organising CTI work, even as the academic literature has remained, in the main, at a distance from it.

### 2.8.3 What the practitioner literature cannot see

The practitioner literature's strengths are real, but they are bounded. The SANS surveys and comparable instruments are, methodologically, self-report surveys of practitioners, subject to the limitations that attend self-report: respondents describe their practice as they understand and represent it, not as an independent observer would document it, and the respondent population is self-selected toward organisations that have invested enough in CTI to have practitioners available to survey. The surveys reveal what practitioners believe they are doing and aspire to do; they are weaker evidence of what is actually happening inside organisations, and weaker still on why CTI operationalisation succeeds in some settings and fails in others. The practitioner literature reports the state of the field; it is not designed to explain it. The vendor literature, which the decision rules excluded from the substantive corpus, exhibits a sharper version of the same limitation. Vendor threat reports such as the CrowdStrike Global Threat Report series and Mandiant's analyses of specific threat actors are substantial documents, often of high technical quality, and they shape the field's vocabulary and priorities to a degree that should not be underestimated. But their purpose is to demonstrate the vendor's threat-intelligence capability to a market of prospective purchasers, and their account of what CTI is and how it should be used is correspondingly shaped by what the vendor sells. The observation made in Section 2.4, that organisations acquire increasingly capable tooling without a corresponding clarification of the intelligence purpose the tooling is meant to serve, is in part a consequence of the field taking its conception of CTI from sources whose interest lies in the tooling. The vendor literature is the clearest instance of the field's vocabulary being set by commercial rather than scholarly or doctrinal authority.

### 2.8.4 What the academic literature cannot see

The academic literature's blind spots are the complement of the practitioner literature's. Where the practitioner literature is close to practice but weak on explanation, the academic literature is oriented toward explanation but, as the preceding sections have shown, has largely not engaged the operationalisation question with depth. The academic CTI literature, concentrated in the Technology stream, has examined the artefacts of CTI in detail while remaining at a distance from the organisations that use them; the smaller body of academic socio-technical work that has engaged organisational practice has done so, with rare exceptions, without analytical depth. The academic literature has the methodological apparatus to explain operationalisation but has not, in the main, turned that apparatus on the question. The consequence is that the two literatures have been weakest in complementary places, and the strength of each corresponds to the weakness of the other. The practitioners know what is happening in organisations but cannot explain it; the academics could explain it but have largely not examined what is happening. A mature field would close this gap through a sustained conversation in which practitioner observation informed academic explanation and academic explanation refined practitioner understanding. The CTI field has not, for the most part, sustained that conversation, and the divide between its two literatures has remained largely unbridged.

### 2.8.5 The divide as a marker of immaturity

The argument that the CTI field is immature has recurred throughout this chapter, surfacing in the Technology stream's lack of a conceptual framework, in the Governance stream's silence on the cycle, in the Socio-technical stream's shallowness, and in the corpus-wide near-absence of the cycle as a working architecture. The practitioner-academic divide is where the argument reaches its clearest expression, and it is worth stating the diagnosis directly.

The CTI field exhibits the characteristic condition of an immature discipline: it has not settled what it is. There is no authoritative definition of CTI, as Section 2.4 observed; there is no agreed unit of analysis, with the field divided between those who treat atomic indicators as the object of intelligence work and those who locate the object higher up; there is no body of doctrine specifying what should be done, when, and by whom, of the kind that mature operational disciplines possess. The contrast with adjacent practices is instructive. Incident management and incident response, which sit alongside CTI in the security function of most organisations, are supported by an extensive literature of playbooks, runbooks, and standards that specify the actions to be taken, the sequence in which to take them, and the roles responsible for each. CTI has no comparable body of operational doctrine. It has been inserted into the organisational security function, frequently as an adjunct to the security operations centre, without the doctrinal infrastructure that would specify how it is to be operationalised, and in many organisations the CTI function is constituted as a residual capability, charged with addressing the questions that the security operations centre cannot, rather than as a function with a clearly specified intelligence purpose of its own.

Into this vacuum, vendors have advanced. In the absence of doctrine specifying what CTI is for, the field has taken its working conception of CTI substantially from the organisations that sell CTI tooling, whose conception is shaped by what they sell. Governments and industry bodies, recognising the gap, have sought objective and neutral assessments of the technology in which they must invest, and have turned to academia to provide them; but the academic literature they have found is concentrated in the Technology stream, which has produced technical assessments of artefacts without the engagement with the intelligence process, or the intelligence cycle, that would let those assessments speak to operationalisation. The result is the lack of cohesion that the field's own foundational commentary has identified: a field in which vendors drive the conception, practitioners report a maturing but unsettled practice, and the academic literature has not yet supplied the integrative account that would let the field understand its own operationalisation. The practitioner-academic divide is not the cause of this condition but its clearest symptom, and bridging it is among the tasks a maturing field must accomplish.

### 2.8.6 Objection 2: An objection considered - practitioner-literature as an integrative account

***Objection 2*** holds that the practitioner literature already provides the integrative account this chapter claims is absent. SANS surveys, vendor white papers, industry-association publications, and practitioner-authored books such as Gibson et al.'s Security Intelligence Handbook describe CTI as it is actually operationalised in functioning organisations, drawing on practitioner experience that the academic literature lacks. On this reading, the academic gap the chapter identifies is real but unimportant, because the integration the academic literature has not produced has been produced by the practitioner literature instead.

What the practitioner literature provides is genuine: practical, current, and grounded in the working life of organisations. What it does not provide is what an academic literature is structured to provide: theoretical generalisation, methodological transparency, and findings that survive removal from the commercial or professional interests that motivated the description. The practitioner literature describes; the academic literature, when it operates well, explains. The integration the former provides is that achieved in particular organisations, with particular vendors, at particular moments; the integration the thesis aims at is an account that may be examined, contested, and applied across organisations and across time. These are different deliverables, and neither substitutes for the other. The chapter's argument is that the academic literature has not yet produced its proper deliverable, not that the practitioner literature is inadequate at the deliverable it does produce.

### 2.8.7 The divide and the thesis

This thesis is positioned, methodologically, to engage the divide rather than to stand on one side of it. Its empirical design, set out in Chapter 3, brings academic methods of investigation to bear on practitioner experience, examining how CTI is operationalised in organisations through the direct study of organisations and the practitioners within them, and validating the resulting framework with practitioners drawn from the field. The conceptual framework developed in Chapter 4 draws the intelligence cycle from the foundational discipline, the stakeholder dimension from the organisational reality the practitioner literature describes, and the analytical depth from the academic tradition, with the aim of producing the integrative account that neither literature has produced alone. Whether the thesis succeeds in this is for the later chapters and their examiners to judge. What this section has established is that the divide between the practitioner and academic literatures is real, that it corresponds to a genuine complementarity of strengths and weaknesses, and that the immaturity it marks is the condition the thesis's contribution is intended to help address. The next and final section of this chapter draws the argument together and states the research gap that the thesis occupies.

## 2.9 The Research Gap and Chapter Positioning

The chapter opened with the claim that the CTI literature has examined the components of operationalisation, technology, governance, and practice, without examining their integration, and that the intelligence cycle that would integrate them sits underused. That claim rests on a structured coding of 413 records, of which 240 engage CTI substantively, and on interpretive engagement with the works the coding identified as substantial. Sections 2.3 to 2.8 have set out what that evidence establishes; it is now possible to state the gap that follows from it.

### 2.9.1 The gap stated precisely

The research gap that this chapter establishes can now be stated with precision, and its precision is important, because a gap stated loosely invites the response that the literature has, after all, addressed the matter. The gap is not that CTI operationalisation has gone unstudied; the Socio-technical stream has studied it, and Kotsias, Ahmad and Scheepers (2022) studied it with real depth. The gap is not that the intelligence cycle has gone unmentioned; thirty-five substantive records engage it fully. The gap is constituted by the conjunction of three requirements that no single work in the corpus satisfies together.

An adequate account of how CTI is operationalised in organisations must, first, engage the operationalisation question with analytical depth, rather than describing or advocating CTI at the surface. It must, second, organise that engagement through the full intelligence cycle, because the cycle is the framework that specifies the phases across which operationalisation occurs and is therefore the architecture that makes a complete account possible. It must, third, attend to the organisational stakeholders who enact the phases of the cycle, because operationalisation is, as Hulnick's critique of the abstracted cycle implies and as Kotsias and colleagues' identification of the stakeholder problem confirms, a question about which organisational actors do what across the intelligence process. No record in the corpus combines these three. The deepest work engages the cycle only partially and does not fully develop the stakeholder dimension it identifies. The works that engage the cycle fully and with attention to organisational practice are the practitioner surveys, which lack the analytical depth to theorise what they observe. The space defined by the conjunction of depth, full cycle engagement, and the stakeholder dimension is unoccupied.

This is the space the thesis occupies. The gap is not a void in the literature but a specific unoccupied conjunction within a literature that has addressed each of its elements separately. That the elements have been addressed separately is what makes the gap genuine rather than merely an absence of attention: the field has the materials for an integrative account and has not assembled them.

### 2.9.2 The position of this thesis

The thesis is positioned against this gap in a manner that the subsequent chapters develop. Its conceptual contribution, presented in Chapter 4, constructs the integrative account the gap requires by crossing the full intelligence cycle, taken as kernel theory, with the organisational stakeholders who enact its phases, producing a framework that specifies what each category of stakeholder does across each phase of the cycle. The framework is built from materials the literature has supplied but not combined: the cycle from the foundational discipline examined in Section 2.3, the stakeholder dimension identified by Kotsias and colleagues and implied by Hulnick's critique, and the orientation toward organisational practice that the Socio-technical stream established but did not pursue with depth.

The thesis’s methodological contribution is the structured coding on which the present chapter rests. Its claim is not to the corpus, which is particular to CTI, but to the procedure: a way of substantiating an assertion about the state of a field rather than about a selection of works within it, and of rendering that assertion open to audit rather than requiring it to be taken on trust. The contribution is stated in full at Chapter 8, Section 8.2.5.

### 2.9.3 From the literature to the framework

What remains is to construct the integrative account the gap requires, and to do so the thesis turns first to its methodology. Chapter 3 sets out the research philosophy, design, and methods through which the question is investigated, and the trustworthiness framework by which an interpretive study of this kind is to be judged. The framework that Chapter 4 then develops is the thesis's answer to the gap established here.

# Chapter 3
# Research Methodology

## 3.1 Introduction

The structured literature review presented in Chapter 2 examined a corpus of 413 records, of which 240 engage cyber threat intelligence as their substantive subject and 173 furnish the foundational layer of intelligence; doctrinal, theoretical, methodological, and contextual works upon which the CTI literature draws. The analysis demonstrated that the CTI literature has examined the components of operationalisation, namely technology, governance, and practice, without examining their integration, and that the intelligence cycle, which is the natural integrative architecture inherited from the kernel discipline of intelligence studies, sits underused in the very literature that most needs it. Three corresponding gaps were identified as demanding empirical investigation: first, the near-total absence of research examining CTI from a multi-stakeholder perspective integrating leadership, business, and technology functions; second, a substantial operationalisation deficit whereby the majority of CTI-substantive research engages the operationalisation question only at surface or moderate depth; and third, the limited engagement with the intelligence cycle as an analytical architecture across the four phases of Direction, Collection, Processing, and Dissemination. No prior research integrates these three dimensions. This chapter presents the research methodology designed to address that integrative gap.

The central research question guiding this inquiry is: 'How do organisations operationalise cyber threat intelligence?' The investigation examines this question across stakeholder groups and intelligence cycle phases, an analytical perspective derived from the stakeholder-activity process model developed in Phase 1 of the research and described in Chapter 4. The question demands an investigative approach capable of examining complex organisational phenomena from the perspectives of the people involved; it requires depth over breadth, contextual richness over statistical generalisation, and the capacity to explore process rather than merely measure outcomes. Accordingly, this research employs an interpretive, qualitative methodology grounded in multiple case studies.

The research unfolds across three sequential phases, each building upon the findings of the preceding stage. Phase 1 comprised expert interviews, during which an initial stakeholder-activity conceptual framework was developed and iteratively refined. Two expert groups, a pilot group and a test group, each comprising three highly experienced CTI practitioners from the Australian financial services sector, were convened to validate the framework structure before it was deployed as an analytical instrument. Phase 2 comprises multiple case study examinations, wherein two large Australian financial institutions with mature CTI practices were examined in depth through semi-structured interviews across three stakeholder groups. Phase 3 comprised focus group validation, wherein the refined framework and emergent findings were presented to practitioner groups (one Australian, one international) for critical assessment and confirmation. This sequential, iterative design reflects the exploratory nature of the research and ensures that the framework developed is grounded in both theoretical rigour and practical experience.

The intelligence cycle, drawn from its origins in military doctrine and adapted for organisational CTI contexts, serves as the kernel theory underpinning the analytical framework. Its four-phase structure (Direction, Collection, Processing, and Dissemination) provides the organising framework for examining stakeholder activities. A comprehensive theoretical exposition of the intelligence cycle, including its historical development, phase-by-phase analysis, quality characteristics, and application to organisational CTI, is presented in Chapter 4, Section 4.2, where it is situated directly alongside the framework it informs.

The remainder of this chapter is structured as follows. Section 3.2 establishes the research philosophy and paradigm, justifying the interpretive epistemological position and the case study strategy. Section 3.3 presents the overall research design, describing the three-phase structure and the rationale for its sequential, iterative approach. Sections 3.4 through 3.6 detail the methods employed in each phase respectively: Phase 1 expert interviews, Phase 2 case study investigation, and Phase 3 focus group validation. Section 3.7 addresses the data analysis and integration strategy applied across all phases. Section 3.8 addresses ethical considerations and the governance of research participants, and Section 3.9 addresses research quality and the criteria by which the rigour of this qualitative inquiry may be assessed.

## 3.2 Research Philosophy and Paradigm

### 3.2.1 Interpretive Epistemology

Research in information systems draws upon two primary philosophical orientations: positivism and interpretivism (Orlikowski & Baroudi, 1991; Weber, 2004). Positivism holds that an independent, objective reality exists independently of the researcher, accessible through structured instruments and measurable observation. Interpretivism, by contrast, holds that people create and associate their own intersubjective meanings as they interact with their environments, and that subjective and objective reality are inseparable (Klein & Myers, 1999; Radeke, 2010). Researchers working within an interpretive tradition therefore seek to understand phenomena by accessing the meanings that participants assign to their experiences and actions, rather than by measuring variables against a predetermined theoretical structure.

This research adopts an interpretive epistemological position. The phenomenon under investigation; how organisations operationalise CTI (across stakeholder groups and intelligence cycle phases), is not amenable to positivist measurement. CTI operationalisation is a complex socio-technical practice embedded within specific organisational contexts, shaped by institutional history, human judgment, resource constraints, and informal norms that resist reduction to measurable variables. Understanding how and why organisations operationalise CTI as they do requires access to the meanings, interpretations, and experiences of the practitioners engaged in that work. Organisational actors do not merely execute predefined procedures; they interpret ambiguous threats, negotiate priorities across stakeholder boundaries, and adapt intelligence processes in response to contextual pressures. These phenomena are inherently social and interpretive in character, demanding a research approach consonant with their nature.

Interpretive case study research has a well-established tradition within information systems (Klein & Myers, 1999; Walsham, 1995). Walsham argues that interpretive methods in IS research aim to produce an understanding of the context of the information system, and the process whereby the system influences and is influenced by the context. This conception aligns directly with the objectives of the present research: to understand CTI not as an abstract technical capability but as an organisational practice embedded within, and shaped by, the specific human and institutional contexts in which it operates. The interpretive orientation adopted here does not preclude rigour; rather, it demands a different standard of rigour, one assessed through the trustworthiness, credibility, and transferability of findings rather than through statistical validity (Lincoln & Guba, 1985), as addressed in Section 3.9.

### 3.2.2 Case Study Strategy

Within the interpretive tradition, this research employs a multiple case study strategy. Yin (2018) identifies case study as the preferred research strategy when the investigator has little control over events and when the focus is on a contemporary phenomenon within a real-life context, particularly where the research question begins with 'how' or 'why'. The central question of this research; how organisations operationalise CTI (across stakeholder groups and intelligence cycle phases), precisely satisfies these conditions. CTI operationalisation is a contemporary organisational phenomenon; it unfolds within specific institutional contexts that the researcher cannot experimentally manipulate; and it demands examination of process and practice rather than the testing of causal hypotheses. Case study methodology is therefore an appropriate strategy for addressing the research question.

The decision to employ multiple rather than single cases reflects the logic of replication (Yin, (2018)). Where a single case study provides rich depth within one context, multiple cases enable the researcher to assess whether findings hold across different organisational settings, a form of analytical generalisation that strengthens theoretical claims. Two Australian financial institutions were selected as case sites, both exhibiting mature CTI practices. This selection enables cross-case comparison whilst controlling for sector and national context, thereby isolating organisational variation rather than conflating it with industry or regulatory differences. The case study was further informed by Eisenhardt’s (1989) inductive approach, wherein evidence is collected from multiple case sites and synthesised to explore emergent concepts and patterns for the purpose of building new theory rather than testing prior hypotheses.

### 3.2.3 Process Theory Development

The theoretical ambition of this research is the development of process theory rather than variance theory. Variance theory asks, 'what causes what?' and explains outcomes in terms of relationships between independent and dependent variables. Process theory, by contrast, asks 'how does this unfold?' and explains outcomes in terms of sequences of events, activities, and interactions occurring over time within a specific context (Mohr, 1982; Van de Ven & Poole, 2005). CTI operationalisation is fundamentally a process; a series of interconnected activities through which information is transformed into actionable intelligence and delivered to decision-makers. Understanding this phenomenon requires a process theoretical lens, not a variance one.

Shaw and Jarvenpaa (1997) argue that process models offer two particular advantages in information systems research: they provide concrete practice insights rather than construct correlations, and they are more readily visualised and implemented by practitioners who can adjust activities rather than manipulate abstract independent variables. These advantages are directly relevant to the present research. The stakeholder-activity process model developed in this thesis is intended to serve precisely this function; to provide organisations with an empirically grounded, practice-oriented map of how CTI operationalisation unfolds across stakeholder groups and intelligence cycle phases.

The construction of a process model requires a kernel theory as its theoretical foundation, a reference point from which constructs may be drawn and against which emergent findings may be interpreted (Ainslie et al., 2023; Walls et al., 1992). The Intelligence Cycle is adopted here as a Type I theory in Gregor's (2006) taxonomy; its precise epistemological role is developed in Chapter 4, Section 4.2. The intelligence cycle, formalised in military doctrine and adapted to organisational CTI contexts, serves as the kernel theory for this research. Its justification on these grounds is fourfold: it frames intelligence as a decision-support process corresponding directly to the research objectives; it offers the simplest and most mature conceptualisation of intelligence centred on four broad constructs (Direction, Collection, Processing, and Dissemination), making it practically useful for process theory development; it has withstood more than seventy years of operational practice across diverse contexts; and it has been affirmed as applicable to the cyber intelligence context by leading researchers in the field (Ettinger et al., 2019). A comprehensive theoretical exposition of the intelligence cycle is provided in Chapter 4, Section 4.2, where it is situated alongside the framework it directly informs.

It would be remiss to adopt the intelligence cycle as a kernel theory without acknowledging that it has attracted sustained critique within the intelligence studies literature. Hulnick (2006) argues that the classical cycle misdescribes how intelligence is actually produced, contending that its phases rarely proceed in the orderly sequence the model implies and that the relationship between collection and analysis is poorly represented. Phythian (2013) and the contributors he assembles further interrogate the cycle’s adequacy as a descriptive account of contemporary intelligence work. These criticisms are taken seriously and are not dismissed. The cycle is adopted here not as a literal description of how intelligence inevitably unfolds, but in its established analytical role: as a stable, widely understood reference structure against which actual organisational practice may be systematically compared, and precisely from which informative divergence may be detected. Indeed, the empirical findings of this research, in which observed practice departs markedly from the doctrinal sequence, depend for their legibility upon retaining the cycle as the comparative baseline. The critique is therefore not an obstacle to the cycle’s use but part of the justification for it, since a model’s diagnostic value lies as much in the deviations it exposes as in the regularities it describes. The detailed theoretical treatment of the cycle, including its historical development, its adaptation to the cyber context, and a fuller engagement with these critiques, is presented in Chapter 4, Section 4.2.

## 3.3 Research Design and Strategy

### 3.3.1 Overview of the Three-Phase Sequential Design

The research is structured as a three-phase sequential design, wherein each phase builds deliberately upon the findings of the preceding stage to produce a progressively grounded and validated understanding of CTI operationalisation in organisations. This design reflects the conceptualist approach described by Shaw and Jarvenpaa (1997), in which a researcher develops a model deductively from extant literature and then iteratively refines and confirms it through empirical engagement in the field. It is also an instance of the structure Mathiassen (2017) sets out for engaged scholarship, in which a real-world problem and an area of scholarly concern jointly generate the research question, a framing and a method condition how it is pursued, and the resulting contributions return to each. The framing here is the intelligence cycle and the method is the three-phase sequence described below; what each receives in return is stated at Chapter 8, Section 8.2. The design was devised at the commencement of the research to delineate a structured sequence of activities ensuring that the framework developed in Phase 1 possessed sufficient rigour before deployment as an analytical lens in the more resource-intensive Phase 2 case study investigation, and that the findings from Phase 2 possessed sufficient breadth and credibility to submit to the practitioner scrutiny of Phase 3 focus group validation.

The three phases are: Phase 1, comprising expert interviews through pilot and test groups for conceptual model development; Phase 2, comprising multiple case study investigation across two mature CTI organisations; and Phase 3, comprising focus group validation with practitioner panels. Table 3.1 summarises the design, providing an overview of the purpose, participants, and outputs of each phase. The overall design approach is depicted in Figure 3.1.

**Table 3.1 - Three-Phase Research Design Summary**

| Phase | Purpose | Participants | Data Sources | Output |
| --- | --- | --- | --- | --- |
| Phase 1<br>Conceptual Model Development | Develop and iteratively refine initial stakeholder-activity framework before case study deployment | Pilot Group (n=3) and Test Group (n=3); senior CTI practitioners, Australian financial services sector | Semi-structured interviews; framework matrices; supervisory working notes | Expert-refined stakeholder-activity framework assessed as fit for Phase 2 deployment |
| Phase 2<br>Case Study Investigation | Examine CTI operationalisation empirically across stakeholder groups and intelligence cycle phases in mature organisations | 14 semi-structured interviews across two Australian financial institutions; three stakeholder groups per case | Interviews; organisational documents; policies and procedures | Empirically grounded process model; within- and cross-case findings |
| Phase 3<br>Focus Group Validation | Assess practitioner resonance, plausibility, utility and preliminary transferability of the framework and findings with practitioner panels beyond the case organisations | Australian focus group (n=7; primarily financial services, supplemented by mining and academic participants for preliminary sectoral transferability assessment); International focus group (n=4, EU/UK/US financial sectors) | Focus group transcripts; validation assessments | Practitioner-assessed and refined stakeholder-activity process model |

**Figure 3.1 - Research Design Model**

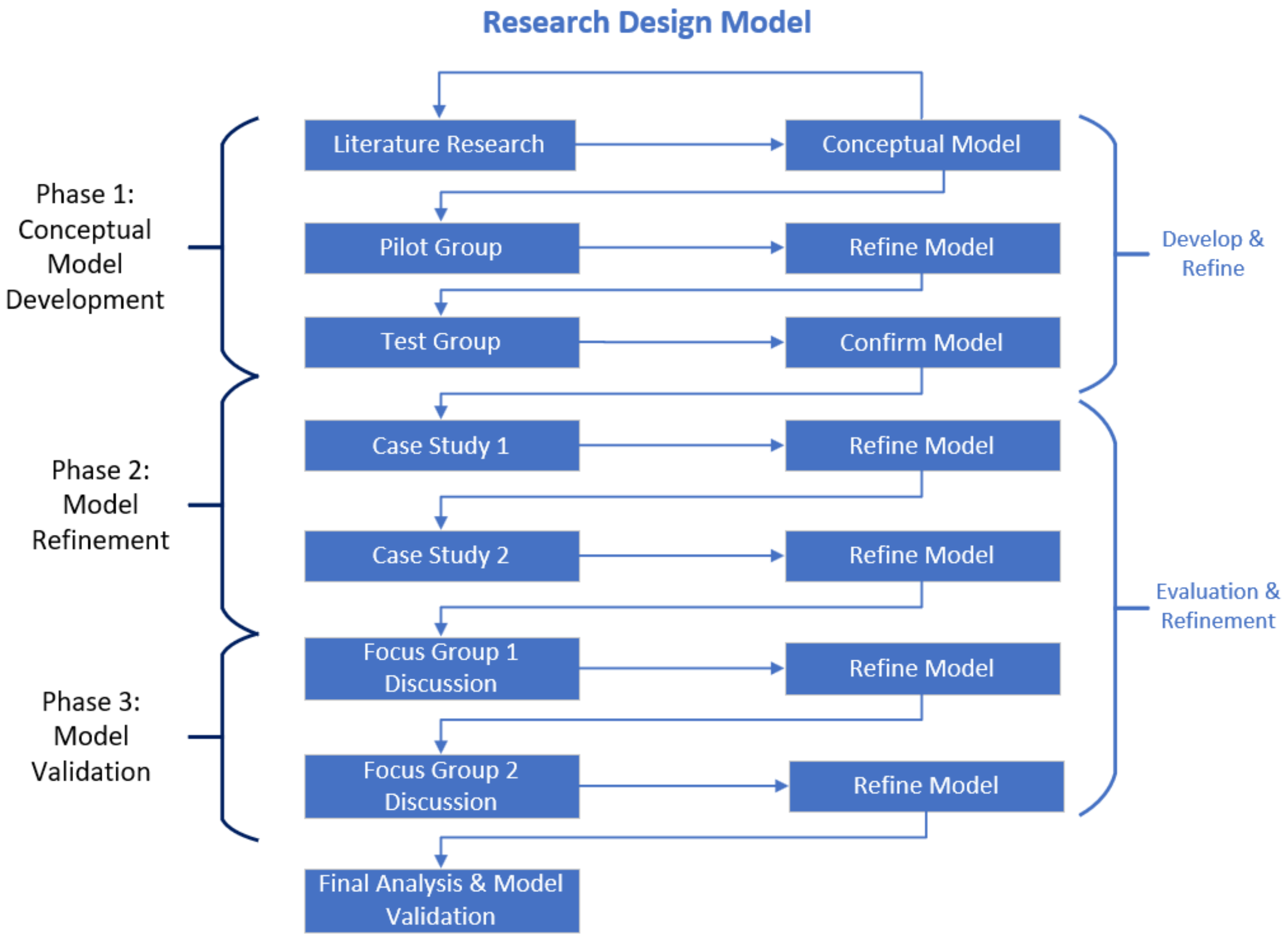

### 3.3.2 Rationale for the Multi-Phase Iterative Approach

The sequential, iterative character of the design is not incidental but serves specific methodological purposes. Phase 1 reduces the risk of deploying an ill-formed framework in the more demanding and sensitive setting of organisational case studies. Convening expert practitioners to stress-test the initial stakeholder-activity framework before committing it to Phase 2 investigation is consistent with Yin's (2018) recommendation that a pilot case study, by its formative nature, permits the researcher to refine data collection plans, question protocols, and analytical structures before the primary investigation commences. The pilot and test group mechanism employed in Phase 1 serves precisely this function, albeit at the framework level rather than the individual case level.

Phase 2 precedes Phase 3 for equally deliberate reasons. Focus group validation is only meaningful if there are substantive, empirically grounded findings to validate. Presenting an untested conceptual framework to practitioner panels would yield feedback of limited theoretical value. By first conducting two complete case studies, the research assembles a rich body of evidence on how CTI is actually operationalised in mature financial institutions, from which patterns, anomalies, and theoretical propositions can be identified. The focus groups in Phase 3 can then respond to these specific, evidence-based claims rather than abstract propositions reflecting a far more rigorous basis for validation.

### 3.3.3 Integration Strategy Across Phases

The three phases are not discrete, self-contained studies but constitute an integrated inquiry. The stakeholder-activity framework developed in Phase 1 provides both the analytical lens through which Phase 2 case study data are examined and the structure against which Phase 3 validation is conducted. Findings from Phase 2 inform and refine the framework, which is then presented in its refined form to Phase 3 participants. This cumulative integration is consistent with Radeke's (2010) process theory case research methodology, wherein within-case analysis produces a case-specific process narrative, cross-case analysis produces a preliminary process theory, and subsequent comparison with extant literature and external validation produces a mature theoretical contribution.

These engagements are not, however, equivalent in their evidential standing, and the distinction between them frames the validation reported in Chapter 6. The Pilot and Test Group consultations of Phase 1 constitute formative validation: they were conducted while the framework was still under construction, and their assessments shaped the configuration that emerged. The Australian and International focus groups of Phase 3, by contrast, constitute independent validation, assessing a settled framework in whose construction they had taken no part, the Australian group providing independent external validation within the Australian financial services sector and the international group a preliminary cross-jurisdictional assessment. Phase 1 thus contributes formative validation as the framework is built, whilst Phase 3 provides independent practitioner assessment of the refined framework and case findings once it has been applied, the two together forming the stepped validation arc developed in Chapter 6.

Analytical consistency across phases is maintained through the intelligence cycle as a persistent organising structure. In Phase 1, expert participants assess the applicability of the cycle to the stakeholder-activity framework. In Phase 2, interview questions are structured around the four-cycle phases to ensure systematic coverage across all stakeholder groups and all 12 cells of the framework matrix. In Phase 3, focus group participants are asked to assess the framework and findings with explicit reference to the cycle phases. This structural consistency enables cumulative, coherent theory development rather than the production of disparate phase-specific findings that resist integration.

The research is purposively scoped to the Australian financial services sector for Phases 1 and 2, with deliberate extension to international financial sector practitioners in Phase 3. The financial sector provides a particularly instructive context for examining CTI operationalisation: it is among the most heavily targeted sectors for sophisticated cyber threat activity; it operates under stringent regulatory requirements that mandate security investment; and it hosts some of the most mature CTI practices in the private sector globally (Brown & Lee, 2021). This sectoral focus enables the research to examine CTI operationalisation in conditions where the phenomenon is most fully developed, thereby providing a substantial basis for theory development. The international composition of Phase 3 then tests whether the findings and framework hold beyond the Australian context, providing a preliminary assessment of transferability.

## 3.4 Phase 1: Expert Interviews for Conceptual Model Development

### 3.4.1 Purpose and Design of Phase 1

Phase 1 was designed to develop and iteratively refine an initial stakeholder-activity conceptual framework prior to its deployment as the analytical lens for Phase 2 case study investigation. Given that no prior research provides an empirically validated, multi-stakeholder process framework for CTI operationalisation, it was necessary to construct and test a preliminary framework before committing it to the demands of organisational case study research. Presenting an unvalidated framework to case study participants would risk collecting data organised around a structure that practitioners found inapplicable, thereby undermining both the data quality and the credibility of the resultant theory.

Phase 1 was conducted in two sequential stages: a Pilot Group and a Test Group, each comprising three senior CTI practitioners from the Australian financial services sector. This two-stage design reflects Yin's (2018) recommendation that pilot case studies serve a formative function, permitting the researcher to refine data collection plans and analytical structures before the primary investigation commences. Here the pilot and test mechanism operates at the framework level: the Pilot Group assessed and refined the initial three-stakeholder matrix, and the Test Group then validated the revised framework to confirm it was fit for purpose before Phase 2 commenced. The full framework development narrative (what each group recommended and the reasoning behind each structural decision) is presented in Chapter 4.

### 3.4.2 Pilot Group: Participant Selection and Data Collection

Participants for the Pilot Group were recruited through personal and professional networks. Given the sensitivity of CTI operations and the specialised expertise required to evaluate a practitioner-oriented framework, purposive sampling was employed, selecting candidates on the basis of their demonstrable experience and relevance rather than any form of random or convenience approach. The selection criteria applied are described at Appendix 2.

Three participants were selected for the Pilot Group, with profiles spanning strategic, managerial, and advisory roles in CTI operations within Australian financial institutions (Table 3.2).

**Table 3.2 - Pilot Group Participant Profiles**

| Role | Stakeholder Group Context | Cybersecurity Experience | Financial Services Experience |
| --- | --- | --- | --- |
| Chief Information Security Officer (CISO) | Leadership Group, strategic security governance | 10+ years | 8 years |
| National CTI Manager / Head of CTI | Technology Group, CTI operations management | 10+ years | 10+ years |
| Board Technology Advisor / Senior Executive | Leadership Group, board-level technology governance | 15+ years | 15+ years |

### 3.4.3 Test Group: Participant Selection and Data Collection

Given that the Pilot Group comprised only three participants and had prompted amendments to the framework rather than a major structural revision, a further stage of expert consultation was warranted to assess the suitability of those changes before committing the revised framework to Phase 2. A Test Group was therefore convened to determine whether the amended framework was fit for purpose. The Test Group applied the same selection criteria as the Pilot Group but comprised entirely different candidates, thereby providing an independent perspective on the revised framework. Three participants were selected, with profiles representing senior operational and executive CTI roles in Australian financial institutions (Table 3.3).

**Table 3.3 - Test Group Participant Profiles**

| Role | Stakeholder Group Context | Cybersecurity Experience | Financial Services Experience |
| --- | --- | --- | --- |
| Chief Technology Officer (CTO) | Leadership Group, enterprise technology strategy | 15+ years | 15 years |
| Head of Cyber Security / National SOC Manager | Technology Group, security operations and CTI | 10+ years | 10+ years |
| CISO / Group Security Executive | Leadership Group, enterprise security governance | 15+ years | 15+ years |

### 3.4.4 Framework Iteration and Decision Process

Following each group session, transcripts were reviewed, and thematic analysis was applied to identify recommendations pertaining to the framework structure, stakeholder categorisation, terminology, and the suitability of the intelligence cycle as the organising framework. Proposed changes arising from each stage were discussed with the supervisory team before implementation, ensuring that structural decisions were grounded in both participant expertise and theoretical rigour rather than individual preference alone. Working notes from these supervisory discussions were maintained throughout to provide an audit trail for all framework modifications.

The decision-making process was guided by two criteria: first, whether a proposed change improved the framework's representational accuracy regarding how CTI is actually practised in organisations; and second, whether the change remained within the scope of the doctoral research design. The application of the second criterion was particularly consequential for the question of external stakeholders raised during the Test Group, where it was determined that the diversity and complexity of external stakeholder relationships exceeded the boundaries of a practicable single-researcher doctoral investigation. The substantive evolution of the framework through these consultations is documented in Chapter 4, Section 4.3, with the trajectory depicted in Figure 4.8.

One aspect of the Phase 1 expert composition warrants candid acknowledgement. The Pilot and Test Group participants were drawn from senior practitioners whose roles concentrated in the Leadership and Technology stakeholder categories; the Business Group, defined within the framework as the operational risk, business-context, and intelligence-consuming function, was less directly represented in the Phase 1 panels. This composition reflected the practical availability of senior framework-development interlocutors at the candidature's outset, and the conscious decision to draw upon interlocutors with structural perspective on the intelligence enterprise as a whole rather than upon participants with single-function involvement. The Business Group perspective is not, however, absent from the research evidence: the Phase 2 case studies furnish substantial Business Group testimony from both FINORG-1 and FINORG-2, and the Phase 3 focus groups include practitioners with Business-aligned roles. The Phase 1 composition shaped the framework's development; the empirical examination of Business Group engagement with CTI rests on the subsequent phases.

## 3.5 Phase 2: Case Study Examination

### 3.5.1 Case Study Design and Rationale

Phase 2 employed a multiple case study design to examine CTI operationalisation empirically across two Australian financial institutions. The case study approach is well-established as the preferred strategy when the research question concerns a contemporary phenomenon embedded in a real-life context that the investigator cannot control, and where the boundaries between the phenomenon and its context are not clearly evident (Yin, 2018). CTI operationalisation satisfies all three conditions: it is a contemporary organisational phenomenon; it cannot be examined through experimental control; and the ways in which organisational context (structure, culture, resource levels, leadership disposition) shapes CTI practice are precisely what this research seeks to understand, not variables to be held constant.

The multiple-case design reflects the logic of replication rather than sampling (Yin, 2018): each case is selected because it is expected to yield similar results for predictable reasons, thereby enabling analytical generalisation from cross-case pattern identification. The selection of two cases within the same sector and national context was deliberate, controlling for industry and regulatory environment whilst allowing meaningful comparison of organisational differences. Both cases represent mature CTI implementations within large Australian financial institutions, fulfilling Flyvbjerg's (2006) criterion of critical case selection, whereby the phenomenon is most fully developed and most instructive precisely in the organisations where conditions for CTI operationalisation are most favourable. Understanding how mature, well-resourced practitioners operationalise CTI provides the strongest possible empirical foundation for theory development.

### 3.5.2 Case Selection Criteria

Cases were selected through purposive sampling on the basis of their capacity to illuminate the research question rather than any form of statistical representativeness. The criteria governing eligibility is described at Appendix 2.

Both case organisations were identified through the lead researcher's professional networks in the Australian financial services cybersecurity community, and access was negotiated through existing professional relationships. This approach to access is consistent with recommended practice in sensitive organisational research contexts where formal gatekeeping would otherwise prevent the depth of inquiry the research requires (Ainslie et al., 2023). Case organisations are identified by pseudonym throughout this thesis to protect organisational confidentiality; the two participating institutions are designated FINORG-1 and FINORG-2 in all subsequent references, and all participant data has been fully anonymised and de-identified in accordance with the ethics approvals governing the research, as described in Section 3.8.

### 3.5.3 Participant Selection and Stakeholder Sampling

Within each case organisation, purposive sampling was employed to ensure representation across all three stakeholder groups constituting the analytical framework: the Leadership Group, the Business Group, and the Technology Group. This structured sampling approach was essential to the research design: the stakeholder-activity process model depends upon gathering evidence about how each distinct group engages with CTI across each intelligence cycle phase, meaning that incomplete stakeholder coverage would produce an analytically incomplete picture of organisational CTI operationalisation. Fourteen distinct participants were engaged across the two cases (seven in FINORG-1 and seven in FINORG-2), distributed to achieve coverage of all three stakeholder groups in each organisation (Table 3.4). Several participants were engaged in more than one interview, and one joint interview was separated into individual transcripts during transcription; the case study fieldwork accordingly yielded a transcript count exceeding the participant count, as documented in the note beneath Table 3.4.

**Table 3.4 - Phase 2 Interview Distribution by Case and Stakeholder Group**

| Stakeholder Group | Representative Roles | CTI Engagement | FINORG-1 Participants | FINORG-2 Participants |
| --- | --- | --- | --- | --- |
| Leadership Group | • CISO<br>• Senior security executive | • Strategic direction<br>• Risk governance<br>• Intelligence consumption | 1 | 1 |
| Business Group | • Risk managers<br>• Strategy executives<br>• Business operations<br>• Compliance | • Operational risk<br>• Business-context provision<br>• Intelligence consumption | 1 | 4 |
| Technology Group | • CTI analysts<br>• SOC managers<br>• Cyber Defence Managers<br>• Senior CTI Managers | • CTI production<br>• Technical analysis<br>• Collection operations<br>• Dissemination | 5 | 2 |
| | | **Total** | 7 | 7 |

The table reports the number of distinct participants in each case organisation, totalling fourteen across the two cases. The transcript count differs from the participant count: in FINORG-1, one joint interview was separated into two transcripts during transcription, because the more junior of the two participants was found to be subordinating responses to the more senior, a structure that would have compromised the integrity of the entire interview if left intact; one participant was also interviewed twice. In FINORG-2, two participants were interviewed twice and one was interviewed three times, yielding additional transcripts beyond the seven base interviews. The transcript figures are reported alongside the participant figures because the analytical unit in the subsequent coding (§3.7) is the transcribed account, whilst the methodological unit of saturation is the distinct participant. The stakeholder distribution is not symmetrical across the two cases: FINORG-1 furnished a Technology-weighted participant set (five of seven), whereas FINORG-2 furnished a Business-weighted set (four of seven). This asymmetry is not a sampling deficiency but a faithful reflection of where each organisation concentrates its CTI personnel and decision authority, and is itself analytically informative; the contrast is examined in the within-case and cross-case findings presented in Chapter 5.

The adequacy of the sample warrants explicit justification, since the fourteen case study participants must be assessed not in isolation but as one component of a larger evidential base. The research draws upon thirty-one distinct participants across all three phases, of whom seventeen were senior practitioners engaged through the validation phases: three in the pilot group, three in the test group, fourteen in the case study fieldwork, seven in the Australian focus group, and four in the international focus group. Sample sufficiency in interpretive case research is not a function of numerical magnitude but of the capacity of the evidence to support credible theoretical interpretation (Dubé & Paré, 2003; Eisenhardt, 1989). Two established principles govern the judgement. The first is theoretical saturation, the point at which additional data cease to yield new conceptual categories or to alter the emerging theoretical account (Eisenhardt, 1989); within each case, the structured interrogation of every stakeholder group across every intelligence cycle phase continued until the accounts converged and no further distinct activity patterns emerged. The second is the principle of information power (Malterud et al., 2016), which holds that the more relevant information a sample holds for the study, the fewer participants are required. The participants engaged here were senior practitioners with direct, substantive responsibility for the phenomenon under study, selected purposively for the density of their relevant knowledge rather than for representativeness; a sample of this composition carries high information power and supports robust interpretation at the numbers reported.

One constraint must nevertheless be acknowledged candidly. The Leadership Group is represented by a single participant in each case, a thinness that reflects the practical reality that the most senior security executives, typically the Chief Information Security Officer (CISO), are few in number within any one institution and are subject to acute availability constraints. Three considerations mitigate this limitation. First, the single Leadership participant in each case was in each instance the office holder with definitive authority over the CTI function, so the account obtained is the authoritative one rather than a partial or delegated view. Second, the Leadership Group findings do not rest on the case interviews alone; they are corroborated through the Phase 3 focus groups, in which leadership-level practitioners external to the case organisations assessed and affirmed the patterns observed. Third, the cross-case consistency of the Leadership findings, the same limited directive engagement appearing independently in both FINORG-1 and FINORG-2, strengthens confidence in the pattern through replication logic (Yin, 2018). The constraint is therefore real but bounded, and the triangulated design compensates for the limited case-level Leadership sample without overstating what a single informant per case can bear.

Leadership testimony varied in openness between the two cases, a contrast rooted in tenure and role security. This variation was treated as a methodological consideration in the analysis: guarded accounts were interpreted with appropriate interpretive caution and were triangulated against focus group testimony from leadership-level practitioners external to the case organisations. The substantive analytical implications of the contrast, including the structural and relational conditions under which senior security executives speak candidly within and beyond their organisations, are taken up in Chapter 7, drawing on relational coordination and psychological-safety perspectives.

### 3.5.4 Data Collection Methods

Data collection employed multiple methods to support triangulation across sources and achieve the depth necessary for Level 3 operationalisation analysis, the deepest tier of the operationalisation-depth dimension established in the Chapter 2 literature analysis, denoting research that examines not merely whether CTI is implemented but how its constituent activities are enacted, by whom, and with what organisational consequence. The primary method was semi-structured interviewing. The semi-structured format was selected over fully structured or unstructured alternatives because it provides systematic coverage of the framework's analytical dimensions, ensuring that each interview addressed each intelligence cycle phase from the participant's stakeholder group perspective, whilst retaining sufficient flexibility to permit participants to describe their experiences in their own terms, pursue emergent themes, and convey the contextual nuance that distinguishes deep operationalisation analysis from surface description.

Interviews ranged from 45 to 90 minutes in duration and explored the domains set out in the interview guide reproduced at Appendix 2. Where clarification was required subsequent to initial interviews, follow-up exchanges were conducted with specific participants. All interviews were conducted via Zoom, as the organisational security constraints of both case sites and prevailing access considerations at the time of data collection precluded on-site engagement. All sessions were audio-recorded with participant consent and subsequently transcribed.

Secondary data collection comprised organisational documents provided by case participants to supplement and contextualise interview accounts. These included policies, standards, operating procedures, and workflow documentation, all provided in redacted form to remove commercially sensitive or classifiable material. The collection of direct observation data was considered where logistically feasible, but the sensitivity of CTI operations within financial institutions and the virtual modality of data collection substantially precluded this. Documentary evidence was treated as supplementary and contextualising rather than primary, in keeping with the study's interpretive orientation, in which participant accounts of organisational practice constitute the principal evidential base.

Document analysis, in its fully developed form, constitutes a systematic method in its own right, comprising the iterative skimming, close reading, and interpretation of a documentary corpus and, where appropriate, its formal coding alongside other evidence (Bowen, 2009). It is important to state plainly that the present study did not pursue documentary evidence to that analytical depth, and that this was a deliberate decision rather than an oversight. The volume of documentation released by the case organisations was modest, and a substantial proportion of the material that was provided could not be anonymised without either compromising its internal integrity or disclosing its point of origin, thereby identifying the source organisation. Given the acute sensitivity of CTI operations within regulated financial institutions and the overriding obligation to protect the participating organisations, the documentary material was therefore not subjected to systematic coding within the stakeholder-activity matrix and is not claimed as an independent evidential stream supporting triangulation in the strict methodological sense. It is used, more modestly, as contextual corroboration: a means of confirming or qualifying particular interview accounts where a corresponding document happened to be available, of grounding interpretive claims in observable organisational artefacts, and of indicating where formally documented practice and reported practice appeared to diverge. The principal evidential base of the research remains the participant interview testimony, consistent with the interpretive orientation of the study. Bowen (2009) is cited here to specify the methodological standard against which the more limited documentary role adopted here is to be understood, rather than to claim a procedure that was not performed.

### 3.5.5 Within Case and Cross-Case Analysis Approach

Data analysis followed an iterative approach beginning with within-case analysis before proceeding to cross-case comparison. Within each case, interview transcripts were analysed systematically using open, axial, and selective coding (Neuman, 2014; Strauss & Corbin, 1990), with the stakeholder-activity framework providing the organising structure: activities and practices were coded initially according to the intelligence cycle phase to which they pertained and the stakeholder group from which they originated, populating the 12-cell matrix. This systematic mapping produced a case-specific process narrative, a detailed account of how that organisation operationalises CTI across stakeholder groups and cycle phases, that could then be compared against the theoretical framework developed in Phase 1.

Cross-case analysis examined patterns, convergences, and divergences between the two case narratives. Consistent with replication logic, convergent findings across cases strengthen the analytical generalisability of theoretical claims, whilst divergent findings signal the influence of organisational contextual factors requiring theoretical attention. The complete analysis procedures, including detailed coding protocols and the systematic within-case and cross-case findings, are presented in Chapter 5. Data management procedures and the integration strategy across all three phases are addressed in Section 3.7.

## 3.6 Phase 3: Focus Groups for Model Validation

### 3.6.1 Purpose and Design of Phase 3

The term 'validation' is used here in its interpretive rather than positivist sense. Phase 3 did not seek to test the framework against an external standard of truth, nor to establish its statistical generalisability; rather, it sought to assess the framework and the Phase 2 findings against four interpretive criteria: *resonance*, the degree to which practitioners recognised the patterns described as faithful to their own professional experience; *plausibility,* the coherence of the explanatory account offered by the framework; *utility*, the framework's capacity to serve as a diagnostic and developmental instrument in organisational settings; and *transferability,* the extent to which the framework appears applicable beyond the immediate Australian financial services setting in which it was developed. These criteria are continuous with the trustworthiness framework of Lincoln and Guba (1985) and the interpretive principles of Klein and Myers (1999), under which 'validation' denotes critical practitioner appraisal rather than verification in the positivist sense.

Phase 3 was designed to validate the stakeholder-activity framework and the empirical findings derived from Phase 2 case study investigation through structured consultation with expert practitioner panels. The focus group methodology was selected for three specific purposes: first, to test whether the framework and findings resonated with practitioners beyond the two case organisations, thereby assessing preliminary transferability; second, to gather practitioner feedback on the framework's practical utility as a diagnostic and developmental tool for organisations seeking to operationalise or improve their CTI capabilities; and third, to identify any substantive challenges to the framework's applicability that might necessitate refinement before finalisation.

A two-group design was employed: one focus group comprising Australian practitioners and one comprising international practitioners from European, United Kingdom, and United States financial institutions. The two groups test slightly different forms of transferability: the Australian focus group provided limited sectoral breadth beyond the case organisations, whilst the international focus group provided preliminary cross-jurisdictional resonance within financial services. The inclusion of an international group was deliberate, but its role and the weight that can be placed upon its findings warrant a precise statement. The framework and findings were developed entirely within the Australian financial services context, and whilst that sectoral focus strengthens internal coherence, it leaves open the question of whether the observed patterns reflect the Australian regulatory environment and prevailing institutional norms, or extend beyond them. The international focus group was convened to test for preliminary cross-jurisdictional practitioner resonance, that is, whether senior practitioners in other financial-services jurisdictions recognised the framework's account as faithful to their own experience; it was not constituted, and cannot stand, as evidence of global generalisability. The smaller size of the international group, four senior participants spanning European, United Kingdom, and United States institutions, is acknowledged at the lower threshold of focus group methodology (Krueger & Casey, 2015), the rationale for and limitations of this composition are addressed in Section 3.6.2.2.

### 3.6.2 Participant Selection and Session Protocol

#### 3.6.2.1 Australian Focus Group

Participants for the Australian focus group were selected through purposive sampling based on their professional experience in cybersecurity and CTI within the financial services sector. The selection criteria required active engagement with CTI as part of participants' regular professional duties, either as producers of intelligence (Technology Group roles), consumers of intelligence (Business or Leadership Group roles), or as decision-makers governing CTI programs. Participants were recruited from organisations not involved in Phase 1 or Phase 2, ensuring fresh perspectives untainted by prior exposure to the framework. No preference was given to race, gender, ethnicity, religion, or national origin; selection was governed exclusively by professional experience and CTI engagement.

Seven participants were convened for the Australian focus group, representing a mix of financial services organisations alongside participants from the mining sector and academic sector. This deliberate inclusion of non-financial participants served as a preliminary test of sectoral transferability; if practitioners from mining and academic contexts found the framework applicable, this would suggest its relevance extends beyond the financial sector in which it was developed. The session was conducted face-to-face in Melbourne, lasting approximately two hours with scheduled breaks. The session was audio-recorded with participant consent, and full transcripts were subsequently produced.

#### 3.6.2.2 International Focus Group

The international focus group applied the same selection criteria as the Australian group: professional experience in cybersecurity and CTI, active engagement with CTI in participants' current roles, and no prior involvement in Phase 1 or Phase 2 of the research. Participants were recruited through professional networks in the European Union, the United Kingdom, and the United States financial services sectors, ensuring geographic diversity whilst maintaining sectoral consistency with the case study contexts. Four participants were convened, representing a range of organisational scales and CTI maturity levels within the international financial sector.

The international session was held via Zoom to accommodate participants' geographic distribution, especially given the nature of multiple time zones involved. The session duration, structure, and protocol were identical to the Australian focus group, ensuring methodological consistency across both validation panels. The same framework presentation materials were employed, the same validation questions were posed, and the same recording and transcription procedures were applied. The session was conducted in English, which posed no difficulty as all participants were fluent English speakers operating in multinational financial institutions where English is the predominant business language.

The international focus group comprised four participants, which sits at the lower threshold for focus group methodology (Krueger & Casey, 2015). This smaller size was a direct consequence of participant seniority within their organisations; the combination of role responsibilities, geographic distribution across the European Union, the United Kingdom, and the United States, and the operational nature of senior cybersecurity leadership rendered the coordination of a larger panel impracticable. The smaller size was offset by the depth of engagement secured from the participants who did convene, and by the methodological complementarity provided by the larger Australian focus group, the two panels together constituting the Phase 3 validation evidence rather than each standing alone.

### 3.6.3 Data Management and Ethical Compliance

Both focus group sessions were governed by the same ethics approvals and confidentiality protocols that applied to Phase 1 and Phase 2. The session protocol is described at Appendix 2, and cross-border compliance for the international focus group is addressed at Section 3.8.3.

The validation findings from both focus groups (including areas of consensus, concerns raised, and recommendations for framework refinement) are presented in Chapter 6, which reports the Phase 3 validation of the model and draws the focus group evidence together with the Phase 2 case study findings reported in Chapter 5 to enable integrated discussion of the complete empirical base. The data analysis approach applied to focus group transcripts, and the integration strategy connecting Phase 3 findings with Phase 1 and Phase 2 outputs, are addressed in Section 3.7.

## 3.7 Data Analysis and Integration Strategy

### 3.7.1 Coding Framework and Analytical Approach

Data analysis across all three phases employed a framework-guided coding approach with inductive sub-coding, drawing on the framework analysis tradition as articulated by Miles, Huberman and Saldaña (2014). The stakeholder-activity process model, developed in Phase 1 and described in Chapter 4, supplied a deductive analytical structure into which transcribed accounts were systematically mapped; within each of the twelve cells of that structure, open coding proceeded inductively from the data, allowing themes, contrasts, and emergent patterns to be identified that the framework structure itself could not anticipate. The combination of deductive structure and inductive within-cell coding is the methodological response to the inherent risk of framework-guided analysis, namely that the framework will be confirmed by the act of coding into it. That risk was mitigated through four deliberate practices: first, the within-cell coding was conducted openly, permitting themes to emerge that the framework had not foreseen and that would, if consistent and weighty, require the framework itself to be reconsidered; second, attention was paid to data that did not fit the framework structure, with such material recorded and analysed rather than discarded; third, disconfirming evidence, most notably the inverted intelligence model that ran counter to the doctrinal expectation, is preserved in the findings as evidence that the analysis followed the data rather than the framework's expectations; and fourth, supervisory consultation was sought at each substantive analytical decision point, providing independent challenge to interpretations the researcher might otherwise have accepted uncritically. The earlier characterisations of open, axial, and selective coding (Miles & Huberman, 1994; Neuman, 2014; Strauss & Corbin, 1990) describe the within-cell analytical mechanism, not the overall analytical architecture, which is framework-guided.

The two dimensions of the model, the three Stakeholder Groups (Leadership, Business, Technology) and the four Intelligence Cycle phases (Direction, Collection, Processing, Dissemination), yielded a twelve-cell analytical matrix into which interview and focus group material were mapped. Each cell admitted both the framework-derived structural codes and inductively developed sub-codes that captured themes internal to the cell. This combined deductive and inductive treatment ensured comprehensive coverage of the framework's dimensions whilst preserving the analytical openness needed to identify patterns, gaps, tensions, and anomalies that an unmodified deductive coding scheme would have rendered invisible.

Several operational features of the coding warrant explicit statement. The unit of coding was the meaning-bearing extract, ranging in length from a clause to several sentences, selected as the smallest unit capable of carrying the substantive claim or account it contained. Each transcript was coded in two passes: a first pass established the principal stakeholder group and intelligence cycle phase assignments and identified candidate within-cell themes, and a second, conducted after a deliberate interval, refined the coding in light of the developing analytical picture across the corpus, ensuring that early interpretations were re-tested against later evidence. A coding workbook recorded each coded extract together with its provenance, its stakeholder group and cycle phase assignments, its within-cell sub-code, an interpretive memorandum where one was warranted, and a cross-reference to any corroborating material in the documentary corpus. Where the assignment of an extract to a cell was uncertain, the question was carried to the supervisory team rather than resolved unilaterally, and the resolution recorded in the workbook for audit-trail purposes. The selection of illustrative quotations for Chapter 5 was governed by three criteria: clarity of expression of the analytical point the quotation supports; representativeness of the stakeholder group from which it originates; and, where multiple candidates were available, the priority of those carrying the greater interpretive weight, that is, those that crystallised a pattern the rest of the data exhibited in less concentrated form.

### 3.7.2 Phase-Specific Analytical Procedures

**Phase 1:** Framework Refinement Analysis. Analysis in Phase 1 focused on framework validation and refinement rather than substantive CTI findings. Pilot Group and Test Group transcripts were analysed thematically to identify recommendations regarding the framework structure, stakeholder categorisation, terminology, and the intelligence cycle's suitability as an organising framework. Recommendations were synthesised and discussed with the supervisory team, producing documented decisions regarding framework modifications. The decision-making criteria applied were: first, whether a proposed change improved the framework's representational accuracy regarding how CTI is practised in organisations; and second, whether the change remained within the scope of the doctoral research. The complete framework evolution narrative, including all decisions and their rationales, is presented in Chapter 4.

**Phase 2:** Within-Case and Cross-Case Analysis. Analysis in Phase 2 began with within-case coding, wherein each case organisation's interview transcripts were coded systematically into the 12-cell matrix. This within-case analysis produced a detailed case-specific narrative describing how that organisation operationalises CTI across stakeholder groups and intelligence cycle phases. Following within-case analysis, cross-case pattern identification compared the two organisational narratives to identify convergences, divergences, and contextual factors shaping organisational variation. Convergent findings across cases strengthen analytical generalisability, whilst divergent findings signal organisational contextual influences requiring theoretical attention. The coding was iterative: initial findings informed subsequent data collection where clarification was required, enabling follow-up engagement with specific participants where needed.

**Phase 3:** Validation Assessment and Framework Refinement. Focus group transcripts were analysed to assess practitioner validation of the framework and findings. Coding identified areas of consensus (where practitioners affirmed framework applicability), areas of concern (where practitioners identified limitations or challenges), and recommendations for refinement. The analysis distinguished between feedback pertaining to the framework structure itself (stakeholder categories, cycle phases, matrix organisation) and feedback pertaining to the empirical findings from Phase 2 (whether the patterns observed in case organisations resonated with practitioners' own experiences). The Australian and international focus group analyses were initially conducted separately to permit assessment of cross-jurisdictional consistency, then synthesised to identify generalisable validation outcomes.

### 3.7.3 Integration Strategy Across Phases

The three phases were not analysed as discrete, self-contained studies but as an integrated inquiry wherein each phase informs and refines the subsequent stage. Phase 1 produced the analytical framework deployed in Phase 2; Phase 2 findings were presented to Phase 3 participants for validation; and Phase 3 feedback informed final framework refinement. This cumulative integration strategy is consistent with process theory case research methodology (Radeke, 2010), wherein within-case analysis produces case-specific narratives, cross-case analysis produces preliminary process theory, and external validation produces mature theoretical contribution.

The intelligence cycle served as the organising thread running through all three phases, providing analytical consistency and enabling cumulative knowledge building. In Phase 1, expert participants assessed the cycle's applicability to organisational CTI. In Phase 2, interview questions were structured around the four cycle phases to ensure systematic coverage across stakeholder groups. In Phase 3, focus group participants validated findings with explicit reference to cycle phases. This structural consistency enabled progressive refinement of understanding rather than producing disparate phase-specific findings that resist integration.

### 3.7.4 Documentation and Analytical Tooling

Data management procedures and the structure of the coding workbook are set out at Appendix 2. Working notes documenting analytical decisions, supervisory team consultations, and framework modifications were maintained throughout to provide an audit trail supporting research dependability and confirmability (Lincoln & Guba, 1985), as addressed in Section 3.9.

EndNote was used for literature management throughout the development of Chapter 2. Qualitative data analysis was conducted within a Microsoft Excel coding workbook rather than within a dedicated computer-assisted qualitative data analysis software package such as NVivo. This was a deliberate methodological choice rather than an absence of consideration of CAQDAS alternatives, and its reasoning is grounded in the structured character of the analytical framework. The stakeholder-activity matrix supplied an a priori organising structure of twelve cells into which coded extracts were systematically mapped. That structure was directly served by the tabular capabilities of a spreadsheet, in which each row represents a single coded extract and the columns record its provenance, analytical location, and supporting material, as set out at Appendix 2. The additional functionalities of CAQDAS packages are of greatest value in exploratory thematic analysis without pre-existing structural commitments, where emergent code hierarchies must be constructed and managed from the data upward; in the present design, where the twelve-cell matrix was established through Phase 1 prior to the commencement of Phase 2 coding, those functionalities offered limited marginal benefit, whilst the spreadsheet afforded transparent and fully auditable mapping of every coded segment to its analytical location. Analytical rigour was maintained through the systematic two-pass coding procedure described in Section 3.7.1, through supervisory consultation at every substantive analytical decision point, and through comprehensive documentation of analytical decisions within the workbook itself, independent of the software employed.

## 3.8 Ethical Considerations

### 3.8.1 Ethics Approval and Governance

All research activities undertaken in this study were conducted in full compliance with the University of Melbourne's Human Research Ethics Policy and the National Statement on Ethical Conduct in Human Research (2007, updated 2018). Formal ethics approval was obtained from the University of Melbourne Office of Research Ethics and Integrity (OREI) under Ethics ID 23890, reference 2022-23890-28266-3, for the project ‘Application of Cyber Threat Intelligence within an Organizational Context’, prior to the commencement of any data collection activity.

All participants (whether in Phase 1 expert interviews, Phase 2 case study interviews, or Phase 3 focus groups) were provided with a Plain Language Statement (PLS) prior to participation. No data collection commenced until a signed Consent Form had been received from each participant, confirming their informed consent to participate. The approval letter and the interview questions are reproduced at Appendix 2.

### 3.8.2 Confidentiality and Anonymisation

All case organisations are identified by pseudonym rather than actual organisational name throughout this thesis and in any publications arising from the research. All participants are identified solely by role or stakeholder group category (Leadership Group, Business Group, Technology Group) without any identifiers that would enable individual identification. No participant names, job titles, or organisational affiliations are disclosed in any research outputs.

All interview and focus group recordings were transcribed verbatim, and transcripts underwent systematic de-identification (anonymisation) prior to analysis. This de-identification process removed all metadata, personally identifiable information (PII), and any organisational details that could compromise participant or organisational anonymity. Additionally, transcripts were categorised according to the Traffic Light Protocol (TLP) to manage sensitivity levels and ensure appropriate handling of information throughout the data lifecycle.

### 3.8.3 Cross-Border Data Transfer Compliance

Phase 3 focus groups included participants from international jurisdictions (European Union, United Kingdom, United States), necessitating compliance with Australian Privacy Principle 8 (APP 8), which governs the cross-border disclosure of personal information. All international participants were explicitly informed through the Plain Language Statement that their participation would involve the transfer of personal information outside their home jurisdiction to Australia for research purposes. Informed consent procedures ensured that participants were aware of the implications of cross-border data transfer prior to agreeing to participate.

Recordings were captured and retained by the research team in accordance with University of Melbourne data governance requirements. Upon completion of the research, all identifiable data will be securely destroyed in accordance with ethics approval conditions and University policy.

## 3.9 Research Quality and Rigour

### 3.9.1 Quality Criteria for Interpretive Research

The quality of interpretive qualitative research is assessed through criteria distinct from positivist notions of validity and reliability, which presume an objective, measurable reality independent of the researcher (Klein & Myers, 1999; Lincoln & Guba, 1985). Interpretive research instead employs trustworthiness criteria comprising credibility, transferability, dependability, and confirmability. These criteria acknowledge the constructed, interpretive nature of qualitative findings whilst maintaining rigorous standards for research quality. This research addresses each criterion systematically.

### 3.9.2 Credibility

Credibility addresses whether the research findings are believable and accurately represent the participants' perspectives and experiences. This research employed three strategies to enhance credibility. First, prolonged engagement with the research context through three sequential phases enabled deep familiarity with CTI practice in Australian financial institutions. Second, triangulation across participant groups and research phases (expert interviews, case study interviews, and focus group validation), supplemented by documentary material used as contextual corroboration where available, enabled cross-verification of findings and reduced reliance on any single source. Third, interpretations were returned to practitioners for assessment. The framework and the case-derived findings were presented to the Phase 3 focus groups, whose recognition, qualification, and challenge of the patterns described constitute respondent validation of the researcher’s interpretations (§§6.4 and 6.5). The validation so obtained is of the interpretations rather than of the transcripts from which they were drawn, and it is reported on that basis.

### 3.9.3 Transferability

Transferability addresses whether findings can inform understanding in other contexts. It is the criterion through which the constructivist tradition addresses the question that positivist research treats as external validity, and it is deliberately distinguished from statistical generalisation: the present research makes no claim that its findings hold across a population by sampling logic. Transferability operates instead through two complementary mechanisms. The first, following Lincoln and Guba (1985), is the provision of sufficient contextual detail that a reader may judge whether the findings are applicable to a setting of their own concern; the burden of the transfer judgement rests with the reader, and the researcher’s obligation is to furnish the description that makes that judgement possible. The second is the logic of analytical generalisation (Yin, 2018), whereby findings are generalised to theoretical propositions rather than to populations, the replication of a pattern across the two cases lending it analytical rather than statistical force. These mechanisms are complementary rather than equivalent: Lincoln and Guba supply the quality criterion by which this interpretive study is to be judged, whilst Yin supplies the case-based reasoning by which cross-case pattern claims are warranted. This research supports transferability through thick description of research contexts, participant characteristics, organisational settings, and CTI practices, enabling readers to assess the applicability of findings to their own contexts. The Phase 3 focus groups explicitly tested preliminary transferability by presenting findings to practitioners beyond the case organisations, indicating that core patterns observed in the Australian financial services context were recognised as faithful by senior practitioners in European, United Kingdom, and United States institutions. The international focus group provides preliminary evidence of cross-jurisdictional practitioner resonance rather than proof of global generalisability, and the findings are positioned accordingly.

### 3.9.4 Dependability

Dependability addresses whether the research process was systematic, transparent, and traceable. This research maintained a comprehensive audit trail documenting all methodological decisions, analytical procedures, and framework modifications throughout the investigation. Working notes from supervisory team consultations, analytical memos, and decision records provide a traceable record enabling external scrutiny of the research process. The three-phase design itself contributes to dependability: Phase 1 decisions are documented and justified before Phase 2 deployment, Phase 2 findings are systematically coded and presented for Phase 3 validation, creating a logical, traceable progression of evidence and interpretation.

### 3.9.5 Confirmability

Confirmability addresses whether findings are grounded in data rather than researcher bias. The stakeholder-activity framework was initially derived from the literature and the intelligence cycle as kernel theory, then iteratively refined through Phase 1 expert consultation, Phase 2 empirical application and Phase 3 practitioner assessment. Systematic coding procedures structured data analysis, reducing opportunities for selective attention to data supporting preconceived conclusions. The inclusion of disconfirming evidence, findings that challenge theoretical expectations, such as the intelligence doctrine inversion observed in case organisations, demonstrates commitment to representing reality as observed rather than as theoretically anticipated. The focus group validation in Phase 3 provided an independent check on the plausibility and applicability of findings, with practitioners assessing whether the framework and findings corresponded to their own professional experience.

The combination of these quality measures; credibility through triangulation and respondent validation of interpretations, transferability through thick description and cross-jurisdictional resonance testing, dependability through systematic documentation, and confirmability through structured analysis and disconfirming evidence, establishes the trustworthiness of this research whilst acknowledging its interpretive, constructed nature. The research does not claim to have discovered objective truth about CTI operationalisation but rather to have produced a credible, transferable, dependable, and confirmable account grounded in rigorous engagement with practitioners and organisations.

### 3.9.6 Researcher Positionality and Reflexivity

Interpretive research does not presume a researcher detached from the phenomenon under study; on the contrary, it acknowledges the investigator as an instrument whose situated knowledge both enables and conditions the inquiry (Klein & Myers, 1999; Walsham, 2006). Walsham (2006) draws a distinction between the neutral observer and the involved researcher, observing that the latter, whilst affording deeper access and richer interpretation, carries a corresponding obligation to render explicit the influence of the researcher’s own position upon the conduct and outcomes of the study. That obligation is discharged here.

The researcher is the Managing Director of a cybersecurity consultancy and has practised within the Australian financial services cybersecurity community over an extended period. This standing furnished the professional networks through which access to expert participants and case organisations was negotiated, access of a depth that formal gatekeeping would in all likelihood have precluded given the acute sensitivity of CTI operations within regulated financial institutions. Insider standing conferred several methodological advantages. It established rapport and credibility swiftly, permitting participants to speak candidly to a peer who comprehended the operational vernacular without elaborate translation; it enabled the researcher to recognise the significance of practices that an outsider might have passed over; and it allowed interview questions to be framed in terms that practitioners found immediately intelligible.

The same standing carried countervailing risks that the research design sought deliberately to contain. Insider familiarity may dispose a researcher to confirm prior expectations, to leave unspoken assumptions unexamined because they are shared, and to render certain practices analytically invisible precisely because they are taken for granted within the professional community. Several measures were applied to mitigate these hazards. The researcher maintained a reflexive bracketing discipline, recording prior assumptions and provisional interpretations in analytical memoranda so that they might be held in view and interrogated rather than allowed to operate unobserved. All framework decisions and substantive interpretations were subjected to scrutiny by the supervisory team, whose composition was deliberately constituted to provide independent challenge to interpretations that the researcher might otherwise have accepted uncritically, as detailed below. The structured stakeholder-activity matrix imposed a systematic analytical discipline that obliged equal evidential attention to every cell, reducing the scope for selective emphasis upon data congenial to prior belief. The deliberate inclusion of disconfirming evidence, most notably the inverted intelligence model that ran counter to doctrinal expectation, attests that the analysis followed the data rather than the researcher’s preconceptions. Finally, the Phase 3 focus groups, drawn entirely from practitioners with no involvement in the earlier phases, furnished an independent test of whether the findings reflected organisational reality or merely the researcher’s situated reading of it.

The composition of the supervisory team itself warrants candid disclosure, both because it bears upon the independence of the scrutiny described above and because one element of it requires transparent management rather than omission. From the outset of the doctoral program, the researcher determined, on the basis of extended professional experience, to constitute a panel of three supervisors rather than one or two. The reasoning was deliberate: a single supervisor affords no redundancy should that relationship lapse; a panel of two carries a structural risk of unresolved deadlock; whereas a panel of three provides both continuity and a mechanism for resolving divergent views. In finalising the panel, the researcher invited a senior colleague from the financial services industry to serve as a third, non-academic supervisor, providing practitioner grounding alongside the academic supervision. That individual was, at the time, associated with one of the FINORG organisations reported here. This connection was recognised at the outset and was managed through a deliberate firewall: the industry supervisor was kept entirely separate from the specific FINORG interview transcripts and from the within-case analysis of that organisation, and played no part in the collection, coding, or interpretation of the respective FINORG case evidence. Methodological decisions regarding data collection, coding, and analysis within the affected case were taken by the researcher with supervisory input from team members not party to the prior association, preserving the analytical independence of the case findings.

Some years after the fieldwork concluded, that individual departed the organisation, though remaining within the technology industry. This disclosure is made in the interest of full transparency: the connection was neither incidental nor concealed, but identified, deliberately bounded, and actively managed so that the independence of the respective FINORG evidence was preserved, and it is recorded here so that the reader may weigh the safeguard for themselves.

The position adopted here is not that researcher influence was eliminated, for within the interpretive tradition, that ambition would be incoherent, but we acknowledge the relationship and the methodological response to it. The reflexive account offered in this subsection is itself a component of the dependability and confirmability of the research, ensuring that the reader is equipped to weigh the findings in full knowledge of the position from which they were produced.

### 3.9.7 Methodological Limitations and Scope Conditions

Several limitations attached to the methodology employed in this study have been stated repeatedly throughout the chapter and are drawn together here for the reader's convenience, so that they may be assessed in the round. The purpose of this consolidation is not to qualify the contribution of the research but to render the boundaries of the empirical claim explicit, consistent with the trustworthiness principle that the credibility of interpretive findings rests in part upon the candour with which their scope conditions are reported.

The case study sample comprises two Australian financial institutions, both with mature CTI practices, examined through fourteen distinct senior participants. The sectoral and national focus was deliberate, and the sample carries high information power for the population it was selected to examine; the findings should nevertheless be understood as the findings of two mature Australian financial-services CTI practices, and not as direct evidence of CTI operationalisation in other sectors, in smaller institutions, in less mature CTI practices, or in different national regulatory contexts.

Within the case study sample, the Leadership Group is represented by a single participant in each case. This thinness reflects the structural scarcity of senior security executives within any one institution and is mitigated through the corroboration of leadership-level testimony in the Phase 3 focus groups, through the cross-case consistency of the Leadership findings, and through the interpretive caution exercised in respect of guarded testimony; it remains, nevertheless, a real constraint that bounds what can be claimed about the Leadership level on the case evidence alone. The Phase 1 expert composition was likewise weighted toward Leadership and Technology rather than Business Group representation, an asymmetry compensated for by the substantial Business Group testimony in Phases 2 and 3, but acknowledged here as a feature of the framework-development panels.

Documentary evidence is used in the study as contextual corroboration of interview testimony, not as an independent evidential stream supporting formal triangulation in the methodological sense; the constraints upon the anonymisation of the documentary material made deeper analytical engagement with it impracticable, as explained in Section 3.5.4. The coding of interview and focus group material was conducted by a single researcher; the consequent risk of single-coder bias is addressed through the supervisory consultation discipline, through the deliberate use of framework-guided rather than purely inductive coding, and through the audit-trail documentation of analytical decisions, but inter-rater reliability statistics are not reported because they were not produced.

The international focus group comprises four senior participants spanning European, United Kingdom, and United States institutions. This composition lies at the lower threshold of focus group methodology and was selected for the seniority and density of relevant knowledge of its participants rather than for population representativeness; the group's role is preliminary cross-jurisdictional resonance testing, not evidence of global generalisability, and the findings should be read accordingly.

The intelligence cycle is adopted as kernel theory in full awareness of the doctrinal critique levelled against it in intelligence studies, notably the objection that the cycle's linear and discrete presentation misrepresents the iterative, contested character of intelligence work in practice (Hulnick, 2006; Phythian, 2013). The position taken in this study is that the cycle remains the appropriate organising architecture for examining how the constituent activities of CTI distribute across stakeholder groups in organisational settings, precisely because the present study examines how the cycle is enacted rather than presuming that its idealised form describes practice. The doctrinal critique informs rather than undermines the analytical framing.

The limitations set out above concern the boundaries of the empirical claim. A complementary view is obtained by setting the methods selected against those that might have been employed in their place, since each choice carries a corresponding cost. A survey or other structured instrument administered across a larger population would have offered evidence of prevalence that two cases cannot provide. It would, however, have required the stakeholder roles and cycle activities to be defined in advance of the inquiry, which is precisely what the research sought to discover, and it could not have surfaced practices that respondents do not themselves recognise as part of the CTI program, such as the informal collection documented at both case organisations (§§5.2.5 and 5.3.5). Quantitative validation is accordingly identified as a direction for future research (§8.5.7) rather than as an alternative design. Ethnographic observation would have given access to enacted rather than reported practice, and would thereby have addressed the principal risk of an interview-based design, namely that participants describe the process as they understand it or would wish it to be, rather than as it occurs. Sustained observation within the security functions of two regulated financial institutions would, however, have demanded a depth and duration of access well beyond that which the interview-based fieldwork required. The risk is instead mitigated through the corroboration of accounts across the three stakeholder groups within each case, through the cross-case replication of the pattern, and through practitioner appraisal in Phase 3.

Three further alternatives warrant note. Action research or design science would have engaged the case organisations in changing their practice, and may in time be the means by which the diagnostic value of the framework is tested (§8.3.1); the present study sought first to describe and explain the existing pattern, since intervention could not be warranted until the pattern was understood, and an interventionist design would have altered the phenomenon under examination. A single, deeper case would have permitted more prolonged engagement with one organisation, but would have forgone the replication logic on which the cross-case claims rest (§3.2.2). A Delphi panel would have offered an alternative to the pilot and test groups of Phase 1 and to the focus groups of Phase 3, with the advantage of anonymous, iterative judgement free of the conformity pressures to which group discussion is subject. The interactive format was preferred because the purpose of both phases was to expose the framework to direct challenge and debate among practitioners, which an anonymised consensus procedure is designed to suppress; the corresponding risk, that group dynamics may favour convergence over dissent, is acknowledged. In each instance the method adopted was judged the better fit to a 'how' question concerning a contemporary phenomenon in a setting the researcher could not control (Yin, 2018), and the alternatives are recorded here so that the reader may weigh what each choice has gained against what it has forgone.

Finally, the researcher's insider standing within the Australian financial services cybersecurity community both enables and conditions the inquiry, as discussed in Section 3.9.6. The methodological safeguards described there, including the supervisory firewall, reflexive bracketing, the structured framework discipline, attention to disconfirming evidence, and the independent Phase 3 validation, are stated as the conditions under which the findings should be read. The position adopted here is not that researcher influence is eliminated, an aspiration that the interpretive tradition would consider incoherent, but that the relationship between researcher and phenomenon is made transparent so that the reader is equipped to weigh the findings in full knowledge of the position from which they were produced.

## 3.10 Chapter Summary

This chapter has set out the research methodology adopted for the present inquiry into the operationalisation of cyber threat intelligence in organisational contexts. The philosophical positioning is interpretive constructivist, the strategic design is a three-phase sequential investigation comprising expert framework development, multiple case study examination, and practitioner focus group validation, and the analytical framework throughout is the stakeholder-activity process model derived from the intelligence cycle as kernel theory. The empirical work draws upon thirty-one distinct senior practitioners across all three phases, comprising three participants in the pilot group, three in the test group, fourteen in the case study fieldwork (seven each in FINORG-1 and FINORG-2), seven in the Australian focus group, and four in the international focus group. The methodological decisions have been made deliberately and have been justified against the requirements of the research question, the conventions of interpretive information systems research, and the standards of trustworthiness applied to interpretive inquiry.

Three considerations bear restatement. First, the sequential character of the design is not incidental but methodologically purposive: each phase reduces the risk and improves the quality of the next, with framework validation preceding case study commitment and case study findings preceding practitioner validation. Second, the analytical lens is consistent across all three phases, with the intelligence cycle providing the organising structure that allows findings to accumulate rather than fragment. Third, the ethical and quality commitments are not procedural appendices but integral elements of the design, governing access, consent, anonymisation, cross-border compliance, and the trustworthiness measures by which the research is to be assessed.

The chapters that follow operationalise the methodology described here. Chapter 4 presents the conceptual framework development that constituted Phase 1 of the research, documenting the theoretical foundation of the intelligence cycle and the iterative refinement of the stakeholder-activity matrix through expert consultation. Chapter 5 presents the findings of Phase 2, in which the refined framework was applied to examine CTI operationalisation in two Australian financial institutions. Chapter 6 reports the Phase 3 validation of the model through Australian and international practitioner focus groups. Chapter 7 develops the discussion of the analytical and theoretical contributions arising from the empirical work, and Chapter 8 presents the conclusion of the thesis. The methodology established here is the foundation upon which the substantive contribution rests.

# Chapter 4
# Conceptual Framework Development

## 4.1 Introduction

This chapter presents the development of the stakeholder-activity process model that emerged from the Phase 1 expert interview consultation. As detailed in Chapter 3, Section 3.4, Phase 1 was designed to develop and iteratively refine an initial conceptual framework prior to its deployment as the analytical lens for the Phase 2 case study investigation. The absence of any prior empirically grounded, multi-stakeholder process framework for CTI operationalisation necessitated the construction and testing of a preliminary model before committing it to the resource-intensive demands of organisational case research. This chapter presents what was discovered through that process: the theoretical foundation upon which the framework rests, the findings that shaped its evolution, and the expert-informed structure that was assessed as fit for deployment in Phase 2.

The framework development followed the conceptualist approach described by Shaw and Jarvenpaa (1997), wherein a researcher develops a model deductively from extant literature and then iteratively confirms and refines it through empirical field engagement. The initial framework was not constructed from a blank slate but rather derived from the researcher’s extensive experience in the field, and long established theoretical foundations; specifically, the Intelligence Cycle as kernel theory, and subsequently tested, challenged, and refined through systematic consultation with senior CTI practitioners. This approach strengthens the empirical grounding of the resulting model whilst providing a structured framework for collecting and interpreting data throughout the research.

The framework underwent substantial evolution during Phase 1. The initial conceptual model presented to the Pilot Group comprised three stakeholder categories organised across the four intelligence cycle phases. Pilot Group feedback prompted the addition of a fourth stakeholder category, which was then tested and refined through the Test Group. Further Test Group discussion raised the possibility of a fifth stakeholder category, which was ultimately excluded on scope grounds following supervisory team discussions and consultation. The framework was refined to a three-stakeholder configuration, arrived at not by reversion to the initial model but by the principled testing and exclusion of candidate groups, with revised categorisations reflecting practitioner input. This iterative refinement process demonstrates the value of expert consultation prior to large-scale empirical deployment: structural weaknesses and boundary questions were identified and resolved before the framework was committed to Phase 2 case study investigation.

This chapter is organised into six sections. Section 4.2 provides a comprehensive theoretical exposition of the Intelligence Cycle, the kernel theory upon which the stakeholder-activity framework is constructed. Understanding the Intelligence Cycle is essential to understanding the framework's vertical dimension: without knowledge of what Direction, Collection, Processing, and Dissemination entail in intelligence practice, the framework's analytical structure cannot be properly interpreted or applied. Section 4.3 presents the framework development narrative, documenting the evolution from the initial three-stakeholder matrix through the four-stakeholder and five-stakeholder iterations to the final three-stakeholder configuration, with a detailed explanation of the rationale for each structural decision. Section 4.4 presents the stakeholder-activity process model in its expert-informed form, defining each stakeholder group and explaining the framework's structure and intended diagnostic use. Section 4.5 positions the framework theoretically, integrating it with process theory literature and situating it relative to existing CTI frameworks. Section 4.6 provides transition to Phase 2, explaining how the expert-informed framework was deployed as the analytical lens for case study investigation.

It is important to note the distinction between this chapter's content and the methodological procedures described in Chapter 3. Chapter 3, Section 3.4 describes how Phase 1 was conducted: participant selection criteria, interview protocols, data collection procedures, and analytical approaches. This chapter presents what Phase 1 produced: the theoretical foundation, the empirical findings from expert consultation, and the expert-informed framework that resulted from that process. The methods describe how the research was done; the findings presented here describe what was discovered. This separation maintains the structural clarity necessary for doctoral examination whilst ensuring comprehensive coverage of both procedural rigour and substantive outcomes.

A word is necessary on the relationship between this chapter’s contribution and prior published work. The general form of the stakeholder-activity process model, stakeholder constituencies on one axis and intelligence cycle phases on the other, was proposed as a research agenda by Ainslie et al. (2023), of which the present researcher is first author. That paper advanced the model form conceptually and called for its empirical development; it did not construct, instantiate, populate, or test the model. The distinct contribution of this thesis is the operationalisation of that proposed form: its iterative refinement through expert consultation (Phase 1), its empirical population across two case organisations (Phase 2), and its validation with practitioners (Phase 3). The conceptual template is acknowledged as the prior contribution of Ainslie et al. (2023); the operationalised, empirically evidenced, and validated model is the contribution of this doctoral research. The supervisory team are co-authors of the antecedent publication, consistent with the supervisory arrangement and researcher positionality disclosed in Chapter 3 (§3.9.6); the contribution boundary is stated explicitly here to preserve the clarity of the originality claim. The empirical instantiation of the model, together with its associated publication, is presented in Chapter 5.

## 4.2 Intelligence Cycle as Kernel Theory

This section provides a comprehensive exposition of the Intelligence Cycle, the kernel theory that underpins the stakeholder-activity process model developed in this research. As established in Section 4.1, process theory development requires a theoretical foundation from which constructs can be drawn. The Intelligence Cycle, formalised in military doctrine across NATO nations, was selected as that foundation for several compelling reasons: (1) it frames intelligence as a decision-support process, which corresponds to the objective of understanding organisational decision-support through CTI; (2) it offers arguably the simplest conceptualisation of intelligence centred on four broad constructs; Direction, Collection, Processing, and Dissemination, rendering it practically useful for process theory development; (3) it represents a long-standing and mature process model that has withstood the rigors of more than seventy years of practice; and (4) it is applicable to diverse contexts and situations, including organisational socio-technical environments (Ainslie et al., 2023).

In adopting the Intelligence Cycle as the kernel theory for this research, a precise statement of its epistemological role is warranted. The term kernel theory is used here in the sense established by Walls et al. (1992), denoting a foundational theory that informs and scaffolds the development of a process model rather than one that is itself subjected to empirical test. The term originates in design science, and its use in an interpretive study is deliberate and confined: what is borrowed is the relation between a foundational theory and an artefact constructed upon it, not the design-science research posture, whose commitments the thesis does not adopt. In the taxonomy of theory types advanced by Gregor (2006), the Intelligence Cycle functions in this research as a Type I theory, a theory for analysing, that establishes the conceptual structure of the intelligence process by classifying its constituent phases and defining their boundaries. It is not deployed as a theory for explaining (Type II) or as a methodology for prescribing system design (Type V), and it advances no causal or predictive claim. This research is aware that the Intelligence Cycle has elsewhere been employed as an explanatory instrument, and has itself been the subject of explanatory critique regarding its fidelity to intelligence practice (Hulnick, 2006; Phythian, 2013); that debate concerns the cycle’s adequacy as an account of how intelligence work unfolds, and is distinct from the use made of it here. The present research uses the cycle for structural scaffolding, not as an account to be judged on explanatory adequacy or operational efficiency. The explanatory contribution of this thesis, the account of how and why CTI is operationalised as it is, resides in the stakeholder-activity process model and its empirical findings, not in the kernel theory upon which the model’s vertical dimension is constructed. One consequence follows and is stated here in advance of Chapter 8. Because the cycle is adopted as scaffolding rather than as a proposition under test, the findings this thesis reports concerning the departure of enacted practice from doctrinal expectation are findings about practice. The instrument built upon the cycle documents what organisations do; that the doing diverges from what doctrine anticipates is an observation about organisations, and the standing of the cycle as a construct for analysing intelligence work is untouched by it.

The following subsections trace the historical evolution of the Intelligence Cycle in military doctrine, describe its four-phase process model in detail, examine the quality characteristics inherent to intelligence production, and establish how these military intelligence concepts translate to organisational CTI contexts. Chapter 1 (§1.5) provided a condensed overview of this material to establish the research foundation; the treatment here is deliberately more comprehensive, as the detailed sub-processes within each phase directly inform the construction of the stakeholder-activity framework presented in Section 4.3.

### 4.2.1 Intelligence in Military Doctrine

It is difficult to pinpoint the precise origin of military intelligence practice, but a common adage describes it as ‘old as war itself’ (Gómez González, 2021). The parallels between the theory and practice of military intelligence and its fundamental aspects underpin the origins of CTI (Ahmad et al., 2019; Ferris, 2004; Oosthoek & Doerr, 2021; Sauerwein et al., 2021). Understanding these origins is essential, as the constructs employed in this research, the intelligence phases, quality attributes, and operational levels are derived directly from military intelligence doctrine.

#### 4.2.1.1 Defining Intelligence

There are many definitions and interpretations of military intelligence dating back centuries, often epitomised in the credited works of Sun Tzu. Breakspear (2012) offers that intelligence represents a capability to ‘forecast change in time to do something about it,’ including foresight and insight to identify aspects of change that represent an impending threat. Lowenthal (2020, p. 9) argues that intelligence should be viewed as a ‘working concept’ encompassing three perspectives: as a process (the intelligence cycle, how information is required, requested, collected, analysed, and disseminated), a product (the output arising from the process), and an organisation (the actors that conduct the intelligence processes). Common to these views is that threat intelligence represents knowledge and understanding of the capability and intent of an actual or perceived threat and is considered fundamental to the successful outcome of operations.

According to the relevant US Army field manual, intelligence is “(1) the product resulting from the collection, processing, integration, evaluation, analysis, and interpretation of available information concerning foreign nations, hostile or potentially hostile forces or elements, or areas of actual or potential operations and (2) the activities that result in the product; and (3) the organisations engaged in such activities” (U.S. Department of the Army, 2019, pp. Glossary–4). The Australian Land Warfare Doctrine describes that the foremost reason for producing intelligence is to understand the adversary, determining their goals, intentions, strategies, tactics, objectives, capabilities, limitations, and vulnerabilities (Australian Army, 2018).

#### 4.2.1.2 Transforming Data and Information into Intelligence

Data and information are not intelligence. A process is required to transform raw or unprocessed data into information that can be further synthesised into intelligence. Figure 4.1 depicts this transformation as a series of phases commencing with the collection of raw data and information from the operational environment, proceeding through processing, which involves synthesising the said data and information into a refined product, and culminating in an intelligence product disseminated to decision-makers. For the intelligence process to be effective, the final product must offer greater utility to decision-makers than the raw input. Intelligence differs from information in two critical aspects: it provides a degree of prediction, and informs decisions by illuminating the differences between courses of action (U.S. Joint Chiefs of Staff, 2013).

**Figure 4.1 - The Transformation of Data and Information to Intelligence**

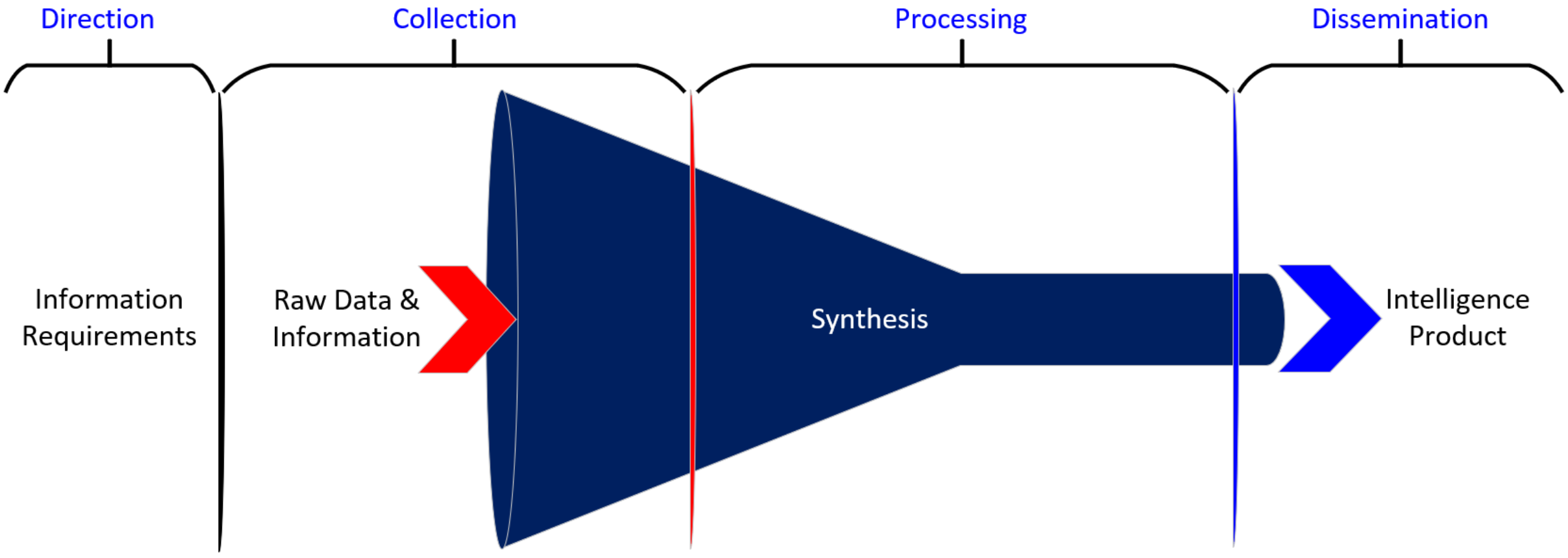

#### 4.2.1.3 Historical Evolution of the Intelligence Cycle

The Intelligence Cycle has seen many iterations since its formalisation in the post-WWII period. The first US doctrinal iteration of the cycle appeared in a Command General Staff Course publication, “Intelligence is for Commanders”, in Glass and Davidson (1948) as depicted in Figure 4.2. Adaptation of the Intelligence Cycle through and following the Cold War era is reflected in military doctrine that shares common ground, a consequence of defence agreements such as NATO, ANZUS, and the Five Eyes intelligence alliance. Primarily, the adaptations sought to apply an increasingly granular approach to the cycle as organisations modified it to suit their specific environment. The most complex of these versions was created by the US Army and described seven discrete phases.

**Figure 4.2 - The Intelligence Cycle (Glass & Davidson, 1948, p. 5)**

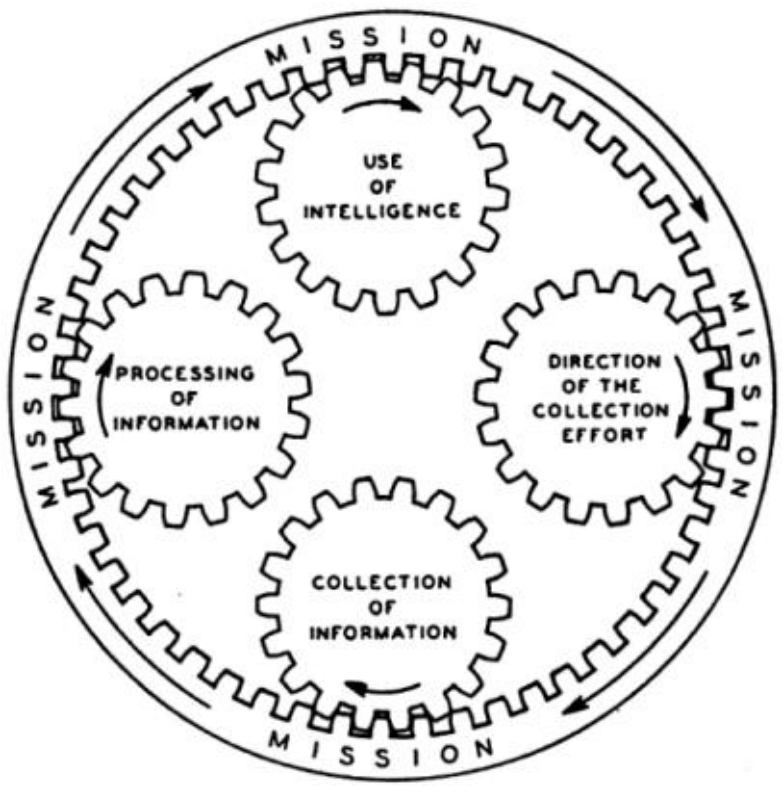

However, advances in the correlation of surveillance and intelligence resources altered the model to represent a more succinct description. National intelligence organisations, such as the newly created Office of the Director of National Intelligence (ODNI), highlighted changes in the model that diverged from single service branches, using six phases as depicted in the adaptation in Figure 4.3. The Central Intelligence Agency also continued to evolve the model to formalise elements such as feedback, recognising the impact of technology arising from speed and data size. Lowenthal surmised that the Intelligence Cycle should include feedback as a formal step, albeit emphasising its importance at each and all steps in the cycle (Lowenthal, 2020). Much of this development can likely be attributed to advances in technology and the arrival of the digital age.

**Figure 4.3 - The Intelligence Cycle (ODNI, 2013, pp. 4–6)**

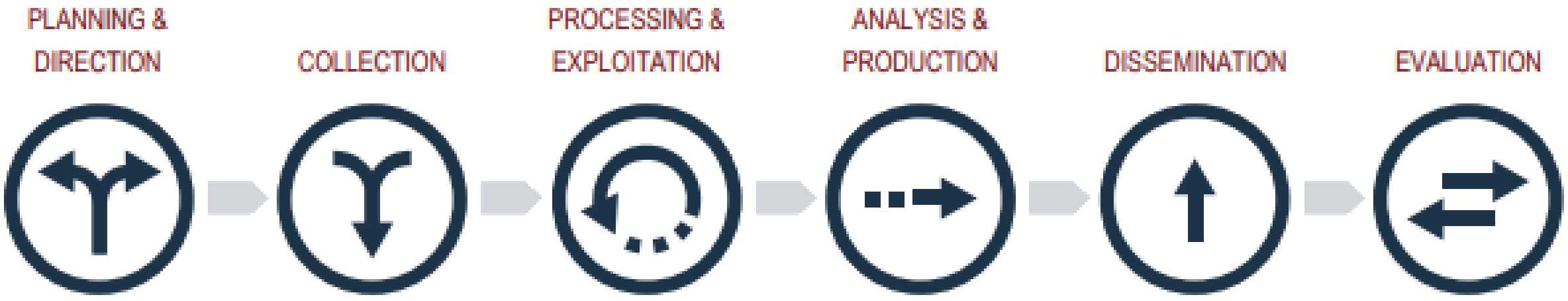

#### 4.2.1.4 Debate Regarding the Efficacy of the Intelligence Cycle

A significant debate exists regarding the efficacy of the Intelligence Cycle process. However, that criticism is more often predicated on a view that the basic process is flawed because the component parts fail to describe the activities that actually occur (Evans, 2009). Many variations of the cycle exist today, often with additional phases created by sub-dividing the major stages; for example, dividing and promoting steps within Processing into additional, distinct stages such as collation (exploitation) and analysis (Figure 4.3). Regardless, the variations remain loyal to the fundamental four-phase structure.

Ettinger et al. (2019, p. 8), in their 2013 ODNI-sponsored Threat Intelligence assessment, described the intelligence cycle as ‘limited in its linear format’ and it was not recommended. However, during the second phase of this assessment in 2018, the evaluation was revised as it became apparent that the intelligence cycle was an interrelated and non-linear process. Furthermore, in the 2019 ODNI CMU report, Ettinger et al. (2019) state that the Intelligence Cycle is an ideal approach to assessing cyber intelligence because it addresses the intersection and pervasiveness of cyber and technology. This endorsement is particularly relevant to the present research, as it affirms the applicability of the Intelligence Cycle to cyber intelligence contexts, precisely the domain in which this thesis operates.

This thesis does not seek to argue the validity or otherwise of the Intelligence Cycle. Rather, it adopts the cycle as a mature and well-established kernel theory from which to develop process theory for CTI practice. As Ainslie et al. (2023) argue, the intelligence process has largely stood unchanged after decades of practice, suggesting it constitutes an adequate starting point for theory development in a practice-driven field of study.

### 4.2.2 The Four-Phase Process Model

The Intelligence Cycle comprises a planned, systematic, and logical process whereby data and information are synthesised into intelligence (Australian Army, 2018). Nominally, the cycle reflects four stages: Direction, Collection, Processing, and Dissemination. As depicted in Figure 4.4, the Intelligence Cycle is a sequence of activities that follows a clockwise path, commencing with a list of information or intelligence requirements that initiate the steps of the Direction phase. The constituent steps of each phase are set out in Table 4.1, as these sub-processes directly inform the activities mapped within the stakeholder-activity process model. Each phase is characterised below.

**Figure 4.4 - The Intelligence Cycle (adapted**), (Australian Army (2018), pp. 11–14)**.**

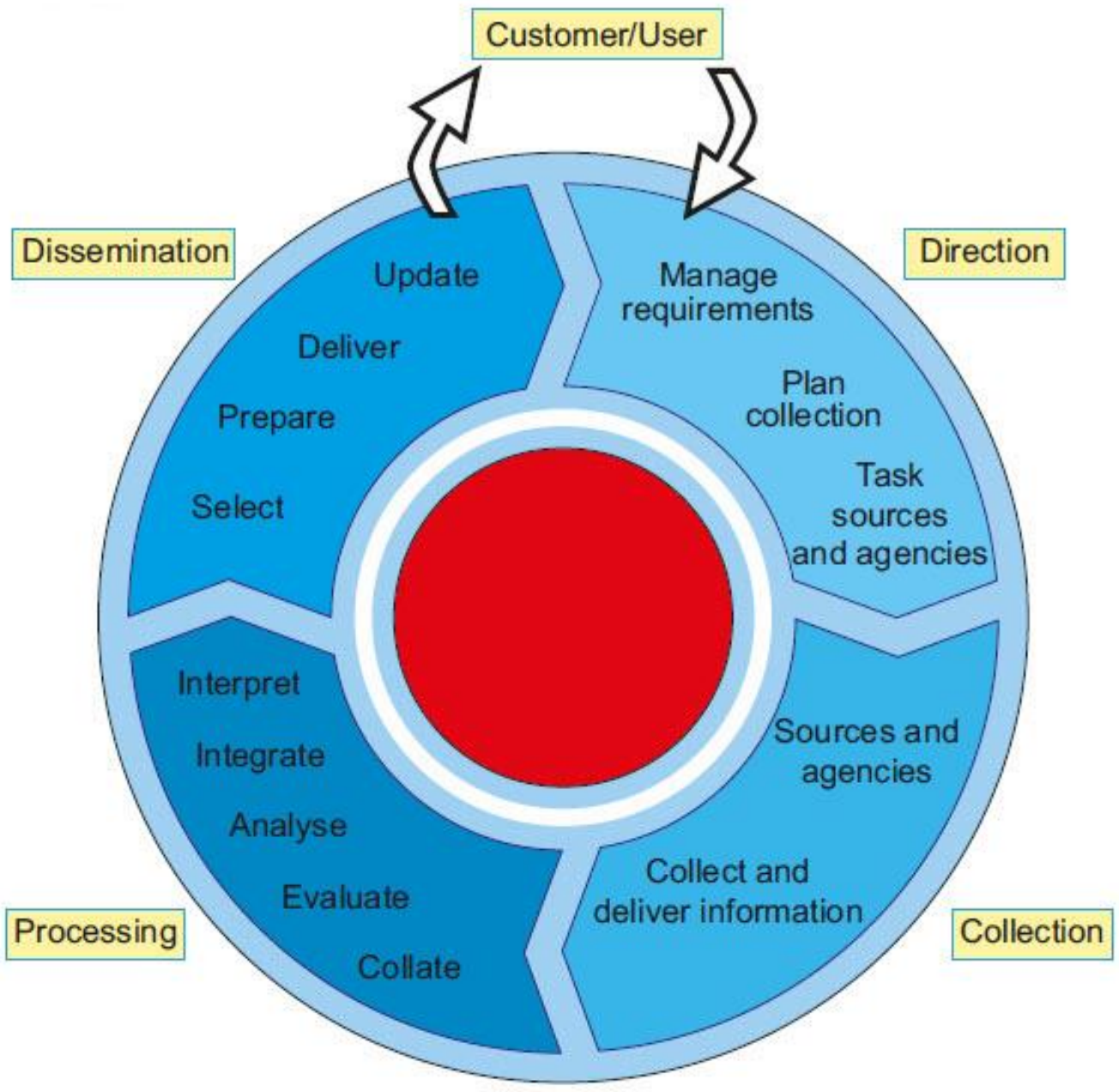

**Table 4.1 - The Four-Phase Intelligence Cycle: Constituent Steps** (after Australian Army, 2018, pp. 11–14)

| Direction | |
| --- | --- |
| The Direction phase is crucial as it initiates the Intelligence Cycle process. Direction refers to the intent of the intelligence required to support the activity. All stakeholders provide advice on the questions they need answered, and those parameters shape the information requirements, including priority. Identifying how and where the information is best sourced underpins the planning elements for information collection, the cycle’s next stage. Direction generally comprises three steps. | |
| Steps | Activity |
| Manage Requirements | Identify the information needed to fill gaps or address deficiencies in information at hand, then prioritise the list by time and importance. In organisational CTI this means articulating the intelligence questions that leadership, business, and technology stakeholders need answered about their threat environment. |
| Plan Collection | Identify which internal or external sources, or which agencies (vendor, industry organisation, third-party stakeholder, public service, government department), are most likely to hold the answers. Planning must account for the time needed to obtain the answer and deliver it to the analyst or organisation. |
| Task Sources and Agencies | Align and allocate the requirements against the identified sources and agencies. A collection spreadsheet or program maps each source’s capability, the timeliness required or expected, and the nature of the response, whether email, verbal, or a technical format such as a STIX/TAXII template. |
| Collection | |
| The Collection phase represents the activities where all information necessary to meet the requirements is gathered by whatever sources and agencies best suit the task. The type of information required could be scarce or guarded, and consequently, its collection may not be timely. This phase requires adroit management, as the collectors may seek time extensions or indicate an inability to fulfil the request. Collection typically comprises two steps. | |
| Steps | Activity |
| Sources and Agencies | Coordinate the overall collection activity through the collection spreadsheet or program, working from the list of sources and agencies established during Direction. Liaison with, and management of, each source and agency is monitored on an ongoing basis, with higher-priority requirements receiving close attention. |
| Collect and Deliver Information | Requirements should be clear, concise, and deliberate, stating when the information is needed and how it is to be returned, including format, type, and transmission platform. The worksheet records who requested the information and where it is directed. Collected material may carry a security label or privacy classification. |
| Processing | |
| The Processing phase is the most critical and complex activity, whereby information is synthesised into intelligence. Sub-processes include collation, evaluation for provenance (trust), analysis using structured analytical techniques, integration with extant information produced by previous collection activity, and review or interpretation to confirm relevance to the requirements. The Processing phase typically consists of five steps. | |
| Steps | Activity |
| Collation | Log and store information as it is collected or returned, enabling retrieval and cross-referencing against material already held and against new information as it arrives. Future exploitation depends heavily on effective database management. |
| Evaluate | Assess the veracity of the information collected. The Admiralty Grading System (§4.2.3.1) is the most common instrument, mapping source reliability against the credibility of the information. |
| Analyse | Examine information by its component parts. The technique applied is designed to remove bias and ambiguity while challenging assumptions, leveraging critical and creative thinking. Structured Analytical Techniques are widely used, particularly where intuitive judgement is involved, and analysts collaborate to improve discernment. |
| Integrate | Often termed fusion or synthesis. Consolidate information undergoing analysis with material previously gathered and assessed. Grouping similar facts and evidence reveals patterns or relationships between component parts not initially recognised. |
| Interpret | Examine the overall package of available information, both that collected in the current cycle and intelligence already held. Interpretation remains largely a product of human cognition, reflecting logic, instinct, experience, and common sense, and at the time of writing lies beyond the full capability of artificial intelligence. |
| Dissemination | |
| Dissemination is the final stage in the cycle. In this phase, relevant, timely, and predictive material is prepared and formatted to ensure accuracy and usability before it is dispatched to those who need it to execute decisions based on the intelligence arising from the preceding process. Dissemination typically comprises four steps. | |
| Steps | Activity |
| Select | Choose the material that meets the intelligence requirement, which demands a thorough understanding of the reasoning behind the original request. Not all information will be required, but omitting critical information may prove problematic. |
| Prepare | Format the assessment for its audience, since presentation affects timeliness where actionable intelligence is involved. Templates may apply. Security, confidentiality, or privacy caveats may require declassification or sanitisation, with downgrading instructions where onward dissemination is likely. |
| Deliver | Timeliness governs delivery, both in reaching the user quickly and in enabling the action that follows. Prioritisation is essential but cannot compromise the security of the message. Technology enables delivery while presenting equal risk of compromise, so source protection remains essential. |
| Update | Feedback identifies where the process has succeeded or failed. Ongoing collection and processing will unearth new information capable of changing assessments, sometimes before Dissemination completes. Recipients are responsible for returning feedback on success and failure so that the system can review and improve its operation. |

Whilst the process is cyclic, it is also iterative and responsive to changes that may arise from real-world events occurring while the cycle is in process, thereby altering the original requirements. For this reason, each phase requires continuous review. For example, in high-intensity operations, intelligence requirements are typically under acute time pressure due to the dynamic nature of the activity. The impact on timeliness arising from factors such as the speed of information technology and the growth of data volumes present typical examples of modern complexity that influence the intelligence process. This iterative quality is particularly relevant to organisational CTI, where the cyber threat landscape can shift rapidly, requiring responsive adjustments to intelligence priorities and collection activities.

### 4.2.3 Intelligence Characteristics and Quality

The quality and trustworthiness of intelligence products are governed by several established mechanisms and attributes. These quality characteristics are foundational to the present research, as they directly inform expectations of what constitutes effective CTI output within organisational contexts.

#### 4.2.3.1 The Admiralty Grading System

The first and possibly the most critical step in the Intelligence Cycle’s processing phase involves determining information accuracy or reliability. Information cannot be blindly accepted as truthful, lest it be incorrect, inaccurate, or a deliberate falsehood placed to undermine the assessment outcome. In 1939, John Godfrey, the British Admiralty’s Director of Naval Intelligence, devised a system to address the ‘intolerable’ lack of any statement or rating representing an information report’s value or reliability (McLachlan, 1968, p. 22). Since then, the grading system has evolved to its current form, used by NATO and throughout the world; it is known as the Admiralty Grading System or Admiralty Code (UK Ministry of Defence, 2023, pp. 59–60).

**Table 4.2 - The Admiralty Grading System** (Australian Army, 2018, p. 13)

| Reliability of Source | | Credibility of Information | |
| --- | --- | --- | --- |
| A | Completely Reliable | 1 | Confirmed by other sources |
| B | Usually reliable | 2 | Probably true |
| C | Fairly reliable | 3 | Possibly true |
| D | Not usually reliable | 4 | Doubtful |
| E | Unreliable | 5 | Improbable |
| F | Reliability cannot be judged | 6 | Truth cannot be judged |

The Admiralty Grading System, as depicted in Table 4.2, provides a framework for an analyst to consistently assess the authenticity or integrity of information by determining the reliability of the source or agency and cross-referencing it with other previously collected and evaluated information. An alphanumeric scale is applied, allowing others to assess the information quickly. For example, if a piece of information were supplied by a completely reliable source and confirmed by other sources, an A1 grade would be applied. Conversely, if the source were unknown and the information uncorroborated, an F6 grade would be assigned. Organisations have developed alternative grading systems by adapting this approach, tailoring it to their specific operating requirements to ensure consistency across their analyst teams.

#### 4.2.3.2 Probabilistic Language

Analysts may work alone; however, other analysts often peer-review or shape complex analyses to produce an improved assessment. Notwithstanding, ‘judgments are inherently subjective’ (UK Ministry of Defence, 2023, p. 62), an aspect that can undermine the value of the assessment. The use of descriptors to ascribe probability has become a normative approach to defining the accuracy or reliability of assessments. Sherman Kent, in a seminal 1964 paper, Words of Estimative Probability, offered a template in an attempt to bring standardisation to Words of Estimative Probability (WEPs) used in National Intelligence Estimates, as an aid to communicating both the quality of evidence used for analysis and the confidence with which analysts have drawn an analytical conclusion (Kent, 1964). The adoption of WEPs introduces a structured vocabulary that mitigates the inherent subjectivity of analytical judgment, a consideration equally pertinent to CTI assessments produced within organisational settings. Following inquiries arising from the Iraq war, the UK government established the Professional Head of Intelligence Assessment (PHIA), who is responsible for maintaining professional standards in analysts' work and assessments. The development of tools such as the PHIA Yardstick in Figure 4.5, and the ‘Common Analytical Standards’ doctrine reflects the ongoing work to ensure a consistently high standard.

**Figure 4.5 - PHIA & NATO Probability Yardstick** (UK Ministry of Defence, 2023, p. 65)

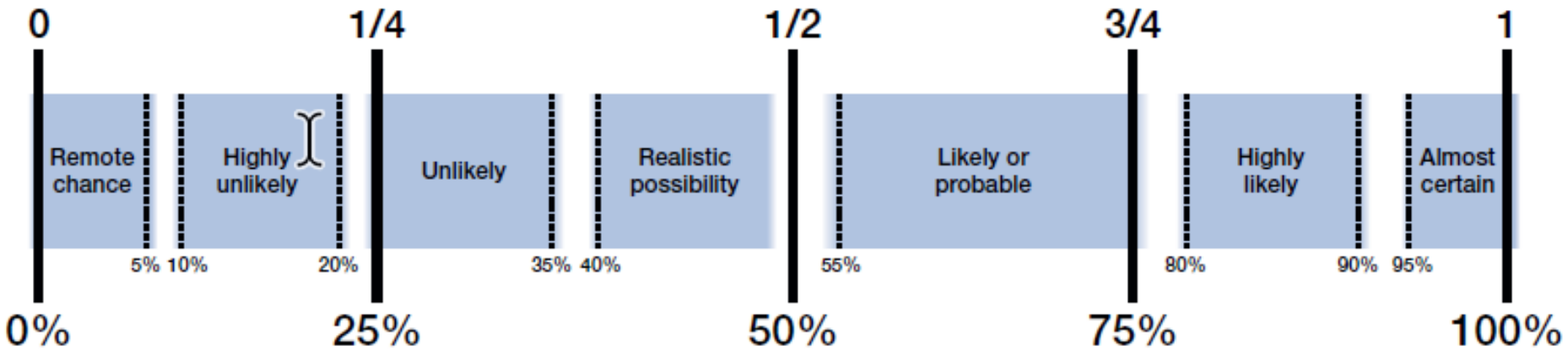

#### 4.2.3.3 Characteristics and Attributes of Effective Intelligence

The production and utility of intelligence will invariably contribute to its successful use in decision-making. The US Army’s Intelligence Field Manual describes six attributes in determining quality, with an additional three refined criteria (U.S. Department of the Army, 2010, pp. 1–17–18). The Australian Army’s Land

Warfare Doctrine identifies a comparable set of attributes that show the subtle differences chosen by each nation in describing the elements that underscore ‘effective intelligence’ (Australian Army, 2018). Table 4.3 compares the effective intelligence characteristics used by the US Army and the Australian Army.

**Table 4.3 - Comparison of Effective Intelligence Characteristics** (Australian Army, 2018; U.S. Department of the Army, 2010)

| US·FM-2.0¤ | | Australian·LWD·2-0¤ |
| --- | --- | --- |
| Quality¤ | Accuracy¤ | Accuracy¤ |
| | Timeliness¤ | Timeliness¤ |
| | Usability¤ | Usability¤ |
| | Completeness¤ | Completeness¤ |
| | Precision¤ | Objectivity¤ |
| | Reliability¤ | Availability¤ |
| Effective¤ | Relevant¤ | Relevance¤ |
| | Predictive¤ | Clarity¤ |
| | Tailored¤ | Format¤ |

Achieving all these attributes is often not possible in an environment of competing demands. For example, when time is the priority, other attributes may suffer to meet an inviolate deadline. From a military perspective, ‘actionable’ intelligence represents the effective combination of these characteristics or attributes in the decision process and is often referred to as critical intelligence in a joint environment (U.S. Department of the Army, 2010). The concept of ‘actionable’ intelligence has gained considerable traction in CTI practice, where its use implies that the intelligence product enables an activity to be initiated quickly or in the immediate term, a quality essential for an effective organisational response to cyber threats. However, inconsistencies may arise when characteristic terms, such as ‘actionable’, are used without understanding their origin or their context as defined in an approved glossary. The absence of a shared or universally applied glossary will undermine the consistent application of any analytical product, as perceptions will likely vary depending on the context in which it was requested or received.

### 4.2.4 Operational Levels and Application to Organisational CTI

Military doctrine reinforces that intelligence, as a decision enabler, is a critical component in supporting three levels of warfare activity: strategic, operational, and tactical. Strategic refers to the broadest time horizon, such as national policy and the overarching theatre of war. Operational refers to the mid-level time horizon, such as military campaigns and major operations. Tactical refers to the shortest time horizon, such as battles, engagements, and small unit actions (U.S. Joint Chiefs of Staff, 2017). The importance of these levels lies in their association with the allocation and prioritisation of assets, resources, and analysis necessary to derive intelligence for which a successful outcome is optimised. Critically, the levels are not distinctly separate: Harvey (2021, pp. 76–77) provides examples whereby intelligence satellites, once considered a strategic asset, are routinely used for tactical operations, while tactical actions may create intended and unintended strategic consequences due to pervasive technology and networked threats. Indeed, the availability of commercial satellite imagery has significantly changed the intelligence landscape, as individuals can easily access global events in near-real-time imagery via a handheld personal device. Harvey (2021) further argues that three levels present an epistemological conflict, as the model establishes three levels of warfare while also stating that ‘there are no finite boundaries between these levels.’ Recognising the significant challenges the cyberspace environment presents, this observation is particularly useful when considering the application of fixed levels to an environment in which cyber operations span a diverse operating continuum, irrespective of geographic or transnational boundaries.

Transposing the three military levels of war described in JP 3-0 Joint Operations (U.S. Joint Chiefs of Staff, 2018) into an adapted cyber threat intelligence equivalent provides a helpful context for understanding the broader implications of CTI output, comparing military with business association, is at Figure 4.6.

**Figure 4.6 - Three Levels of Cyber Threat Intelligence**

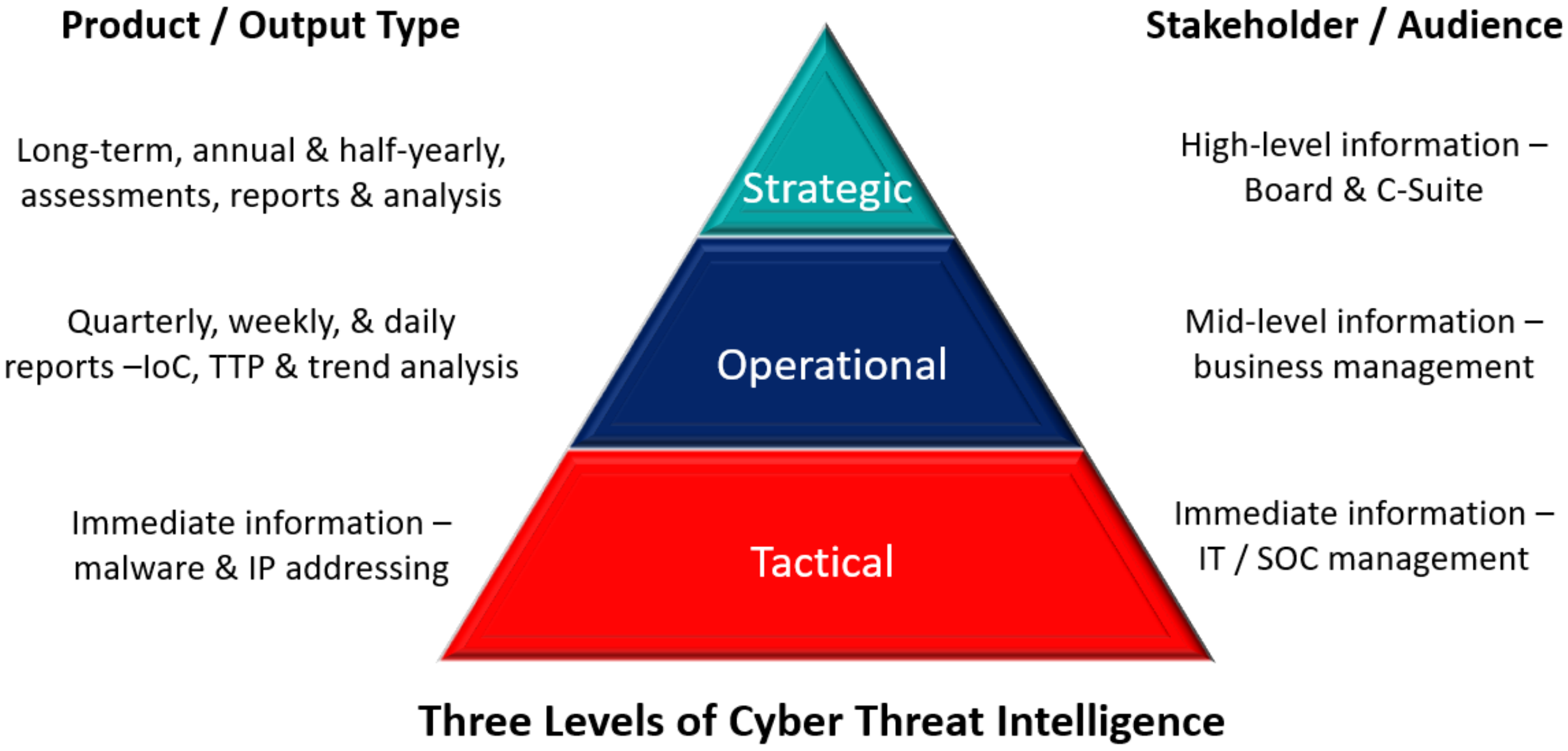

Chismon and Ruks (2015) propose a model (adapted version at Figure 4.7) that extends this framework to four sub-domains of threat intelligence, categorised by user consumption: Strategic, Operational, Tactical, and Technical. The allocation of activities at each level provides a helpful approach to translating traditional labels to reflect the cybersecurity landscape.

**Figure 4.7 - Threat Intelligence Sub-types** (adapted from Chismon & Ruks, 2015, p. 6)

| Sub-type | Consumer | What it provides, and the question it answers |
| --- | --- | --- |
| **Strategic**<br>*High level*<br>*Long-term use* | The board and senior executives | High-level information on changing risk.<br>Who may target us, and why? |
| **Operational**<br>*High level*<br>*Short-term or immediate use* | Defenders | Details of a specific incoming attack.<br>What is coming, and against what? |
| **Tactical**<br>*Low level*<br>*Long-term use* | Architects and system administrators | Attacker methodologies, tools, and tactics.<br>How do adversaries operate? |
| **Technical**<br>*Low level*<br>*Short-term or immediate use* | SOC staff and incident response | Indicators of specific malware.<br>What should we detect and block? |

**Note**. The four sub-types, their descriptions, their consumers, and their placement on the high-level to low-level and long-term to short-term dimensions are those of Chismon and Ruks (2015, p. 6, Figure 3). The tabular presentation and the question that each sub-type answers are additions by the present author.

CTI has the ability to inform strategic, operational, and tactical-level domains, but only if all areas of an organisation recognise and adapt the CTI output to the level at which each stakeholder group operates. The impact of CTI output also extends to areas external to the organisation, as intelligence is shared with other organisations in the same or similar industry. This multi-level perspective is central to the stakeholder-activity process model developed in Section 4.3, where the framework’s horizontal dimension identifies distinct stakeholder groups whose intelligence activities correspond, albeit not exclusively, to these operational levels. The fluid boundaries between levels, as Harvey (2021) argues, further reinforces the necessity of a framework that accounts for cross-stakeholder interaction rather than rigid hierarchical separation.

### 4.2.5 Summary and Transition

The Intelligence Cycle, as described in this section, provides the theoretical spine from which the stakeholder-activity process model is constructed. Its four phases, Direction, Collection, Processing, and Dissemination, form the vertical dimension of the framework, structuring the activities that organisations undertake in operationalising CTI. The quality characteristics and operational levels described herein provide additional analytical lenses through which CTI practice can be examined.

The intelligence cycle has been adapted to reflect various CTI conceptualisations, as summarised in Table 4.4.

**Table 4.4 - Intelligence Cycle ‘naming adaptations’**

| Adaptations | Sources |
| --- | --- |
| CTI Process | (Lee, 2020; Sauerwein et al., 2021) |
| CTI Lifecycle | (Bauer et al., 2020; Chantzios et al., 2019) |
| CTI Framework | (Abu et al., 2018) |
| Threat Intelligence Cycle | (CBEST, 2016; Chismon & Ruks, 2015; Samtani et al., 2020; UK Government. Digital Data and Technology, 2019) |

Additionally, Ettinger et al. (2019) use the CTI process to build their analytic framework for benchmarking processes across participating organisations. Section 4.3 describes how these theoretical foundations were operationalised through expert consultation to develop the conceptual framework that guided the empirical phases of this research.

## 4.3 Framework Development Through Expert Consultation

Having established the Intelligence Cycle as the kernel theory for this research (§4.2), this section describes how the stakeholder-activity process model was developed and iteratively refined through Phase 1 expert consultation. As detailed in Chapter 3 (§3.4), Phase 1 employed two sequential consultation groups, a Pilot Group (n=3) and a Test Group (n=3), comprising experienced CTI practitioners and cybersecurity professionals from the Australian financial services sector. The methodological procedures governing participant selection, interview protocols, and data collection are described in Chapter 3; the present section focuses on the substantive findings that shaped the framework’s evolution from its initial conceptualisation to the final model that served as the analytical lens for Phase 2 case study investigation. The framework’s development followed a deliberate iterative trajectory. The evolution of the framework through these consultations is depicted in Figure 4.8.

**Figure 4.8 - Framework evolution trajectory**

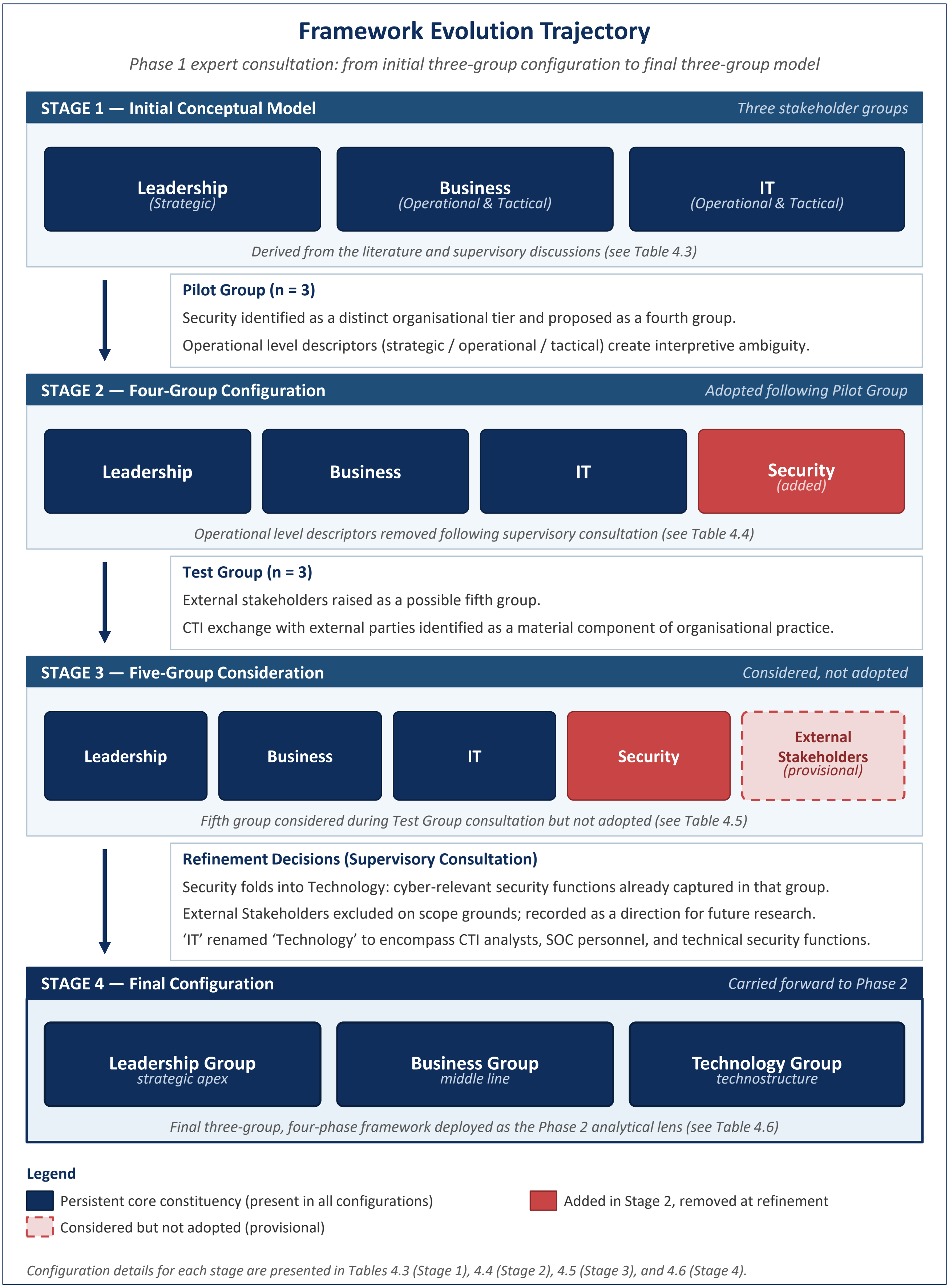

**Note.** From the initial three-group configuration through four and five-group refinements to the final three-group model, showing the Phase 1 consultation triggers and substantive observations for each transition.

### 4.3.1 Initial Conceptual Model

The initial conceptual model was constructed as a two-dimensional artefact drawing upon two theoretical foundations. The vertical dimension comprises the four phases of the Intelligence Cycle: Direction, Collection, Processing, and Dissemination, as established in military doctrine and described in Section 4.2. The horizontal dimension identifies organisational stakeholder groups engaged in CTI practice. The rationale for this two-dimensional structure derives from process theory literature. Shaw and Jarvenpaa (1997) argue that process models provide concrete practice insights rather than construct correlations, and are easier to visualise and implement than variance models because practitioners can change activities in the organisation rather than independent variables. Accordingly, the framework was designed to map who (stakeholders) does what (activities) at which stage (intelligence cycle phase) of the CTI process.

The initial conceptual model presented to the Pilot Group reflected a three-stakeholder matrix (Table 4.5). The three-stakeholder group matrix served as a starting point for discussions about who is responsible for, or engaged in, CTI operations and how they could be grouped or labelled. The groups chosen comprised: Leadership (Strategic), Business (Operational and Tactical), and IT (Operational and Tactical). Notably, each stakeholder group included a descriptor (strategic, operational, and tactical) related to the perceived and reported alignment of the activities for which the stakeholder group was responsible. Thus, Leadership would likely reflect a strategic perspective, whilst the Business and IT stakeholders would be more operationally and tactically focused.

**Table 4.5 - The Initial Three-Stakeholder Matrix**

| | **Stakeholders** | | |
| --- | --- | --- | --- |
| **Intelligence Cycle Phase** | **Leadership** *(Strategic)* | **Business** *(Operational & Tactical)* | **IT** *(Operational & Tactical)* |
| **Direction** | | | |
| **Collection** | | | |
| **Processing** | | | |
| **Dissemination** | | | |

This initial model was deliberately parsimonious, intended not as a definitive representation of organisational CTI practice but as a structured starting point from which expert practitioners could critique, challenge, and refine the framework’s composition. The three-group structure was informed by the literature’s consistent identification of leadership, business, and technology perspectives in organisational cybersecurity (see Chapter 2), and by Lowenthal’s (2020) conceptualisation of intelligence as process, product, and organisation, suggesting that different organisational actors engage with intelligence in fundamentally different ways.

### 4.3.2 Pilot Group Findings

The Pilot Group (n=3) provided the first critical examination of the conceptual model. Two principal findings emerged from these consultations: a recommendation to add a Security stakeholder group, and an identification of terminological ambiguity in the operational level descriptors.

#### 4.3.2.1 Addition of the Security Stakeholder

Commentary arising from the Pilot Group interviews suggested that a fourth group should be added, comprising ‘security’ (Table 4.6). The reasoning behind this inclusion was that all major financial organisations leverage security as a fundamental operating tier within their structure. Regardless of its tenet, be that physical, personnel, or technology security domains, these elements all carry a significant impact on the nature of an organisation’s operations. Participants argued that security functions, whilst often distributed across the enterprise, maintain distinct intelligence requirements and consumption patterns that warranted separate representation in the framework.

**Table 4.6 - The Four-Stakeholder Matrix (following Pilot Group recommendation)**

| | Stakeholders | | | |
|---|---|---|---|---|
| **Intelligence Cycle Phase** | **Leadership** | **Business** | **IT** | **Security** |
| **Direction** | | | | |
| **Collection** | | | | |
| **Processing** | | | | |
| **Dissemination** | | | | |

#### 4.3.2.2 Terminological Ambiguity

The Pilot Group discussions also highlighted confusion regarding the language and terminology associated with the stakeholder groups, particularly the descriptors ‘Strategic,’ ‘Operational,’ and ‘Tactical’ that had been appended to each group in the initial model. Participants noted that using strategic, operational, and tactical terms in the matrix could be easily confused due to varied interpretations of activities aligned with those tiers. This confusion was particularly evident because the tiered structure of the ‘theatre’ or ‘activity’ association varies between military and business models. In military doctrine, these terms carry specific doctrinal meaning (see §4.2.4), whereas in organisational practice they are applied with considerably less precision. The Pilot Group’s identification of this ambiguity directly supported Harvey’s (2021) observation that fixed levels present epistemological challenges when applied across different operational contexts.

#### 4.3.2.3 Supervisory Consultation

Revision of the Pilot Group transcriptions was discussed at length with the supervisory team. Several elements were discussed, and refinements were made to reflect the Pilot Group’s findings. Two decisions were taken: first, the transition to a four-stakeholder matrix incorporating the Security group, and second, the removal of all operational level labels (strategic, operational, tactical) from the stakeholder group headings. The rationale for removing the level descriptors was twofold: Firstly, the labels introduced unnecessary ambiguity, and secondly, limiting stakeholders to predetermined operational levels risked obscuring the cross-level engagement that practitioners described in their daily CTI activities.

As the Pilot Group comprised a small sample and no fundamental changes had been made to the framework’s core structure, it was determined that a further test should be conducted to ascertain the veracity of the assessed changes before proceeding to the second phase of case study investigation. Consequently, a Test Group was proposed to determine whether the model was fit for purpose.

### 4.3.3 Test Group Findings

The Test Group (n=3) was convened to examine the revised four-stakeholder matrix and to confirm the framework’s suitability as an analytical lens for Phase 2 case study investigation. The consultations yielded one significant finding regarding the framework’s scope.

#### 4.3.3.1 External Stakeholders Consideration

Further discussion among Test Group participants alluded to a possible fifth group of stakeholders, namely, external stakeholders, those outside the organisation. It was argued that organisational risk had significantly increased because of the access provided to third-party providers, ergo external stakeholders (Table 4.7).

The large number of external connections into a financial organisation would generate a significant amount of traffic management that required monitoring. Participants observed that CTI exchange with external parties, including industry sharing groups, government advisories, vendor intelligence providers, and sector-level coordination bodies, constitutes a material component of organisational CTI practice.

**Table 4.7 - The Five-Stakeholder Matrix (Test Group consideration)**

| | Stakeholders | | | | |
|---|---|---|---|---|---|
| **Intelligence Cycle Phase** | **Leadership** | **Business** | **IT** | **Security** | **External Stakeholders** |
| **Direction** | | | | | |
| **Collection** | | | | | |
| **Processing** | | | | | |
| **Dissemination** | | | | | |

#### 4.3.3.2 Exclusion of External Stakeholders as a separate column

The Test Group’s observation that external parties are material to CTI practice was accepted as valid. CTI is, by its nature, a connected practice: organisations exchange intelligence with industry sharing groups, consume vendor and government advisories, and participate in sector-level coordination. The question was not whether external parties matter, but whether they should be represented as a separate stakeholder column. They were excluded from that separate representation on two grounds. The first is scope: the category of ‘external stakeholder’ ranges from direct intelligence-sharing partners and Information Sharing and Analysis Centers (ISACs) to arms-length vendor relationships and government advisory bodies, each with distinct engagement mechanisms, and adjudicating which of these qualify for inclusion would introduce complexity disproportionate to the analytical gain available within doctoral scope. The second, and the more important for the integrity of the model, is that external engagement is already represented within the framework, not as a column of its own but as an activity performed by the internal groups that conduct it. The model captures external parties at precisely the points at which internal stakeholders engage them: in Collection, through ISAC participation, vendor-intelligence consumption, and open-source monitoring; in Dissemination, through external representation and regulatory reporting; and across the cycle, through the liaison and intelligence-sharing activities that appear within the cells of the Leadership, Business, and Technology groups. External stakeholders are therefore excluded as a separate column but retained within the model as objects of internal engagement. The separate-column question, namely whether inter-organisational CTI warrants a framework of its own, is recorded as a consideration for future research (see Chapter 7).

### 4.3.4 Framework Refinements and Final Configuration

The iterative consultations through the Pilot and Test Groups, combined with supervisory team deliberations, culminated in three consequential decisions regarding the framework’s final configuration.

#### 4.3.4.1 Removal of the Security stakeholder

The Security column, introduced for testing following the Pilot Group, was removed after the Test Group consultation. It is important to state precisely what this decision was and was not. It was not a reversion to the initial three-group model, as though the addition of Security had been an error subsequently corrected. Security was admitted as a genuine candidate stakeholder group, tested on its merits, and excluded for reasons that emerged only through that testing. Two findings drove the exclusion. First, much of what constitutes Security in a financial organisation sits outside the scope of CTI: the physical security of premises, fraud detection within risk and credit divisions, and personnel security, as each operates under distinct mandates and processes that do not substantively engage the CTI function. Second, the part of Security that does engage CTI, namely security operations and incident response, was already represented within the Technology group. Retaining Security as a separate column would therefore have divided a single coherent function across two columns while drawing into the framework a body of activity that lies beyond its analytical concern. The three-group model that resulted is not the model the research began with: it is a model arrived at by a different route, in which the CTI-relevant content of Security has been deliberately located within a Technology group widened for that purpose, and the non-CTI content of Security has been deliberately placed outside the frame.

#### 4.3.4.2 Confirmation of Three Stakeholder Groups

The removal of both Security and External Stakeholders returned the framework to a three-group structure, albeit a refined one. The stakeholder groups, now designated as the Leadership Group, the Business Group, and the Technology Group, were confirmed as providing comprehensive coverage of the organisational actors substantively engaged in CTI practice. The renaming of the ‘IT’ group to ‘Technology’ reflected practitioners’ preference for a broader descriptor that encompasses CTI analysts, security operations teams, and technical teams whose functions extend beyond traditional information technology. Each group was defined as follows:

- ***The Leadership Group*** comprises C-suite executives and senior security management responsible for strategic direction, resource allocation, and organisational risk governance. This group sets the overarching parameters within which CTI operates and consumes intelligence at the highest organisational level.
- ***The Business Group*** encompasses risk management, operations, and business unit security teams who consume intelligence to inform operational decision-making. This group translates strategic priorities into operational requirements and provides the organisational context that shapes intelligence relevance and utility.
- ***The Technology Group*** includes CTI analysts, security operations centre (SOC) personnel, cyber defence teams, and technical security staff who produce intelligence. This group conducts the majority of collection and processing activities and translates raw data and information into intelligence products for consumption by the other stakeholder groups.

#### 4.3.4.3 Removal of Operational Level Labels

As foreshadowed by the Pilot Group findings, all labels associating stakeholder groups with specific operational levels (strategic, operational, tactical) were permanently removed from the framework. This decision reflected three considerations. First, the labels introduced interpretive ambiguity, as practitioners in both military and organisational contexts apply these terms differently. Second, the empirical evidence from Phase 1 suggested that stakeholder engagement with CTI does not conform neatly to predetermined operational levels; leadership may engage with tactical intelligence during crisis events, whilst technology staff may contribute to strategic assessments. Third, removing the labels preserved the framework’s flexibility as an analytical tool, allowing the case study investigation to reveal the actual patterns of stakeholder engagement rather than constraining observations within a priori level assignments. Table 4.8 presents the resulting final configuration of the framework, in which the stakeholder groups carry no operational-level labels.

**Table 4.8 - The Stakeholder-Activity Process Model** (Final Configuration)

| | **Stakeholders** | | |
|---|---|---|---|
| **Intelligence Cycle Phase** | **Leadership Group** | **Business Group** | **Technology Group** |
| **Direction** | | | |
| **Collection** | | | |
| **Processing** | | | |
| **Dissemination** | | | |

The final three-group, four-phase framework thus comprises twelve cells, each representing the intersection of a specific stakeholder group with a specific intelligence cycle phase. This 3×4 matrix, the stakeholder-activity process model, serves as the organising structure through which CTI practice in organisations can be systematically examined. As Ainslie et al. (2023) describe, the model determines how the firm’s CTI capability is implemented through processes that vertically and horizontally integrate stakeholders across the broad enterprise. The model is intended to be used as a diagnostic tool to develop and evaluate CTI practices in large and well-resourced organisations.

### 4.3.5 Substantive Observations from Phase 1 Consultation

The structural decisions documented in Sections 4.3.1 to 4.3.4 record what changed in the framework and why. The Phase 1 consultations also produced a body of substantive observation that did not alter the framework’s structure but materially informed its interpretation and anticipated findings that the Phase 2 case studies subsequently confirmed. These observations are reported here in their framework-construction aspect; their treatment as validation evidence, assessed against the four validation criteria stated at Section 6.1.2, is presented in Chapter 6.

Four substantive observations warrant recording. First, the Phase 1 consultations produced observations that prefigured the inverted pattern of intelligence practice the case studies would later identify. They did so unevenly, and the record is stated here precisely because the provenance of the finding bears upon the evidential weight it may afterwards carry. Pilot Group participants offered two partial observations: that the Leadership and Business Groups have, in practice, little engagement with the Processing phase; and that the absence of an explicit feedback connection from Dissemination to Direction is a material structural omission. Neither amounts to a description of the pattern as a whole. It was a Test Group participant, consulted at the conclusion of Phase 1, who named the full configuration descriptively: Direction-setting that delegates without prescribing intelligence requirements; Collection and Processing concentrated within the Technology Group; and Dissemination flowing largely upward to consumers who receive but do not redirect (§6.3.3). The consequence for the research is that the framework was sensitised to a structurally significant phenomenon before it was deployed as an analytical lens. The consequence for the evidence is that neither group may afterwards serve as independent corroboration of a finding it helped to bring into view, and neither is counted as such in Chapter 7.

Second, the question of feedback as a constituent element of the cycle was raised during Phase 1. A participant queried the representation of Dissemination as the cycle’s terminus, arguing that the absence of an explicit feedback connection from Dissemination to Direction was a structural omission. The observation is analytically valid, and it is accommodated by the model, but not by the addition of a fifth phase. Feedback is not a discrete stage of the intelligence process; it is a property of the process’s iterative character. The cycle is cyclical precisely because the products and shortfalls of Dissemination inform the Direction of subsequent iterations, refining the requirements against which collection is next tasked, and because at every phase the review of what has been produced may alter what is required (Lowenthal, 2020). To render feedback as a fifth phase would be to mistake a pervasive property of the process for a stage within it. The model, therefore, represents feedback as the recursive linkage that closes the cycle and reopens it, rather than as an additional column or row; its analytical treatment is developed under the model’s information-flow component in Section 4.4, and its bearing on the validation criteria is taken up in Chapter 6.

Third, a participant raised the status of a step-zero threat model as a prerequisite to Direction. This was acknowledged as an analytically valid observation that lies upstream of the cycle’s formal commencement, and it is treated as context-setting rather than as a phase of the cycle itself. A related observation proposing an explicit actionability step following Dissemination is partially accommodated by the model’s treatment of Dissemination as encompassing the contextualisation of intelligence to consumer requirements.

Fourth, the Test Group consultations produced finer-grained descriptive content regarding the tools and activities associated with each phase of the cycle. Whilst not material to structural validation in itself, this content confirmed that the cycle phases as defined correspond to recognisable tooling and activity sets in practice, and it informs the cell-level descriptive expectations presented in Section 4.4.

In aggregate, the substantive observations from Phase 1 did not reconstruct the framework but enriched its interpretive basis and provided an early, independent intimation of the empirical patterns that Chapters 5 and 6 develop in full.

Section 4.4 now presents the complete stakeholder-activity process model in detail, describing the theoretical expectations for each cell of the framework and establishing the analytical lens through which Phase 2 case study findings (Chapter 5) are organised and interpreted.

The structural evolution of the framework through Phase 1 is summarised in Table 4.9. The table consolidates the consultation findings reported above into an explicit evidentiary trail, recording for each issue the input received, the decision taken, its rationale, and its consequence for the model. It is intended to make the line from practitioner observation to framework decision directly inspectable.

**Table 4.9 - Framework Decision Record (from consultation finding to structural decision)**

| Issue raised | Expert input | Decision taken | Rationale | Consequence for the model |
| --- | --- | --- | --- | --- |
| Operational-level labels | Pilot Group found the strategic/operational/tactical descriptors ambiguous, conflating the level of decision-making with the nature of the activity. | Remove all level descriptors from the stakeholder headings. | The labels introduced ambiguity, and fixing groups to predetermined levels obscured the cross-level engagement practitioners described. | Headings reduced to stakeholder names; cross-level activity is now expressed within cells rather than constrained by column labels. |
| Security as an operating tier | Pilot Group recommended a fourth group for Security, on the grounds that security is a fundamental operating tier in financial organisations. | Add Security as an interim fourth group. | Security carries distinct intelligence requirements and consumption patterns that appeared, at first consideration, to warrant separate representation. | An interim four-stakeholder configuration was carried into the Test Group for examination. |
| Scope of the Security group | Test Group held that much of Security is siloed and falls outside CTI, while the CTI-relevant part is already performed within the Technology group. | Remove Security as a separate column. | Physical, fraud, and personnel security do not substantively engage CTI; security operations and incident response, which do, are already captured under Technology. | Not a reversion to the initial model: the CTI-relevant content of Security is retained inside the renamed Technology group, and the redundancy of a separate column is removed. |
| External parties as a fifth group | Test Group identified third-party risk, ISAC exchange, vendor intelligence, and government advisories as material to CTI practice. | Exclude External Stakeholders as a separate column; retain their influence within internal cells. | The boundary of ‘which externals qualify’ is unmanageable within doctoral scope, and external engagement is already represented through the internal groups that conduct it. | External engagement is captured in-cell (for example ISAC participation, government liaison, vendor intelligence); the separate-column question is flagged for Chapter 7. |
| Feedback as a phase | A Test Group participant queried Dissemination as the cycle’s terminus and the absence of an explicit feedback link to Direction. | Do not add feedback as a fifth phase. | Feedback is a property of an iterative cycle, present at every phase; the Dissemination-to-Direction linkage refines future requirements rather than constituting a discrete stage (Lowenthal, 2020). | The cycle is represented as iterative with a recursive feedback linkage; feedback is treated analytically under the model’s information-flow component (§4.4). |
| Breadth of the ‘IT’ label | Practitioners preferred a descriptor broader than ‘IT’ to capture CTI analysts, security operations, and cyber-defence functions. | Rename the ‘IT’ group to ‘Technology’. | ‘Technology’ encompasses functions whose remit extends beyond traditional information-technology services, including the CTI-relevant security functions absorbed from the removed Security group. | The three-group model is completed as Leadership, Business, and Technology, with Technology defined to include CTI-relevant security. |

## 4.4 The Stakeholder-Activity Process Model

The stakeholder-activity process model is presented here in its expert-informed form, as refined through the Phase 1 consultation documented in Section 4.3 and assessed as fit for deployment in the Phase 2 case study investigation. The model is frequently depicted as a matrix, and its tabular representation in Table 4.10 is convenient for compact display. It is essential, however, that the artefact be understood not as a matrix but as a process model. A matrix is a static cross-tabulation of two sets of categories; a process model is an account of how an activity unfolds over time through the ordered actions and interactions of identifiable actors. The distinction is not cosmetic. The analytical claims this thesis advances, and the diagnostic work the model is built to perform, depend upon the model’s processual character rather than upon its tabular convenience. This section, therefore, presents the model by its constituent components, establishing from the literature why each exists and what analytical work it performs. One property of the model as presented here should be recorded, because it does not survive the research unchanged. The framework at this stage carries a single layer of activity: what each stakeholder group does within each phase of the cycle. The process-management dimension, comprising the informal, governance-mediated, and relational work that sustains the practice but appears in no policy document, is absent from the model as deployed in Phase 2 and emerges from the validation engagements reported at Chapter 6, Section 6.4.2. What follows is therefore an account of the framework as it entered the case study investigation, not of the model as it was finally settled.

The distinction between process and variance approaches is long established in information systems research. Variance models identify relationships among variables and seek the conditions that predict an outcome; process models trace the sequence of events that produce an outcome over time (Markus & Robey, 1988; Mohr, 1982). Shaw and Jarvenpaa (1997) locate models along three dimensions, namely concepts (events, mixed, or variables), relationships (sequential, temporal, or non-temporal), and predictability, and position the process form as sequential, event-based, and oriented toward explanation rather than prediction. The value of the process form, they argue, is practical as much as theoretical, for a process model identifies activities that practitioners can change rather than variables they can only correlate. Ralph (2019, p. 716) offers a definition that serves as a useful specification of what a process model must contain, holding that process theories model how something ‘happens, unfolds, develops, changes or emerges’, and capture ‘activities, actors, objects, phases, steps, subprocesses and diverse non-causal interconnections’. The stakeholder-activity process model is constructed to contain precisely these elements. The subsections that follow identify each in turn.

A note on sourcing is warranted. The synthesis of process-modelling scholarship relied upon in this section is set out in Alsubaie et al. (2025), of which the present author is a co-author; the positionality disclosure made in Section 4.1 and in Chapter 2 applies equally here. Consistent with that disclosure, the primary sources, namely Ralph, Van de Ven & Poole, Shaw & Jarvenpaa, Markus & Robey, Newman & Robey, and Niederman, are cited directly throughout, and Alsubaie et al. is drawn upon as a synthesising guide rather than as a standalone authority.

### 4.4.1 Sequence: the intelligence cycle as the model’s temporal spine

The vertical dimension of the model is its temporal spine. The four phases of the intelligence cycle, Direction, Collection, Processing, and Dissemination, are not an unordered set of categories but an ordered sequence through which data and information are transformed into intelligence and delivered to those who require it. Van de Ven and Poole (2005) distinguish four motors of organisational change, the teleological, the dialectical, the evolutionary, and the life cycle; the intelligence cycle is a life-cycle motor, in which change proceeds through a prescribed progression of phases, each functioning as a precondition of the next. The sequence is ordinal rather than strictly linear: the phases are iterative, may overlap, and are subject to the continuous review described in Section 4.2, such that emerging information can reshape requirements before a cycle completes. The ordering is not arbitrary, however, and it is this ordering, the ‘phases’ and ‘steps’ of Ralph’s specification, that gives the model its processual character and distinguishes it from a mere classification of activities.

The stakeholder-activity process model is a two-dimensional analytical framework designed to explain and evaluate the practice of CTI in organisational contexts. Its construction addresses the central insight of this research: that CTI operationalisation is simultaneously a process challenge, requiring the systematic execution of intelligence cycle phases, and a stakeholder challenge, requiring the coordination of diverse organisational actors with distinct roles, capabilities, and intelligence needs. A framework that addresses only one dimension cannot adequately capture the complexity of how organisations actually practice CTI.

The vertical dimension of the model comprises the four phases of the Intelligence Cycle, Direction, Collection, Processing, and Dissemination, as established in military doctrine and described in detail in Section 4.2. These phases represent the sequential (though iterative) process through which data and information are transformed into actionable intelligence. In the organisational context, each phase encompasses a range of activities that may differ significantly from their military antecedents, yet the fundamental logic of the process, from requirements setting through collection and analysis to the delivery of intelligence products, remains applicable.

The horizontal dimension identifies three organisational stakeholder groups, the Leadership Group, the Business Group, and the Technology Group, each of which engages with CTI in distinct ways. These groups were derived through the iterative Phase 1 consultation process described in Section 4.3, wherein the initial three-group configuration was tested, expanded, and ultimately confirmed through expert engagement and supervisory deliberation.

The intersection of these two dimensions creates a 3×4 matrix of twelve cells, each representing the activities that a given stakeholder group performs within a given intelligence cycle phase. The model is thus read both vertically, how does intelligence flow through the cycle phases, and horizontally, how do different stakeholder groups engage with the same intelligence activity? This dual reading capability makes the model a powerful diagnostic tool: it can reveal not only whether particular phases are being executed, but also whether the appropriate stakeholder groups are contributing to and benefiting from each phase.

**Figure 4.9 - Ainslie et al. (2023) Process Model**

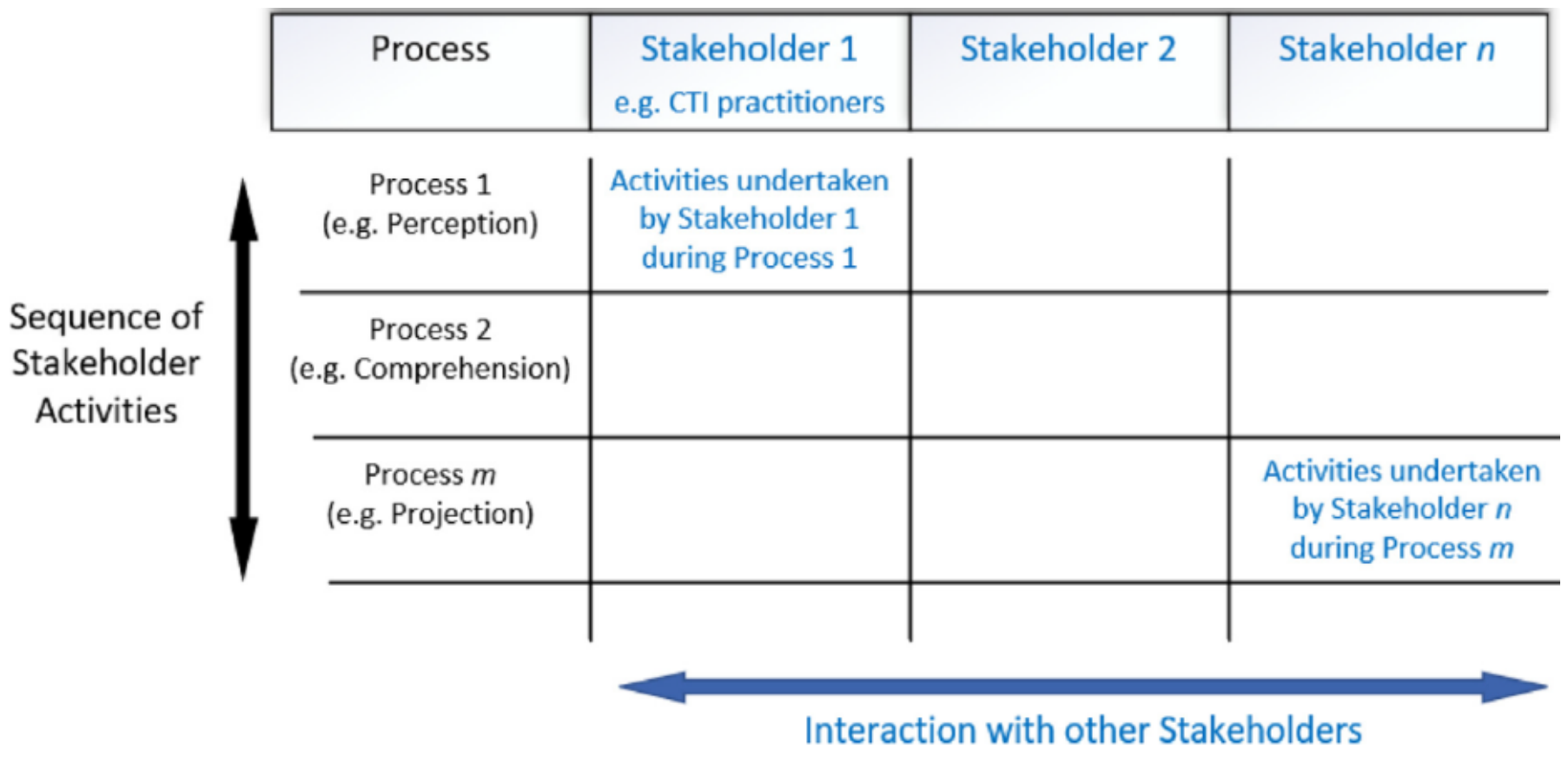

Before the model is presented, the epistemic status of Table 4.10 requires an explicit statement. Table 4.10 is a conceptual, a priori construction; it is not an empirical finding. The activities populating each of its twelve cells are illustrative and theoretically derived, drawn from the intelligence cycle literature and the Phase 1 expert consultation, and they are advanced as an analytical scaffold from which divergence is detected, not as a claim regarding what organisations are observed to do. The empirical question of which activities actually occur within each cell, and of where observed practice diverges from this a priori scaffold, is the work of the Phase 2 case study investigation reported in Chapter 5. The distinction is essential to the integrity of the research design: the conceptual model is held separate from, and prior to, its empirical population, and it is this separation that preserves the non-circularity of the three-phase approach.

Ainslie et al (2023) depict this general form of a stakeholder-activity process model (Figure 4.9), illustrating how the horizontal axis captures organisational stakeholder roles while the vertical axis captures the sequence of process phases. The remaining cells describe the precise activities undertaken by each stakeholder during each process phase, and the arrows between cells represent the process’s sequential flow and cross-stakeholder interactions. Table 4.10 presents the stakeholder-activity process model as configured for this research, with illustrative activity descriptions in each cell that reflect the types of activities the framework is designed to capture.

**Table 4.10 - The Stakeholder-Activity Process Model with Illustrative Activity Descriptions** (Conceptual A Priori Construction)

| | **Stakeholders** | | |
| --- | --- | --- | --- |
| **Intelligence Cycle Phase** | Leadership Group | Business Group | Technology Group |
| Direction | • Strategic priorities<br>• Risk appetite<br>• Resource allocation<br>• Organisational mission | • Business-specific threats<br>• Operational requirements<br>• Sector-relevant priorities<br>• Business context translation | • Technical requirements<br>• Collection planning<br>• Source identification<br>• Workflow design |
| Collection | • Industry peer networks<br>• Board-level briefings<br>• Executive intelligence sharing<br>• Government liaison | • Sector intelligence<br>• Business operations data<br>• Third-party information<br>• Open-source monitoring | • Technical feeds & platforms<br>• Threat hunting<br>• ISAC participation<br>• Dark web monitoring<br>• Internal telemetry |
| Processing | • Strategic interpretation<br>• Risk contextualisation<br>• Investment prioritisation | • Business contextualisation<br>• Risk translation<br>• Scenario development<br>• Impact assessment | • Technical analysis<br>• Correlation & enrichment<br>• Threat assessment<br>• Indicator production<br>• Report generation |
| Dissemination | • Board reporting<br>• Strategic communication<br>• Regulatory reporting<br>• External representation | • Risk advisories<br>• Business unit briefings<br>• Operational guidance<br>• Compliance reporting | • Technical bulletins<br>• IOC distribution<br>• Alert notifications<br>• Platform updates<br>• Feedback collection |

It is important to note that the activity descriptions presented in Table 4.10 are illustrative and theoretically derived rather than prescriptive or empirically observed. They represent the types of activity the framework is designed to capture, drawn from the intelligence cycle literature and the Phase 1 expert consultation. The empirical population of these cells, what organisations actually do within each cell, is the purpose of the Phase 2 case study investigation presented in Chapter 5, against which observed practice is compared as divergence from this a priori scaffold. The framework’s value lies not in prescribing what stakeholders should do, but in providing a structured analytical lens through which what they actually do, and where that diverges from the scaffold, can be systematically examined.

### 4.4.2 Stakeholder interaction: the actors and their differentiated engagement

The horizontal dimension identifies the actors. Ralph’s specification names ‘actors’ as a constituent of process theory, and it is the explicit representation of multiple, differentiated actors that distinguishes the stakeholder-activity model from the undifferentiated intelligence-cycle adaptations reviewed in Chapter 2. Those adaptations describe the intelligence process as though it were performed by a single, unified organisational actor; the stakeholder-activity model insists that it is performed by several, the Leadership, Business, and Technology groups defined below, whose engagement with each phase differs in kind and not merely in degree. A process model that foregrounds the interaction of multiple actors has clear precedent in information systems research: Newman and Robey’s (1992) social process model traces how distinct actors, analysts and users interact through a sequence of encounters and episodes to produce an outcome that neither determines alone. The stakeholder-activity model adopts the same commitment, representing CTI as the product of interaction among groups rather than as the output of a single function. Crucially, the model does not assume that the three groups engage each phase identically; on the contrary, it is constructed to reveal that they do not, and the character of their differential engagement is among its principal objects of analysis. One objection should be met at the point at which it arises. A two-dimensional array of organisational groups against process phases resembles, on its face, a responsibility assignment matrix of the RACI kind, and a reader may reasonably ask whether the model amounts to one. It does not, and the differences are of kind rather than of degree. A responsibility matrix is prospective and normative: it allocates accountability for tasks before they are performed, and its cells record decisions about who ought to do what. The cells of the stakeholder-activity model are retrospective and descriptive: they record what each group was observed to do, including where that is nothing, and the analytical interest lies precisely in the divergence between observed occupancy and doctrinal expectation. A responsibility matrix has, further, no temporal dimension; its columns are tasks in no particular order. The vertical axis of this model is a sequence in which each phase is a precondition of the next, which is what permits a deficiency in one phase to be traced into the next and is the property on which the cascade reported at Chapter 5 depends. A responsibility matrix could not represent that relation, and an organisation reading its own practice through one would not detect it.

The three stakeholder groups represent the principal organisational actors who engage with CTI, whether as producers, consumers, or both. The definitions below establish the composition, role, and characteristic engagement of each group. These definitions are intentionally broad enough to accommodate organisational variation, as not all organisations will configure these functions identically, but are specific enough to provide meaningful analytical boundaries.

The tripartite stakeholder structure, whilst refined and named through Phase 1 consultation, is not derived de novo from practitioner input alone; it adopts a parsimonious reduction of a long-established principle in organisational theory. Organisations have long been understood to differentiate structurally into distinct components with correspondingly distinct coordinating roles and information requirements. Mintzberg’s (1980) account of organisational structure distinguishes, among its parts, a strategic apex responsible for direction and governance, a middle line through which strategy is mediated into operations, and a technostructure of analytical specialists who design, standardise, and produce expert work rather than execute routine operating tasks. The Leadership, Business, and Technology groups adopted in this research instantiate a three-constituency reduction of this differentiation logic for the CTI domain: Leadership corresponds to the strategic apex, Business to the mediating middle line, and Technology, critically, to the technostructure, the analytically productive specialist tier within which CTI is generated rather than merely consumed. This grounding is invoked as a principle, not as a claim of structural isomorphism with Mintzberg’s full five-part configuration; the Phase 1 consultation refined and named the constituencies for the CTI context, but the underlying logic of differentiation by coordinating role is established theory. The empirical elaboration of these groups into the specific organisational roles observed in practice is developed in Chapter 6. Mintzberg supplies the precedent for the constituencies; the precedent for the architecture, that is, for crossing a dimension of actors with a dimension of process phases, is furnished by Crossan et al. (1999). Their 4I framework of organisational learning arrays three levels of actor, the individual, the group, and the organisation, against four processes, intuiting, interpreting, integrating, and institutionalising, and reads the resulting cells as the sites at which learning does or does not occur. The stakeholder-activity model makes the same architectural move in a different domain, and the correspondence is not merely formal: in both cases the analytical yield comes from cells that prove empty, and from flows that run in a direction the framework did not anticipate. The precedent matters for the standing of the present model, since it establishes that crossing actor with process is an established form of theorising in information systems and organisational scholarship rather than a convenience adopted for this study. Crossan and colleagues are engaged substantively at Chapter 7, Section 7.5, where their account of the feed-forward and feedback flows is used to explain what the populated model revealed.

#### 4.4.2.1 The Leadership Group

The Leadership Group comprises C-suite executives and senior security management responsible for strategic direction, risk governance, and resource allocation. In the financial services context, this group typically includes the CISO, Chief Risk Officer, Chief Information Officer, and members of the board or executive committee with security oversight responsibilities. The Leadership Group’s primary engagement with CTI is as a consumer of strategic intelligence that informs organisational decision-making regarding security investment, risk appetite, regulatory compliance, and strategic planning. This group sets the broad organisational mission and priorities that should, in principle, flow downward to shape intelligence requirements.

The Leadership Group’s engagement with the intelligence cycle is predominantly concentrated in the Direction and Dissemination phases, providing strategic guidance that shapes requirements, and receiving intelligence products that inform executive decision-making. Their direct involvement in Collection and Processing is typically limited, though their decisions regarding technology investment and organisational structure profoundly influence how those phases are executed by other groups.

#### 4.4.2.2 The Business Group

The Business Group comprises risk management, business operations, and business unit security teams who occupy an intermediary position between strategic leadership and technical operations. In financial institutions, this group typically includes senior risk managers, business continuity managers, strategy and research executives, compliance officers, and operational security managers. The Business Group functions both as a consumer of intelligence, requiring contextualised threat information to inform operational decisions, risk assessments, and regulatory reporting, and as a contributor to intelligence providing business context, sector-specific knowledge, and operational requirements that enrich the intelligence process.

The Business Group’s engagement spans all four intelligence cycle phases, though the nature of that engagement differs from both the Leadership and Technology Groups. In Direction, the Business Group translates strategic priorities into operational requirements; in Collection, it contributes sector-specific information and business context; in Processing, it contextualises technical intelligence for business application; and in Dissemination, it distributes operationally relevant intelligence to business units and contributes to regulatory reporting.

#### 4.4.2.3 The Technology Group

The Technology Group comprises CTI analysts, security operations centre (SOC) personnel, cyber defence teams, and technical security staff who constitute the primary producers of intelligence within the organisation. In financial institutions, this group typically includes dedicated CTI analysts, threat hunters, incident responders, security engineers, and technical managers responsible for intelligence operations. The Technology Group is the most deeply and continuously engaged with all four phases of the intelligence cycle, as it is responsible for the day-to-day execution of intelligence collection, analysis, and production activities.

The Technology Group’s engagement is characteristically intensive in Collection and Processing, operating technical collection infrastructure, managing threat intelligence platforms, conducting analytical work, and producing intelligence products. In Direction, the Technology Group frequently generates its own requirements based on technical expertise and available data, and in Dissemination, it delivers intelligence products across the organisation through various channels and formats tailored to different consumer groups.

### 4.4.3 Dependencies: the interconnections between phases and between groups

Ralph (2019) includes ‘diverse non-causal interconnections’ among the constituents of a process model, and the stakeholder-activity model represents two classes of such interconnections. The first is the dependency between phases: Processing presupposes Collection, which presupposes Direction, for an organisation cannot meaningfully analyse intelligence it has not collected against requirements it has not set. The second is the dependency between stakeholder groups: the Business group’s contextualisation of intelligence presupposes the Technology group’s production of it, and the Leadership group’s strategic interpretation presupposes the analytical work performed beneath it. These dependencies are not causal in the variance sense of one variable exerting a measurable effect upon another; they are the structural interconnections through which the process coheres. Their representation allows the model to show not merely what each group does, but what each group’s activity depends upon, and therefore where the failure of one group’s contribution will propagate through the work of the others.

### 4.4.4 Information flow: the movement of the intelligence object, and the place of feedback

Among the objects that Ralph’s specification names, the central object of this model is the intelligence product itself, the thing that is directed, collected, processed, and disseminated, and that is transformed as it moves through the model. The model is, in this respect, an account of flow: of how the intelligence object passes between phases and between groups. The directionality of that flow is an empirical question the model is designed to pose rather than to presume. Doctrine prescribes a descent of Direction from the senior level downward; whether organisations conform to that prescription, or invert it, is precisely what the model is built to expose.

It is within this component that the question of feedback, raised during Phase 1, is properly located. Feedback is not a discrete stage of the intelligence process but a property of its iterative character, present at every phase and not only at its close. The cycle is cyclical because the products and shortfalls of Dissemination inform the Direction of subsequent iterations, refining the requirements against which collection is next tasked (Lowenthal, 2020). To represent feedback as a fifth phase would be to mistake a pervasive property of the process for a stage within it. The model therefore renders feedback as a recursive linkage, a return path from Dissemination to Direction, and more generally as a continuous review across the phases, rather than as an additional row or column. Figure 4.10 represents this linkage as a closing-and-reopening of the cycle, distinguishing it visually from the four phases it connects.

**Figure 4.10 - Feedback as a Cross-Cycle Linkage in the Intelligence Cycle** (after Lowenthal, 2020)

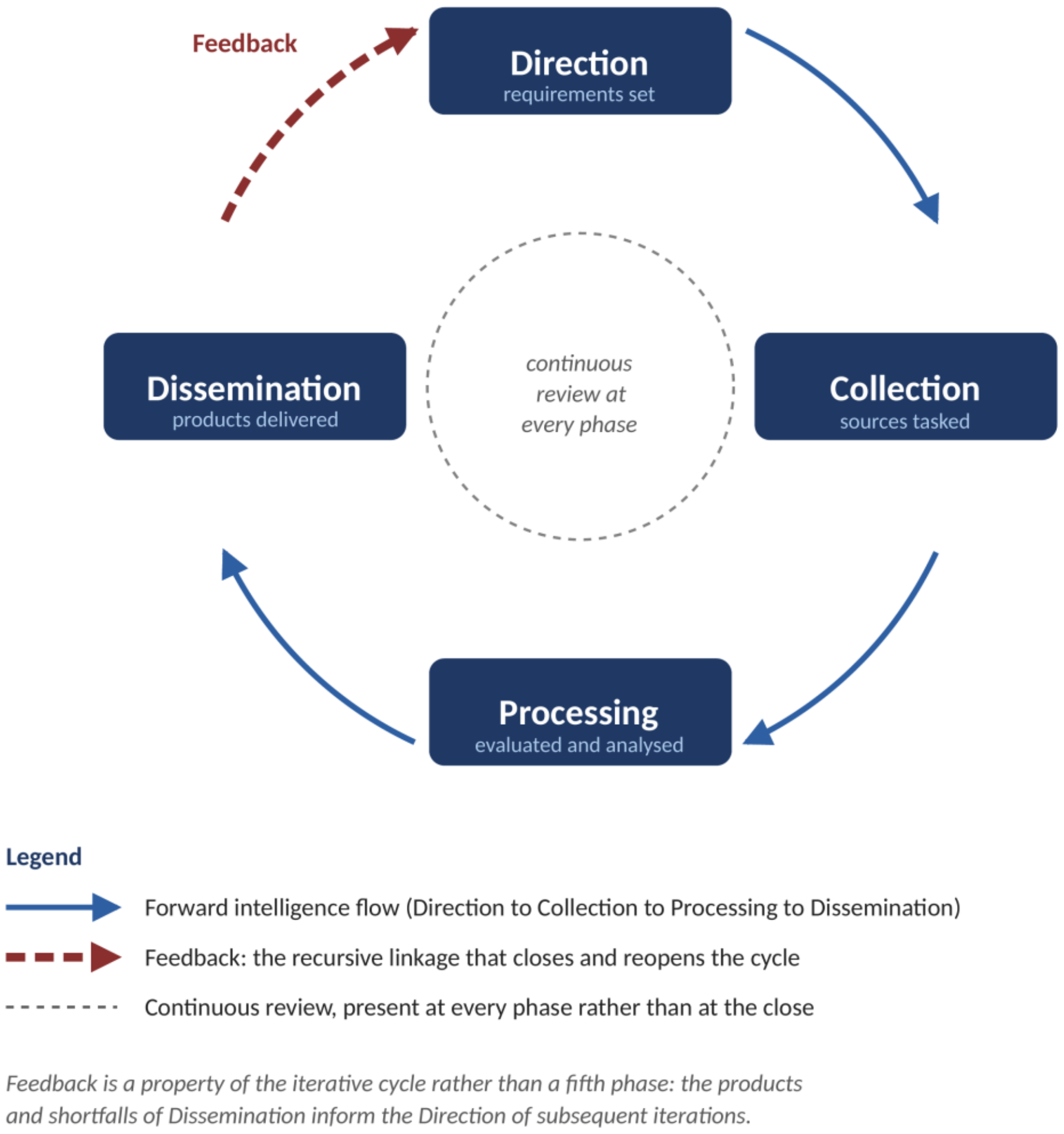

Section 4.2 described the Intelligence Cycle phases as established in military doctrine. In organisational CTI contexts, these phases retain their fundamental purpose but manifest differently owing to the distinct characteristics of corporate environments: flatter hierarchies, less formalised command structures, resource constraints, competing organisational priorities, and the simultaneous engagement of multiple stakeholder groups with different intelligence needs. This section describes how each phase is conceptualised within the stakeholder-activity process model.

#### 4.4.4.1 Direction in Organisational CTI

In military doctrine, Direction is a top-down process wherein commanders articulate intelligence requirements that are prioritised and tasked through a formal chain of command (see §4.2.2). In organisational contexts, Direction is more complex and less hierarchical. Intelligence requirements may originate from any stakeholder group: the Leadership Group may define broad strategic priorities; the Business Group may identify sector-specific threats or regulatory requirements; and the Technology Group may generate technical requirements based on observed threat activity or available data. The framework is designed to reveal how these multiple requirement streams are, or are not, coordinated, prioritised, and translated into actionable collection tasks. A critical diagnostic question the framework enables is whether intelligence requirements flow from organisational strategy (top-down) or from technical capability (bottom-up), and what consequences attend each orientation.

#### 4.4.4.2 Collection in Organisational CTI

Military Collection involves the systematic tasking of specialised collection assets against prioritised requirements, often managed through dedicated Collection management teams or departments specifically trained and tasked for coordinating and executing this activity. In organisational contexts, collection is typically more distributed and less formally coordinated. Each stakeholder group may collect information from different sources: the Leadership Group through industry peer networks and government liaison; the Business Group through sector intelligence, third-party relationships, and open-source monitoring; and the Technology Group through technical feeds, threat intelligence platforms, ISACs, and internal security telemetry. The framework enables analysis of how collection activities are distributed across stakeholder groups, whether collection is coordinated or siloed, and whether the information collected aligns with the requirements established during Direction.

#### 4.4.4.3 Processing in Organisational CTI

Processing represents the transformation of collected information into intelligence through analysis, evaluation, and interpretation. In military contexts, this is conducted by trained intelligence analysts using structured analytical techniques (see §4.2.2). In organisational contexts, Processing is often distributed across stakeholder groups with varying levels of analytical capability. The Technology Group typically conducts the most intensive processing activities (correlation, enrichment, threat assessment, and indicator production), but the Business Group also engages in processing by contextualising technical intelligence for business application, and the Leadership Group may interpret intelligence in light of strategic priorities. The framework is designed to capture these distributed processing activities and to reveal whether analytical effort is appropriately matched to organisational intelligence needs, or whether processing remains concentrated in technical functions without adequate business or strategic contextualisation.

#### 4.4.4.4 Dissemination in Organisational CTI

Military Dissemination involves the formal delivery of intelligence products through established channels to authorised consumers (see §4.2.2). In organisational contexts, Dissemination is both more varied and more consequential, as the value of intelligence is realised only when it reaches the stakeholders who can act upon it. Each stakeholder group has distinct dissemination needs: the Leadership Group requires strategic-level reporting suitable for board and executive consumption; the Business Group requires operationally contextualised intelligence that informs risk decisions and regulatory compliance; and the Technology Group requires technical bulletins, indicators of compromise, and alert notifications that enable immediate defensive action. The framework enables analysis of whether intelligence products are appropriately tailored to their intended consumers, whether feedback mechanisms exist to improve future intelligence production, and whether intelligence flows across stakeholder boundaries or remains confined within the group that produced it.

### 4.4.5 Coordination gaps and divergence: what the model is built to detect

The components described above equip the model to perform its central analytical function, which is diagnostic. Ralph (2015) draws a distinction of consequence here: a process model depicts one particular process, whereas a process theory explains a class of processes. The stakeholder-activity model is advanced as an instrument of the more general kind, not as a description of how one organisation operationalises CTI, but as a scaffold against which the practice of any comparable organisation may be read, and from which departure may be detected. Two kinds of departure are of particular interest. The first is the coordination gap: a phase executed by one stakeholder group without the engagement of another that the process requires, or an intelligence product that is produced but not disseminated to those who could act upon it. Because the model represents both the phases and the actors, and the dependencies between them, such gaps appear as structural features rather than as anecdotes. The second is divergence from the doctrinal sequence itself: the case reported in Chapter 5 in which Direction does not descend from Leadership but originates within the Technology group, inverting the flow that doctrine prescribes. It is the model’s capacity to render such divergence visible, against the ordered scaffold of the cycle, that constitutes its diagnostic value; and it is in the detection of these patterns that the model’s processual character does its work.

### 4.4.6 The model in process-theoretic terms

Taken together, these components position the stakeholder-activity model within the process tradition of information systems research. In the terms of Shaw and Jarvenpaa (1997) it is a hybrid form, crossing an event-sequence dimension, the cycle, with a stakeholder-structure dimension; in the terms of Van de Ven and Poole (1995) it is driven by a life-cycle motor; and in the terms of Nilsen (2015) it serves a function at once descriptive, in accounting for how CTI is operationalised, and prescriptive, in indicating where coordination ought to occur. Its orientation is, as Niederman (2021, p. 21) characterises process theory generally, ‘strongly linked to practice in focusing on what managers or other stakeholders do (or should do) to create intended results’. The strength of the claim that the model constitutes a process theory, as distinct from a process model in Ralph’s (2015) narrower sense, is one that this thesis advances with deliberate restraint. The theoretical warrant is established here, through the components set out above; its demonstration rests upon the empirical application of Chapter 5 and the validation of Chapter 6. The claim is therefore stated in bounded form, and is developed, not concluded, in Section 4.5.3. It is useful to state what would have to be shown for the stronger claim to be earned, since a restraint that names no condition is indistinguishable from an evasion. Ralph (2015) distinguishes a process model, which depicts one process, from a process theory, which explains a class of them. The stronger claim would therefore require, first, that the model be applied to organisations it was not built from and prove capable of describing their practice; second, that it detect divergence from the doctrinal expectation rather than merely accommodate whatever it finds, since a framework that can represent any state of affairs explains none of them; and third, that the divergences it detects prove to be systematically related rather than incidental. Chapters 5 and 6 supply evidence bearing on each, and Chapter 8, Section 8.2.4 states what the thesis takes itself to have established.

The stakeholder-activity process model thus provides a structured, two-dimensional lens through which to observe and analyse how organisations operationalise CTI. By mapping stakeholder activities against intelligence cycle phases, the framework enables systematic identification of strengths, gaps, disconnects, and coordination challenges across the enterprise. Section 4.5 positions this framework theoretically, establishing its relationship to the literature gaps identified in Chapter 2, its distinction from existing frameworks, and its contribution to process theory in the CTI domain. Section 4.6 then describes how the framework was prepared for deployment in Phase 2.

## 4.5 Theoretical Integration and Framework Positioning

### 4.5.1 Addressing Literature Gaps

The systematic literature review presented in Chapter 2 identified three characteristic limitations across CTI research. Technology-focused research provides *capability without context,* describing what tools and systems exist without examining how they are embedded in organisational practice. Governance-focused research offers *process without practice*, proposing frameworks and coordination mechanisms without empirical grounding in what organisations actually do. Socio-technical research delivers *practice without depth*, acknowledging that CTI is an organisational phenomenon involving multiple stakeholders and complex processes, yet rarely examining implementation with the operational specificity necessary to advance either theory or practice. That review coded a corpus of 413 records, of which 240 engage cyber threat intelligence as their substantive subject and constitute the population on which claims about the cyber threat intelligence literature properly rest. Across those 240 substantive records, none combines the three dimensions this research considers essential: a socio-technical perspective, deep operationalisation analysis (Level 3), and full integration of the intelligence cycle. The single record to achieve deep operationalisation, Kotsias et al. (2022), does so from a socio-technical perspective but with only partial engagement of the cycle; the gap this thesis addresses is therefore not the absence of any one dimension, but the absence of their combination.

The stakeholder-activity process model directly addresses each of these limitations. Its two-dimensional structure, integrating intelligence cycle phases with organisational stakeholder groups, embeds technical capability within organisational context, grounds process in empirical practice, and provides the analytical depth absent from existing research. The model does not merely describe what CTI technologies exist (the technology research limitation), nor does it prescribe what governance structures should be adopted (the governance research limitation). Rather, it provides a structured lens through which to observe, analyse, and explain how different organisational actors actually engage with CTI across the full intelligence cycle, the precise intersection that current literature fails to address.

Table 4.11 positions this research against the three dominant research perspectives identified in Chapter 2, illustrating how the stakeholder-activity process model integrates the dimensions that each perspective addresses in isolation.

**Table 4.11 - Framework Positioning Against CTI Research Perspectives**

| Dimension | Technology (n=113) | Governance (n=16) | Socio-technical (n=111) | This Research |
| --- | --- | --- | --- | --- |
| **Operationalisation Depth** | 85.8% at Level 0; two records at Level 2; none at Level 3. | 87.5% at Level 0; none above Level 1. | 94.6% at Level 0 or 1; one record at Level 3 (Kotsias et al., 2022). | Level 3: deep multi-stakeholder analysis across two case organisations. |
| **Intelligence Cycle Integration** | 15.0% any reference; 7.1% full, the thinnest engagement of the three streams. | No cycle reference across the 16 records. | 40.5% any reference; 24.3% full, the strongest of the three streams. | Full four-phase cycle as the model’s structural architecture. |
| **Stakeholder Perspective** | Single-function focus (technical operations). | Inter-organisational focus (sharing relationships, governance). | Organisational focus, but limited stakeholder differentiation at depth. | Three differentiated groups engaged across all four phases. |
| **Characteristic Limitation** | Capability without context | Process without practice | Practice without depth | Integrates socio-technical perspective, deep operationalisation, and full cycle. |

### 4.5.2 Distinction from Existing Frameworks

Several existing contributions in the CTI literature provide points of comparison that illuminate the stakeholder-activity process model’s distinctive positioning. The Intelligence Cycle itself, in its various adaptations, as reflected in Table 4.4, provides the process structure that this research adopts as its vertical dimension. However, these adaptations typically describe the cycle as a singular, undifferentiated process without examining how distinct organisational stakeholders engage differentially across its phases. They provide the ‘what’ of the intelligence process but not the ‘who’ or the ‘how’ in organisational practice.

Kotsias et al. (2022) represent the closest academic precedent, achieving Level 3 operationalisation depth through a single-case clinical study in a mature financial services organisation. Their analysis provides a rich examination of multiple stakeholder perspectives and implementation challenges, demonstrating the analytical value of deep organisational engagement. However, as identified in Chapter 2 (§2.6.5), their study provides only partial intelligence cycle reference, examining collection and dissemination activities with substantial depth while treating direction and processing with less comprehensive attention. The stakeholder-activity process model extends this contribution by explicitly structuring analysis around all four intelligence cycle phases, ensuring systematic examination of how each stakeholder group engages across the complete cycle, and by employing a comparative case design across two organisations rather than a single case.

Ettinger et al. (2019) employ the intelligence cycle as an analytical framework to benchmark cyber intelligence (albeit CTI) processes across participating organisations, demonstrating the cycle’s utility as a comparative lens. Their contribution validates the applicability of the intelligence cycle to organisational CTI assessment. However, their benchmarking approach does not differentiate stakeholder engagement within organisations, treating each organisation’s CTI capability as a unified entity rather than examining how different internal stakeholders contribute to and engage with different cycle phases. The stakeholder-activity process model addresses this by introducing the horizontal stakeholder dimension, enabling analysis not only of whether an organisation executes a given intelligence phase, but of which stakeholders execute it, how their activities differ, and where coordination succeeds or fails.

Ahmad et al. (2021) provide a process model for cyber situation awareness, using Endsley’s (1995) Situation Awareness theory to describe how CTI practice contributes to organisational understanding of the threat environment. Their model maps specific activities and interactions of stakeholders, including CTI practitioners, within the perception-comprehension-projection framework. This contribution demonstrates the value of process models for explaining CTI practice; however, its theoretical foundation, situation awareness rather than the intelligence cycle, structures the analysis around cognitive processes rather than the operational intelligence workflow. The stakeholder-activity process model complements this work by adopting the intelligence cycle as its process structure, thereby aligning the analytical framework with the operational process that CTI practitioners themselves employ and recognise.

Webb, Ahmad, Maynard, and Shanks (2014) offer a nearer precedent. Their situation-aware model for information security risk management maps a twelve-phase intelligence cycle onto Endsley’s (1995) model, using the United States national security intelligence enterprise as its exemplar, and assigns the cycle’s work to functional roles: a risk-management head who directs collection and analysis, the collectors and analysts who produce intelligence, and a decision-maker whose goals determine requirements and who is obliged to return feedback. The model is conceptual and prescriptive, however. Its consumer is the information security risk manager rather than the organisation’s executive and business leadership, and its authors leave the distribution of intelligence responsibilities across organisational levels to future work, while anticipating that decision-makers can be vague about their requirements. The stakeholder-activity process model takes up that question empirically, examining how Leadership, Business, and Technology stakeholders actually engage each phase, including where the requirements and feedback the prescriptive model assumes do not arise.

Ainslie et al. (2023), of which the present researcher is first author, provide the conceptual antecedent for the model form adopted in this research. That paper proposes, as a research agenda, that process models constructed with stakeholder roles on one axis and intelligence cycle phases on the other can serve as powerful instruments for studying and improving CTI practice, and calls for researchers to adopt process thinking and empirical engagement with organisational stakeholders as the basis for theory development. The paper advances this proposition conceptually; it does not construct, populate, or test the model. The present research answers that call directly: it takes the conceptual template proposed by Ainslie et al. and operationalises it through expert consultation (Phase 1), empirical case investigation (Phase 2), and practitioner validation (Phase 3). The distinction is material to the originality claim of this thesis. What Ainslie et al. proposed in principle, this research constructs, evidences, and validates in practice, as elaborated in the contribution boundary stated in Section 4.1 and developed in Section 4.5.3.

Where Table 4.11 positions the model against the research literature in aggregate, Table 4.12 positions it against the specific frameworks with which it is most directly comparable, recording for each what it contributes, what it does not do, and how the stakeholder-activity process model extends it.

**Table 4.12 - The Stakeholder-Activity Process Model Positioned Against Comparable Prior Frameworks**

| Prior framework | What it contributes | What it does not do | How the model extends it |
| --- | --- | --- | --- |
| **Intelligence-cycle adaptations** (CTI ‘Process’, ‘Lifecycle’, ‘Framework’: e.g. Lee, 2020; Sauerwein et al., 2021; Bauer et al., 2020; Chantzios et al., 2019; Abu et al., 2018; CBEST, 2016; Chismon & Ruks, 2015) | Provide the process spine, the phased structure of the intelligence process, adapted to the CTI domain. | Treat the cycle as a single, undifferentiated process; do not represent the distinct stakeholders who execute it. | Adds the horizontal stakeholder axis, so that each phase is examined as it is executed differentially by Leadership, Business, and Technology. |
| **Ettinger et al. (2019)** | Uses the intelligence cycle to benchmark CTI processes across organisations, demonstrating the cycle’s comparative utility. | Treats each organisation’s capability as a unified entity; does not differentiate stakeholder engagement within the organisation. | Differentiates which stakeholders execute each phase, how their activities differ, and where coordination succeeds or fails. |
| **Ahmad et al. (2021)** | A process model of cyber situation awareness, mapping the activities and interactions of stakeholders including CTI practitioners. | Grounded in Situation Awareness (perception, comprehension, projection) rather than the intelligence cycle. | Adopts the intelligence cycle as the process spine that practitioners themselves employ; complements the situation-awareness account. |
| **Webb et al. (2014)** | Maps a twelve-phase intelligence cycle onto Endsley’s situation-awareness model for information security risk management, assigning direction, production, and consumption to functional roles. | Conceptual and prescriptive; its consumer is the security risk manager, and the distribution of intelligence responsibilities across organisational levels is left to future work. | Examines empirically how Leadership, Business, and Technology engage each phase, including where prescribed requirements and feedback do not arise. |
| **Kotsias et al. (2022)** | The sole record in the corpus to reach deep operationalisation: a rich, socio-technical, multi-stakeholder case study. | A single case, with only partial cycle reference (Direction and Processing less fully treated). | Structures all four phases against three groups, and applies a comparative two-case design. |
| **Ainslie et al. (2023)** | Proposes the stakeholder-by-phase model form as a research agenda for studying CTI operationalisation. | A conceptual proposal only; does not construct, populate, or test the model. | Operationalises the proposed form: expert-informed (Phase 1), empirically populated (Phase 2), validated (Phase 3). |

### 4.5.3 Contribution to Process Theory

Section 4.4 has presented the model component by component, and in doing so has made the case for its standing within the process tradition rather than merely asserting it. The contribution to process theory may now be stated concisely. First, the model answers a ‘how’ question of the kind that process approaches are distinctively suited to address, namely how CTI is operationalised through the activities and interactions of organisational stakeholders over the course of the intelligence cycle, rather than a ‘what’ question concerning the variables associated with CTI effectiveness (Markus & Robey, 1988; Shaw & Jarvenpaa, 1997). Second, it is constructed from the constituents that the literature requires of a process model: sequence, actors, objects, dependencies, and the interconnections among them (Ralph, 2019), and it is driven by a recognisable life-cycle motor (Van de Ven & Poole, 1995). Third, it is built to be generative and diagnostic in Ralph’s (2015) sense, explaining a class of CTI processes against which particular organisational instances may be read and from which divergence, including the inversion of doctrinal Direction, may be detected. Fourth, its orientation is practical in the manner Niederman (2021) ascribes to process theory: it identifies what organisational actors do, and where they might do otherwise, rather than correlating antecedents with outcomes. A fifth point is of a different order, and it concerns the instrument rather than its standing within the tradition. The intelligence cycle specifies the phases through which intelligence is produced but does not specify who performs them: doctrine describes the activity and leaves the actor unnamed. Crossing the cycle with a stakeholder dimension accordingly does more than add a second axis of classification. It supplies a dimension the kernel theory does not carry, and it is that supply which allows the model to register questions the cycle alone cannot pose, among them whether direction is being given, by whom, and to whom. The methodological consequence is that findings concerning the location of activity, of the kind Chapters 5 and 7 report, are available to this instrument and are not available to the cycle taken by itself.

The contribution claimed here is, at the close of Chapter 4, a theoretically warranted claim awaiting empirical demonstration. The model is advanced as a generative, diagnostic process model of CTI operationalisation; whether that warrant rises to the standing of a process theory, in the fuller sense, is a question the thesis approaches with restraint and resolves through the case application of Chapter 5 and the systematic validation of Chapter 6. Section 4.6 describes how the expert-informed framework was prepared for deployment in Phase 2.

## 4.6 Preparation for Case Study Investigation

The preceding sections have established the stakeholder-activity process model as a theoretically grounded and expert-informed conceptual framework for analysing CTI operationalisation in organisational contexts. This section describes how the framework was translated from a conceptual instrument into a practical research tool for Phase 2, the case study investigation, and identifies the specific questions the framework was designed to address through empirical engagement with organisational practice.

### 4.6.1 Research Questions Refined for Case Study Deployment

The overarching research question: “How do organisations operationalise cyber threat intelligence” across the intelligence cycle, required refinement for case study deployment. The stakeholder-activity process model provides the analytical structure through which this question is examined, decomposing the broad inquiry into two dimensions. The first dimension asks: What activities do each of the three stakeholder groups, Leadership, Business, and Technology, perform within each intelligence cycle phase? This question populates the twelve cells of the framework with empirical content, revealing the specific practices, routines, and behaviours that constitute CTI operationalisation within each case organisation. The second dimension asks: How do stakeholder groups interact, coordinate, and exchange intelligence across cycle phases, and where do disconnects, tensions, or gaps emerge? This question examines the cross-stakeholder dynamics that the framework’s horizontal dimension is designed to capture, the flows of information, requirements, and intelligence products between groups, and the coordination challenges that attend multi-stakeholder intelligence practice.

Together, these questions direct the case study investigation toward producing empirically populated frameworks for each case organisation, completed matrices that describe what each stakeholder group actually does within each intelligence cycle phase, and toward identifying the patterns, disconnects, and coordination dynamics that shape CTI practice in organisational settings.

### 4.6.2 Framework Elements Requiring Empirical Investigation

The Phase 1 consultation process established the framework’s structure, its dimensions, stakeholder group definitions, and intelligence cycle phase conceptualisations, but deliberately left the content of each cell open for empirical investigation. Several specific elements required examination through case study engagement.

First, the ***activity content*** of each cell required empirical population. The illustrative activities presented in Section 4.4.1 were drawn from the literature and Phase 1 expert consultation but do not constitute empirical findings. The case studies needed to reveal what organisations actually do, the specific practices, routines, decision processes, and operational behaviours that constitute CTI within each stakeholder group at each cycle phase. This required deep engagement with organisational participants who could describe their lived experience of CTI practice.

Second, the ***intelligence flow patterns*** between stakeholder groups and across cycle phases required investigation. The framework assumes that intelligence activities are distributed across stakeholder groups and that intelligence products flow between them; however, the direction, mechanisms, and effectiveness of these flows are empirical questions. Do requirements flow from the Leadership Group downward through the Business Group to the Technology Group, as military doctrine would suggest? Or do intelligence products flow from the Technology Group upward, with requirements being generated bottom-up? These questions regarding the directionality and coordination of intelligence flows could only be answered through organisational investigation.

Third, the ***gaps and disconnects*** within the framework required identification. Which cells in the matrix are well-populated with organised activities, and which are sparse or empty? Where do stakeholder groups operate in isolation rather than coordination? Where does intelligence production fail to align with intelligence consumption? The diagnostic function of the framework depends on its capacity to reveal not only what organisations do but what they fail to do or do inadequately, patterns that emerge only through systematic empirical investigation.

Fourth, the ***organisational context*** shaping CTI practice required examination. The framework provides a structural lens, but the content within each cell is shaped by organisational factors that lie outside the framework itself: organisational size, maturity, culture, resourcing, regulatory environment, and the historical evolution of the CTI program. Understanding how these contextual factors influence what appears in each cell, and what fails to appear, is essential for developing transferable insights rather than merely describing idiosyncratic practice.

### 4.6.3 Case Study Protocol Informed by the Framework

The stakeholder-activity process model directly informed the design of the case study protocol described in Chapter 3 (§3.4). The framework’s two-dimensional structure shaped participant selection, ensuring that interviews were conducted with representatives from all three stakeholder groups (Leadership, Business, and Technology) within each case organisation. This design decision was essential: a study that interviewed only Technology Group participants would populate only one column of the matrix, providing a partial and potentially misleading account of CTI operationalisation.

The semi-structured interview guide was organised around the four intelligence cycle phases, with questions designed to elicit participants’ descriptions of their activities, interactions, and experiences within each phase. This approach enabled systematic coverage of the framework while allowing participants to describe their practice in their own terms, revealing activities and dynamics that the framework’s structure anticipates but does not predetermine. Participants were asked about their understanding of CTI’s purpose and value, specific activities they perform within the CTI program, interactions with other stakeholder groups, challenges and workarounds in daily practice, examples of intelligence processes used in decision-making, and their perspectives on CTI effectiveness and opportunities for improvement.

The coding framework employed during data analysis was similarly informed by the model’s structure. Open coding identified activities and practices described by participants; axial coding organised these activities according to stakeholder group and intelligence cycle phase; and selective coding identified cross-cutting themes, coordination patterns, and emergent dynamics. This approach ensured that the empirical findings could be systematically mapped back to the framework while remaining open to insights that transcend or challenge the framework’s structure.

## 4.7 Chapter Summary and Transition

This chapter has presented the development and theoretical positioning of the stakeholder-activity process model for analysing CTI operationalisation in organisational contexts. Section 4.1 introduced the chapter’s objectives and situated the framework development within the broader three-phase research design. Section 4.2 established the Intelligence Cycle as kernel theory, providing the detailed doctrinal foundations from which the framework’s vertical dimension is drawn. Section 4.3 documented the iterative framework development process through Phase 1 expert consultation, tracing the evolution from an initial three-stakeholder configuration through four-group and five-group alternatives to the final three-group model. Section 4.4 presented the stakeholder-activity process model in its final form, defining the three stakeholder groups and describing how each intelligence cycle phase manifests in organisational contexts. Section 4.5 positioned the framework theoretically, establishing its relationship to the literature gaps identified in Chapter 2 and its distinction from existing frameworks in the CTI domain.

The framework now enters its empirical phase. Chapter 5 presents the Phase 2 case study findings, reporting how two Australian financial services organisations operationalise CTI as revealed through systematic investigation guided by the stakeholder-activity process model. The populated frameworks that emerge from this investigation provide the empirical substance that transforms the conceptual model into a grounded description of organisational CTI practice.

# Chapter 5
# Case Study Findings

## 5.1 Introduction

This chapter presents the empirical findings of Phase 2 of the research: the in-depth case study investigation of cyber-threat intelligence (CTI) practice in two Australian financial services institutions. The chapter applies the stakeholder-activity process model developed in Chapter 4 through a three-stakeholder configuration (Leadership Group, Business Group, Technology Group) mapped against the four phases of the intelligence cycle (Direction, Collection, Processing, Dissemination) as the analytical framework through which each case is examined.

The two case organisations are reported under the pseudonyms FINORG-1 and FINORG-2. Both are Australian-headquartered, multinational financial institutions operating under the prudential supervision of the Australian Prudential Regulation Authority (APRA), and both maintain dedicated CTI capabilities of comparable maturity. Both organisations are recognised as industry leaders in information security, empowered by their financial strength, enabling investment in specialist areas such as CTI. The two cases are not presented as a replication. They are structurally dissimilar in the respects that bear upon the research question, FINORG-1 carrying a deep and stratified hierarchy beneath a flatter naming convention and FINORG-2 a traditional hierarchical form, and the value of the pairing lies in that dissimilarity: a pattern that survives instantiation in two differently constituted organisations is more securely established than one observed twice in the same conditions. The evidentiary weight of the two cases is also unequal, and the inequality is stated rather than smoothed. FINORG-2 carries a full stakeholder participant set and is the primary evidentiary case; FINORG-1, whose Leadership and Business representation is thinner, corroborates it (§8.4.2). The treatment of each case is principally within-case in orientation: the analysis concentrates upon the operationalisation of CTI within each organisation in turn, and admits only such limited descriptive comparison between the two cases as is necessary to situate a finding. Full cross-case synthesis, theoretical interpretation, and comparison with the broader literature are reserved for the discussion in Chapter 7. Consistent with this orientation, the term ‘inverted intelligence model’, which names the principal pattern observed in both cases, is employed in this chapter as a descriptive empirical label rather than as a theoretical construct; its theoretical significance is developed in Chapter 7.

The format applied to each case is uniform. Each case is introduced with an account of the organisational context and the participant profile, followed by a statement of the primary finding for that case. The narrative then proceeds phase-by-phase through the intelligence cycle. For each phase, a brief doctrinal description is provided, a summary finding is stated, and the activities of the three stakeholder groups are described and evidenced through verbatim quotation drawn from the participant interview transcripts. The doctrinal description provided in each phase serves as an analytical point of comparison rather than as a maturity standard against which practice is graded; divergence from doctrine is not, of itself, treated as a deficiency, but becomes analytically consequential where it produces identifiable consequences for requirements management, collection coordination, analytical traceability, dissemination, or feedback. Each case concludes with the populated stakeholder-activity process model, which consolidates the observed activities into a single matrix.

Five methodological notes warrant brief mention. First, the case ordering reflects the research chronology rather than any analytical priority; FINORG-1 was the initial case investigated, followed by FINORG-2. The FINORG-2 case has also been reported, in condensed form, in Ainslie, Ahmad, Thompson, and Maynard (2026). The account presented in Section 5.3 and that publication draw independently on the same FINORG-2 fieldwork, rather than either being adapted from the other; the thesis account is developed for the broader research frame and includes material that lies beyond the scope of the journal article. Second, role descriptions across the two cases differ in nomenclature because the participating organisations adopted different structural conventions; FINORG-1 employs a flatter, agile-influenced naming scheme superimposed on a deep, complex management hierarchy, while FINORG-2 employs a more traditional hierarchical naming scheme. The descriptive role titles used in this chapter retain those organisational distinctions while preserving anonymity. Third, all verbatim quotations in this chapter are drawn from anonymised participant interview transcripts, with any direct organisational identifier replaced by the case pseudonym in square brackets where necessary. Fourth, the stakeholder quote registers reproduced in Appendices 3 and 4 are indexed, illustrative subsets of the respective interview corpora, curated to evidence the principal activities reported in each case rather than constituting the complete transcribed record. Their purpose is to render the analysis traceable to representative source material; where an activity reflects program structure, established capability, or contextual matter set out in the organisational profile, it rests upon the broader interview data rather than upon an individually indexed quotation. Fifth, the allocation of quotations to phases, in the narrative and in the registers at Appendices 3 and 4 alike, reflects the primary analytical reading of each passage rather than an exclusive one. The phases of the intelligence cycle are analytically distinct but not empirically discrete, and the work of one is frequently conducted within the conduct of another; a passage evidencing an activity may therefore be polysemous, sustaining a reading under more than one phase according to the context brought to bear upon it. The FINORG-2 CISO’s account of translating intelligence into plain language for the board (Appendix 4, Q38) illustrates the difficulty: it is registered under Dissemination, the act described being the conveyance of a product to a consumer, yet it sustains a reading under Processing, the translation described being itself an exercise of analytical judgement upon material not settled as a completed assessment. Where such a reading is available, the distinction maintained is between the act and its content; the act of dissemination is observable and datable, and its attribution is not in doubt, whereas whether the content conveyed is a finished assessment or work still in train is frequently indeterminate. Selection and allocation alike were governed by criteria applied uniformly across both cases, and the indeterminacy that remains is reported as a property of the practice rather than as a defect of the coding, consistent with the account, established in Chapter 2, of the canonical cycle as an idealisation which omits much of the informal practice through which intelligence proceeds.

The chapter proceeds as follows. Section 5.2 presents the findings of FINORG-1. Section 5.3 presents the findings of FINORG-2. Section 5.4 summarises the principal findings of each case and signposts forward to Chapter 6 (Model Validation) and Chapter 7 (Discussion).

## 5.2 Case Study 1: FINORG-1

### 5.2.1 Organisational context and CTI program characteristics

FINORG-1 is an Australian-headquartered multinational financial services institution operating across multiple continents and product lines. The organisation is subject to the prudential supervision of the Australian Prudential Regulation Authority and is bound by the cybersecurity controls mandated under APRA Prudential Standard CPS 234 (Information Security) (2019). FINORG-1 maintains a dedicated CTI capability situated within its Technology Group, structurally subordinate to the CISO. The CTI function is established and resourced; it operates a commercial Threat Intelligence Platform (TIP), maintains subscriptions to multiple specialist intelligence vendors, employs security-cleared analysts for open-source and dark-web collection, and produces a tiered portfolio of intelligence products distributed across the organisation.

The CTI program at FINORG-1 has been operating for at least ten years and is recognised within the organisation as a mature, resourced capability. Its production of a regularly distributed weekly threat report, which is subscribed to by more than ten thousand employees, is illustrative of both its scale and its acceptance within organisational practice. The program has access to government intelligence-sharing channels including the Australian Cyber Security Centre (ACSC) and the Cyber Threat Intelligence Sharing platform (CTIS), and participates in peer-institution intelligence exchange both bilaterally and through industry forums.

FINORG-1 is a significant organisation in the Australian financial services, with a broad global presence, reflecting a deep and stratified institutional management hierarchy supporting the scale of its operating footprint. Notwithstanding this structural depth, FINORG-1 has adopted a flatter, agile-influenced naming and reporting convention, particularly for the cybersecurity and intelligence functions. The descriptive role titles used in this chapter (Cyber Defence Manager, Cybersecurity Operations Manager, SOC Manager, CTI Manager, CTI Team Lead, Cyber Security Executive) reflect functional positioning under that convention rather than the formal organisational titles. The juxtaposition of an agile-influenced naming convention with a deep traditional hierarchy is, in itself, analytically relevant to the findings reported below: the structural depth of the organisation amplifies the consequences of communication-pathway gaps that the analysis identifies in Direction, Collection, and Dissemination.

The organisation operates within a regulatory environment that imposes specific cybersecurity obligations and within an industry sector that has been the subject of sustained and sophisticated threat actor interest. These contextual factors are pertinent to the findings that follow, but are not in themselves objects of analysis in this chapter; they are noted here to situate the case.

### 5.2.2 Participant profile

Seven participants were interviewed at FINORG-1, distributed across the three stakeholder groups of the analytical framework (Table 5.1). All participants were senior practitioners with substantive responsibilities in cybersecurity, intelligence, or related functions. Interviews were conducted under the ethical protocols described in Chapter 3 and ranged in duration from 45 to 90 minutes. Each interview was audio-recorded and transcribed verbatim for subsequent analysis. The seven stakeholders generated a quote register of forty-one indexed quotations distributed across the four intelligence cycle phases, which serves as the principal evidentiary substrate for the findings reported in Sections 5.2.4–5.2.7.

**Table 5.1 - FINORG-1 Participant Profiles**

| Stakeholder Group | Role Description | Industry Experience (years) | CTI Experience (years) |
| --- | --- | --- | --- |
| Leadership Group | CISO | 7 | 20 |
| Business Group | Cyber Security Executive | 8 | 6 |
| Technology Group | Cyber Defence Manager | 12 | 3 |
| | Cybersecurity Operations Manager | 8 | 10 |
| | SOC Manager | 5 | 7 |
| | CTI Manager | 4 | 6 |
| | CTI Team Lead | 4 | 4 |

**Note**. Industry Experience reflects experience in the financial services sector, not in the IT or cybersecurity domains specifically. Where a participant has spent the majority of a career in computer science or cybersecurity outside the financial services sector before entering FINORG-1, this may produce ratios in which CTI experience is greater than financial-sector industry experience.

### 5.2.3 Primary finding

The primary finding from FINORG-1 is that CTI practice is structured around an inverted intelligence model. Direction does not flow from the senior decision-maker downward to the producing function; rather, intelligence requirements are generated within the Technology Group and pushed outward and upward to the Business and Leadership Groups. The Leadership Group consumes intelligence products without exercising a directive function over their generation; the Business Group issues only ad hoc, reactive requests and does not formally articulate intelligence requirements; and the Technology Group operates as a self-directing producer, drawing its requirements primarily from the professional judgment of its senior analytical leadership.

This pattern not only characterises the Direction phase but cascades through the cycle, and the cascade is causal rather than merely concurrent. Because requirements are not articulated by those who consume the intelligence, there is no statement of need against which collection can be planned; because collection is unplanned against requirements, there is no basis on which a source may be judged more or less pertinent, and evaluation of sources gives way to acceptance of whatever the sources supply; because nothing has been asked, nothing can be answered, and dissemination becomes distribution; and because distribution is not an answer to a question, no consumer is in a position to say whether the answer was useful, which is the condition under which feedback does not arise. Each phase, in short, inherits the deficiency of the phase before it. Collection is broadly sourced but largely unmanaged against formally stated requirements, and is, in significant measure, mediated by commercial vendors who have themselves performed much of the upstream collection work. Processing is competent and expert-dependent but lacks structured analytical methods, formal source evaluation, and institutional collation systems. Dissemination is the most mature phase, but it is decoupled from any formal feedback mechanism by which consumer assessment of intelligence utility could be returned to the producing function. The four sections that follow present this finding in detail, phase by phase, with the activities of each stakeholder group documented and evidenced from the participant interview data.

### 5.2.4 The Direction phase

**Phase Description.** The Direction phase represents the foundational step of the intelligence cycle. It establishes what information is needed, why it is needed, and how it is to be sourced; it sets priorities; and it issues the requirements that drive subsequent collection, processing, and dissemination activities. In doctrinal practice, Direction is centrally controlled, hierarchically governed, and originates from the senior decision-maker who consumes the resulting intelligence (Australian Army, 2018; UK Ministry of Defence, 2023).

**Summary Finding.** At FINORG-1, Direction does not originate from the Leadership or Business Groups in the form of formally articulated intelligence requirements. The Leadership Group provides only ambient mission context and occasional ad hoc queries. The Business Group issues informal, reactive requests but does not articulate structured requirements. Direction is, in practice, self-generated within the Technology Group, where the senior analytical leadership translates personal expertise and environmental knowledge into operational priorities for the CTI team.

#### 5.2.4.1 The Leadership Group

The Leadership Group’s involvement in Direction is limited to the provision of a broad organisational mission context and the issuance of occasional, reactive queries triggered by external events. The CISO is explicit on this point: *“I don’t go and say, ‘can you go and look at threat actor X and see if they’re doing Y and do we need to do Z to stop them?’ That’s not the way I work. I consume, the team does that sort of work, and then would share with me”* (Q1). This is a clear statement that the Leadership Group does not exercise the requirements-management function that doctrine ascribes to the senior decision-maker. The CISO is not a director of intelligence in the doctrinal sense; but is a consumer of it.

The CISO’s further observation is analytically significant: “*Threat intelligence probably is at the start of a lot of things rather than being driven by demand from other parts of the organisation*” (Q2). This describes a push model of intelligence generation, in which the producing function originates the topic and pace of intelligence work, and the broader organisation receives outputs that the producing function judges to be relevant. The Leadership Group’s role is therefore one of endorsement, advocacy, and consumption: the CISO endorses the intelligence-led posture at the board and executive committee level, advocates for continued investment in the function, and uses intelligence outputs to support strategic conversations both internally and externally, but does not direct the intelligence function in any structured sense.

#### 5.2.4.2 The Business Group

The Business Group at FINORG-1, represented in the participant set by the Cyber Security Executive, contributes to Direction primarily through awareness of the threat landscape and the communication of high-level security priorities to the Technology Group. The Cyber Security Executive characterises the Business Group’s posture as one of continuous environmental scanning: *“We certainly do focus in on those that are relevant to our sector and our industry. For us, it is really about continuously mapping and understanding the tactics and the techniques of those particular threat actors, not just the style and approach of how they look to execute on their attacks, but also in terms of the motivation”* (Q3).

This characterisation is significant for what it does not include. It does not describe the formulation of priority intelligence requirements, the identification of specific essential elements of information, or the issuance of formal collection tasking. The Business Group’s contribution is best characterised as the maintenance of a watching brief over the threat environment and the informal communication of organisational risk concerns. Where threat scenarios arise from specific business activities, such as new geographies, new product lines, and significant transactions, the Business Group will translate those concerns into ad hoc threat queries directed to the Technology Group; however, these queries are reactive rather than systematic.

#### 5.2.4.3 The Technology Group

In the absence of substantive Direction from either the Leadership or Business Groups, the Technology Group at FINORG-1 has assumed the requirements-generation function itself. The CTI Manager (the senior analytical leader within the Technology Group) explicitly describes the consequences of this arrangement: *“If you don’t have an intel lead that really understands where to direct the team, they’re all going to be running off in their own directions, thinking that they found the most important thing they’d be working on. So, vision from the top is very important”* (Q7). The remark articulates a paradox: the CTI Manager identifies the absence of vision from the top as a risk, while simultaneously occupying the role that compensates for that absence. Direction is provided, but it is provided by the producing function rather than by the consuming function.

The CTI Manager further observes the disjunction between the rhetoric of intelligence-led security and the absence of operational specificity: *“Our executives speak about intelligence-led everything all the time, but what does that actually mean? And sometimes too much of a focus is a bad thing because then people don’t actually understand where the lines are”* (Q8). This remark captures the substantive content of the Direction-phase finding in that organisational rhetoric describes an intelligence-led posture, but the operational mechanisms that would translate that posture into concrete intelligence requirements are not in place.

The CTI Team Lead provides corroborative evidence on the informal character of requirements management. Describing the way in which ad hoc requests are received and handled, she observes: *“It’s very informal. Sometimes there’s the big things that are more formalised. So when Optus happened, because there was just so much going on about it, they were like, ‘we need a formal write-up, an assessment.’ But not as often. It’s quite infrequent, it’s very casual”* (Q9). Formality emerges only in response to events of unusual prominence; routine requirements management is not instrumented.

The CTI Team Lead also identifies an aspirational area of Direction-phase development that has not yet been institutionalised: “*This is a piece of work that I’m building in the bank, how we’re touching on all the different areas, our chief risk officers. If we’re rolling out to a new location, if we’re rolling out a new piece of technology, how do we create that pathway into threat intel? So it’s not existing yet, but it’s in the works*” (Q10). This indicates an awareness within the Technology Group of the gap in formal direction-setting, and a personal effort to construct, retroactively, the structural mechanisms that doctrine prescribes prospectively.

Two further Technology Group participants, the Cybersecurity Operations Manager and the SOC Manager, describe their roles in Direction in operationally specific terms. The Cybersecurity Operations Manager identifies a two-trigger model of CTI tasking: self-initiated monitoring by the CTI team based on industry and global threat activity, and reactive tasking arising from SOC operations. He observes: *“There are probably two main triggers. The first one is so that [the] team should really be monitoring for activity that threat actors are doing within the industry, within the globe. The second trigger I would call out is one where the SOC might be seeing something. Those are the two main triggers, self-triggers and triggers from the SOC”* (Q5). This formulation makes explicit that the source of Direction at FINORG-1 is internal to the Technology Group rather than external to it. The SOC Manager, in a complementary fashion, describes a bilateral relationship with the CTI team: *“It’s a two-way street, really, in that scenario. We may be dealing with a particular investigation where we go, threat intelligence may be beneficial here to see if other organisations have dealt with something similar or not. Or threat intelligence may come to us because they’ve been monitoring some particular campaign”* (Q6). The SOC–CTI relationship is therefore a peer-to-peer requirements exchange between two operational teams within the Technology Group, rather than a hierarchical tasking arrangement initiated from above.

The Cyber Defence Manager’s contribution to Direction is functionally minimal. He describes himself as an endpoint of intelligence consumption rather than a contributor to its tasking: *“No direct interaction with this threat intelligence, but almost the output of that intelligence comes to me. I’d say probably for the last seven to eight years, I’ve been a bit of an endpoint of threat intelligence, but no direct input to it, if that makes sense”* (Q4). This is consistent with the Cyber Defence Manager’s broader functional positioning, which is oriented toward resilience, business continuity, and post-incident learning rather than active engagement with the intelligence cycle.

In summary, Direction at FINORG-1 is the product of the Technology Group’s own internal requirements-generation activity, augmented by reactive tasking from the SOC and informal cues from the Business and Leadership Groups. The structural mechanisms that doctrine ascribes to the Direction phase (priority intelligence requirements, collection management plans, centralised requirements coordination) are not evident.

### 5.2.5 The Collection phase

**Phase Description.** The Collection phase involves the active gathering of information to satisfy the intelligence requirements established in the Direction phase. Doctrinally, Collection is a synchronised exploitation of multiple sources and disciplines, controlled and coordinated centrally, planned methodically against stated requirements, and subject to source corroboration and multi-source fusion (Australian Army, 2018; UK Ministry of Defence, 2023).

**Summary Finding.** Collection at FINORG-1 is broadly sourced and multi-disciplinary, drawing on commercial vendor platforms, open-source intelligence, government feeds, peer-institution networks, and internal telemetry. The breadth of the Collection effort is consistent with doctrinal principles of multi-source coverage. However, collection is not managed against formally stated requirements (a consequence of the Direction-phase finding), is predominantly mediated by commercial vendors who themselves have done much of the upstream collection work, and is, in significant measure, driven by the capabilities of available platforms rather than by articulated organisational information needs.

#### 5.2.5.1 The Leadership Group

The Leadership Group conducts a parallel and informal collection activity that operates alongside, rather than as part of, the formal CTI program. The CISO describes this activity in terms of personal and institutional networks: *“We have lots of different sources of information, including what we see and know from operating our own network, as well as working with a range of different partners to get a good view of what’s happening”* (Q11). This describes a multi-channel collection posture wherein bilateral discussions with peer-institution CISOs and government and industry contacts combine with the ingestion of insights from the Technology Group’s own outputs. The CISO further notes the operationally significant point that this collection covers two distinct temporal horizons: *“We not only have the longer term, more strategic analysis of what’s happening, but also that we can see if something’s changing day to day or hour to hour”* (Q12).

The Leadership Group’s collection activity is therefore not absent, it is in fact substantial in its own right, but it is informal, relationally based, and conducted outside the CTI program. The intelligence gathered through this channel does not enter the formal collection management process and is not, in any systematic approach, integrated with the Technology Group’s collection effort.

#### 5.2.5.2 The Business Group

The Business Group similarly conducts collection activities that complement, rather than integrate with, the formal CTI program. The Cyber Security Executive describes a continuous monitoring posture that draws on industry peer forums, government publications, including ACSC outputs, and cross-functional collaboration with adjacent risk teams: *“Continuously mapping and monitoring is an important part of what we do. To then look at how that might influence or drive activity within our organisation, whether it’s around providing greater reporting up to different levels within our organisation”* (Q13). Collection by the Business Group is therefore both directly conducted (through subscription to publications and participation in forums) and indirectly assembled (through cross-functional discussions with geopolitical risk, physical security, and country risk teams).

This activity reflects the Business Group’s role as both a contributor to and a consumer of intelligence: it gathers contextual material relevant to organisational risk, and feeds aspects of that material into discussions with the Technology Group, but the volume and structure of its collection are determined by the Business Group’s own judgment rather than by formal collection tasking.

#### 5.2.5.3 The Technology Group

The Technology Group operates the formal collection apparatus of the CTI program. This apparatus is multi-channel and substantive in its capability. Three major commercial intelligence vendors (amongst others) are operated in parallel, each serving a differentiated purpose. The CTI Team Lead describes the deliberate selection: *“Our threat intel vendors are Flashpoint, Recorded Future, and Mandiant, and all three of them provide quite a different lens, which is why we have all three. It very much depends on what we’re doing to where we go for information”* (Q19). This reflects a degree of source diversification consistent with doctrinal principles: Mandiant provides curated analytical depth, Recorded Future provides near-real-time monitoring at scale, and Flashpoint provides access to forums and the dark web.

Active collection is also undertaken directly by FINORG-1’s analysts. The CTI Manager describes both human-driven OSINT collection and the automated mass-scraping capability provided by the platform stack: *“We’ve got security cleared analysts, we spend a lot of time combing through OSINT or open-source intelligence to look for things. We’ve got tools like Recorded Future that have mass scraping capability. So, we’re always looking for intelligence. And the trick is to find relevant intelligence that’s of high value to us”* (Q18). Internal telemetry collection is also a significant component of the Technology Group’s posture; the CTI Manager describes proactive analysis of internal data sources to identify and attribute campaign activity: *“Looking through Splunk, looking through email logs, looking through all the telemetry we have access to, are we able to attribute things that we can say, this is definitely an attempted compromise and we can actually attribute it to X and Y, at that point, package it together and share it”* (Q17).

Two characterisations of the collection posture emerge from the Technology Group’s senior practitioners that are analytically significant. The first is the CTI Team Lead’s quantification of the technological dependence of collection: *“We use it [technology] for most of our collection, pretty much 99% of it, aside from face-to-face intel exchange events”* (Q20). The second is the Cybersecurity Operations Manager’s frank assessment of the relationship between vendor subscriptions and the locus of the upstream collection effort: *“What we’re essentially doing by buying these tools, which really are subscriptions in many ways, is we’re paying for accessing the reporting that someone else has produced because they’ve gone and collected* *the data on our behalf”* (Q15). The Cybersecurity Operations Manager’s observation describes a collection model in which the substantive collection effort, the active acquisition of raw information, has been outsourced to specialist commercial vendors, with the organisation’s own role consisting predominantly of subscription, ingestion, and selection from vendor-curated feeds.

The Cyber Defence Manager’s contribution to Collection is similarly informal but distinct in character: he participates in peer-institution forums focused on resilience and business continuity, and in informal early-warning networks among peer banks. His description of his own intelligence inputs is illustrative of a passive consumption posture: *“Right now we get a weekly threat intelligence notification which shares information. The completeness of that would be unknown to me because it’s delivered to me rather than understanding where it’s come from”* (Q14). The unknown and untested provenance from the consumer’s perspective is a recurring theme in the FINORG-1 data, and is one that bears on the Processing-phase findings discussed below.

The SOC Manager describes a peer-bank early-warning collaboration that operates as a lateral collection channel: “*If someone sees something and they’ve given us the heads up or vice versa, we’re essentially using each other as early warning systems for certain campaigns occurring*” (Q16). This is collection through professional relationships rather than through formal institutional arrangements, and is conducted outside the visibility of the formal CTI program’s collection management.

In summary, Collection at FINORG-1 is broad and multi-channel, but it is also substantially commercially mediated, technologically driven, and unmanaged against formally stated requirements. The Technology Group operates the formal collection apparatus while the Leadership and Business Groups conduct parallel informal collection through personal and institutional networks. Three streams of collection therefore operate concurrently: formal Technology Group collection, informal Leadership Group collection, and informal Business Group collection, without integration or coordination. The two informal streams are the first appearance in the case data of what Chapter 7, Section 7.5 examines as the shadow culture: collection and interpretation that occur outside the documented process, that no policy records, and on which the organisation nonetheless relies.

### 5.2.6 The Processing phase

**Phase Description.** The Processing phase is the activity by which collected information is transformed into intelligence. Doctrinally, Processing comprises collation (the structured grouping of related information), evaluation (the assessment of source reliability and information credibility, formally conducted in military practice through the Admiralty Grading System), interpretation (the assessment of the significance of information against the existing body of knowledge), analysis (the application of structured analytical techniques and the synthesis of new intelligence with existing intelligence), and integration (the incremental building of an institutional intelligence picture) (Australian Army, 2018; UK Ministry of Defence, 2023).

**Summary Finding.** Processing at FINORG-1 is characterised by competent and expert-dependent human analysis, with notable strengths in threat actor mapping, TTP analysis, and the use of an attack simulation platform to test analytical hypotheses empirically. However, the phase exhibits three structural deficits relative to doctrine: it lacks formal source evaluation mechanisms equivalent to the Admiralty Grading System; it lacks institutional collation and audit systems that would build organisational memory across analytical tasks; and it concentrates analytical capability in individual expertise rather than encoding it in systematic processes.

#### 5.2.6.1 The Leadership Group

The Leadership Group’s engagement with Processing is best characterised as the secondary re-analysis of intelligence outputs in the context of organisational risk and investment decisions, rather than direct participation in primary intelligence analysis. The CISO describes a structured organisational mechanism: *“We have a very formalised risk management process where we take the different threats and scenarios that might occur and map them to what we currently have in terms of security services or controls and then* *what’s changing and what do we need to do”* (Q21). The Leadership Group’s processing activity is therefore the application of intelligence to risk management; intelligence outputs are mapped against organisational controls, gaps are identified, and investment or remediation decisions are derived from the resulting analysis.

This is a legitimate form of processing, but it is processing ***of*** intelligence rather than processing ***into*** intelligence. The synthesis of raw collected information into intelligence, the doctrinal heart of the Processing phase, is conducted within the Technology Group; the Leadership Group’s processing activity, by contrast, operates upon the finished output of that synthesis rather than contributing to it, and is in that sense secondary to the Processing phase as doctrine defines it.

#### 5.2.6.2 The Business Group

The Cyber Security Executive’s account of Business Group processing emphasises the distinction between possession of intelligence feeds and the organisational capability required to derive value from them: *“Just having a threat intelligence feed doesn’t really mean you’re receiving real threat intelligence. You need to have the capability to understand what it means to your organisation and to be able to actually then use it to inform decision making”* (Q22). This articulation, made by a Business Group participant, identifies the substantive nature of processing: it is the work by which information becomes intelligence, and by which intelligence becomes decision-relevant.

Within the Business Group, processing takes the form of contextualisation, which comprises the interpretation of intelligence outputs in light of organisational risk, regulatory obligations, and operational priorities. Threat-themed assessments are derived from intelligence products and translated into resilience, control uplift, and exercise design activities. The Cyber Security Executive’s description of this activity is consistent with doctrinal interpretation: it is the assessment of significance against an existing body of organisational knowledge.

#### 5.2.6.3 The Technology Group

The Technology Group is the locus of primary processing at FINORG-1, and its activities are multifaceted. Threat actor mapping, TTP analysis, IOC sweep interpretation, malware reverse engineering, behavioural analysis, and the empirical testing of TTP-based hypotheses through an attack simulation platform are all undertaken. The CTI Team Lead describes the team’s collaborative analytical posture: *“We are very collaborative and we bounce off one another all day, every day on what should we do with this, who should look into it, is it worth looking into all that sort of thing”* (Q28). This is consistent with the doctrinal preference for peer review and multi-analyst engagement on complex assessments.

However, two characterisations of the analytical work emerge from senior Technology Group practitioners that bear on the structural deficits identified at the head of this section. The first is the CTI Manager’s articulation of the role of expert judgment: *“That’s where the magic happens in my opinion. That’s where an analyst becomes a great analyst, when they understand that, that’s very difficult to put on paper”* (Q27). This is a fair description of the doctrinal recognition that interpretation is essentially a mental discipline. However, in the absence of structured analytical techniques, encoded methodological frameworks, and institutional capture of analytical reasoning, the consequence is that analytical capability is held in the individual rather than in the institution.

The second characterisation is the CTI Team Lead’s quantification of the locus of analytical work: *“The analysis component is probably like 80% in the analyst’s mind, I would say”* (Q29). This is consistent with the CTI Manager’s observation but also points to a structural concern: the absence of mechanisms by which analytical reasoning is captured, peer-reviewed, audited, and accumulated as institutional knowledge. The cognitive content of analysis is internal to the analyst, and the organisational record of analytical work is largely confined to the resulting intelligence products rather than to the reasoning that underlies them.

The Cybersecurity Operations Manager identifies the absence of formal model-based analytical frameworks as an organisational gap: *“Ideally, we’d get to a point where that model is developing over time so that you can then start to go, well, I think it could be these threat actors. And so therefore, I think we need to concentrate on looking for X-Y-Z or improving X-Y-Z”* (Q24). This is an aspirational observation; the implication is that formal analytical models such as the Diamond Model, the Cyber Kill Chain, the ATT&CK matrix, or comparable structured frameworks are not yet applied systematically. The CTI Manager’s distinction between activity-as-substitute-for-analysis and analysis-of-substantive-value reinforces the point: *“Easy things you can do that don’t actually offer much value [referring to indiscriminate IOC ingestion as a substitute for genuine analytical work]. And then there’s really hard things that you can attempt that could offer value if you get it right”* (Q26). Bulk IOC ingestion is identified as an example of the former; structured TTP analysis and behavioural attribution as examples of the latter.

The SOC Manager identifies a specific analytical gap of operational consequence: the absence of campaign-level synthesis. Where the Technology Group identifies indicators of compromise within incidents, the integration of those indicators into a coherent campaign picture is not performed systematically: *“If this particular phishing campaign all relates to... this is all part of a single campaign, that would give a much better view to the organisation around where is the control failing here, that it’s allowing it to get to this point”* (Q25). Doctrinally, this is the collation function, the structured grouping of related information from multiple incidents into a single intelligence picture, and the SOC Manager’s observation is, in effect, a characterisation of the absence of an institutional collation mechanism.

The Cyber Defence Manager’s engagement with Processing is, like his engagement with Direction, characterised by passive consumption: he describes the use of disseminated intelligence products to derive thematic resilience scenarios for business continuity and recovery planning purposes: *“It’s probably more thematic rather than threat actor specific. So, if I see a number of ransomwares happening within that or within the environment, is that thematic? That’s a real threat to organisations. Now, what are we doing to potentially make our organisation more aware and more fit for responding to those things?”* (Q23). This is a secondary form of processing analogous to that conducted by the Leadership Group: the reapplication of disseminated intelligence to a derived organisational purpose, rather than primary analytical work on collected information.

In summary, Processing at FINORG-1 is characterised by capable and expert-dependent human analysis but exhibits structural deficits in source evaluation, institutional collation, and the encoding of analytical methodology. Analytical capability is concentrated in the senior leadership of the CTI function and is not yet institutionalised in a manner that would make the function resilient to personnel change.

### 5.2.7 The Dissemination phase

**Phase Description.** The Dissemination phase is the conveyance of intelligence in appropriate form to those who need it for decision-making. Doctrinally, Dissemination is governed by the principles of timeliness, appropriateness (format and content matched to consumer need), urgency, distribution, and security; it is intended to be demand-driven, satisfying the requirements established in the Direction phase, and is closed by a feedback loop from consumer to producer that confirms requirements have been met and informs the refinement of subsequent cycles (Australian Army, 2018; UK Ministry of Defence, 2023).

**Summary Finding.** Dissemination at FINORG-1 is the most structurally developed phase of the intelligence cycle. The organisation produces a tiered portfolio of intelligence products differentiated by audience, urgency, and format; products are pushed proactively to subscribed consumers; and operational dissemination mechanisms (such as the daily SOC operations call) are embedded within the organisation’s standing routines. However, three departures from doctrine emerge: the absence of any formal feedback mechanism by which consumer assessment of intelligence utility is returned to the producer; an explicit gap in the actionability of products delivered to operational consumers; and the decoupling of dissemination from formal requirements, which means that products reflect producer judgment of consumer need rather than consumer-articulated requirements.

#### 5.2.7.1 The Leadership Group

The Leadership Group’s role in Dissemination is one of redistribution and strategic influence. The CISO describes the use of intelligence outputs as instruments in strategic conversations: *“I might read something and then use that when I’m talking to someone like you or when I’m talking to customers or when I’m talking to our board”* (Q30). Intelligence is therefore disseminated upward (to the board), outward (to peer institutions, customers, and regulators), and laterally (to executive committee colleagues), with the CISO functioning as a redistribution node.

The CISO further articulates the strategic value proposition of intelligence: *“It can actually be a force multiplier, it can be an efficiency driver, it can put you one step ahead of your competitors”* (Q31). A third observation captures the political and persuasive dimension of dissemination, a dimension that, while not explicitly addressed in military doctrine, is recognised in practice as essential to intelligence utility in organisational contexts: *“Everyone loves a good story... The papers that people probably read, most of ours are not budget papers, and the boring control stories, it’s the exciting stuff about what threat actors are doing, particularly if they’re not doing it to us. It’s a good story to tell”* (Q32). Intelligence is, at the Leadership Group level, an instrument of organisational influence as well as an input to decision-making.

#### 5.2.7.2 The Business Group

The Cyber Security Executive describes the Business Group’s posture in dissemination as substantively operational and characterised by two-way data flow: *“My team certainly far more operational... we are far more operational and certainly involved in sort of the two-way flow of data. The information we continue to receive and assess and map does drive a level of activity, whether it might be investment or prioritisation or uplift”* (Q33). Intelligence received from the Technology Group is redistributed within the Business Group’s domain of responsibility, comprising risk, control uplift, business continuity, and regulatory engagement, and is converted into operational and investment activity.

The Business Group also serves as a dissemination conduit to external parties, including government, law enforcement, and peer banking institutions. This external dissemination operates alongside, and in some respects in parallel to, the Technology Group’s external dissemination via ACSC and CTIS, with the Business Group’s external posture more strongly oriented toward regulatory and law enforcement engagement.

#### 5.2.7.3 The Technology Group

The Technology Group operates the formal dissemination apparatus of the CTI program, and its product portfolio is differentiated by audience and urgency. The CTI Manager describes the principal vehicle for broad organisational dissemination: *“We publish a weekly threat report that goes out to over 10,000 employees. These are employees that have actually subscribed themselves to this because they find it useful. And we cover things like what are the major cyber events in the news going on at the moment that they might be seeing, and then we explain the relevance of what, if any, this means to [FINORG-1]”* (Q38). The weekly threat report is the principal organisational vehicle for awareness-level intelligence dissemination, and its scale, with over ten thousand subscribers, is also indicative of its embedded nature in organisational routine.

The portfolio extends to quarterly board papers, executive committee briefings, ‘flash’ reports for time-sensitive events, technical advisories to the SOC and vulnerability governance functions, geopolitical and regional reports co-developed with adjacent risk teams, and external dissemination to ACSC, CTIS, and peer institutions. The CTI Manager articulates a governing editorial principle: *“We give clear, simple intelligence rather than convoluted here’s a whole bunch of data that you don’t really need. Too much context is always a bad thing”* (Q39). This is consistent with the doctrinal principle that intelligence must be intelligible and concise for the receiving audience.

The Cybersecurity Operations Manager describes the systemic role of the weekly threat report in organisational education: "*They produce a weekly threat report, which is a high-level report around what's going on in the world from a cyber threat perspective, and they disseminate that to thousands of people each week. It's a bit of an education in terms of this is really the magnitude of the risk that we're facing all the time*" (Q35). Dissemination at this scale fulfils an awareness function across the workforce, distinct from but complementary to the operational dissemination conducted via the SOC.

The SOC Manager describes the operational dissemination mechanism most directly relevant to incident response: "*The CTI team do participate in that [morning operations call]. So they provide, I guess, a summary of the last 24 hours of threat activity across major threat activity. In a morning meeting, they may talk about this particular financial institution was compromised through ransomware. Here are some IOCs that are good to be aware of*" (Q37). The morning operations call is therefore a routine vehicle by which CTI outputs are integrated into the SOC's standing operational tempo.

However, three significant gaps in the dissemination posture emerge from the data. The first is the absence of a formal feedback mechanism. No participant describes a structured process by which consumers confirm receipt, assess utility, communicate satisfaction or dissatisfaction with products, or articulate gaps that should inform the next cycle of collection and analysis. The Cyber Defence Manager, a senior consumer of intelligence products, captures the consumer-side experience of this absence: *"I get what they give me, which is cut, it's filtered, it then becomes maybe here's the top five stories that might interest you. But there could be 50 stories there that might also interest me. Having that more granular, more visibility of their outputs and the intelligence that they're gathering would be very useful for someone in my position"* (Q34). This is a clear articulation of consumer dissatisfaction with the curation logic of the producer, and yet there is no mechanism by which that dissatisfaction is formally communicated to the producer. The cycle is, in this respect, not a cycle, but rather, it is a linear production-and-distribution process, with the consumer's response to intelligence falling outside the system.

The second gap is in the actionability of operational products. The Cybersecurity Operations Manager identifies this gap directly: *"Where there's still a gap is that operational, actionable side of it"* (Q36). Operational consumers, particularly the SOC, receive intelligence products that may be information-rich but that do not always provide the specific guidance required to drive operational response. This is a recognised failure of the doctrinal 'Prepare' activity, namely, the matching of format and content to the recipient's actual decision requirements.

The third gap concerns the cadence of urgent dissemination. The CTI Team Lead's description of flash report timing reveals a less-than-systematic application of the urgency principle: *"Sometimes that can be like consecutive weeks and then other times we may not send one [flash report] for a whole quarter. It very much depends on what's happening"* (Q41). Variability in flash report frequency is, in itself, unsurprising; the cadence of urgent intelligence is naturally event-driven. However, the absence of a managed latency standard, a standing organisational expectation about the time within which significant events must be communicated to relevant consumers, leaves the timing of urgent dissemination as a matter of producer discretion rather than as a managed parameter.

The CTI Team Lead also notes that human-mediated dissemination supplements the document-based portfolio: "*As far as dissemination goes, there'd be like a 20% component that would be more from human interaction in meetings, sharing observations or whatever it will be"* (Q40). This indicates that approximately one-fifth of dissemination occurs through meetings, briefings, and informal channels rather than through formal products (a non-trivial proportion), which further compounds the difficulty of establishing institutional memory for what intelligence has been communicated, when it was communicated, and to whom it was communicated.

In summary, Dissemination at FINORG-1 is broad, structurally differentiated, and embedded in organisational routine, but it is decoupled from formal requirements management, lacks a feedback mechanism, exhibits an acknowledged actionability gap at the operational level, and operates without a managed latency standard for urgent communications.

### 5.2.8 The FINORG-1 Stakeholder-Activity Process Model

The activities documented across the four phases of the intelligence cycle, and across the three stakeholder groups, are consolidated in Tables 5.2–5.5, one for each phase. Together, the tables present the FINORG-1 stakeholder-activity process model: a synthesis of observed practice that maps what each stakeholder group actually does, by phase, in the operationalisation of CTI at FINORG-1. The activities are grounded in the evidence presented in Sections 5.2.4–5.2.7; the supporting quote indices refer to the FINORG-1 quote register reproduced in Appendix 3.

**Table 5.2 - FINORG-1 Stakeholder-Activity Process Model - Direction**

| | Stakeholder Group | | |
| --- | --- | --- | --- |
| Intelligence Cycle Phase | Leadership Group | Business Group | Technology Group |
| **Direction** | • Provides broad organisational mission context and strategic security objectives (Q1)<br>• Issues occasional ad hoc intelligence queries triggered by media reporting or peer-bank conversations (Q1)<br>• Endorses intelligence-led security posture at board and executive committee level (Q2)<br>• Advocates for CTI investment and raises the profile of intelligence as a strategic enabler (Q2)<br>• Evidence: “I don’t go and say, can you go and look at threat actor X… That’s not the way I work” (Q1) | • Generates informal, reactive intelligence requests based on operational security observations (Q3)<br>• Translates geopolitical or business-context awareness into ad hoc threat queries (Q3)<br>• Identifies potential threat scenarios arising from organisational activities (new geographies, business transactions) (Q3)<br>• Communicates high-level security priorities to technology operations without formal requirements articulation (Q3)<br>• Evidence: “Continuously mapping and understanding the tactics and techniques of those particular threat actors” (Q3) | • Self-generates intelligence requirements based on CTI Manager expertise and analyst experience (Q7, Q8)<br>• Derives collection priorities from available data, known threat actor activity, and environmental knowledge (Q5)<br>• Directs collection independently without formal top-down tasking (Q5, Q7)<br>• Establishes collection workflows and BAU playbooks without formal organisational requirements mandate (Q9, Q10)<br>• Receives and acts upon SOC-generated operational intelligence requirements during incidents (Q5, Q6)<br>• Identifies gaps in coverage and adjusts priorities dynamically in response to the evolving threat landscape (Q10)<br>• Evidence: “If you don’t have an intel lead that really understands where to direct the team, they’re all going to be running off in their own directions” (Q7) |

***Summary**.* Table 5.2 shows the inversion at its point of origin. The Leadership Group column records mission context, endorsement, and advocacy, but no articulated requirement; the Business Group column records informal, reactive requests rather than structured requirements; and only the Technology Group column contains the activities that doctrine assigns to Direction, namely the generation of requirements, the setting of collection priorities, and the adjustment of those priorities as the threat landscape changes. The table therefore records not an absence of Direction but its relocation from the consuming function to the producing function (§5.2.4). Because each subsequent phase inherits this condition (§5.2.3), Table 5.2 is the reference point against which Tables 5.3–5.5 should be read.

**Table 5.3 - FINORG-1 Stakeholder-Activity Process Model - Collection**

| | Stakeholder Group | | |
|---|---|---|---|
| Intelligence Cycle Phase | Leadership Group | Business Group | Technology Group |
| **Collection** | • Gathers intelligence informally through industry and government peer networks (Q11)<br>• Receives intelligence via bilateral discussions with peer-institution CISOs and government contacts (Q11)<br>• Sources context and early-warning information through personal professional networks (Q11, Q12)<br>• Evidence: “We have lots of different sources of information… operating our own network, as well as working with a range of different partners” (Q11) | • Collects intelligence through industry peer forums and cross-bank sharing arrangements (Q13)<br>• Accesses government feeds and publications (ACSC) directly (Q13)<br>• Gathers contextual intelligence through internal business channels and cross-functional discussions with geopolitical, physical security, and country risk teams (Q13)<br>• Participates in external intelligence sharing as both a collector and contributor (Q13)<br>• Evidence: “Continuously mapping and monitoring is an important part of what we do” (Q13) | • Operates paid commercial collection platforms: Mandiant, Recorded Future, Flashpoint (Q15, Q19)<br>• Conducts OSINT collection by security-cleared analysts across open and restricted sources (Q18)<br>• Ingests and automates IOC feeds via the threat intelligence platform and Splunk (Q18)<br>• Accesses government feeds (ACSC) and classified sharing communities including CTIS<br>• Monitors dark web for credentials, organisational data exposure, and campaign activity (Q19)<br>• Analyses internal telemetry (Splunk, email logs) to identify and attribute campaigns (Q17)<br>• Exchanges intelligence bilaterally with peer banking institutions and via CTIS (Q16)<br>• Participates in physical intelligence exchange events (Q20)<br>• Evidence: “We use it [technology] for most of our collection, pretty much 99% of it” (Q20) |

***Summary**.* Table 5.3 shows that Collection is the one phase in which all three stakeholder groups are substantively active, yet the activity in each column proceeds independently of the other two. The Leadership and Business Groups collect through peer networks, industry forums, and cross-functional discussion, outside the formal CTI program. The Technology Group operates the formal apparatus, which is broad in coverage but, by the CTI Team Lead’s estimate, it’s almost wholly technology-mediated and in a substantial measure is commercially sourced (§5.2.5). The table therefore records three concurrent streams of collection with no stated requirement against which they might be synchronised. The two informal streams are the first appearance in the case data of the shadow culture examined in Chapter 7 (§7.5).

**Table 5.4 - FINORG-1 Stakeholder-Activity Process Model - Processing**

| | Stakeholder Group | | |
| --- | --- | --- | --- |
| Intelligence Cycle Phase | Leadership Group | Business Group | Technology Group |
| **Processing** | • Re-analyses disseminated CTI products to extract strategic and investment-relevant implications (Q21)<br>• Maps intelligence outputs to organisational risk management frameworks and security strategy (Q21)<br>• Applies intelligence to board-level priority-setting and security investment decisions (Q21)<br>• Does not directly participate in the analytical production of intelligence (Q21)<br>• Evidence: “We have a very formalised risk management process where we take the different threats and scenarios… map them to what we currently have in terms of security services or controls” (Q21) | • Applies processed intelligence to operational risk and control uplift decisions (Q22)<br>• Interprets CTI products in the context of organisational security posture and regulatory obligations (Q22)<br>• Derives threat-informed exercise scenarios and resilience planning activities from intelligence products (Q22)<br>• Re-processes strategic intelligence in domain-specific contexts (business continuity, geopolitical risk) (Q22)<br>• Evidence: “Just having a threat intelligence feed doesn’t really mean you’re receiving real threat intelligence. You need the capability to understand what it means to your organisation” (Q22) | • Performs threat actor mapping and TTP analysis using the threat intelligence platform<br>• Conducts malware reverse engineering and behavioural analysis<br>• Evaluates source provenance and assesses feed quality for trustworthiness (informally, not via Admiralty Grading)<br>• Integrates new intelligence with existing threat actor profiles and prior analytical work (Q24)<br>• Generates proactive detection rules from processed TTP analysis<br>• Tests TTP-based hypotheses empirically against the live environment using the attack simulation platform<br>• Applies predominantly human-centred analysis: approximately 80% of analytical work occurs in the analyst mind (Q27, Q29)<br>• Conducts collaborative team-based analysis with informal peer review (Q28)<br>• Does not yet employ formal structured analytical techniques or model-based frameworks (e.g., Diamond Model) (Q24, Q26)<br>• Lacks organisational memory mechanisms; processed intelligence is not systematically archived for incremental refinement (Q25, Q29)<br>• Evidence: “That’s where the magic happens… that’s where an analyst becomes a great analyst” (Q27) |

***Summary.*** Table 5.4 distinguishes two kinds of processing. The Leadership and Business Groups process intelligence that has already been produced, mapping it to risk frameworks, control uplift, and resilience planning; this is processing of intelligence rather than processing into intelligence (§5.2.6.1). Primary processing is confined to the Technology Group, where the table records genuine analytical strength, including TTP analysis and the empirical testing of hypotheses through attack simulation, alongside three structural deficits: informal rather than formal source evaluation, the absence of structured analytical techniques, and the absence of institutional collation and memory. The CTI Team Lead’s estimate that approximately 80% of analysis takes place in the analyst’s mind (Q29) summarises the consequence: analytical capability resides in individuals rather than in the institution.

**Table 5.5 - FINORG-1 Stakeholder-Activity Process Model - Dissemination**

| | Stakeholder Group | | |
|---|---|---|---|
| Intelligence Cycle Phase | Leadership Group | Business Group | Technology Group |
| **Dissemination** | • Redistributes intelligence products to board, executive committee, regulators, and external audiences (Q30)<br>• Uses intelligence as a strategic influencing mechanism to drive security investment and organisational priority (Q31, Q32)<br>• Advocates for an intelligence-led posture at the most senior organisational level (Q31)<br>• Shares relevant intelligence externally with government and peer institutions where appropriate (Q30)<br>• Evidence: “I might read something and then use that when I’m talking to customers or when I’m talking to our board” (Q30) | • Redistributes CTI products to operational security teams and drives control uplift actions (Q33)<br>• Shares intelligence externally with government, law enforcement, and peer banking organisations (Q33)<br>• Disseminates threat-informed assessments to the business continuity community and non-technical business units (Q33)<br>• Raises threat-derived risks to business unit partners through risk and governance forums (Q33)<br>• Evidence: “We are far more operational and certainly involved in the two-way flow of data” (Q33) | • Weekly threat report distributed to 10,000+ subscribing employees in accessible, non-technical language (Q35, Q38)<br>• Quarterly board papers and executive committee threat papers tailored to senior decision-makers<br>• Flash reports for significant time-sensitive events (e.g., Log4J, major breaches) (Q41)<br>• Geopolitical and regional reports co-developed with risk teams<br>• Daily SOC operations call contributions: briefings on significant threat activity in the preceding 24 hours (Q37)<br>• SOC incident tickets (SIR) raised to escalate threat indicators and potential compromises<br>• Vulnerability Governance notifications to the patching and vulnerability management team<br>• Monthly Cyber Specialist briefings: threat landscape updates to the bank-wide security awareness network<br>• Quarterly second-line risk team briefings<br>• External dissemination to ACSC, CTIS, and peer banking organisations<br>• Weekly internal analyst workshops<br>• Evidence: “We give clear, simple intelligence rather than convoluted here’s a whole bunch of data… Too |

| | Stakeholder Group | | |
| --- | --- | --- | --- |
| Intelligence Cycle Phase | Leadership Group | Business Group | Technology Group |
| | | | much context is always a bad thing” (Q39) |

***Summary**.* Table 5.5 records the most developed phase at FINORG-1. The Technology Group column lists a portfolio differentiated by audience and urgency, from the weekly threat report with more than 10,000 subscribers to the daily SOC operations call, while the Leadership and Business Groups act as redistribution nodes to the board, regulators, peer institutions, and operational teams. What the table does not record is equally significant. No cell describes a mechanism by which consumers return an assessment of utility to the producer, and the portfolio is shaped by the producer’s judgment of consumer need rather than by stated requirements (§5.2.7). Dissemination therefore completes a linear process of production and distribution rather than closing a cycle.

---

**Author’s Note**. Activities reflect what stakeholders actually do at FINORG-1, as evidenced in interview transcripts. Doctrinal definitions (Australian Land Warfare Doctrine 2-0; UK Joint Doctrine Publication 2-00) provide the analytical lens that defines what constitutes an activity within each phase; the content of each cell, however, reflects observed rather than prescribed practice. Italicised supporting evidence is drawn from the FINORG-1 quote register; quote indices (Q-numbers) appear in roman type. Consistent with the methodological note at Section 5.1, the Appendix 3 register is an indexed, illustrative subset of the interview corpus; activity lines reflecting program structure, established capability, or the dissemination portfolio rest upon the contextual account at Section 5.2.1 and the broader interview data, and are accordingly not all tied to an individual quote index. The absence of a quote index against an activity line reflects data gathered during fieldwork whose supporting quotations were removed from the register to meet the length constraints of the thesis; the evidential basis for each such line is set out in Appendix 5. Feedback mechanisms are not represented as a separate row because, as documented in Section 5.2.7, formal feedback mechanisms are systematically absent at FINORG-1. Additionally, a Stakeholder Activity Evidence Allocation is in Appendix 5.

---

The model demonstrates the principal feature of FINORG-1’s CTI practice (the inverted intelligence model identified in §5.2.3) and provides the foundation for the cross-case analysis conducted in Chapter 7. Section 5.3, which follows, presents the corresponding findings of FINORG-2.

## 5.3 Case Study 2: FINORG-2

### 5.3.1 Organisational context and CTI program characteristics

FINORG-2 is an Australian-headquartered multinational financial services institution operating across multiple continents and product lines. As with FINORG-1, the organisation is subject to the prudential supervision of the Australian Prudential Regulation Authority and is bound by the cybersecurity controls mandated under APRA Prudential Standard CPS 234 (Information Security) (2019). FINORG-2 maintains a dedicated CTI capability that, at the time of data collection, had been operating for more than 10 years and was recognised within the organisation as a mature, well-resourced practitioner of the discipline. The CTI function is positioned within the Technology Group as a sub-function of cybersecurity operations, reporting upward through the security operations chain rather than directly to executive leadership.

FINORG-2 differs from FINORG-1 in terms of its significantly larger market approach and share of the Australian market. Both organisations have distinct structural hierarchies, with FINORG-2 being more domestically focused. This is reflected in the structural conventions through which its functional roles are organised, as FINORG-2 retains a more traditional hierarchical naming and reporting convention, with senior roles designated by formal seniority labels (Senior Strategy Executive, Senior Risk Manager, Senior CTI Manager) and clear vertical reporting lines through the cybersecurity and risk functions. Substantively, the underlying functional responsibilities of FINORG-2 personnel are not greatly dissimilar from those at FINORG-1; the difference is principally one of nomenclature and reporting structure, rather than of role content. The role descriptions used here (Senior Strategy Executive, Business Operations Executive, Strategy & Research Executive, Senior Risk Manager, and Senior CTI Manager, alongside CISO and Cyber Defence Manager titles common to both organisations) are consistent with the participant set of the published account of this case (Ainslie, Ahmad, Thompson, & Maynard, 2026).

The CTI program at FINORG-2 is well-resourced. The organisation operates a threat intelligence platform (TIP) supplied by a major commercial vendor, maintains subscriptions to multiple specialist intelligence services including Mandiant, BAE, and Flashpoint, conducts dark-web collection and OSINT analysis, and produces a high-volume tiered portfolio of intelligence products. The Technology Group disseminates between five and fifteen tactical reports per day in addition to weekly and quarterly strategic products. The program participates in industry intelligence exchange forums, including peer-bank sharing communities, and engages with government feeds. The program’s maturity, resourcing, and breadth of activity make FINORG-2 a substantively comparable case to FINORG-1.

It bears noting that the findings reported below reflect a substantial extension of the published case account. The journal version (Ainslie et al., 2026) condensed the case material to the requirements of a single article; the thesis version presented here is permitted greater latitude in the reporting of stakeholder activity, in the cross-referencing of activity to the conceptual framework developed in Chapter 4, and in the integration of the case findings with the broader research design. The substantive findings are consistent with the published version, but the analytical framing and the level of detail provided here exceed those of the journal article.

### 5.3.2 Participant profile

Seven participants were interviewed at FINORG-2, distributed across the three stakeholder groups of the analytical framework (Table 5.6). All participants were senior practitioners with substantive responsibilities in cybersecurity, intelligence, business risk, or related strategic functions. Interviews were conducted under the ethical protocols described in Chapter 3 and ranged in duration from 45 to 90 minutes. Each interview was audio-recorded and transcribed verbatim for subsequent analysis using the open, axial, and selective coding methods described in Chapter 3.

**Table 5.6 - FINORG-2 Participant Profiles**

| Stakeholder Group | Role Description | Industry Experience (years) | CTI Experience (years) |
| --- | --- | --- | --- |
| Leadership Group | CISO | 20 | 10 |
| Business Group | Senior Strategy Executive | 20 | 12 |
| | Business Operations Executive | 17 | 15 |
| | Strategy & Research Executive | 8 | 1 |
| | Senior Risk Manager | 20 | 3 |
| Technology Group | Cyber Defence Manager | 15 | 5 |
| | Senior CTI Manager | 20 | 12 |

**Author's Note**. Industry Experience reflects experience in the financial services sector. CTI Experience reflects total experience in the cyber threat intelligence discipline, irrespective of the sector in which that experience was acquired. The participant profile reproduced here corresponds to that of Ainslie et al. (2026), Table 2.

### 5.3.3 Primary finding

The primary finding from FINORG-2 is materially analogous to that from FINORG-1: CTI practice is structured around an inverted intelligence model in which intelligence requirements are generated within the Technology Group and pushed outward and upward, rather than originating from the Leadership and Business Groups and flowing downward to the producing function. The Leadership Group’s engagement with the formal CTI program is limited largely to consumption, supplemented by parallel informal collection through personal and institutional peer networks. The Business Group attempts to act as a translation layer between absent leadership direction and operational intelligence needs, but lacks both the structural mandate and the analytical apparatus to perform that role effectively. The Technology Group has, in consequence, become self-directing, generating its own requirements on the basis of analyst experience and technical capability and operating an industrialised production-and-distribution apparatus that produces intelligence at high volume but with limited evidence of strategic alignment.

While the principal contour of the finding is analogous to that observed at FINORG-1, the FINORG-2 case exhibits two distinguishing features. First, the consequences of the inverted model are amplified at FINORG-2 by the high volume of intelligence production: the Technology Group produces between five and fifteen tactical reports per day, alongside weekly and quarterly strategic products, and the resulting tempo creates an industrialised appearance that masks underlying questions about strategic relevance. Second, the Business Group at FINORG-2 has developed a more visible translation function than its counterpart at FINORG-1, with Business Information Security Advisors mediating between technical intelligence outputs and business unit consumers, a structural response to the absence of direct intelligence-to-business engagement that is described candidly by the Strategy & Research Executive. These distinguishing features are described in the phase-by-phase narrative that follows. The cascade described at Section 5.2.3 operates identically here, and with the same causal ordering: unarticulated requirements leave collection unplanned, unplanned collection leaves source evaluation without a criterion, and dissemination without a question to answer leaves no occasion for feedback. What differs is the volume at which the cascade runs, and volume is not a mitigating factor but an amplifying one.

### 5.3.4 The Direction phase

**Phase Description.** As stated in Section 5.2.4, the Direction phase establishes what information is needed, why it is needed, and how it is to be sourced; it sets priorities and issues the requirements that drive subsequent collection, processing, and dissemination. Doctrine prescribes centralised control, hierarchical governance, and origination from the senior decision-maker (Australian Army, 2018; UK Ministry of Defence, 2023).

**Summary Finding.** Direction at FINORG-2 emerges primarily from the Technology Group. The Leadership Group provides only general organisational mission guidance and reactive queries; the Business Group issues specific and ad hoc requests but is unable to articulate systematic intelligence requirements; and the Technology Group, in consequence, generates its own requirements based on analyst experience and technical capability.

#### 5.3.4.1 The Leadership Group

The Leadership Group’s participation in Direction at FINORG-2 is, with the exception of occasional queries triggered by media reporting, virtually non-existent. The CISO captures the typical pattern through which leadership engagement is initiated: *“Board members usually are on several boards at any one time; they’d seen it [threat information] discussed in other companies, and so, they were demanding to know, why weren’t we doing more here [to counter that threat to us]?”* (Q13). The pattern is reactive rather than directive: leadership engagement with intelligence is occasioned by externalities rather than by the systematic articulation of organisational intelligence requirements.

Executive leadership at FINORG-2 expects intelligence to materialise without sustained leadership input. The Business Operations Executive describes the organisational struggle with requirements elicitation since the program’s inception: *“When we went hard at setting up a structured CTI program about five years ago, we did start off by trying to go and elicit requirements, but we found that the organisation wasn’t very good at articulating what their intel requirements were. Some of that is culture shock”* (Q1). This is a candid acknowledgment that the organisation, even when actively attempting to construct a requirements-driven CTI program, was unable to extract articulated intelligence requirements from its own senior consumers.

The Senior Strategy Executive describes a quarterly engagement that approximates a strategic touchpoint: “*I’m responsible for the security strategy for the organisation. We run a threat intel-informed investment strategy. So, every quarter my team refreshes our strategy… with the Cyber-Threat Intelligence team and understanding their updated assessment of the current threat environment*” (Q2). While this engagement is described as strategic, the Cyber Defence Manager confirms that it does not translate into actionable, day-to-day intelligence requirements: “*We review with [the Senior Strategy Executive] what are those requirements from a business level perspective at the very top? So, they’re fairly infrequent. They often, they don’t change, to be honest with you. The tasking requirements in terms of then as it flows down to the collection requirements, there’s not a ticket generated for them. They have a mission to execute against, which is to collect information that is relevant to the strategy piece. And then they have on a day-to-day basis automated workflows to gather intelligence, bring that in”* (Q11). Strategic engagement at the quarterly level produces general mission guidance; it does not produce the specific, actionable, traceable intelligence requirements that doctrine prescribes.

#### 5.3.4.2 The Business Group

The Business Group at FINORG-2 attempts to bridge the gap between absent leadership direction and operational intelligence needs, but struggles both to obtain requirements from above and to translate them downward. The Strategy & Research Executive identifies the structural problem directly: *“CTI are not necessarily in those [strategic] decision forums. If it’s about security tools, however, they provide the input for it”* (Q6). The Technology Group is engaged for technical input but is structurally absent from the strategic forums in which intelligence requirements would, ideally, be generated.

The translation burden falls accordingly on the Business Group, and creates an indirect feedback path: “*So when I said this is the group view of the key threat scenarios we care about, we have a team of Business Information Security Advisors who will work with those respective business units… they need to effectively have a translation of that to understand basically the cyber risk profile for their division. And so, they’ll use that as input/output. And then certainly if there’s any feedback, I would expect to hear that from our Business Information Security Advisors*” (Q4). The structural response to absent direct engagement between intelligence producers and business consumers has been the institutionalisation of a translation cadre. The cadre permits intelligence to reach business consumers, but it does so in a manner that further insulates the producing function from direct contact with consumer requirements.

The Strategy & Research Executive further notes a structural mismatch in scope: “*They [the CTI Team] are primarily focused on the threat angle and specifically threat actors. So even in the context of the threat model, that doesn’t cover all of the threat scenarios*” (Q3). The framing of intelligence by the Technology Group is, in this characterisation, a subset of the threat scenarios with which the Business Group is concerned, with the consequence that the Business Group is required to source from elsewhere the intelligence relevant to scenarios that the CTI program does not address.

When the Business Group does provide direction, it most commonly takes the form of ad hoc requests rather than systematic requirements articulation. The Strategy & Research Executive describes the typical engagement: *“If we’ve identified what we think might be a new threat scenario, I might share that with them [the CTI team] and say, actually, can we keep an eye out on this particular topic and see if there’s any signs of escalation?”* (Q5). The form of this engagement is conversational rather than instrumented; it is consistent with the broader pattern of informal, ad hoc requirements management observed at both case organisations.

#### 5.3.4.3 The Technology Group

The Technology Group at FINORG-2, in consequence of the absence of coherent Direction from above, has assumed the requirements-generation function itself. The Senior CTI Manager’s candid admission identifies the central condition: *“Yeah we don’t get the direction”* (Q7). The absence is then made operational: *“Our requirements at the moment are purely just derived from, I think, me and the rest of the team are thinking about what sort of information we actually have and what sort of information people should be caring about”* (Q8). Requirements are, in practice, the product of analyst judgment about the information available to the team and the analyst’s view of what consumers should find of interest.

The Senior CTI Manager identifies a deeper structural problem in this condition: even were direction sought, the apparatus for eliciting it from organisational consumers is not in place. *“From the requirements part, it’s actually understanding what our customers want. But the hard thing is that I think the challenge that we have is that we don’t know how to actually ask the right questions to tell them what they want as well, because we know that the customer never knows what they want”* (Q9). This is a circular condition: analysts must guess at requirements because consumers cannot articulate them, and consumers cannot articulate requirements because they do not understand the intelligence apparatus well enough to formulate questions of it.

The self-generation of requirements based on analyst experience rather than organisational strategy is further confirmed by the Senior CTI Manager: *“We [the CTI team] had no understanding [of intelligence requirements], and so I had to make it up based on my experience… So that’s going to be one of our requirements then in terms of actually having that experience and talking to people about gathering requirements. We haven’t done that yet”* (Q10). The Direction phase at FINORG-2 is, accordingly, an inverted phase: requirements originate from the producing function, are derived from individual professional experience rather than from organisational strategy, and are not anchored to a structured requirements-elicitation process.

In summary, Direction at FINORG-2 exhibits the same inversion observed at FINORG-1, but with two case-specific characteristics: a quarterly strategic touchpoint that produces general mission guidance but no actionable requirements; and a Business Group translation cadre (the Business Information Security Advisors) that mediates between technical intelligence and business consumers, with the consequence of further insulating the producing function from direct engagement with consumer requirements. The translation cadre is examined further at Chapter 7, Section 7.4, where it is read as an organisational response to the semantic boundary between business and technology stakeholders: a structure that makes the boundary passable without making it narrower, and that in doing so removes the occasion on which producers and consumers would otherwise have had to understand one another directly.

### 5.3.5 The Collection phase

**Phase Description.** As stated in Section 5.2.5, the Collection phase involves the active gathering of information to satisfy the intelligence requirements established in the Direction phase. Doctrine prescribes synchronised multi-source collection, centrally controlled, planned methodically against stated requirements, and subject to source corroboration (Australian Army, 2018; UK Ministry of Defence, 2023).

**Summary Finding.** Without clear requirements from the Direction phase, Collection at FINORG-2 is fragmented into three parallel streams. The Leadership Group reaches out to informal peer networks, bypassing its own threat intelligence capability. The Business Group has established its own collection capability, which is in significant measure redundant with the more sophisticated capability operated by the Technology Group. The Technology Group operates an industrial-scale collection apparatus drawing on commercial subscriptions, OSINT, dark-web sources, and bilateral peer-bank exchanges, but does so in the absence of formally stated requirements that would synchronise collection against organisational information needs.

#### 5.3.5.1 The Leadership Group

Unable or unwilling to provide formal direction, the Leadership Group at FINORG-2 collects its own intelligence through informal relationships and personal networks. The CISO describes the receipt of informal early-warning information through professional channels: *“We might hear something or be told something, or I might get a phone call that says, off the record, I just want to give you a heads up”* (Q12). The same pattern extends to peer-network and group-chat sources: *“We’ve got friends and colleagues monitoring and seeing Twitter feeds and we’ll get a Signal chat which we’re all on and we’ll go, hey, just seen this”* (Q14). Leadership Group collection is therefore conducted through informal, personal, and peer-mediated channels, in parallel with the formal CTI program.

The CISO further describes a reactive collection posture occasioned by media reporting: “*I’ll quickly get asked… do we know who it is? Do we know who did it? What’s their MO? Do we understand their capability and how might that impact us? That’s a very quick and rapid set of discussions that will happen anytime something’s been disclosed in the media and we’ll work pretty hard to figure out who is it, what do we know and therefore, what can we ascribe about their capabilities and likely intent and what’s likely to happen next*” (Q15). Media disclosures function as triggering events that prompt rapid leadership-level intelligence inquiry; this inquiry is, in significant measure, conducted through informal channels rather than through the formal CTI program.

#### 5.3.5.2 The Business Group

The Business Group at FINORG-2 has its own parallel collection mechanisms that address business-relevant scenarios not always covered by the CTI element within the Technology Group. The Business Operations Executive describes a third stream of intelligence reception that complements top-down and bottom-up flows: *“Then you’ll have stuff that sort of comes in I like to think of it as sideways. And that’s more of your collaboration pieces, where it might be participation in your trusted circles or it might be your quarterly InterBank, or what have you, where you’re effectively getting information from other peers who are calling out trends or threats or interesting things, and you start doing some of your own digging”* (Q19). The Business Group is, in this account, a node in lateral peer-bank intelligence exchange that operates alongside, but separately from, the Technology Group’s formal collection apparatus.

The Business Operations Executive also describes the typical form of leadership-initiated requests: “*We do also get a lot of top-down stuff where our CISO, has seen a thing, or one of the group executives or the CEO has read an article or has had a question about a thing and they pop a request [to] facilitate a response*” (Q20). Top-down inquiries thus arrive as ad hoc requests rather than as formally articulated intelligence requirements; they are typically reactive to media reporting or peer-network discussion, and they are managed through informal facilitation.

The Strategy & Research Executive characterises the Technology Group’s collection as informal and producer-curated: “*CTI has a very informal process of going out there, collecting whatever they think is important, input-wise, and then sending it off to the people that they think need to know”* (Q23). The framing reveals a Business Group concern that the Technology Group’s collection priorities are determined by producer judgment rather than by consumer requirements, a concern consistent with the Direction-phase findings. The Senior Strategy Executive describes the structural breadth of the Technology Group’s sources: “*They [the CTI team] have a set of information sources that’s everything from private information sharing communities of various kinds, both kinds of email-based as well as increasingly TIP to TIP links through STIX and TAXII. Plus, obviously, lots of open-source information, lots of open-source reporting about what’s going on in cyber*” (Q17). The same participant identifies the operational tension that breadth introduces: “*In the modern world, everybody’s already drowning in data and information, and there’s a real question of not just every time you bring in a bunch more signal, it comes with ten times [the] noise… so there’s this natural tension between how do we get connected up to every possible source of information set against the fact that we can’t possibly consume an infinite amount of information. So, there’s a natural tension there that CTI team’s kind of need to manage and really build a really deliberate practice of curating on an ongoing basis*” (Q18). The breadth of available collection is itself a source of organisational difficulty: signal cannot, in the absence of articulated requirements, be reliably distinguished from noise.

#### 5.3.5.3 The Technology Group

The Technology Group at FINORG-2 operates an extensive collection apparatus that ranges across open-source, commercial subscription, premium, and bespoke sources. The Cyber Defence Manager details the principal commercial channels: *“We’ve got a number of different collection sources. So, we’ve got a lot of paid collection sources. So, we’ve got things like Mandiant, BAE, Flashpoint, and the like… but for each one of those, we’ve actually requested an additional service, which has somebody within their organisation doing prioritised collection based on our requirements”* (Q24). The collection posture extends beyond passive subscription to include vendor-side prioritised collection, in which the vendor itself executes targeted collection in response to FINORG-2 requirements.

The Cyber Defence Manager describes the standing collection routine: “*At the moment, we’ve got a standard suite of forums that we go and collect information from, both on the open Internet and also, then some dark web forums*” (Q25). The Senior Strategy Executive describes the technological infrastructure through which much of that collection is mediated: “*So they’ve gone through an Intelligence platform, they’ve got a bunch of processes that they run… The second big kind of big block of tech is [name removed], which is a threat intelligence platform*” (Q26). Collection is, in significant measure, structured by the affordances of the collection technology stack rather than by formally articulated intelligence requirements.

The Business Operations Executive characterises the locus of analyst-driven collection as a complementary bottom-up stream: “*You’ve got your bottom-up. I like to think about it as where the threat intel analysts are doing their own discovery work and each intel analyst has people have preferences. They’ll have their own sources, their own sites. They like to follow everything from a bunch of Twitter feeds through to articles published by threat intel providers, that sort of thing. But I think of that as bottom-up because that’s really the intel team gathering activity themselves*” (Q21). Individual analyst preference functions, in this account, as a non-trivial determinant of collection scope; the analyst body operates as a heterogeneous collection of personal collection routines.

The CISO describes the formal and informal channels through which the Technology Group conducts peer-network exchange: “*They [the CTI team] work with peer network groups like CISOlens and the Interbank Community, the I-RAP Threat Intel community to share operational intelligence, attack intelligence details about the latest techniques from different groups and operators and then they ascribe labels and names and definitions to what those groups are*” (Q16). Peer-bank exchange is, accordingly, a substantive component of the Technology Group’s collection posture, conducted both bilaterally and through industry forums.

In summary, Collection at FINORG-2 is industrial in scale and broad in source coverage, but it is fragmented into three parallel streams: Leadership Group informal collection, Business Group lateral peer-network collection, and Technology Group formal multi-source collection, with limited integration across the three. The Technology Group’s collection is, moreover, in significant measure technology-driven rather than requirements-driven; the absence of articulated requirements means that collection scope is determined by platform affordance and analyst preference rather than by organisational information need.

### 5.3.6 The Processing phase

**Phase Description.** As stated in Section 5.2.6, the Processing phase is the activity by which collected information is transformed into intelligence through collation, evaluation, interpretation, analysis, and integration (Australian Army, 2018; UK Ministry of Defence, 2023).

**Summary Finding.** Processing at FINORG-2 centres on aggregation and curation through standardised templates rather than structured analytical synthesis. The Leadership Group plays no direct role in primary Processing; the Business Group focuses on contextualisation for its own consumption; and the Technology

Group conducts extensive processing activity but exhibits significant deficits in analytical methodology, source-reliability evaluation, and analyst training.

#### 5.3.6.1 The Leadership Group

The Leadership Group at FINORG-2 has no direct involvement in primary Processing. The transformation of information into intelligence is regarded as a technical function performed within the Technology Group, with leadership engagement confined to consumption of the resulting intelligence products. The absence of leadership engagement in Processing is consistent with the broader pattern of inverted intelligence flow observed across all four phases: leadership occupies the consumer position rather than the directing or analytical position prescribed by doctrine.

#### 5.3.6.2 The Business Group

The Business Group at FINORG-2 attempts to process intelligence for its specific organisational context but struggles both with analytical capability and with strategic relevance. The Strategy & Research Executive identifies the analytical challenge directly: *“It’s really quite difficult. It’s a deliberate discipline to take a whole series of those event summaries over, say, a six-month period, and turn it into a view of situational intelligence. Where are we in aggregate? How is the universe moving? And how do we need to adapt to that set of shifts?”* (Q30). The synthesis of event-level data into a strategic situational picture is recognised as a deliberate analytical discipline, but the Business Group does not possess the apparatus to perform that synthesis in a structured way.

Where the Business Group does conduct processing, it does so primarily for aggregation rather than for analysis: “*One of the key outputs from our CTI team is their strategic quality threat assessment… primarily, I use that as an input into the strategy to determine changes in trend direction for the set of threat scenarios we have, as well as identification of whether there are new threat scenarios that we might need to consider”* (Q27). The Strategy & Research Executive’s use of the CTI team’s strategic threat assessment is therefore as an input to a separate, business-side processing activity, the strategic threat scenario review, rather than as a finished intelligence product directly applicable to decision-making.

The interpretive challenge of translating external threat intelligence into internal organisational risk is explicitly acknowledged: *“When we talk about CTI and threat intelligence, this is largely what’s happening in the outside world. That threat environment, how we translate that to our internal organization is the use of that threat model and that’s connecting it back to cyber risk as a risk class”* (Q31). The Strategy & Research Executive thus identifies a translation step, from external threat picture to internal cyber risk, that the Business Group performs but that doctrine ascribes to the Processing phase of the intelligence cycle itself.

By exception, intelligence products are integrated directly into the strategic and threat-modeling processes of the Business Group: *“By exception for things like major events, [such as] Ukraine, Russia, [and] Log4J, they [the CTI team] will generally produce an operational update that will factor into [the] threat model. Similarly, it [is] also factored into the strategic output. So just to your earlier comment around specific IOCs or TTPs or attributing those to threat actors, that gets, I’m going to say grouped up, synthesized and bundled into the quarterly threat assessment is how I see it”* (Q28). Major events trigger a more direct integration of operational intelligence into strategic processes; routine intelligence flow does not.

#### 5.3.6.3 The Technology Group

The Technology Group at FINORG-2 conducts extensive processing activity but faces fundamental challenges in analytical methodology and analyst training. The Senior CTI Manager describes a basic discipline that is not consistently practiced and identifies an associated cause: *“The most basic thing that I ask people to provide nowadays is when you’re writing your tactical report, go through and highlight what you think needs to be included from that original source and tell me how you’ve planned it and no one gives that to me at all… the hard thing is when you’re resource tight as well and when people are just trying to just get it done, for example, then people will forget to use it or not want to use it”* (Q36). Even rudimentary analytical traceability, the indication, in the analyst’s output, of which source elements are being used and what reasoning is being applied, is acknowledged as not being delivered. Production pressure, in this account, is a factor in the displacement of structured analytical practice.

The use of formal source-reliability frameworks at FINORG-2 is illustrative of a particular pattern: doctrinal forms are observed but their derivation is delegated to vendors. The Cyber Defence Manager describes the application of the Admiralty Grading System: *“In terms of the source that we actually get this from, we go through the summary… So, this one’s ‘A’, which was reliability, ‘A-1’… So, it’s come from Mandiant. So, we do rank our sources accordingly”* (Q34). The form of the doctrinal evaluation has been adopted; however, the rating itself is inherited from the external vendor rather than derived through independent organisational assessment of source reliability. The data describes the application of vendor-supplied reliability ratings within FINORG-2’s internal workflow but does not describe an organisational process for testing or corroborating those ratings against independent evidence. The finding warrants naming, because it is the sharpest instance in the case data of a general condition. The Admiralty Grading System, described at Section 4.2.3.1, exists to record a judgement the analyst has made about a source. Where the grade is received from the vendor that supplied the source, the instrument continues to display a judgement while ceasing to record one, and the organisation retains the appearance of evaluation without its substance. Chapter 7, Section 7.7 develops this as an instance of the capability illusion, in which the presence of a doctrinal form is taken for the performance of the function the form exists to serve.

The Senior CTI Manager describes the analytical activity that does occur in human terms rather than in methodological terms: “*The actual intel itself… it’s not just a report of someone saying something. It’s actually, like it does go through that process of someone thinking about it, looking at the trends, and then pulling it all together*” (Q33). The reliance on individual judgment is, accordingly, the principal mechanism by which information is processed; structured analytical techniques play a limited role. The Senior CTI Manager identifies analyst training as the central structural problem: “*How do we train more intel analysts to be doing actual critical thinking and structured analysis techniques, types of intel analysis, and not oh, here’s an indicator of compromise that’s within oh, here’s a TTP. How do we train them to be thinkers and not data monkeys?*” (Q35). The framing is candid: in the Senior CTI Manager’s own assessment, the analyst body has been trained to handle indicators and TTPs at an operational level but not to practice the structured analytical thinking that doctrinal Processing requires.

In summary, Processing at FINORG-2 is characterised by extensive activity volume but limited structural sophistication. Doctrinal forms (such as the Admiralty Grading System) are present in the workflow, but their derivation is assigned by vendors and generally accepted by FINORG-2 analysts without undergoing independent assessment to confirm its origin or veracity. Additionally, analyst training emphasises operational handling of indicators rather than structured analytical thinking; and individual judgment, as opposed to systematic methodology, remaining the principal analytical mechanism. The deficits identified in Processing at FINORG-2 are analogous in kind to those identified at FINORG-1, but at FINORG-2 the deficits are more visible because the higher production volume of the Technology Group magnifies their consequences.

### 5.3.7 The Dissemination phase

**Phase Description.** As stated in Section 5.2.7, the Dissemination phase is the timely conveyance of intelligence in appropriate form to those who need it for decision-making, governed by the principles of timeliness, appropriateness, urgency, distribution, and security, and closed by a feedback loop from consumer to producer (Australian Army, 2018; UK Ministry of Defence, 2023).

**Summary Finding.** The Technology Group at FINORG-2 produces between five and fifteen tactical reports per day in addition to weekly and quarterly strategic products, using standardised templates and workflows that prioritise quantity, consistency, and structural uniformity over consumer-side relevance. Consumers across the organisation engage in re-interpretation and additional analysis of the content to draw relevant insights, suggesting that intelligence products do not have the desired effect of directly informing organisational decision-making. The Leadership and Business Groups, in particular, exhibit a discernible reliance on informal peer networks for relevant intelligence, in preference to internal CTI products. The relation between production volume and demonstrated value is taken up at Chapter 7, Section 7.7. What the case data establish here is the narrower point that the templates and workflows govern the form of the product and its rate of issue, and that neither records whether the product was required.

#### 5.3.7.1 The Leadership Group

A range of intelligence products is consumed by the Leadership Group at FINORG-2: weekly CEO intelligence summaries, quarterly Board Risk Committee briefings, and Board Paper executive summaries. The Cyber Defence Manager identifies the weekly CEO product: *“On a weekly level, we provide a threat intelligence summary that goes to the CEO. So, the CISO provides a quick email to the CEO every week, and that includes a summary of the most relevant and pertinent bits of information that the CEO would like to read”* (Q51). The CISO functions as the principal node through which intelligence is conveyed to the most senior decision-maker.

The CISO acts as a translator between the Technology and Leadership Groups, with responsibility for the quarterly board engagement: *“I present to the board every quarter through the Board Risk Committee a cybersecurity update… I’ll talk about the latest threats. So, I’ll describe the recent breaches that we’ve been seeing on other organisations, recent breaches on file transfer appliances. We ascribe them to a threat actor in the report, for example, where we tell them that it was the Klopp Ransomware Group or FIN11”* (Q37). The Strategy & Research Executive identifies a third leadership-facing product: *“The executive summary of that (Quarterly Threat Assessment) section is taken out of the threat assessment and included in board papers”* (Q41). Three vehicles, the weekly CEO email, the quarterly Board Risk Committee presentation, and the Board Paper executive summary, thus convey intelligence to the Leadership Group.

The CISO explicitly acknowledges the translation burden imposed by the format of intelligence as it arrives at the leadership level: *“But you can see how we use the kind of CTI or what’s happening in the threat space to permeate the way we update the board. But obviously, other than naming the initiatives, we then translate it into plain English for them. So, my team helped produce all of those updates, but then I kind of tell the story, if you like, in plain vernacular, for the Board”* (Q38). The Senior CTI Manager confirms the dependence of intelligence utility on the CISO’s translation: *“The CISO does read our reports and does try to, I think, use our data and interpret our data”* (Q54). Translation, accordingly, is performed by the CISO; the structural consequence is that the intelligence reaching the Leadership Group is one analytical step downstream of the Technology Group’s primary output.

#### 5.3.7.2 The Business Group

The Business Group at FINORG-2 receives intelligence products but frequently finds them misaligned with business needs. The Senior Risk Manager identifies the actionability concern directly: *“Because a lot of the stuff that I find comes from CTI is not directly relevant for FINORG”* (Q40). The translation barrier between technical intelligence outputs and business-relevant decision-support is acknowledged by the Strategy & Research Executive: *“We have a team of Business Information Security Advisors who will work with those respective business units… they need to effectively have a translation of that [CTI information] to understand basically the cyber risk profile for their division”* (Q29). The institutional response to this disconnect has been the establishment of a translation cadre: a structural mechanism that compensates for the misalignment without addressing its underlying causes.

To compensate for the disconnect, the Business Group has developed stratified dissemination processes calibrated to the decision contexts of business consumers. The Strategy & Research Executive describes the operating principle: *“Here’s the decision you’re making. Here’s the best information we have to support that decision”* (Q42). The Strategy & Research Executive also observes that the level of organisational embedding of the CTI function varies between strategic and operational levels: *“I absolutely do think it’s institutionalised [CTI placement in the SOC]. Whilst they have been in place for years, they are relatively new to the security* *function. At a tactical level, at an operational level, that can be the part where it’s a little bit more ad hoc, where they might get asked for something but then back again at a strategic level that again is fairly industrialised”* (Q39). The CTI program is industrialised at the strategic and tactical extremes; the operational middle is more ad hoc.

The volume of intelligence reaching the Business Group is significant. The Strategy & Research Executive reports the receipt of distribution-list products at high cadence: *“So we receive the threat intelligence updates from the CTI team. We’re on their distribution list, so they do about eight a day, four to ten a day, and they’ve got a daily summary, and then they have a quarterly view as well”* (Q22). The Business Operations Executive observes, however, that high product volume does not necessarily translate into broad organisational impact: *“I don’t think we’re at the level of maturity where the broad business really makes use of CTI. To be fair, I think the cybersecurity message more broadly for most of the organisation is really around cyber resilient practices… It’s really around those tactical behaviours”* (Q43). The dissemination of CTI to the Business Group is high in volume but limited in influence on the substantive cybersecurity behaviours of the broader business.

#### 5.3.7.3 The Technology Group

The Technology Group at FINORG-2 produces an array of intelligence products distributed to consumers at the operational, tactical, and strategic levels of the organisation. The production system is highly standardised, leveraging formal templates and software-mediated workflows that prioritise quantity, consistency, and structural uniformity. The Senior CTI Manager describes the standard production approach: *“We have a standard template to use for all of our main reports. But all of them it’s just basically like you just need the title, you need the summary and then you need the body of the information kind of thing. And the references at the end”* (Q46). The same participant describes the tactical production cadence: *“The tactical reports, they go out via email and we will do each tactical analyst should be aiming for like three to five each day. And that’s because there’s a lot of cyber attacks that we become aware of”* (Q47).

The threat intelligence platform is integral to the dissemination architecture, functioning as a repository, a workflow engine, and a playbook tool. The Senior CTI Manager describes its three operational uses: *“From the TIP perspective… The first thing is [its] repository to store indicators of compromise and hopefully have that talking to the other machines that need to use it… The second thing that we want to use it for is the raw database of things that we just know about that’s happening. Things that don’t meet the actual report threshold… And then the last thing is [as] the playbooks tool for the intel team as well”* (Q32). The Senior Strategy Executive describes the workflow software that orchestrates production: *“They use software for workflow. So, all of the kind of the management process around… producing a document, a message, an instruction, an alert and advisory, all of that is coordinated through [software] as a workflow system. And the cyber-threat intelligence product is numbered according to the [software] ticket, which creates really useful traceability for us”* (Q44). Production is, accordingly, an industrialised activity, governed by templates, workflows, and traceable ticketing.

The Senior Strategy Executive characterises the maturity of the threat intelligence platform itself as a driver of industrialisation: *“the second big kind of big block of tech is [name removed], which is a threat intelligence platform… It replaces some reasonably agricultural implementations of MISP with a sustainable industrial, well-run tool.”* (Q45). The framing is significant: the platform is positioned not merely as a dissemination conduit but as the organisational mechanism through which a previously fragmented and partially manual intelligence operation has been transformed into an industrial-scale production line. The dissemination architecture is, in this account, inseparable from the platform that supports it.

The Cyber Defence Manager describes the multi-tiered dissemination structure: “*That’s more the tactical ‘inform the war fighter’ level. So tactical is quite frequent. We’ll have anywhere between five to 15 a day of those coming through from the team”* (Q49). He further describes the IOC-level operational integration: “*Actually, at a tactical level, we use a TIP. It’s relatively new for us… in terms of IOCs, those types of things, we received all of those things. We deduplicate them all, and then we disseminate them into [name removed]* *as well for review. And that’s also pushed into enrichment of alerting [on] those types of things”* (Q50). Tactical dissemination is integrated with the SOC’s alerting and detection apparatus through automated platform-to-platform exchange.

Strategic-level products serve general awareness rather than direct action. The Cyber Defence Manager’s account of the weekly CEO summary is illustrative: *“On a weekly level, we provide a threat intelligence summary that goes to the CEO. So, the CISO provides a quick email to the CEO every week, and that includes a summary of the most relevant and pertinent bits of information that the CEO would like to read”* (Q51). Quarterly products are similarly framed as awareness-oriented: *“And then we start to step up into the monthly and then quarterly reports. These are going to be threat actor reports. Once again, kind of a larger version of the body of events, a summary of the body of events”* (Q52). The Cyber Defence Manager observes that even strategic products are not designed to drive action: *“Not really for any particular action, it’s just to go through and inform”* (Q53).

A central dissemination concern raised by the Senior CTI Manager is the disconnect between the producing function and the consuming Leadership Group: *“But I think the challenge that we have at the moment with them [the Executive and Leadership Group] is that it’s like they’re trying to ‘reanalyse’ our data in a way that kind of fits what they think they’re looking for rather than trying to, I suppose, purely use our data… And so, at a high level, they’re saying to use threat intel, but nobody actually knows that we’re using it”* (Q55). The Leadership Group’s consumption pattern, in which intelligence products are ‘reanalysed’ in light of consumer expectations rather than directly used as intelligence, is, in the Senior CTI Manager’s assessment, a primary symptom of the disconnect between production and consumption. The remark carries a second observation that is analytically distinct from the first and is developed at Chapter 7, Section 7.5. The Leadership Group directs that intelligence be used and does not itself use it in the form produced; endorsement of the practice and reliance upon its output have come apart. The account given here does not rest on any inference about why that is so, which the data would not support, but the decoupling itself is visible on the face of the evidence.

The Technology Group maintains an extensive archive of disseminated intelligence reports, although there is no evidence that the archive is actively used during the Processing phase. The Cyber Defence Manager confirms the archival practice without identifying any active analytical use: *“And then we keep them all archived within [name removed] and some other systems as well”* (Q48). The archive functions, accordingly, as a record-of-issue rather than as an institutional memory feeding back into ongoing analytical work; its principal purpose appears to be compliance-oriented rather than analytical.

In summary, Dissemination at FINORG-2 is industrialised, high-volume, and structurally tiered, but is decoupled from the Direction phase, requires translation by intermediaries (the CISO at the leadership tier; the Business Information Security Advisors at the business unit tier), and operates without a substantive feedback loop. Consumers across the organisation engage in re-interpretation and re-analysis of intelligence outputs in order to derive decision-relevant insight, indicating that the products themselves do not consistently meet consumer needs in the form in which they are issued.

### 5.3.8 The FINORG-2 Stakeholder-Activity Process Model

The activities documented in Sections 5.3.4–5.3.7 are consolidated in Tables 5.7–5.10, one for each phase. Together, the tables reproduce, with thesis-level extensions, the stakeholder-activity process model published in Ainslie et al. (2026, Table 3). The model identifies, by phase and by stakeholder group, the activities observed in the operationalisation of CTI at FINORG-2.

**Table 5.7 - FINORG-2 Stakeholder-Activity Process Model - Direction**

| | Stakeholder Group | | |
| --- | --- | --- | --- |
| Intelligence Cycle Phase | Leadership Group | Business Group | Technology Group |
| **Direction** | • Provides general organisational mission context but no articulated intelligence requirements (Q13)<br>• Issues reactive ad hoc queries triggered by media reporting and peer-board discussion (Q13)<br>• Demands intelligence response to externally surfaced events without articulating systematic requirements (Q13)<br>• Endorses intelligence-led posture rhetorically without operationalising the requirements that doctrine prescribes (Q1)<br>• Evidence: “Board members usually are on several boards at any one time; they’d seen it discussed in other companies, and so, they were demanding to know, why weren’t we doing more here” (Q13) | • Generates ad hoc intelligence requests rather than systematic requirements (Q5)<br>• Identifies potential threat scenarios arising from organisational and geopolitical context (Q5)<br>• Engages in quarterly strategic touchpoint with the Technology Group at the strategy-refresh cadence (Q2)<br>• Translates strategic priorities into operational intelligence needs through Business Information Security Advisor cadre (Q4)<br>• Acts as translation layer between technical intelligence and business unit consumers (Q4)<br>• Identifies a structural gap: CTI absent from strategic decision forums except for security-tool input (Q6)<br>• Recognises scope mismatch between CTI threat-actor framing and broader Business Group threat-scenario framing (Q3)<br>• Evidence: “We did start off by trying to go and elicit requirements, but we found that the organization wasn’t very good at articulating what their intel requirements were” (Q1) | • Self-generates intelligence requirements based on Senior CTI Manager experience and analyst judgment (Q7, Q8)<br>• Derives requirements from available data and analyst view of consumer relevance, in the absence of articulated organisational requirements (Q8)<br>• Directs collection priorities independently without formal organisational tasking (Q8, Q11)<br>• Establishes collection workflows and BAU playbooks without formal requirements articulation (Q11)<br>• Acknowledges absence of a structured requirements-elicitation apparatus and lack of organisational capacity to formulate intelligence questions (Q9, Q10)<br>• Operates a quarterly strategic touchpoint at strategy-refresh cadence that produces general mission guidance but does not generate ticketed, traceable requirements (Q2, Q11)<br>• Evidence: “Yeah we don’t get the direction… our requirements at the moment are purely just derived from… me and the rest of the team thinking about what sort of information we actually have” (Q7, Q8) |

***Summary**.* Table 5.7 shows the same inversion as Table 5.2, with two features specific to FINORG-2. First, the Business Group column is fuller than its FINORG-1 counterpart: it records a quarterly strategic touchpoint and a translation cadre of Business Information Security Advisors, yet neither produces the ticketed, traceable requirements that doctrine prescribes (§5.3.4.2). Second, the Technology Group column records not only the self-generation of requirements but the producing function’s own acknowledgement that it lacks the means to elicit them (Q9, Q10). The Leadership Group column, as at FINORG-1, contains reactive queries and endorsement but no articulated requirement. Direction at FINORG-2 is therefore inverted and, in addition, mediated.

**Table 5.8 - FINORG-2 Stakeholder-Activity Process Model - Collection**

| | Stakeholder Group | | |
| --- | --- | --- | --- |
| Intelligence Cycle Phase | Leadership Group | Business Group | Technology Group |
| **Collection** | • Sources information through industry and business peer networks (Q12, Q14)<br>• Collects intelligence via informal ‘off-the-record’ phone calls and Signal-chat groups (Q12, Q14)<br>• Receives early-warning information through bilateral peer-CISO and peer-board discussions (Q12)<br>• Conducts reactive collection occasioned by media reporting (rapid ‘who, MO, capability, intent’ inquiry) (Q15)<br>• Accesses information from personal professional networks independently of the formal CTI program (Q12, Q14)<br>• Evidence: “We might hear something or be told something, or I might get a phone call that says, off the record, I just want to give you a heads up” (Q12) | • Collects information from multiple sources, including personal, open-source, and commercial services<br>• Subscribes to commercial intelligence services in parallel with the Technology Group<br>• Gathers information through internal business channels and lateral peer-bank exchange (‘sideways’ collection through trusted circles, quarterly InterBank forums) (Q19)<br>• Receives top-down ad hoc requests from the CISO and other group executives in response to media articles (Q20)<br>• Participates in external intelligence sharing as both a collector and contributor (Q19)<br>• Evidence: “You’ll have stuff that sort of comes in I like to think of it as sideways… information from other peers who are calling out trends or threats” (Q19) | • Operates an extensive paid commercial collection apparatus (Mandiant, BAE, Flashpoint, and others) (Q24)<br>• Procures vendor-side prioritised collection services in addition to standard subscriptions, in which the vendor itself executes targeted collection in response to FINORG-2 requirements (Q24)<br>• Monitors a standard suite of open-internet and dark-web forums (Q25)<br>• Collects through automated intelligence platforms (TIP) and standing analyst processes (Q26)<br>• Manages collection systems and platform-to-platform exchange via STIX/TAXII (Q17)<br>• Engages in formal and informal peer-network exchange (CISOlens, Interbank Community, I-RAP Threat Intel community) (Q16)<br>• Conducts analyst-driven ‘bottom-up’ OSINT collection: each analyst maintains personal sources, sites, and Twitter feeds (Q21)<br>• Faces an acknowledged signal/noise tension: breadth of collection produces volume that the team cannot, in the absence of articulated requirements, fully curate (Q18)<br>• Evidence: “We’ve got a lot of paid collection sources… things like Mandiant, BAE, Flashpoint, and the like… we’ve actually requested an additional service, which has somebody within their organization doing prioritized collection based on our requirements” (Q24) |

***Summary**.* Table 5.8 records the three parallel streams of collection observed at FINORG-1 (Table 5.3), operating here at greater scale. The Leadership Group collects through off-the-record calls, group-chat channels, and media-triggered inquiry; the Business Group maintains its own subscriptions and lateral peer-bank exchange, in part duplicating the Technology Group’s capability; and the Technology Group operates an extensive commercial, open-source, and dark-web apparatus that extends to vendor-side prioritised collection. The final Technology Group entry identifies the consequence of breadth without requirements: a tension between signal and noise that the team cannot fully resolve through curation (§5.3.5). Collection scope is accordingly determined by platform affordance and analyst preference rather than by organisational information need.

**Table 5.9 - FINORG-2 Stakeholder-Activity Process Model - Processing**

| | Stakeholder Group | | |
| --- | --- | --- | --- |
| Intelligence Cycle Phase | Leadership Group | Business Group | Technology Group |
| Processing | • Does not directly participate in the analytical production of intelligence<br>• Receives processed intelligence via the CISO’s translation into plain-language summaries for the board<br>• Engages with intelligence at the executive consumption level rather than at any phase of the production cycle<br>• Evidence: (no direct primary processing activity at the Leadership Group level) | • Synthesises CTI strategic threat assessments as inputs to the business-side threat scenario review (Q27)<br>• Contextualises technical intelligence against business risk classes and regulatory obligations (Q31)<br>• Translates external threat picture into internal cyber-risk framing through the threat model (Q31)<br>• Integrates exception-driven CTI operational updates (Ukraine/Russia, Log4J) into strategic and threat-modeling outputs (Q28)<br>• Recognises the analytical discipline of converting event-level data into a strategic situational picture but lacks structured apparatus to perform that synthesis (Q30)<br>• Conducts processing for aggregation rather than for primary analysis (Q27)<br>• Evidence: “It’s a deliberate discipline to take a whole series of those event summaries… and turn it into a view of situational intelligence” (Q30) | • Collates information using the threat intelligence platform as a structured repository<br>• Applies vendor-supplied source-reliability ratings (Admiralty Grading System), inherited rather than independently derived (Q34)<br>• Processes intelligence through automated workflows and standardised templates<br>• Transforms raw data into standardised report formats with limited structured analytical methodology (Q33)<br>• Relies primarily on individual analyst judgment rather than encoded analytical techniques (Q33)<br>• Demonstrates limited analytical traceability: source attribution and reasoning indication not consistently delivered, particularly under production-volume pressure (Q36)<br>• Acknowledges deficits in analyst training in critical thinking and structured analytical methods (‘thinkers, not data monkeys’) (Q35)<br>• Evidence: “So this one’s ‘A’, which was reliability, ‘A-1’… So, it’s come from Mandiant. So, we do rank our sources accordingly” (Q34) |

***Summary**.* Table 5.9 shows an uneven distribution of processing activity. The Leadership Group column records no primary processing; the Business Group column records aggregation and contextualisation in support of its own threat-scenario review, together with an acknowledged lack of the apparatus that strategic synthesis requires (§5.3.6.2). The Technology Group column records substantial activity but limited analytical method. Its most significant entry concerns the Admiralty Grading System, whose ratings are inherited from vendors rather than derived by the organisation, so that the form of source evaluation is retained without its substance (§5.3.6.3). Read together with the recorded deficits in analytical traceability and analyst training, this entry anticipates the capability illusion developed in Chapter 7 (§7.7).

**Table 5.10 - FINORG-2 Stakeholder-Activity Process Model - Dissemination**

| | Stakeholder Group | | |
| --- | --- | --- | --- |
| Intelligence Cycle Phase | Leadership Group | Business Group | Technology Group |
| **Dissemination** | • Receives intelligence assessments through weekly CEO summary, quarterly Board Risk Committee briefing, and Board Paper executive summaries (Q37, Q41, Q51)<br>• Receives translated intelligence via the CISO acting as plain-language interpreter for the Board (Q38, Q54)<br>• Communicates threat intelligence via executive briefings to the board and senior committees (Q37)<br>• Reinterprets CTI data and intelligence assessments through a leadership-side analytical lens, in part because intelligence as produced does not directly fit consumer expectations (Q55)<br>• Evidence: “We then translate it into plain English for them… I kind of tell the story, if you like, in plain vernacular, for the Board” (Q38) | • Receives intelligence updates at high cadence (four to ten products per day plus daily and quarterly summaries) (Q22)<br>• Distributes intelligence to business unit stakeholders via the Business Information Security Advisor cadre (Q29)<br>• Customises intelligence reports for different audiences and decision contexts (‘here’s the decision you’re making’ framing) (Q42)<br>• Delivers contextualised threat information to business decision-makers (Q42)<br>• Recognises that high product volume does not consistently translate into broad organisational impact (Q43)<br>• Identifies misalignment between CTI product framing and direct organisational relevance (Q40)<br>• Operates as the principal channel for advisory-mediated intelligence transfer to business units rather than as a direct conduit (Q29)<br>• Evidence: “Here’s the decision you’re making. Here’s the best information we have to support that decision” (Q42) | • Produces five to fifteen tactical reports per day using standardised templates (Q46, Q49)<br>• Each tactical analyst targets three to five reports per day (Q47)<br>• Distributes intelligence across regions via email and distribution networks (Q47)<br>• Disseminates weekly CEO summary, quarterly threat actor reports, and quarterly threat assessment (Q51, Q52)<br>• Operates a standardised template architecture (title, summary, body, references) for all main reports (Q46)<br>• Coordinates production through a workflow-software ticketing system that creates traceable product numbering (Q44)<br>• Uses the threat intelligence platform as a repository, raw-database, and playbook tool (Q32)<br>• Broadcasts tactical IOC products internally through automated platform-to-platform systems with deduplication and SOC-side enrichment (Q50)<br>• Frames strategic and quarterly products as awareness-oriented rather than action-driving (‘just to go through and inform’) (Q52, Q53)<br>• Maintains an extensive archive of disseminated reports for compliance and reference rather than analytical reuse (Q48)<br>• Identifies a producer-consumer disconnect: leadership reanalyses the team’s data through their own lens rather than directly using the team’s output as intelligence (Q55)<br>• Industrialises intelligence platform infrastructure, replacing earlier ad hoc MISP-based implementations with a sustainable enterprise-grade tool (Q45)<br>• Evidence: “We have a standard template to use for all of our main reports… the tactical reports, they go out via email… each tactical |

| | Stakeholder Group | | |
|---|---|---|---|
| Intelligence Cycle Phase | Leadership Group | Business Group | Technology Group |
| | | | analyst should be aiming for like three to five each day” (Q46–Q47) |

***Summary.*** Table 5.10 records the most extensive production apparatus in either case. Five to fifteen tactical reports per day, standardised templates, ticketed workflow, and automated platform-to-platform exchange together describe an industrialised production system (§5.3.7.3). The Leadership and Business Group columns show what becomes of that output on arrival: the CISO translates it for the Board, the Business Information Security Advisors translate it for business units, and leadership re-analyses it through its own lens (Q55). As at FINORG-1, no cell records a feedback mechanism. The table therefore records a high rate of issue without a corresponding record of whether the product was required or used, a relation taken up in Chapter 7 (§7.7).

---

**Author’s Note**. Activities reflect what stakeholders actually do at FINORG-2, as evidenced in the participant interview transcripts. Doctrinal definitions (Australian Land Warfare Doctrine 2-0; UK Joint Doctrine Publication 2-00) provide the analytical lens that defines what constitutes an activity within each phase; the content of each cell, however, reflects observed rather than prescribed practice. Italicised supporting evidence is drawn from the FINORG-2 quote register; quote indices (Q-numbers) appear in roman type and refer to the FINORG-2 quote register reproduced in Appendix 4. Consistent with the methodological note at Section 5.1, the Appendix 4 register is an indexed, illustrative subset of the interview corpus; activity lines reflecting program structure, established capability, or the dissemination portfolio rest upon the contextual account at Section 5.3.1 and the broader interview data, and are accordingly not all tied to an individual quote index. The absence of a quote index against an activity line reflects data gathered during fieldwork whose supporting quotations were removed from the register to meet the length constraints of the thesis; the evidential basis for each such line is set out in Appendix 6. The structure and content of these tables extend, with thesis-level detail, the stakeholder-activity process model originally published in Ainslie et al. (2026, Table 3). Feedback mechanisms are not represented as a separate row because, as documented in Section 5.3.7, formal feedback mechanisms are systematically absent at FINORG-2. Additionally, Appendix 6 includes a Stakeholder Activity Evidence Allocation.

---

The model identifies, in the same format as Tables 5.2–5.5, the activities of each stakeholder group across the four phases of the intelligence cycle at FINORG-2. The structural similarity to the FINORG-1 model (inverted Direction, parallel uncoordinated Collection, expert-dependent Processing with significant analytical deficits, and industrialised Dissemination decoupled from formal feedback) will be addressed in the cross-case analysis conducted in Chapter 7.

## 5.4 Chapter Summary

This chapter has presented the empirical findings of two in-depth case studies of CTI operationalisation in Australian financial services institutions: FINORG-1 (§5.2) and FINORG-2 (§5.3). Both organisations are mature, well-resourced practitioners of CTI, both operate within the APRA regulatory framework and the APRA Prudential Standard CPS 234 (2019), and both have invested substantially in dedicated CTI capabilities, commercial intelligence platforms, and analyst staffing. The chapter has applied the stakeholder-activity process model developed in Chapter 4, namely, the three-stakeholder configuration of Leadership, Business, and Technology Groups, mapped against the four-phase intelligence, as the analytical framework through which each case has been examined.

Within the within-case orientation of this chapter, and by way of limited descriptive comparison only, four observations may be drawn together at its close; their full cross-case synthesis and theoretical interpretation are developed in Chapter 7.

- ***First***, both case organisations exhibit a structurally analogous pattern of CTI operationalisation: an inverted intelligence model in which the Direction phase fails to originate from the senior decision-maker downward in the form of articulated intelligence requirements, with the consequence that the Technology Group becomes self-directing, the Leadership and Business Groups conduct parallel informal collection, and the cycle as a whole is decoupled from the formal feedback mechanism that doctrine prescribes. The pattern is not a set of four independent observations but a single chain: an unarticulated requirement leaves collection unplanned, unplanned collection leaves evaluation without a criterion, and an intelligence product that answers no stated question affords its consumer no occasion to report whether it was useful. The convergence of this chain across two organisations differently constituted, and its corroboration in the wider literature noted in the published account of FINORG-2, is treated as a substantive empirical finding that the cross-case analysis in Chapter 7 will examine.

- ***Second***, the cases differ in case-specific characteristics that are themselves informative. FINORG-1 exhibits a Cybersecurity Operations Manager-mediated structural arrangement in which the actionability gap at the operational consumer interface is explicitly named within the organisation, but in which the institutional translation function between the Technology Group and business consumers is comparatively undeveloped. FINORG-2, in contrast, has institutionalised a translation function in the form of the Business Information Security Advisor cadre, which mediates between technical intelligence and business consumers but has the effect of further insulating the producing function from direct engagement with consumer requirements. The cases also differ in dissemination cadence: FINORG-2’s tactical production volume of five to fifteen reports per day is substantially higher than that observed at FINORG-1, with consequences for the visibility of analytical deficits that are amplified by production volume. These case-specific characteristics are treated as variants of the underlying structural pattern rather than as departures from it.

- ***Third***, the absence of formal feedback mechanisms is observed at both case organisations and across all four phases of the intelligence cycle. Doctrine prescribes feedback as a continuous, cycle-traversing activity that connects consumer assessment of intelligence utility to the producing function and informs the refinement of subsequent cycles. Neither case organisation operates a structured mechanism by which consumer feedback is captured, returned, and acted upon. The consequence is that the intelligence cycle, in both cases, is not in fact a cycle: it is a linear production-and-distribution process punctuated by ad hoc inquiries, with no systematic means by which the cycle’s products inform the next iteration of the cycle’s requirements. The structural significance of this finding will be addressed in Chapter 7.

- ***Fourth***, a substantial portion of the intelligence work observed at both case organisations is conducted informally and lies outside the activities that the analytical framework of Chapter 4 specifies. In each case the pattern presents in the same three forms. Requirements are formed informally: at FINORG-1 the Business Group issues informal, reactive requests in place of structured requirements, its contribution amounting to a watching brief over the threat environment and the informal communication of organisational risk concerns (§5.2.4, §5.2.4.2), a finding evidenced at that site from within the security function and carried, at FINORG-2, by a business-side participant set (§8.4.2), while at FINORG-2 the Business Group attempts to act as a translation layer between absent leadership direction and operational intelligence needs (§5.3.3). Collection is conducted relationally: the Leadership Group at FINORG-1 maintains a parallel and informal collection activity that operates alongside, rather than as part of, the formal CTI program (§5.2.5.1), and the Leadership Group at FINORG-2 reaches out to informal peer networks, bypassing its own threat intelligence capability (§5.3.5). Intelligence is mediated for governance consumption: the CISO functions at FINORG-1 as a redistribution node conveying intelligence upward to the board (§5.2.7.1), and at FINORG-2 as the translator between the Technology and Leadership Groups, carrying the quarterly board engagement (§5.3.7.1). Such work is neither incidental nor peripheral, for it is the means by which requirements are in fact formed, by which collection is in fact supplemented, and by which intelligence in fact reaches the senior decision-maker. The framework applied in this chapter, specifying as it does the formal activities alone, affords no means of distinguishing this work from the formally constituted activity that it surrounds; the models at Tables 5.2 and 5.4 accordingly record it within the cells of the phase to which it belongs rather than as a category in its own right. That the same informal, relational, and governance-mediated activity is observed at both organisations is treated here as a structural regularity of the cases rather than as a characteristic of either. The analytical response to it is developed in Chapter 6, and its structural significance is addressed in Chapter 7.

The findings reported in this chapter constitute the empirical input to two subsequent stages of the research. Chapter 6 reports the validation of the stakeholder-activity process model against the case findings through four practitioner engagements: the Pilot Group and the Test Group, convened during Phase 1 to assess and refine the initial model structure, and two subsequent Phase 3 Focus Groups, one Australian and one international, convened to assess whether the refined case-derived model resonated beyond the two case organisations and beyond the Australian regulatory and institutional context. Chapter 7 then synthesises the cross-case findings, situates them within the broader literature on CTI operationalisation and intelligence theory, and develops the theoretical and practical contributions of the research.

The cases reported in this chapter are not, in themselves, the contribution of the research; they are the empirical foundation on which the contribution rests. The contribution of the research, the validated stakeholder-activity process model, and the associated theoretical and practical insights into CTI operationalisation are developed across Chapters 6 and 7.

# Chapter 6
# Model Validation

## 6.1 Introduction and Validation Methodology

### 6.1.1 Chapter Purpose and Structure

This chapter reports the validation of the stakeholder-activity process model developed during Phase 1 of the research (Chapter 4) and applied through the case study investigation in Phase 2 (Chapter 5). Validation in a qualitative inquiry of this kind is not a singular act of confirmation but a sustained inquiry into whether a model possesses the structural integrity, practical applicability, analytical utility, and transferability required to warrant its claim as a contribution to the field (Lincoln & Guba, 1985; Radeke, 2010). The validation reported in this chapter accordingly does not rest on a single engagement or a single criterion. Four distinct expert engagements are drawn upon: the Pilot Group and Test Group convened during Phase 1 to validate the framework’s initial construction prior to its deployment as an analytical lens; and the Australian and International Focus Groups convened during Phase 3 to validate the refined model, and the case findings derived through its application, against the experience of practitioners outside the case organisations. Together, these engagements provide a stepped validation arc spanning the framework’s initial conceptual integrity, its formative refinement, its empirical application, and its transferability beyond the immediate research context.

The chapter is organised as follows. Section 6.1.2 sets out the validation methodology and criteria. Sections 6.2 and 6.3 report the formative Pilot and Test Group validations of the framework under construction; Sections 6.4 and 6.5 report the independent Australian and International Focus Group validations of the settled model and the case findings. Section 6.6 synthesises the outcomes across all four engagements; Section 6.7 presents the final model and its implementation considerations; and Section 6.8 positions the validated model against existing frameworks and states its contribution.

A clarifying point is warranted regarding the relationship between this chapter and Chapter 4. Chapter 4 documents the framework’s development, that is, the structural decisions that produced the final 3×4 configuration: the addition and subsequent removal of the Security stakeholder, the consideration and exclusion of External Stakeholders on scope grounds, the renaming of ‘IT’ to ‘Technology’, and the deletion of the strategic-operational-tactical level descriptors. The present chapter approaches the same Pilot and Test Group engagements through a different lens: that of validation. Where Chapter 4 asks what changed and why, Chapter 6 asks whether the model, at each stage of its evolution, was found credible, applicable, and useful by the practitioners to whom it was presented. The two readings are complementary, and cross-references to Chapter 4, Sections 4.3.1 through 4.3.4 are provided where structural decisions are referenced rather than re-narrated.

### 6.1.2 Validation Methodology

The validation methodology applied across all four expert engagements followed the methodological commitments established in Chapter 3 (§§3.4 and 3.6) and remained consistent across the Phase 1 and Phase 3 activities. Three methodological principles governed the work. Throughout, validation denotes the interpretive assessment of the framework by experienced practitioners, of its structural coherence, its practical recognisability, and its analytical usefulness, rather than the statistical or predictive verification of a hypothesis.

First, validation was conducted with practitioners selected on the basis of substantive professional experience rather than statistical representativeness. This commitment, consistent with the interpretive constructivist paradigm adopted for this research (§3.2), reflects the recognition that the validity of a process model is most meaningfully assessed by those whose professional practice the model purports to describe (Lincoln & Guba, 1985; Yin, 2018). The four engagements together provided sustained engagement with seventeen senior practitioners spanning Australian, European, United Kingdom, and United States financial services contexts, with participation across roles including executive cybersecurity leadership, senior CTI management, executive consulting practice, and regulatory advisory positions.

Second, four validation criteria were applied consistently across the engagements. Structural integrity asked whether the framework’s two-dimensional construction of mapping stakeholder groups against intelligence cycle phases, held together as a coherent representation of CTI practice, and whether the specific groups and phases chosen were the correct ones. Practical applicability asked whether the model corresponded to the manner in which CTI is actually practised in organisations, or whether it represented an idealised abstraction that practitioners did not recognise. Analytical utility asked whether the model served the research question; that is, whether using the framework to examine an organisation’s CTI practice produced insight that would be unavailable through an alternative approach. Transferability asked whether the model held beyond the Australian financial services context in which it was developed, and to what extent it required adaptation when applied in other jurisdictions or sectors. A qualification attaches to analytical utility, and it is stated here because it governs what the engagements reported below may be taken to establish. No participant in any of the four engagements applied the framework to their own organisation; participants were presented with the model and invited to judge it. Phase 3 accordingly validates the framework’s structural integrity, the practical applicability of the account it gives of CTI practice, and the resonance of the case findings. The demonstration of analytical utility rests not on practitioner endorsement but on the application reported in Chapter 5, in which the framework was used to examine two organisations and produced the cell-level account that Chapter 7 interprets. That demonstration is the thesis’ own, and it is sufficient; but it is a demonstration by application rather than a finding of the validation engagements, and the distinction is preserved throughout this chapter. These four criteria give operational form, for the assessment of a process model, to the interpretive criteria declared at Chapter 3, Section 3.6.1. Structural integrity specifies what plausibility requires of a framework’s construction; practical applicability specifies what resonance requires of its correspondence to practice; analytical utility corresponds to utility; and transferability is carried unchanged. The vocabularies differ because Chapter 3 states the criteria by which an interpretive study is to be judged, whereas the present chapter states what each criterion asks of the artefact under assessment.

Third, the analysis distinguished consistently between structural feedback (concerns about the framework’s design, with respect to its stakeholder groups, cycle phases, and matrix organisation) and substantive feedback (concerns about the case study findings derived through the framework’s application). This distinction, which becomes particularly consequential in Sections 6.4 and 6.5, where the Phase 3 participants engaged with both the framework and the empirical findings simultaneously, prevents the conflation of model-design concerns with concerns about the patterns observed in the case organisations. Coding of the validation transcripts followed the open-axial-selective sequence established for the broader research Chapter 3, (§3.7); (Neuman, 2014; Strauss & Corbin, 1990), with codes initially generated separately for structural and substantive feedback before integration in the synthesis presented in Section 6.6.

These four engagements are not equivalent in their evidential standing, and the distinction between them is methodologically consequential. The Pilot and Test Group consultations of Phase 1 were formative: they were conducted while the framework was still under construction, and their findings shaped the configuration that emerged, the Pilot Group informing the move from a three-stakeholder to a four-stakeholder matrix, and the Test Group confirming the fitness for purpose of the configuration carried into the Phase 2 fieldwork. The two focus groups of Phase 3, by contrast, were independent: they assessed a framework that was by then settled, and their participants had taken no part in its construction. The seventeen practitioners therefore engaged with successive configurations of the framework rather than a single fixed artefact, and the formative engagements are reported for the developmental evidence they provide rather than as independent corroboration of the finished model.

The Plain Language Statement, Consent Form, and ethics protocols described in Chapter 3 (§3.8) governed all four engagements. International participants in the Phase 3 focus group were additionally provided with notification regarding the cross-border data transfer to Australia under Australian Privacy Principle 8, with informed consent obtained prior to the session.

## 6.2 Pilot Group: Initial Framework Validation

### 6.2.1 Pilot Group Composition and Engagement

The Pilot Group comprised three senior CTI practitioners drawn from the Australian financial services sector (see Chapter 3, Table 3.2 for full participant profiles). The participants represented a deliberate spread across operational, advisory, and executive CTI roles: a head of CTI at a major insurance organisation, with significant incident response and security operations experience; a multi-organisational CISO with portfolio responsibility extending across cybersecurity investment and significant global financial-sector practice; and a serving CISO with prior military service. Together, they brought operational practitioner, executive leader, and ex-military intelligence perspectives to bear on the same artefact: the initial three-stakeholder matrix described in Chapter 4, Section 4.3.1, presented in slide form alongside the v0.4 Interview Protocol.

Each session was conducted as a one-to-one engagement between the lead researcher, a supervisor present in an observing and interlocutory capacity, and the participant. The methodology described in Chapter 3, Section 3.4 was applied. Each session opened with a participant profile, proceeded through a presentation of the framework and its underlying logic, and then opened to a structured discussion of the framework’s structural integrity, practical applicability, and analytical utility. Sessions were audio-recorded, transcribed verbatim, and anonymised in accordance with the ethics protocol.

### 6.2.2 Structural Validation: The Two Dimensions

On the framework’s foundational design, its two-dimensional construction of stakeholder groups against intelligence cycle phases, the Pilot Group’s response was substantively affirming. None of the three participants questioned the legitimacy of the underlying construction; that is, that CTI practice could meaningfully be examined as activities that distinct stakeholder groups conduct across distinct intelligence cycle phases. The four phases of the cycle (Direction, Collection, Processing, Dissemination) were accepted by all three participants as appropriate, with one observing that whilst longer cycles of seven, eight, or nine phases exist, the four-phase formulation is consistent, well known, and operationally adequate without sacrificing analytical fidelity. The military-derived genealogy of the cycle was accepted unproblematically; one participant, drawing on his own military service, explicitly endorsed the linkage between the commander’s intent at the strategic level and the cascading requirements process that flows across business and technology stakeholders.

On the horizontal dimension, the three-stakeholder matrix attracted more substantive engagement. Two participants found the three-group structure (Leadership, Business, IT) broadly serviceable, described variously as a serviceable one-size-fits-all option and as appropriately sweeping for a generic model, whilst flagging the question of whether a separate Security column was warranted. The third participant explicitly recommended the addition of Security as a fourth stakeholder column on the grounds that all major financial organisations operate Security as a fundamental operating tier whose physical, personnel, and digital tenets bear materially on CTI practice. The structural decisions that flowed from these inputs, the formal addition of the Security column for subsequent Test Group examination, and the eventual return to a three-group configuration once the Security functions were found to be analytically captured within the Technology Group, are documented in Chapter 4, Sections 4.3.2 and 4.3.4.

A separate structural concern raised by all three participants converged on the strategic-operational-tactical descriptors initially appended to the stakeholder columns. The descriptors were variously characterised as introducing interpretive confusion (because military and business uses of these terms diverge), as constraining the framework’s flexibility (because real-world CTI engagement crosses operational levels routinely), and as reinforcing a hierarchical reading that the framework was not in fact intended to assert. The descriptors were subsequently removed from the framework on these grounds, as detailed in Chapter 4, Section 4.3.4.

### 6.2.3 Practical Applicability and Analytical Utility

Beyond the structural feedback, the Pilot Group raised three substantive observations regarding the framework’s practical applicability. Each is worth recording because each anticipates findings that emerged subsequently in the case study investigation (Chapter 5) and the Phase 3 focus groups.

First, on the question of which stakeholders engage with which cycle phases, two participants observed independently that the Leadership and Business groups have, in practice, little to no engagement with the Processing phase. One participant put this point with particular clarity: practical CTI practice does not muddy the waters by involving senior management in the technical work of converting information into intelligence. The Processing phase, he argued, sits with technical staff supported by security operations capabilities, not with strategic decision-makers. This observation prefigures the inverted intelligence pattern reported in Chapter 5, in which both case organisations exhibit Direction, Collection, Processing, and Dissemination concentrated within the Technology Group, with limited substantive engagement from Leadership and Business beyond approval and consumption.

Second, the Pilot Group raised the question of feedback as a constituent element of the cycle. One participant, querying the framework’s representation of dissemination as the cycle’s terminus, argued that the absence of an explicit feedback connection from dissemination back to direction was a material structural omission. He described the missing element as a dotted line running from dissemination back to direction, and named it explicitly as feedback. This observation, which connects directly to the third structural finding reported in Chapter 5, the absence of formal feedback mechanisms across both case organisations, anticipates the very gap that the Phase 2 case studies subsequently confirmed.

Third, the framework was assessed as a useful diagnostic and developmental instrument for organisations seeking to operationalise or improve CTI practice. One participant characterised the model as the right path that needed further exploration; a second described it as a point of reference that organisations could use to structure their own thinking about what good CTI practice looks like. A reservation was nonetheless flagged: that a framework of this kind, if poorly applied, could produce ‘garbage in, garbage out’ outcomes and a false sense of capability. This reservation does not undermine the framework’s analytical utility, but it does identify an implementation risk that Section 6.7 returns to in considering the model’s practical use.

### 6.2.4 Reservations and Recommendations

Four reservations are worth recording for completeness. The first, concerning external stakeholders, was raised by two of the three participants and was substantively pursued through Test Group consultation; the eventual exclusion of an External Stakeholders column on scope grounds is documented in Chapter 4, Section 4.3.3. The second, concerning a ‘step zero’ threat model as a prerequisite to direction, was raised by one participant and remains acknowledged as an analytically valid observation that lies upstream of the cycle’s formal commencement; it is treated as context-setting rather than as a phase of the cycle itself. The third, concerning the addition of an explicit ‘actionability’ or ‘call-to-arms’ step following Dissemination, was raised by one participant; it is partially addressed by the model’s treatment of Dissemination as encompassing the contextualisation of intelligence to consumer requirements, and the residual concern is taken up in the final model specification in Section 6.7. The fourth, concerning whether risk management or third-party stakeholders warrant separate columns, is taken up in Section 6.3 in light of subsequent Test Group commentary.

In aggregate, the Pilot Group’s findings supported the framework’s structural integrity, surfaced recommendations on stakeholder-column composition and level descriptors, and anticipated empirical patterns the Phase 2 case studies subsequently confirmed. The framework was deemed robust enough to warrant the Test Group consultation of Section 6.3.

## 6.3 Test Group: Refined Framework Validation

### 6.3.1 Test Group Composition and Engagement

The Test Group comprised three senior CTI practitioners drawn from the Australian financial services sector, distinct from the Pilot Group cohort and providing an independent perspective on the revised framework that emerged from the Pilot Group consultations (see Chapter 3, Table 3.3 for full participant profiles). The participants represented executive technical leadership and senior CTI operational roles: a Chief Technology Officer with two decades of CTI and IT experience including team leadership across security operations, threat-hunting, and defence functions; a senior CTI analyst at a major Australian financial institution with roughly seven years of CTI experience embedded in a multi-tier security organisation; and a senior cybersecurity leader with multi-organisational experience and significant exposure to risk governance and business decision-making structures.

The Test Group’s brief was different from the Pilot Group’s in an important respect. Where the Pilot Group had been asked to critique an initial three-stakeholder matrix that explicitly invited augmentation, the Test Group was asked to assess a revised four-stakeholder configuration (Leadership, Business, IT, Security) that had emerged from the Pilot Group consultations, and to determine whether the model, now presented in this revised form, alongside the version 0.5 interview protocol, was fit for purpose as an analytical lens for the more demanding Phase 2 case study investigation. The methodology applied was that described in Chapter 3, Section 3.4: extended semi-structured engagement with each participant on a one-to-one basis, with an introductory framework presentation followed by structured discussion across the validation criteria. Two of the three sessions yielded full transcripts; the third was captured through detailed interview summary notes. The Test Group evidence is treated with appropriate caution where it derives from detailed summary notes rather than full transcript, although the structural findings drawn from that engagement were consistent with the fully transcribed sessions and later validation evidence.

### 6.3.2 Structural Validation: External Stakeholders and the Five-Group Question

On the framework’s structural integrity at this revised four-group state, the Test Group’s most substantively consequential finding was the proposal of a fifth stakeholder column representing External Stakeholders. The reasoning advanced, drawing in particular on the participants’ experience with critical-infrastructure regulatory environments, third-party connectivity, and intelligence-sharing relationships, was that organisational CTI practice in financial services cannot be adequately understood without reference to the substantial ecosystem of external parties through which intelligence flows. The categories named included ISACs, peer financial institutions, prudential and law-enforcement regulators, intelligence-sharing groups, government advisory bodies, and the vendor ecosystem providing both intelligence feeds and tooling.

The Test Group also raised the related observation that the diversity within the External Stakeholder category is itself substantial. The range extends from direct intelligence-sharing partners with formal exchange protocols to arms-length vendors and government bodies whose engagement mechanisms differ materially from one another. This observation directly informed the scope-management decision documented in Chapter 4, Section 4.3.3, in which the External Stakeholder category was acknowledged as substantively valid but excluded from the framework on the grounds that its inclusion would introduce unmanageable complexity within the constraints of doctoral research without proportionate analytical gain. The decision to flag external stakeholder engagement as a future research direction (Chapter 7) follows directly from the Test Group’s input.

The four-stakeholder configuration itself was otherwise endorsed. None of the three participants questioned the appropriateness of the Leadership-Business-IT-Security distinction at the structural level, nor the four-phase intelligence cycle. The structural decisions that produced the final three-group configuration are documented in Chapter 4, Section 4.3.4. The most consequential of these was the eventual removal of the Security column, once it became clear during the Test Group consultations and supervisory deliberations that security functions are largely captured within the Technology Group's CTI-relevant activities.

### 6.3.3 Empirical Anticipation: The Inverted Pattern

A significant feature of the Test Group consultations is the extent to which participants’ descriptions of CTI practice in their own organisations directly anticipated the inverted intelligence pattern that the Phase 2 case studies subsequently identified (Chapter 5). Two observations are particularly notable.

First, when invited to describe how stakeholders in his organisation engaged across the cycle, one participant stated unambiguously that Collection and Processing were wholly technology-operations activities; that Leadership engaged primarily through Direction (in setting the mandate) and Dissemination (in receiving products); and that Business engaged primarily through ad hoc consumption rather than through systematic engagement at any phase. The structure described: a Direction-setting that delegates without prescribing intelligence requirements; Collection and Processing concentrated in the Technology Group; and Dissemination that flows largely upward to consumers who receive but do not redirect, reflecting the structural pattern documented in Chapter 5 for both case organisations. That this structural pattern was named, descriptively, by a Test Group participant during the framework validation phase represents a non-trivial confirmation that the pattern observed in the case studies is not an artefact of those specific organisations but represents a more widely held shape of CTI practice in Australian financial services.

Second, a separate Test Group participant raised what amounts to a reframing of the operationalisation research question itself. CTI practice, this participant argued, is rarely consulted proactively at the point of strategic business decision-making; rather, it is engaged downstream, through formal change-management processes, after major business decisions have been taken. Where CTI is rejected or not consumed, the participant argued, the cause is rarely a CTI capability deficiency; it is more typically a ‘risk culture problem’ in which the underlying governance arrangements do not require Leadership and Business stakeholders to attend to threat-derived risk. This observation, which questions whether non-consumption of CTI is a CTI problem at all, or whether it is more properly understood as an organisational governance problem, is recorded here for completeness and is taken up substantively in the discussion in Chapter 7.

### 6.3.4 Tools and Activity Granularity

The Test Group consultations also produced finer-grained descriptive content regarding the tools used across each phase of the cycle and the activities undertaken within them. The interview summary captured for one participant, for example, identified PowerPoint and process-tracking tools at the Direction phase; threat intelligence platforms (TIPs), security information and event management (SIEM) systems, RSS readers, and Kanban boards at the Collection phase; structured analytic techniques (including Analysis of Competing Hypotheses (ACH) and the MITRE ATT&CK framework), Bayesian analysis, and visual whiteboarding at the Processing phase; and templated dissemination through SIEM-integrated reporting and STIX-formatted exchanges at the Dissemination phase. This granular content, albeit not material to structural validation in itself, was nonetheless useful in confirming that the cycle phases as described correspond to recognisable tooling and activity sets in practice, and is referenced in the cell-by-cell descriptive content of the final model presented in Section 6.7.

A further descriptive finding from the Test Group related to the manner in which activities are conducted across the cycle. One summary captured the observation that Direction is largely ad hoc with limited structural support; Collection is hybrid (combining automated TIP-driven processes with informal back-channel discussion); Processing is similarly hybrid; and Dissemination is largely automated with personalised variations for sensitive material. This characterisation is consistent with the patterns observed in both case organisations (Chapter 5) and contributes to the ‘*shadow-intelligence systems*’ noted in Ainslie et al. (2026), but may also reflect a ‘*shadow culture,*‘ as the encompassing pattern in which it sits. These themes are developed in Section 6.6.

### 6.3.5 Fitness-for-Purpose Determination

In aggregate, the Test Group’s findings supported the framework’s structural integrity at the four-group state, treated the External Stakeholder question as a scope-boundary matter rather than a structural defect, and provided descriptive content on the activities and tools of each cycle phase. Combined with the supervisory team’s scope deliberations, the consultation determined that the framework, following removal of the External Stakeholder column on scope grounds and the Security column on analytical-redundancy grounds, was fit for purpose as the analytical lens for Phase 2. The final three-group, four-phase configuration that emerged from this determination, and that served as the analytical framework for the case study fieldwork, is the configuration documented in Chapter 4, Section 4.3.4 and Table 4.8.

The remainder of the chapter (§§6.4 through 6.8) reports the Phase 3 validation of this final configuration against practitioner experience extending beyond the case organisations and beyond the Australian financial services context.

## 6.4 Focus Group 1: Validation in the Australian Financial Services Context

### 6.4.1 Focus Group Composition and Engagement

Focus Group 1 was convened in Melbourne on 25 November, 2024, on a face-to-face basis, with seven senior practitioners drawn primarily from the Australian financial services and cybersecurity consulting community, supplemented by participants from the mining and academic sectors. The session lasted approximately two hours, with scheduled breaks, and was conducted under the same ethics and recording protocols that applied to Phase 1 (§3.6.3). The slide deck (version 1.0) presented the post-case-study refinement of the stakeholder-activity process model (the three-stakeholder, four-phase configuration documented in Chapter 4 §4.3.4), augmented by a five-role specification that emerged from the case study fieldwork.

Two features of the framework presented to Focus Group 1 require brief explanation. First, the IT stakeholder column was renamed Technology, in response to recurring practitioner preference for a broader descriptor encompassing CTI analysts, security operations personnel, and technical security teams whose activities extend beyond traditional IT. Second, five recurring roles were abstracted from the case material, operating within and across the three stakeholder groups: the Board (positioned within the Leadership Group), the CISO (with positional engagement spanning Leadership and Business), the Head of Cyber Strategy or equivalent (Business, with engagement reaching into Technology), the CTI Senior Manager (Technology), and the CTI Analyst (Technology). The framework also began to surface a distinction between formally constituted CTI activities and process-management activities, the latter encompassing the informal, contextual, and governance-related work that surrounds the CTI cycle but is not itself part of it. This refinement is the version of the framework against which Focus Group 1 was asked to assess applicability. Subsequent reflection on the transcripts prompted the dropping of ‘the Board’ as a role, on the grounds that, unlike the other four, it is not a single individual but a collective body of differing engagement; this is documented in Section 6.6 and reflected in the final model at Section 6.7.

The process-management dimension warrants a word on its provenance. It does not form part of the a priori conceptual framework developed in Chapter 4, which specifies the formal stakeholder-activity model alone. It emerged from the Phase 2 case analysis, in which both organisations were observed to conduct consequential intelligence work, informal requirements, relationally based collection through peer networks, and governance-mediated communication of risk, that the formal cycle did not accommodate, drawn together as a structural regularity of both cases at Chapter 5, Section 5.4. The dimension is not itself a finding of the case studies but the analytical response to that regularity: a second layer capturing the informal, contextual, and governance-related activity that surrounds the formal cycle. So construed, it is continuous with the Chapter 2 critique that the canonical cycle is an idealisation omitting much of the informal practice through which intelligence proceeds (Hulnick, 2006). The augmented model was the version presented to the validation panels, which consolidated the dimension rather than originating it (Hulnick, 2006).

The five-role specification warrants a similar word on its provenance. It is not reported as a finding of the case studies. The two organisations named their roles differently, a divergence Chapter 5 records as principally one of nomenclature and reporting structure rather than role content (§§5.1, 5.2.1, and 5.3.1). Comparison therefore required the organisation-specific titles at Tables 5.1 and 5.3 to be generalised into descriptions capable of travelling beyond either organisation: the Head of Cyber Strategy or equivalent generalises the Cyber Security Executive at FINORG-1 and the Senior Strategy Executive at FINORG-2, and the CTI Senior Manager generalises the CTI Manager at FINORG-1 and the Senior CTI Manager at FINORG-2. Two of the five stand on a different footing. No CTI analyst was interviewed at either organisation, so the CTI Analyst role is attested through the accounts of the managers and leads who describe analysts’ work; the Board, likewise, appears as a consumer described by participants rather than as a participant in its own right. Both absences are recorded among the limitations at Chapter 8, Section 8.4.2. Generalisation across divergent conventions carries a residual risk of lost equivalence, and the specification is advanced on that understanding: it is an analytical construction placed before the validation panels for their assessment, not a finding presented to them for confirmation.

Participant composition is summarised in Table 6.1. The seven practitioners brought a combined total of 122 years of industry experience and 89 years of CTI experience. The cohort comprised executive practitioners and senior consultants from financial-sector organisations and cybersecurity consulting firms. None of the participants had been involved in Phase 1 or Phase 2, and none was employed by the case study organisations at the time of the session.

**Table 6.1 - Focus Group 1 (Australian): Participant Profiles**

| Candidate # | Role Description | Industry Experience (years) | CTI Experience (years) |
| --- | --- | --- | --- |
| FG1-P1 | Executive Cybersecurity Consultant (IRAP assessor) | 20 | 15 |
| FG1-P2 | Cybersecurity Executive (Financial Organisation) | 15 | 12 |
| FG1-P3 | Executive Cybersecurity Consultant | 17 | 12 |
| FG1-P4 | Security Executive (Consulting Firm) | 15 | 10 |
| FG1-P5 | Cybersecurity Executive (Financial Organisation) | 20 | 15 |
| FG1-P6 | Cybersecurity Manager (Financial Institution) | 15 | 10 |
| FG1-P7 | Executive Cybersecurity Consultant | 20 | 15 |

**Note**: The descriptors ‘financial institution’ and ‘financial organisation’ are used consistently with the convention adopted across this research: ‘financial institution’ designates an entity within the financial sector broadly, whilst ‘financial organisation’ designates a banking entity specifically. Roles are described at a level of generality consistent with the anonymisation protocols described in Chapter 3, Section 3.8.

The session protocol followed the structure set out at Appendix 2: introductions and contextualisation, framework presentation, and structured discussion. The lead researcher walked the group through the framework’s two dimensions, the role specification, and the cell-by-cell activity descriptions. Participants were invited to interrogate the framework and assess its applicability to their own contexts, and engaged substantively across multiple cycle phases and stakeholder roles.

### 6.4.2 Structural Validation

On the framework’s structural integrity, Focus Group 1 returned a substantively affirming assessment. The three-stakeholder construction (Leadership, Business, Technology) attracted no challenge across the two-hour session; the four-phase intelligence cycle was likewise accepted as the appropriate organising structure. The role specification within the stakeholder groups, including the explicit recognition that the CISO and the Head of Cyber Strategy have positional engagement across stakeholder boundaries, was characterised by participants as an accurate reflection of how senior cybersecurity roles actually operate in financial services. One participant’s observation, that role-holders cannot be assigned to a single stakeholder column because their actual practice spans multiple groups, was endorsed by other participants present and confirmed in their own organisational descriptions.

The process-management row attracted particular interest. The framework’s distinction between formal CTI activities and the informal, governance-related, and contextual activities that surround them was accepted by the group as a useful analytical separation. Participants extended the model’s process-management observations in several directions. One participant noted that approval of distribution lists by senior management functions as a mechanism by which information is removed from intelligence feeds before reaching the board, characterising this as a form of upward filtering that the framework’s process-management row helpfully exposes. One participant captured the mechanism in direct terms, observing that the approval of the distribution list ‘*is the way we saw data being removed out of the feed upwards*’. A further dynamic, raised in discussion and recognised by the group, was that boards are increasingly engaged directly by vendors, with vendor representatives joining boards or providing direct briefings, and that this was eroding internal CTI capability, a finding that was not anticipated in the case study work and that the focus group helped to surface.

Participants did engage critically with two structural claims. First, the framework’s depiction of the board as having no formal role in the CTI cycle was tested at length. Participants ultimately confirmed the depiction but qualified it: boards do not formally engage the cycle, but they do ask cybersecurity questions of the CISO that effectively constitute direction-setting in disguise; they do consume products of dissemination, even if not as identified intelligence products; and they do approve communications and disclosures arising from CTI activity, particularly where reputational or share-price implications arise. The framework’s process-management row was found to capture these activities adequately. Second, the framework’s exclusion of fraud-related and human-resources functions as separate stakeholders was discussed. Participants confirmed the exclusion: fraud functions, in their experience, operate in parallel to but largely separately from CTI, with information flows feeding back into CTI through different channels rather than constituting an integrated stakeholder relationship. This validated the scope decisions documented in Chapter 4, Section 4.3.

### 6.4.3 Substantive Validation: The Inverted Pattern and the CTI-as-Technology Problem

Focus Group 1’s most substantive contribution lay in its validation of the empirical findings derived through the framework’s application in Phase 2. Three findings from Chapter 5 were directly engaged with by the group, and each was endorsed in terms that strengthen the empirical claim made in that chapter.

The first concerns the inverted intelligence pattern. The lead researcher’s presentation of the case-study finding that both case organisations exhibit Direction, Collection, Processing, and Dissemination concentrated in the Technology Group with limited substantive Leadership and Business engagement, was met with what amounted to recognition rather than challenge. Several participants offered confirmatory anecdotes from their own organisational experience, and no participant disputed the pattern’s existence or characterised it as anomalous. One participant observed that CTI is often perceived as part of the Technology function and is consequently ‘hidden down in the technology department’, where its reach into business-level decision-making is limited by its organisational placement. This observation aligns directly with the structural placement issues identified in both FINORG case organisations and provides practitioner-resonance evidence that the inverted pattern may extend beyond the two case organisations.

The second concerns the absence of formal feedback mechanisms. Whilst this finding was not engaged in the systematic terms in which Chapter 5 reports it, participants returned to feedback-related observations at multiple points in the discussion: the difficulty of validating sources, the absence of formalised loops connecting consumer assessment back to producing functions, and the dependence on informal industry exchanges (described by one participant as the ‘cocktail circuit’) for the kind of cross-organisational learning that doctrine assigns to formal feedback. The picture that emerged was consistent with Chapter 5’s structural finding that the intelligence cycle, in practice, is not in fact a cycle. Other ‘provenance’ aspects associated with informally collected intelligence are discussed in Chapter 7.

The third concerns the role of legal and audit/risk committees as additional consumers and influencers of CTI. Participants noted that legal teams engage with intelligence content not for threat purposes but for exposure prediction, assessing the probability and consequences of contemplated actions in the light of intelligence inputs. Audit and risk committees were named as significant consumers of strategic CTI products, often more substantive than the board itself. These additional consumer relationships had not been a feature of the framework as presented; they emerged from the focus group as refinements to the dissemination cell of the model that warrant incorporation in the final specification (§6.7).

### 6.4.4 Refinements Recommended

Five specific refinements emerged from the Focus Group 1 discussion, each of which is taken up in the synthesis presented in Section 6.6 and incorporated as appropriate in the final model presented in Section 6.7.

- ***First***, a recommendation that the framework be supported by a definitional dictionary or style guide when applied across jurisdictional contexts. One participant noted that terms such as ‘control’, ‘risk’, and even ‘intelligence’ carry materially different meanings across countries, vendors, and business units, and that a framework intended to be transferable beyond its developmental context requires accompanying terminological discipline to retain analytical fidelity. As the participant expressed it, applying the framework across jurisdictions means that ‘you’re going to need to develop a dictionary that goes with this because … every country has their own description of what these terms mean’. This recommendation is acknowledged as material and is treated in Section 6.7 as an implementation consideration.

- ***Second***, an extension of the Dissemination cell to capture the upward-filtering and approval-control behaviours that participants described. Distribution control by senior management (the approval of who receives what intelligence) was characterised as a meaningful determinant of whether intelligence reaches the consumers most able to act on it. The framework’s process-management row was extended in subsequent analytical work to explicitly capture this dynamic.

- ***Third***, a recognition that external liaison occurs at every level of CTI seniority and is not confined to the senior practitioner roles. One participant noted that CTI Analysts, CTI Senior Managers, the Head of Cyber Strategy, and the CISO all maintain external peer relationships, and that the framework’s depiction of external engagement as a senior-role activity should be loosened to reflect this. One participant put the matter plainly, noting that external liaison is something ‘I see … at all levels of CTI from the analyst all the way through’. The final model (§6.7) reflects this refinement.

- ***Fourth***, an observation that the source-validation function within the Processing phase was under-developed in the framework as presented. Participants noted that organisations frequently lack formal mechanisms for source assessment and that the framework’s Processing cell would benefit from explicit recognition of source-validation as a constituent activity. This is incorporated in the final model.

- ***Fifth***, a concern about emerging dynamics that the framework, in its current form, does not capture: in particular, the direct engagement between vendors and boards that several participants characterised as eroding internal CTI capability. This concern is acknowledged but is treated in Chapter 7 as a substantive issue for the discussion of CTI operationalisation, rather than as a structural defect in the framework itself.

### 6.4.5 Validation Summary

Focus Group 1’s validation of the post-case-study framework was substantively affirming. The three-stakeholder, four-phase configuration was endorsed, the role specification confirmed as accurate for senior CTI roles in Australian financial services, the process-management row characterised as a useful analytical separation, and the inverted intelligence pattern reported in Chapter 5 recognised as familiar. The refinements recommended are substantive but not structural, and are incorporated in the final model at Section 6.7; concerns regarding vendor-board engagement and CTI-as-Technology placement bear on Chapter 7. The framework was deemed appropriate for further testing of cross-jurisdictional transferability, reported in Section 6.5.

## 6.5 Focus Group 2: Preliminary Cross-Jurisdictional Assessment

### 6.5.1 Focus Group Composition and Engagement

Focus Group 2 was convened via Zoom on 21 February 2025, with four senior practitioners drawn from the international financial services sector. The panel’s international composition, spanning the United States, the European Union, and the United Kingdom, was central to its analytical purpose: to assess whether the framework and the findings derived in the Australian context resonated with practitioners in different regulatory and organisational environments. The session lasted approximately two hours, with scheduled breaks, and was conducted under the same protocols as Focus Group 1, with the additional procedural element of cross-border data transfer notification under Australian Privacy Principle 8 (Chapter 3 §3.8). The slide deck used (version 2.0) was a refinement of the version presented to Focus Group 1, incorporating the recommendations and observations gathered during that session.

Participant composition is summarised in Table 6.2. The panel was smaller than Focus Group 1 but more uniformly senior: all four held executive cybersecurity or technology positions at financial institutions or in global consulting, reporting 15 years of CTI experience and between 17 and 20 years of industry experience, a combined total exceeding 60 years of CTI practice, all at the executive tier of large multinational financial institutions. Participants had no prior involvement with Phase 1 or Phase 2 of the research.

**Table 6.2 - Focus Group 2 (International): Participant Profiles**

| Candidate # | Role Description | Industry Experience (years) | CTI Experience (years) | Region |
| --- | --- | --- | --- | --- |
| FG2-P1 | CISO – Cybersecurity (Financial Institution) | 20 | 15 | USA |
| FG2-P2 | CIO (Financial Institution) | 20 | 15 | EU |
| FG2-P3 | CISO – Technology (Financial Institution/Regulator) | 17 | 15 | UK/EU |
| FG2-P4 | VP – Cybersecurity (Global Consulting Firm) | 20 | 15 | UK |

**Note:** The descriptors ‘financial institution’ and ‘financial organisation’ are used consistently with the convention adopted across this research: ‘financial institution’ designates an entity within the financial sector broadly, whilst ‘financial organisation’ designates a banking entity specifically. Roles are described at a level of generality consistent with the anonymisation protocols described in Chapter 3, Section 3.8.

The session protocol mirrored that of Focus Group 1, with a framework presentation followed by a structured discussion. Two interviewer roles were involved: the lead researcher and a supervisory observer (introduced in §6.2.1). The substantive discussion was extensive, with participants engaging substantively across all four cycle phases and across the role specification.

### 6.5.2 Structural Validation: Convergence and Variance

On the framework’s structural integrity, the international panel’s response was, in its broad strokes, congruent with that of Focus Group 1: the three-stakeholder, four-phase construction was accepted as the appropriate organising structure, and the role specification was endorsed as a recognisable representation of senior CTI roles in international financial services. Two structural variances of consequence nonetheless emerged from the discussion.

The first concerns the positional location of the CISO. In the Australian case organisations, and in the framework as presented to Focus Group 1, the CISO is depicted with engagement spanning the Leadership and Business groups, often reporting to a Chief Risk Officer, a Chief Technology Officer, or directly to a member of the executive committee. The European participant noted that, in the German banking context and frequently elsewhere in Europe, the CISO is not a member of the formal board but operates within a sub-board structure attached to the Chief Risk Officer. In the participant’s own words, ‘*the CISO is not part of the formal board, it’s part of a sub-board*’, an arrangement ‘*not uncommon in Germany, or at least in Europe*’. The participant further observed that, in such structures, the Chief Risk Officer takes direction from the CISO on threat-intelligence matters rather than the reverse, a configuration in which the formal organisational hierarchy and the substantive direction of authority on intelligence matters operate in different directions. The participant’s broader observation, that the framework should not be tied to the organisational chart because the governance structure dominates the org chart in CTI matters, is recorded here as a refinement of the framework’s interpretation rather than as a structural defect: the framework’s stakeholder groups are functional categories rather than reporting-line designations, and this characterisation is reinforced in Section 6.7.

The second concerns the relationship between roles and stakeholders. One participant proposed that the framework would be more analytically robust if it were specified in terms of roles, recognising that in smaller organisations a single individual may play multiple roles across the framework’s stakeholder groups, whilst in larger organisations roles are distributed across many individuals. The framework, as presented, assumes role-stakeholder correspondence; the participant’s recommendation is that this be relaxed to permit the model to scale across organisational sizes. The implications of this recommendation are taken up in Section 6.6.

### 6.5.3 Substantive Validation: The Risk-Conversation Ceiling

Focus Group 2’s most analytically consequential contribution was the articulation of what may be termed the ‘risk-conversation ceiling’. The observation, made by one participant and substantively endorsed by others, is that whilst CTI as a discipline operates productively within the Technology Group and engages meaningfully with the Business Group, it does not survive translation to the board level as CTI. By the time intelligence reaches the board, it has been translated into a risk-based formulation: the question put to the board is not ‘do we have good threat intelligence’ but ‘do we understand the risk appropriately’. The participant articulated this directly in stating that he had never written a board paper that contained CTI as such, but had translated CTI inputs into risk-based statements about exposure, geopolitical risk, technology risk, or financial risk. In the participant’s own words: ‘*I’ve never written a board paper that had CTI in it. I translate it all, I get rid of all the CTI stuff, and I translate that into a risk-based statement … It could be geopolitical, it could be technology risk, it could be financial, but I’m not actually talking about threat intelligence ever at the board level.’* The board, on this account, asks not ‘*do you think we’ve got good threat intelligence?’ but ‘do you think we understand the risk appropriately?’*

This observation is consequential for two reasons. First, it sharpens the inverted intelligence pattern reported in Chapter 5: the absence of substantive Leadership engagement with the CTI cycle is not merely a finding about the Australian case organisations but appears, on the international panel’s account, to be a recurring pattern in how CTI relates to board-level governance within mature financial services contexts. Second, the observation reframes the question of board-level CTI engagement from one of capability to one of translation. The board is not failing to engage with CTI; it is engaging with CTI in its translated, risk-framed form. The framework’s process-management row, with its recognition that boards operate within governance and risk structures rather than within the formal CTI cycle, captures this dynamic accurately. Whether this constitutes an analytical strength of the framework or whether it amounts to a structural concession that limits the framework’s utility for advancing CTI engagement at the board level is a question taken up in Chapter 7.

A related substantive observation concerned the boundary between CTI and incident response. One participant noted that the framework’s depiction of board approval of dissemination during major events arguably belongs more properly to incident response than to the CTI cycle, and that the framework should distinguish more clearly between the two. The observation is acknowledged: the boundary between CTI dissemination and incident-response communication is genuinely indistinct in practice, and the framework’s treatment of Dissemination encompasses both. One participant questioned whether material disclosed publicly during an incident constitutes an intelligence product at all, observing that ‘*by the time you reach … the public, it’s a comms piece. There’s no security piece’*. A comment was made reflecting a view that incident response is a ‘well-worn road’, whereas CTI, as the ‘new kid on the block’, is perceived as a ‘work in progress’. The treatment of this boundary is addressed in Section 6.7.

### 6.5.4 Regulatory Context and Cross-Jurisdictional Variance

The international panel’s discussion brought into focus several regulatory and structural variances between the Australian context within which the framework was developed and the contexts within which it would be applied internationally.

In the European context, two regulatory instruments, the Digital Operational Resilience Act (DORA) and the Network and Information Security Directive 2 (NIS2), were named as material drivers of CTI practice. Under DORA, financial institutions are required to demonstrate participation in intelligence-sharing communities such as the Financial Services Information Sharing and Analysis Center (FS-ISAC); intelligence collection is therefore not solely a matter of organisational discretion but a regulatory obligation. Dissemination, similarly, is shaped by regulatory reporting obligations to the European Central Bank (ECB) for material incidents and threat intelligence concerning specific attack vectors. The G7 principles for threat-led penetration testing were named as a globally applicable framework that incorporates a CTI element subdivided into the generic threat landscape and the targeting report. The cumulative effect of these regulatory drivers is that the Dissemination cell of the framework, and to a lesser extent the collection cell, carries a more pronounced external-stakeholder load in European jurisdictions than in the Australian context. The framework as a whole accommodates this variance rather than requiring restructuring; the practical effect is that the cell-by-cell descriptive content varies by jurisdiction even where the framework’s structural form holds.

A second cross-jurisdictional variance, noted earlier, concerns the positional location of the CISO. The variance does not invalidate the framework but reinforces the participant’s observation that the framework’s stakeholder groups must be read as functional categories rather than as organisational-chart designations.

A third observation, raised by the European participant, concerns the impact of artificial intelligence-based attack vectors on the conduct of CTI at machine speed and scale. The participant noted that the volume and velocity of AI-driven attacks materially affects how CTI is conducted at the daily operational level, with consequences for the structure and tempo of activities within the Collection and Processing phases. This observation does not constitute a critique of the framework but is recorded as an emerging concern that bears on the substantive content of CTI practice and that warrants attention in future research (Chapter 7).

### 6.5.5 Validation Summary

Focus Group 2’s validation of the framework was substantively affirming on its structural integrity, with two qualifying observations regarding the positional location of the CISO and the relationship between roles and stakeholders that refine the framework’s interpretation rather than challenge its design. The panel’s most consequential contribution was the articulation of the risk-conversation ceiling at board level, which sharpens the inverted intelligence pattern reported in Chapter 5 by suggesting that the limited Leadership engagement with CTI is not specific to the case organisations but a recurring pattern in how CTI relates to board-level governance. The session also identified material regulatory variances between the Australian and European contexts that affect the descriptive content of the framework’s cells without challenging its structural form. The framework as affirmed and refined through both focus groups, with the refinements recommended by each, is the framework synthesised in Section 6.6 and presented in its final form in Section 6.7.

## 6.6 Validation Synthesis and Model Refinement

### 6.6.1 Cross-Engagement Synthesis

This section synthesises the validation outcomes of the four engagements reported in Sections 6.2 through 6.5. Three cross-engagement findings warrant particular attention: a high degree of consensus on the framework’s structural integrity across the four engagements; the emergence of a ‘shadow culture’ theme as an analytical lens that runs through Chapter 5 and that the validation engagements illuminated and named; and a sharpening of the inverted intelligence pattern through the articulation of the risk-conversation ceiling. Table 6.3 summarises the principal validation outcomes from each engagement.

**Table 6.3 - Validation Outcomes Across the Four Engagements**

| Engagement | Structural Validation | Substantive Validation | Refinements Recommended |
| --- | --- | --- | --- |
| Pilot Group (n=3) Phase 1, Stage 1 | • Endorsed 2D construction<br>• Recommended Security column<br>• Flagged level-descriptor ambiguity | • Anticipated inverted pattern (Processing)<br>• Raised feedback-loop omission | • Add Security; remove level descriptors<br>• Consider feedback loop |
| Test Group (n=3) Phase 1, Stage 2 | • Endorsed 4-group construction<br>• Raised External Stakeholders question | • Confirmed inverted pattern descriptively<br>• Raised ‘risk culture’ reframing | • Consider External Stakeholders<br>• Provide tool/activity granularity |
| Focus Group 1 (n=7) Phase 3, Australian | • Endorsed 3-group post-case configuration<br>• Assessed five-role specification; confirmed cross-boundary positional engagement; Board later removed as a discrete role | • Confirmed inverted pattern<br>• Recognised CTI-as-Technology placement issue<br>• Identified shadow-culture activity in distribution control | • Definitional dictionary<br>• Explicit source validation<br>• External liaison at all seniority levels |
| Focus Group 2 (n=4) Phase 3, International | • Endorsed structural form; flagged CISO sub-board variance<br>• Raised roles-vs-stakeholders question | • Articulated risk-conversation ceiling at board level; raised CTI/IR boundary | • Functional vs organisational reading<br>• Jurisdictional adaptation<br>• Recognise regulatory dissemination load |

**Note:** ‘n’ denotes the number of practitioner participants in each engagement; the table summarises principal outcomes only and does not represent the full content of each session, which is reported in Sections 6.2–6.5.

On structural integrity, the four engagements returned a substantively consistent assessment. The two-dimensional construction of stakeholder groups against intelligence cycle phases was accepted across all four engagements without fundamental challenge. The four-phase intelligence cycle (Direction, Collection, Processing, Dissemination) was endorsed at every stage. The three-stakeholder configuration that emerged following Phase 1, after the addition and subsequent removal of Security and the consideration and exclusion of External Stakeholders on scope grounds, was endorsed by both Phase 3 focus groups, with the qualifying observation from the international panel that the stakeholder groups should be read as functional categories rather than as organisational-chart designations. The cumulative force of this consensus across seventeen senior practitioners and two distinct phase-stages is treated here as substantive evidence supporting the framework’s structural integrity.

On substantive validation, the four engagements provided a stepped corroboration of the empirical findings reported in Chapter 5. The inverted intelligence pattern, in which Direction, Collection, Processing, and Dissemination are concentrated in the Technology Group with limited substantive Leadership and Business engagement, was anticipated descriptively by Pilot Group participants prior to the case study fieldwork, named directly by a Test Group participant during the framework’s pre-deployment validation, recognised by Focus Group 1 participants as familiar to their own organisational experience, and extended by Focus Group 2 to the level of board-CTI relations through the articulation of the risk-conversation ceiling. The pattern’s appearance across these four non-case engagements, comprising two formative Phase 1 consultations and two independent Phase 3 focus groups, supports the proposition that the inverted pattern is a recurring structural pattern within mature financial services organisations, rather than merely an artefact of the two case organisations specifically. This cross-jurisdictional resonance is, however, preliminary. It rests on the testimony of the four international practitioners convened in Focus Group 2, and is offered as an indication that the pattern is not confined to the Australian context, not as established transferability beyond the mature financial-services settings in which the framework was developed and validated.

### 6.6.2 The Shadow-Culture Theme

A theme that the validation engagements illuminated, and that warrants discrete treatment, is what may be termed the ‘shadow culture’ of CTI practice in organisations. Ainslie et al. (2026) use the term *shadow intelligence systems* specifically, denoting parallel informal intelligence channels (off-the-record calls, peer networks) that operate alongside and substitute for formal CTI processes.

The term ‘shadow culture’ is introduced here to designate the recurring divergence between the formal, policy-codified account of CTI activity and the actual practices through which CTI work is conducted; the divergence is demonstrated extensively in the case organisations in Chapter 5 and confirmed by the validation engagements in the wider practitioner community. The two terms are complementary: shadow intelligence is one specific manifestation of the broader shadow-culture phenomenon. It arises where CTI practice is materially shaped by informal channels, relational exchanges, back-channel communication, undocumented workarounds, and governance-mediated filtering that operate outside the formal CTI operating model. The conception extends to organisational practice the established information-systems notion of shadow information technology, the unsanctioned and informal practices that arise alongside formally instituted systems (Sauerwein et al., 2018). Table 6.4 summarises its principal manifestations and the evidence from which each is drawn.

**Table 6.4 - Shadow-Culture Manifestations and Evidence Sources**

| Shadow-culture manifestation | Evidence source |
| --- | --- |
| Informal Technology-generated requirements | FINORG-1 and FINORG-2 Direction findings |
| Parallel Leadership and Business Collection | FINORG-1 and FINORG-2 Collection findings |
| Peer-network and ‘cocktail circuit’ learning | Focus Group 1 |
| Distribution filtering / upward filtering | Focus Group 1 |
| Board translation into risk language | Focus Group 2 |
| Informal analysis held in analysts’ judgement | FINORG-1 and FINORG-2 Processing findings |

The formal account is not false but incomplete: it captures what is documented while leaving unrepresented the substantial body of activity conducted informally, contextually, and outside the policy framework, the divergence Chapter 5 documents cell by cell across both cases.

The shadow-culture theme emerges from across the four engagements in several specific forms. The Pilot Group anticipated the theme in the observation that strategic decision-making does not engage CTI’s formal Processing phase but extracts intelligence from disseminated products through informal re-analysis. The Test Group named the theme in observations regarding the gap between the defined operating model and the implemented practice, and in the characterisation of CTI rejection as a ‘risk culture problem’. Focus Group 1 demonstrated the theme in the observations regarding distribution-control as upward filtering of intelligence by senior management, in the recognition of the ‘cocktail circuit’ as the substantive mechanism of cross-organisational CTI learning, and in the description of legal and audit/risk committee engagement as informal but substantive. Focus Group 2 sharpened the theme in the articulation of the risk-conversation ceiling, in which CTI is translated at the boundary of the board into a risk-framed conversation that bears the substance of CTI without naming it as such.

The framework accommodates the shadow-culture theme through its process-management dimension. The distinction between formally constituted CTI activities (the formal layer) and process-management activities (the informal, governance-related, and contextually mediated layer) provides the analytical structure within which shadow-culture activity can be represented and examined. The validation engagements confirmed the utility of this analytical separation and extended it through the specific behaviours they identified: distribution control, peer-network exchange, regulatory translation, and risk-framing at the board boundary. The shadow-culture theme is taken up substantively in Chapter 7’s discussion as a candidate analytical contribution arising from the research.

### 6.6.3 The Risk-Conversation Ceiling

The most analytically consequential observation produced by the validation arc is the articulation of the risk-conversation ceiling by the international focus group. As described in Section 6.5.3, the observation is that CTI as such does not survive translation to the board level: by the time intelligence reaches the board, it has been recast as a risk-framed conversation, with the result that the substantive content of CTI is engaged with at board level whilst CTI as a discipline is not. The panel’s account suggests the absence of direct CTI-form engagement at board level may reflect a recurring governance-translation pattern rather than a defect specific to the case organisations. The ceiling is advanced as a practitioner-grounded proposition bounded to the mature financial-services settings from which the testimony derives; its standing as a general structural feature of CTI-board relations is a matter the discussion in Chapter 7 takes up rather than presumes.

The risk-conversation ceiling sharpens the inverted intelligence pattern reported in Chapter 5 in a specific way. The framework’s representation of the Leadership Group must accordingly be read functionally rather than instrumentally: the Leadership Group engages with the substance of CTI, but in its risk-framed translation rather than its CTI form. The framework’s process-management dimension captures this dynamic; the substantive question of whether and how CTI ought to be engaged with at board level in CTI form, rather than in risk-framed translation, is reserved for discussion in Chapter 7.

### 6.6.4 Model Refinements Resulting from Validation

Six refinements to the framework flow from the validation engagements and are incorporated in the final model presented in Section 6.7.

- ***First***, the role categorisation within the stakeholder groups was revised in light of post-Focus-Group reflection on the Board categorisation. As the Focus Group transcripts made evident, the role descriptions that had been developed (CISO, Head of Cyber Strategy, CTI Senior Manager, CTI Analyst) refer in each case to specific individuals occupying defined organisational positions. The Board, by contrast, is not a single individual but a collective body whose members engage with CTI in differentiated and frequently informal ways. The Board categorisation was therefore dropped from the role specification, with board engagement represented instead through the process-management dimension at the Leadership Group level. This refinement preserves the framework’s representation of board engagement as a substantive feature of CTI operationalisation, whilst aligning the role specification with the unit of analysis (the individual role-holder) that the other categories employ.

- ***Second***, the renaming of ‘IT’ to ‘Technology’ was retained as a result of recurring practitioner preference observed across both Phase 1 and Phase 3 engagements.

- ***Third***, the strategic-operational-tactical level descriptors were permanently removed from the framework, as documented in Chapter 4, Section 4.3.4 and reaffirmed by Phase 3 participants who observed that operational-level engagement with CTI does not conform to predetermined hierarchical assignments.

- ***Fourth***, the process-management dimension was developed as a constituent element of the framework, providing the analytical separation between formally constituted CTI activities and the informal, governance-related, and contextually mediated activities that surround them. This dimension captures the shadow-culture theme described in Section 6.6.2.

- ***Fifth***, the Processing phase was extended to include explicit recognition of source validation as a constituent activity, in response to Focus Group 1’s observation that organisations frequently lack formal mechanisms for source assessment and that the framework benefits from the explicit naming of this function.

- ***Sixth***, the framework’s stakeholder groups are clarified as functional categories rather than as organisational-chart designations, in response to Focus Group 2’s observation that the framework should not be tied to the org chart because the governance structure dominates the org chart in CTI matters. As one participant put it, ‘*the governance structure is the dominating factor, not necessarily where somebody is in an org chart*’. This clarification permits the framework to be applied across organisational structures (including the European sub-board CISO configuration) without structural restatement.

### 6.6.5 Persistent Boundary Questions

Five questions raised in the validation engagements are not resolved by the framework as refined and are reserved for discussion in Chapter 7. The first concerns the External Stakeholder dimension, which was acknowledged as substantively valid but excluded on scope grounds; the international focus group’s observations regarding regulatory dissemination obligations confirm that this remains a material direction for future research. The second concerns the boundary between CTI and incident response, raised by Focus Group 2 and not fully resolved within the framework. The third concerns the relationship between roles and stakeholders for the purpose of organisational scaling, raised by Focus Group 2 with the suggestion that the framework be specified in role terms to permit application at varying organisational sizes. The fourth concerns the impact of artificial intelligence-driven threat activity on the conduct of CTI at machine speed and scale, raised by Focus Group 2 as an emerging concern. The fifth concerns the question of whether non-consumption of CTI at the board level is a CTI capability problem or a risk-culture and governance problem, raised by the Test Group and reinforced by Focus Group 2’s articulation of the risk-conversation ceiling. These five questions form part of the agenda for the discussion of theoretical and practical implications in Chapter 7.

## 6.7 The Final Stakeholder-Activity Process Model

### 6.7.1 Model Structure

The final stakeholder-activity process model that emerged from the validation arc is a two-dimensional analytical artefact comprising three stakeholder groups and four intelligence cycle phases, generating a 3×4 matrix of twelve cells, each of which is further specified as comprising both a formally constituted activity layer and a process-management layer. Within the stakeholder groups, four roles are specified: the CISO (positioned with engagement spanning the Leadership and Business Groups), the Head of Cyber Strategy or equivalent (positioned in the Business Group with engagement reaching into the Technology Group), the CTI Senior Manager (Technology Group), and the CTI Analyst (Technology Group). The Board is represented at the Leadership Group level not as a discrete role but through the process-management dimension, in recognition of its collective and governance-mediated mode of engagement with CTI. Stakeholder boundaries are functional rather than organisational-chart-bound, permitting the framework to accommodate structural variances such as the European sub-board CISO configuration without restatement. Figure 6.1 presents the high-level cell-by-cell specification. Two further features of this specification warrant emphasis. The cell descriptors are pitched deliberately at a generalisable level of abstraction, higher than that of the case-specific models of Chapter 5, so that the validated model functions as a cross-case analytical artefact rather than as a description of any single organisation; and although the stakeholder groups denote functional domains rather than positions on an organisational chart, the four specified roles denote the common organisational instantiations of those domains, individuals who may, as the cross-boundary positioning of the CISO illustrates, span more than one group. The model further incorporates feedback as a cross-cycle linkage, by which the products of Dissemination inform subsequent Direction, consistent with the canonical intelligence cycle and represented diagrammatically in Chapter 4, Figure 4.10. The linkage is a property of the cycle as a whole rather than a discrete phase and the absence of its formal instrumentation in the case organisations, reported in Chapter 5, is itself a condition the model is designed to expose.

**Figure 6.1 - The Stakeholder-Activity Process Model (Final, Validated Configuration)**

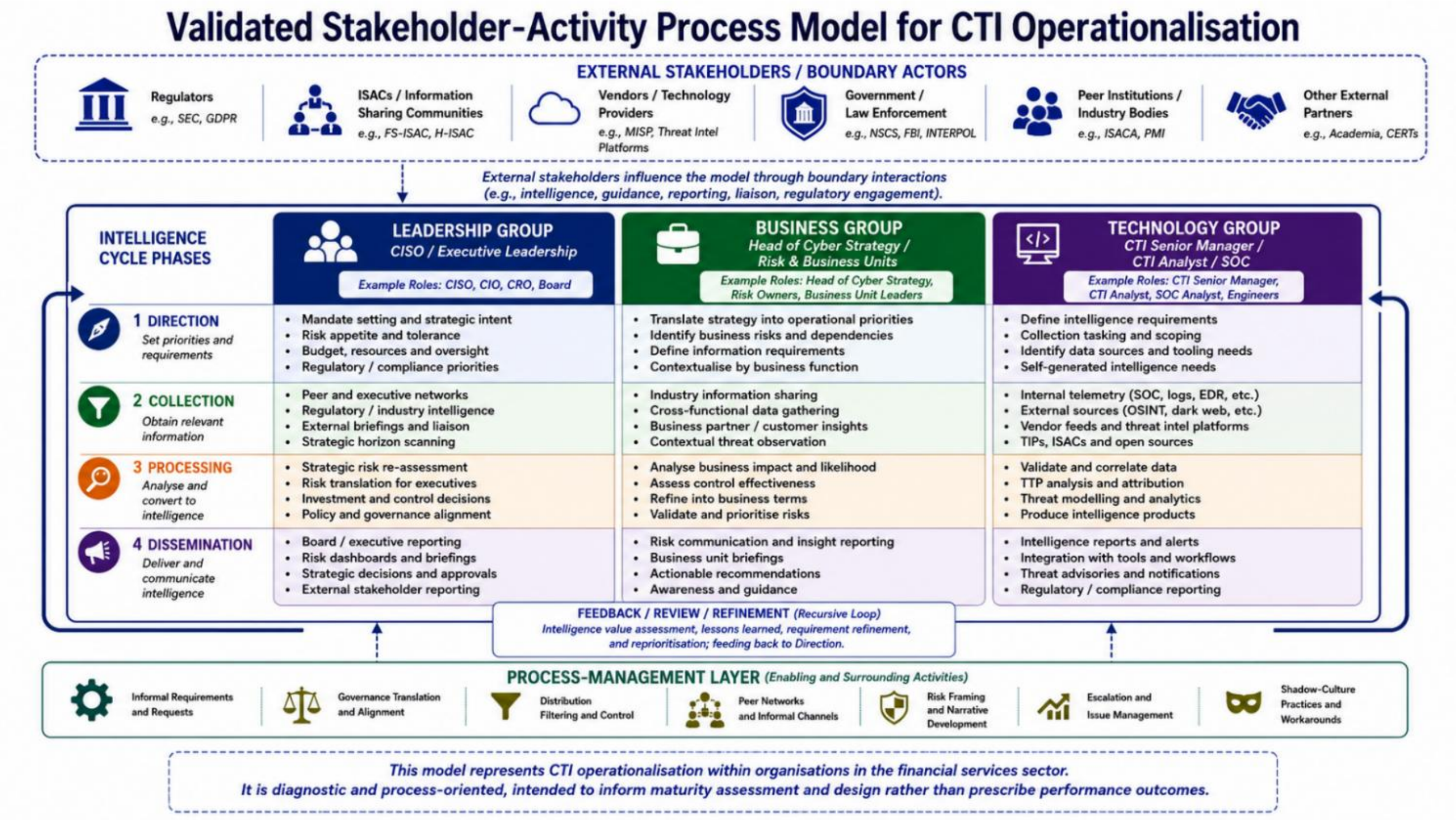

**Note**. The descriptors in each cell are summary characterisations integrating findings from Phase 2 (Chapter 5) and the refinements arising from the validation engagements.

### 6.7.2 Implementation Considerations

Four implementation considerations bear on the framework’s application in organisational settings. The first concerns terminological discipline. As Focus Group 1 observed, terms such as ‘control’, ‘risk’, and even ‘intelligence’ carry materially different meanings across countries, vendors, and business units. The framework’s analytical fidelity in any specific application depends on the disciplined definition of these terms within the organisational context to which it is applied. A definitional appendix or organisational style guide is recommended as accompanying material when the framework is used as a diagnostic instrument in practice.

The second concerns adaptation to organisational scale. The framework is specified at a level appropriate to large mature financial institutions, in which the four roles within the stakeholder groups are typically populated by distinct individuals or teams. In smaller organisations, single individuals may occupy multiple roles across stakeholder boundaries; in still smaller organisations, the framework’s stakeholder groups themselves may be collapsed into fewer organisational positions. Focus Group 2’s recommendation that the framework be read in role-functional rather than role-instantiated terms supports this scaling adaptation, with the recognition that the framework’s analytical content remains valid across organisational sizes whilst its instantiation varies.

The third concerns jurisdictional adaptation. As Focus Group 2 demonstrated, the regulatory environment within which CTI is practised varies materially across jurisdictions. Under European DORA and NIS2 obligations, intelligence-sharing community participation is mandated and material-incident reporting to the ECB is required; under the G7 threat-led penetration testing principles, the generic threat landscape and the targeting report constitute structurally distinct CTI products with regulatory significance. These jurisdictional features affect the descriptive content of the framework’s collection and dissemination cells without altering the framework’s structural form. Application of the framework in any specific jurisdiction requires the cell-by-cell descriptive content to be specified against the regulatory context of that jurisdiction.

The fourth concerns the framework’s use as a diagnostic versus a normative instrument. The framework, as developed and validated, is descriptive and diagnostic: it provides a structured representation of how CTI is operationalised in organisations and supports the identification of gaps, inconsistencies, and structural patterns of the kind documented in Chapter 5. The framework does not, in itself, prescribe how CTI ought to be practised; the normative implications of the framework’s findings, particularly the inverted intelligence pattern, the absence of formal feedback mechanisms, and the risk-conversation ceiling, are taken up in the discussion of practical implications in Chapter 7.

### 6.7.3 Boundary Conditions

The framework’s analytical scope is defined by three boundary conditions that should be borne in mind in its application. First, the framework addresses CTI operationalisation within the focal organisation. External stakeholders, including industry information-sharing organisations, regulators, vendors, and government bodies, are recognised as material to CTI practice but are not represented as a stakeholder group within the framework, on the scope grounds documented in Chapter 4, Section 4.3.3. Their influence upon CTI practice is nonetheless represented within the model, through the Collection activities that ingest regulatory, supervisory, vendor, and peer-network inputs, the Dissemination activities that discharge regulatory reporting obligations, and the process-management layer through which governance and regulatory expectations are mediated. Second, the framework distinguishes CTI from related but distinct functions. Fraud, human-resources, and incident-response functions interact with CTI but are not represented as constituent stakeholder groups within the framework. The boundary between CTI dissemination and incident-response communication, raised in Focus Group 2, is acknowledged as indistinct in practice; the framework treats the CTI cycle and incident response as adjacent but distinct processes, modelling the former and locating incident response at the Dissemination boundary as a process that both consumes CTI products and triggers CTI tasking, rather than as a constituent stakeholder group. Third, the framework was developed and validated in the context of mature financial services organisations and the senior CTI practitioners who serve them. Application beyond this context, to less mature CTI programs, to non-financial sectors, or to organisations with materially different governance structures, requires further empirical work that is beyond the scope of the present research.

### 6.7.4 Transferability

The transferability of the framework and of the findings it organises follows the interpretive logic established in Chapter 3, Section 3.9.3, and is analytical rather than statistical. No claim is advanced that the patterns reported hold across a population by sampling logic. Transferability operates instead through two complementary mechanisms: the provision of sufficient contextual description that a reader may judge whether the findings apply to a setting of their own concern, the burden of that judgement resting with the reader (Lincoln & Guba, 1985); and analytical generalisation to theoretical propositions, the replication of the core pattern across the two case organisations lending it analytical rather than statistical force (Yin, 2018).

The Phase 3 validation provides preliminary transferability evidence at two levels. The Australian focus group, which included participants from the mining and academic sectors alongside financial services, offered a preliminary test of sectoral breadth; the international focus group, spanning European, United Kingdom, and United States institutions, offered a preliminary test of cross-jurisdictional resonance within financial services. In both, senior practitioners recognised the core patterns as faithful to their own experience. This evidence establishes preliminary practitioner resonance rather than global generalisability, and the framework and findings are positioned accordingly.

Transferability is not uniform across the elements of the research, and it is useful to distinguish three levels. The framework, as a two-dimensional analytical and diagnostic instrument whose stakeholder groups are defined functionally rather than by organisational chart, is the most readily transferable element, being designed to accommodate structural variance of the kind documented in Section 6.7.1. The findings, including the inverted intelligence pattern, the shadow-culture theme, and the risk-conversation ceiling, transfer as analytically generalisable propositions that practitioners in comparable contexts may recognise and test, rather than as claims of identical operation. The recommendations developed in Chapter 7 transfer as reader-judged guidance whose applicability each organisation must assess against its own maturity, sector, and governance arrangements. In every case the boundary conditions set out in Section 6.7.3 apply: the framework was developed and validated in the context of mature financial services organisations, and application beyond that context, to less mature CTI programs, to non-financial sectors, or to organisations with materially different governance structures, requires further empirical work. Table 6.5 summarises this differentiated position.

**Table 6.5 - Transferability of the framework, findings, and recommendations**

| Element | What transfers | Boundary and qualification |
| --- | --- | --- |
| Framework (stakeholder-activity process model) | The 3×4 structure, the activity and process-management layers, and the functional definition of stakeholder groups, offered as a diagnostic and developmental instrument | Validated in mature financial services; application to less mature functions, other sectors, or materially different governance requires further empirical work |
| Findings (inverted intelligence pattern, shadow culture, risk-conversation ceiling) | Analytically generalisable propositions that practitioners in comparable contexts may recognise and test | Analytically, not statistically, transferable; cross-jurisdictional resonance is preliminary and is not evidence of global generalisability |
| Recommendations (Chapter 7 practical implications) | Reader-judged guidance and a diagnostic frame for improvement | Applicability is context-dependent and strongest within mature regulated financial services; each organisation must judge fit against its own maturity, sector, and governance |

## 6.8 Model Contribution and Positioning

### 6.8.1 Distinguishing Contribution

The validated stakeholder-activity process model presented in Section 6.7 makes three claims to contribution. The first is empirical: the framework is grounded in two in-depth case studies of mature CTI programs at large Australian financial institutions, refined through Phase 1 expert consultation and assessed through Phase 3 practitioner focus groups spanning Australian, European, United Kingdom, and United States contexts. The empirical foundation comprises seventeen senior practitioners across the validation engagements, supplemented by the Phase 2 case study fieldwork reported in Chapter 5. To the author’s knowledge, and on the basis of the structured literature review reported in Chapter 2, the framework is the first stakeholder-activity process model of CTI operationalisation in the financial services sector to be developed through this stepped, empirically grounded methodology.

The second is structural. As the literature review in Chapter 2 documented, existing CTI frameworks tend to address either the process dimension (the intelligence cycle, the CTI lifecycle, structured analytic techniques) or the stakeholder dimension (responsibility-assignment matrices, governance frameworks), but rarely both simultaneously. Ainslie et al. (2023), in setting out a CTI research agenda for the financial services sector, called explicitly for the development of stakeholder-activity process models combining horizontal stakeholder roles with vertical intelligence cycle phases as a basis for studying and improving CTI practice. The present framework answers that call directly. The two-dimensional construction permits the simultaneous examination of who does what at which stage of the CTI process, and supports the identification of structural patterns, such as the inverted intelligence pattern reported in Chapter 5, that would not be visible to a single-dimensional analysis.

The third is conceptual. The framework introduces and formalises two analytical concepts that arose through the empirical and validation work and that warrant separate articulation in Chapter 7. The first is the shadow-culture or shadow intelligence system distinction between formally constituted CTI activities and process-management activities, which provides the analytical structure within which the gap between policy and practice in CTI operationalisation can be examined. The second is the risk-conversation ceiling, which articulates a structural feature of how CTI relates to board-level governance and which sharpens the inverted intelligence pattern from a finding-about-cases to a structural proposition about CTI-board relations.

### 6.8.2 Practical Utility

The framework is intended for use as a diagnostic and developmental instrument by organisations seeking to operationalise or improve their CTI capabilities. Validation engagement participants characterised the framework variously as a ‘point of reference’ against which an organisation might assess its own CTI practice, as a structured starting point for organisations seeking to build CTI capability from a low baseline, and as a diagnostic against which mature CTI programs might identify structural gaps. The framework supports each of these uses without prescribing a single mode of application. The implementation considerations described in Section 6.7.2, terminological discipline, scaling adaptation, jurisdictional adaptation, and the diagnostic-versus-normative distinction, apply in each case.

### 6.8.3 Forward to the Discussion

The validated framework, the empirical findings derived through its application, and the analytical themes that emerged through the validation arc together constitute the empirical and conceptual base on which the discussion in Chapter 7 builds. Five questions in particular are taken forward to that chapter: the implications of the inverted intelligence pattern for the operationalisation of CTI in organisational practice; the analytical and theoretical significance of the shadow-culture distinction; the implications of the risk-conversation ceiling for board-level CTI engagement; the relationship between CTI and adjacent functions, including fraud, incident response, and risk governance; and the directions for future research that the framework’s scope-bounding decisions and the validation engagements’ emerging concerns identify. The contribution of the research, the validated stakeholder-activity process model, and the associated theoretical and practical insights into CTI operationalisation, is developed in those terms across Chapter 7.

# Chapter 7
# Discussion

## 7.1 Introduction

This chapter discusses the empirical and conceptual contributions of the research, drawing on the case study findings reported in Chapter 5 and the validation engagements reported in Chapter 6. The inquiry asked how organisations operationalise cyber threat intelligence, and pursued the question through the three-phase sequential design set out at Chapter 3. Across the three phases, seventeen senior practitioners, fourteen case study participants, and two case organisations have contributed the material the present chapter develops.

The principal empirical finding of the research is that mature CTI programs in regulated financial services operate according to an inverted intelligence model. Direction does not flow from senior decision-makers downward to producing functions as intelligence doctrine prescribes; rather, intelligence requirements are generated within the Technology Group and pushed outward and upward to operational, tactical, and strategic consumers. This pattern was initially discovered in the FINORG-1 case study and, on deeper investigation, was confirmed in the FINORG-2 case study and reported by Ainslie et al. (2026). It was prefigured in the Phase 1 consultations before the case study fieldwork began, in the terms Section 7.2.2 records. Furthermore, it was recognised by the Australian focus group as familiar to its participants’ own organisational experience and extended by the international focus group to the relationship between CTI and board-level governance through the articulation of what this thesis terms the risk-conversation ceiling. The cumulative force of this evidence supports the claim that the inverted intelligence model is a recurring structural pattern within the mature regulated financial-services contexts examined in this study, rather than an artefact of a particular organisation’s dysfunction. It is plausibly shaped by transnational regulatory, professional, and mimetic isomorphic pressures, and culminates, at the board boundary, in the translation of CTI into risk-framed governance discourse.(2026)

The chapter’s organising logic follows Radeke’s (2010) three-level architecture for process-theoretic case research, which separates the documentation of processual sequences from the analysis of their causal conditions and their outcomes. Chapter 5 documented the processual sequences, the cell-by-cell activity of stakeholder groups across cycle phases in two organisations, and Chapter 6 established the structural integrity of that documentation. The present chapter takes up the remaining two levels: the causal conditions that produce the inverted pattern, and the analytical, theoretical, and practical outcomes that follow from it. Section 7.2 establishes the inverted pattern as a structural feature of CTI operationalisation in regulated financial services, drawing together the cross-case and cross-engagement evidence that supports this claim. Section 7.3 examines the structural drivers of the inverted pattern: the positioning of CTI as an operational rather than strategic function, the semantic boundary between Business and Technology stakeholders, technology amplification, and the systematic absence of feedback mechanisms. Section 7.4 develops the risk-conversation ceiling as a structural property of CTI-board relations and considers its implications. Section 7.5 articulates the broader shadow-culture phenomenon of which Ainslie et al.’s (2026) shadow intelligence systems are one specific manifestation. Section 7.6 takes up the reframing question raised by the Test Group: whether the non-consumption of CTI is a CTI problem or a governance problem. Section 7.7 examines the production of curated intelligence and the capability illusion it generates. Section 7.8 articulates the chapter’s contributions to theory across four domains. Section 7.9 considers the practical implications for organisations seeking to operationalise CTI more effectively. Section 7.10 closes by signposting the conclusion in Chapter 8.

Two framing observations bear on the chapter as a whole. The first concerns the methodological posture the discussion adopts. The arguments are process-theoretic in form: they explain how the inverted pattern unfolds across stakeholder groups and cycle phases, why structural conditions produce it with predictable regularity, and what its dynamics entail for organisations seeking to address it. The renewed attention to process theory in information systems research (Alsubaie, Ahmad, et al., 2025; Niederman, 2021; Pentland et al., 2017) supplies the register. Process theory, as Pentland et al. (2017) put it, captures ‘reality in flight’ in a way variance approaches do not, and the inverted model, the shadow culture, and the risk-conversation ceiling are phenomena of exactly that kind.

The second concerns the relationship between this chapter and Ainslie et al. (2026). The published paper reports the FINORG-2 case study and develops the inverted intelligence model, the broken feedback loop, the Business-Technology semantic boundary, the institutional isomorphism account of CTI positioning, and the curated intelligence concept. The thesis extends each of these contributions in three respects. The empirical base is broader, two cases rather than one, supplemented by four validation engagements absent from the published work. Two conceptual contributions are added that the paper does not contain: the risk-conversation ceiling, articulated by the international focus group, and the shadow culture, introduced at Chapter 6, Section 6.6.2 as the encompassing pattern of which the published shadow intelligence systems are one manifestation. Third, the institutional isomorphism argument is sharpened from a national-jurisdictional claim about Australian financial services to a transnational claim about regulated financial services more broadly, supported by the international focus group’s engagement with regulatory contexts in Europe, the United Kingdom, and the United States. Where the chapter cites the published paper, it does so to acknowledge prior treatment and to mark where the thesis advances on it.

The discussion advanced in this chapter makes structural claims about the operationalisation of cyber threat intelligence in mature regulated financial services, grounded in two Australian case studies and validated through practitioner engagements across Australian and international financial services contexts. These claims are analytically transferable rather than statistically generalisable. The chapter does not claim that the inverted intelligence model operates identically across all sectors, in immature CTI functions, or in organisations with materially different governance structures, nor that regulatory isomorphism alone produces the pattern. It identifies, rather, a set of recurring structural patterns and a plausible set of mutually reinforcing drivers that warrant further research beyond the present setting.

## 7.2 The Inverted Intelligence Model: Cross-Case Confirmation and Cross-Jurisdictional Extension

### 7.2.1 The Empirical Pattern

The inverted intelligence model is the principal empirical finding of the research. The model describes a CTI practice in which the four phases of the intelligence cycle are concentrated within the Technology Group, with the Leadership and Business Groups engaging the cycle only at its endpoints, (occasional ad hoc tasking at Direction; consumption of intelligence products at Dissemination), and not at all in its analytical core (Collection and Processing). The pattern reverses the doctrinal expectation, in which strategic direction cascades from senior decision-makers downward to producing functions and intelligence products are drawn upward to consumers in answer to articulated requirements (Australian Army, 2018; UK Ministry of Defence, 2023; U.S. Joint Chiefs of Staff, 2013). The empirical reality, in both case organisations and in the practice described by the eleven independent practitioners of the Phase 3 validation engagements, is that direction is generated bottom-up within the Technology Group, whereby intelligence is pushed outward and upward to consumers who did not articulate requirements for it. A comparable inversion has been reported in information security governance, where security strategic context developed bottom-up in the absence of guidance from corporate-level mission statements (Maynard, Tan, Ahmad, & Ruighaver, 2018). That the pattern recurs in an adjacent security domain is consistent with the claim that the inversion is structural rather than specific to the CTI function.

The pattern was reported in Ainslie et al. (2026) on the basis of the FINORG-2 case study, where the Senior CTI Manager’s candid statement, namely that the function does not get the direction, captured the foundational void at the head of the cycle. Chapter 5 of this thesis documents the same pattern at FINORG-1, where the CTI Manager’s parallel observation, that without an intelligence lead the analysts each pursue what they take to be the most important work, reproduces the FINORG-2 finding from a different organisation and a different participant set. That two independent case organisations exhibit the same structural pattern is the first piece of evidence that the inverted pattern is not specific to the organisation in which it was first observed.

The cross-case evidence is reinforced by the cascading structural effects that follow from the absent Direction. Chapter 5 documented these effects phase by phase in both organisations: Collection broadly sourced but unmanaged against requirements; Processing competent at the analyst level but lacking structured methods, source evaluation, and institutional collation; Dissemination well-developed but decoupled from feedback. The pattern is not a single deficiency at one phase of the cycle, but a coherent structural reorientation that propagates through the cycle as a whole, and the propagation is observed consistently across the two case organisations.

### 7.2.2 Validation Across Four Engagements

Beyond the cross-case evidence, the inverted pattern was prefigured in the two formative engagements of Phase 1 and independently corroborated in the two Phase 3 focus groups reported in Chapter 6. The engagements are not equivalent in evidential standing (§6.1.2), and the distinction is observed throughout what follows. The Pilot Group, consulted prior to the case study fieldwork, anticipated the pattern in two specific observations: that the Leadership and Business Groups have, in practice, little to no engagement with the Processing phase; and that the absence of an explicit feedback connection from Dissemination back to Direction is a material structural omission. Both observations prefigured findings that the case study work subsequently confirmed.

The Test Group, consulted at the conclusion of Phase 1, named the pattern descriptively. One participant, articulated a structure indistinguishable from the pattern that Chapter 5 subsequently documented at FINORG-1 and FINORG-2: Direction-setting that delegates without prescribing intelligence requirements; Collection and Processing concentrated in the Technology Group; Dissemination flowing largely upward to consumers who receive but do not redirect. That the pattern was named in this way, before the case study fieldwork commenced, is significant for the research, though not as corroboration. The Test Group was a formative engagement whose participants contributed to the framework’s construction, and its evidential standing is developmental rather than independent. Its significance is that the configuration was already apparent to an experienced practitioner outside the case organisations before the instrument that subsequently documented it had been deployed.

Focus Group 1, the Australian validation panel, recognised the pattern as familiar to its participants’ own organisational experience. The lead researcher’s presentation of the case-study finding was met with confirmatory anecdotes rather than challenge, and one participant’s observation that CTI is often hidden down in the technology department, where its reach into business-level decision-making is constrained by its organisational placement, concisely captured the structural placement issue that drives the pattern. No participant in the Australian panel disputed the existence of the pattern or characterised it as anomalous.

Focus Group 2, the international validation panel of four senior practitioners, neither disputed the pattern nor characterised it as a peculiarity of the Australian regulatory or organisational context. To the contrary, the international panel extended the pattern to the relationship between CTI and board-level governance by articulating the risk-conversation ceiling: the observation that CTI, as such, does not translate to the board level but is recast there as a risk-framed conversation. That extension is taken up substantively in Section 7.4. The international panel’s testimony provides preliminary evidence that the inverted pattern resonates beyond the Australian regulatory context, at least within comparable mature financial services settings.

### 7.2.3 From Case-Specific Finding to Structural Claim

The cumulative weight of the cross-case and cross-engagement evidence supports an empirical claim stronger than any single piece of evidence, and stronger than the Ainslie et al. (2026) paper was in a position to make from a single case. The inverted intelligence model is observed in two independent case organisations;

recognised by an Australian focus group of seven senior practitioners; and extended by an international focus group of four senior executives spanning three additional jurisdictions. Across these eleven independent non-case practitioner perspectives, the inverted pattern is consistently present and is not characterised by any practitioner as anomalous, idiosyncratic, or limited to the case organisations in which it was originally observed. The Phase 1 engagements prefigured the pattern, as Section 7.2.2 records, but they are not counted here. Their participants contributed to the construction of the instrument through which the pattern was subsequently documented, and a single observation cannot serve both as the origin of an insight and as independent evidence for it. The claim advanced is accordingly narrower than the aggregate of all four engagements would allow, and it is the more secure for being so.

Taken together, the evidence supports the claim that the inverted intelligence model is a recurring structural pattern within the mature regulated financial services contexts examined in this study, rather than an artefact of a single organisation’s dysfunction. ‘Structural’ is intended here in a specific sense: the pattern is produced by features of the organisational, regulatory, and professional context within which CTI is practised, rather than by deficiencies in any individual program’s capability, resourcing, or governance. The structural drivers that produce the pattern, which Section 7.3 examines in detail, operate consistently across the case organisations, the wider practitioner community, and jurisdictions. Where they vary, they vary in the descriptive content of CTI activity at the cell level (the regulatory drivers operating in European jurisdictions differ from those in Australia) rather than in the structural form of the pattern itself.

#### 7.2.3.1 Regulatory drivers

Three further observations bear on the cross-jurisdictional dimension of the claim. The first is that the regulatory environments within which CTI is practised internationally vary materially in their specifics whilst converging in their structural effect on CTI positioning. Australian financial institutions operate under APRA Prudential Standard CPS 234 (2019), which mandates information security capabilities positioned within operational risk frameworks. European institutions operate under the Digital Operational Resilience Act (DORA)[3] and the Network and Information Security Directive 2 (NIS2)[4], which mandate participation in intelligence-sharing communities and impose regulatory reporting obligations to the European Central Bank. The G7 principles for threat-led penetration testing operate as a globally applicable framework. The net effect is that CTI positioning, intelligence-sharing formality, and dissemination obligations are shaped by regulatory architecture in materially similar ways across the jurisdictions covered, even where the instruments differ.

#### 7.2.3.2 Certification practices and global networking

The second observation is that the professional networks, certifications, and benchmarking practices that shape CTI staffing and operational approach are themselves transnational. The principal professional infrastructures fall into three categories. The certification and accreditation bodies include ISC2, which administers the Certified Information Systems Security Professional (CISSP); ISACA, which administers the Certified Information Security Manager (CISM) certification; and the Council of Registered Ethical Security Testers (CREST), which accredits the threat-led penetration testing programs the G7 principles set out and the threat intelligence-based ethical red-teaming TIBER-EU framework. The incident-response co-ordinating bodies include the Forum of Incident Response and Security Teams (FIRST). The intelligence-sharing communities include FS-ISAC and the peer-bank intelligence-sharing communities that the Pilot Group and Focus Group 1 participants described. All operate across jurisdictional lines and propagate consistent professional norms. The transnational character of these professional structures provides one mechanism through which structural similarity is produced across jurisdictions.

#### 7.2.3.3 Isomorphic pressure on structural design

The third observation, which sets up the analysis of structural drivers in Section 7.3, is that the convergence the validation engagements observed is consistent with what institutional theory would predict. Following

[3] DORA - https://www.digital-operational-resilience-act.com/

[4] NIS2 - https://www.nis-2-directive.com/

DiMaggio and Powell’s (1983) typology, the pressures that produce structural similarity in CTI configurations across regulated financial services operate through coercive isomorphism (regulatory mandates), normative isomorphism (professional certifications and standards), and mimetic isomorphism (peer benchmarking under conditions of uncertainty). Ainslie et al. (2026) developed this argument from the FINORG-2 case to establish the likely prevalence of the inverted pattern within Australian financial services. The cross-jurisdictional evidence the thesis brings to bear extends the argument: the isomorphic pressures associated with the pattern appear not to be nationally bounded but to operate transnationally through stacked regulatory regimes (APRA, Basel, SOX, DORA, NIS2, TIBER-EU, G7) and transnational professional infrastructures, although further research would be required to isolate the specific effect of each regime within the jurisdictional and legal context in which it applies, and the evidence is consistent with an institutional-isomorphism explanation rather than proving the independent causal effect of each regulatory regime. The structural claim about the inverted pattern thereby acquires a stronger institutional warrant than the single-case study could provide.

With the empirical pattern established and its scope clarified, the chapter turns to the question of why the pattern emerges with such structural regularity. Section 7.3 examines the four causal conditions that produce the inverted intelligence model in mature regulated financial services: Each of these conditions has been documented at the case level in Chapter 5 and confirmed at the practitioner level in Chapter 6; the present discussion takes them up as structural drivers and traces their causal logic.

## 7.3 Structural Drivers of the Inverted Pattern

Section 7.2 characterised the inverted intelligence model as a recurring structural pattern within the mature regulated financial services contexts examined, rather than an organisation-specific dysfunction. The present section examines the structural drivers that produce the pattern with such regularity. Four drivers are taken up in turn: the operational positioning of CTI within the Technology Group, which prevents it from supporting strategic decision-making; the semantic boundary between Business and Technology stakeholders, which inhibits the knowledge transfer doctrine assumes; the role of technology platforms in institutionalising the bottom-up pattern; and the systematic absence of feedback, which prevents the iterative learning doctrine prescribes. Ainslie et al. (2026) developed these four threads from the FINORG-2 case study; the present discussion extends each of them with the cross-case and cross-jurisdictional evidence the thesis brings to bear.

### 7.3.1 The Operational Positioning of CTI

The first structural driver is the positioning of CTI as an operational function within the Technology Group rather than as a strategic capability supporting senior decision-making. Both case organisations exhibit this positioning, with CTI reporting through technology operations chains rather than directly to executive leadership. The structural consequence is straightforward: the CTI function is denied direct engagement with the strategic conversations whose informational needs it ought to serve, and its outputs reach Leadership only through the translational intermediation of the CISO.

The CISO thereby becomes, in Ainslie et al.’s (2026) formulation from FINORG-2, a structural separator rather than an integrator: present at the boundary between Technology and Leadership, but obliged by that position to translate CTI products out of CTI form before they reach the strategic level. The pattern is observed identically at FINORG-1 and was endorsed by Focus Group 1 participants as accurate to their own organisational experience. The finding qualifies the normative account of the CISO as an organisational strategist responsible for aligning security with business objectives (Maynard, Onibere, & Ahmad, 2018). In the case organisations, the boundary position that such accounts treat as an integrating vantage point functions instead as a point of translation and attenuation. A similar separation has been documented for incident response teams, whose technical orientation toward containment and recovery limits their contribution to the wider organisational security function (Ahmad, Hadgkiss, & Ruighaver, 2012). The CTI functions examined here exhibit a comparable confinement to the operational layer.

The forces that produce this positioning are predominantly institutional rather than organisational. Following DiMaggio and Powell’s (1983) typology of isomorphic pressures, the case organisations’ placement of CTI within the Technology Group reflects the cumulative effect of three convergent mechanisms. Coercive isomorphism arises from regulatory mandate: APRA Prudential Standard CPS 234 (2019) positions information security capabilities within operational risk frameworks, with the practical effect that CTI, as an information security capability, is likewise positioned. Basel Committee, (2021), guidance on operational resilience reinforces this positioning by framing cyber threat intelligence as a technical risk management function. Normative isomorphism arises from professional infrastructure: the certification regime producing senior practitioners, the sharing communities through which CTI knowledge propagates, and the benchmarking practices by which organisations assess their maturity all reproduce a shared understanding of what CTI ought to look like and where it ought to sit. Mimetic isomorphism arises from the conditions of uncertainty under which CTI programs were initially built: when the practice was novel, and the criteria for effective performance were unclear, organisations adopted the structural patterns of peers perceived as successful, with the consequence that early structural choices have propagated across the sector.

The Australian regulatory environment within which the case organisations operate carries additional coercive force that warrants explicit treatment. The Security of Critical Infrastructure Act 2018, substantially expanded in 2021 and 2022, designates the major Australian banks as critical infrastructure assets and imposes obligations that include mandated information-sharing arrangements and government intervention powers. The legislative detail is not pursued here; what matters for the argument is that the obligations attach to the sector as a whole and are not elective. The FINORG-2 CISO characterised the recent Australian regulatory expansion as a journey through which compliance-driven security obligations have proliferated across previously unregulated industry sectors. The cumulative effect on the case organisation, in his observation, was both an operational burden and, paradoxically, an opportunity to leverage compliance investment toward strategic capability through the institutional warrant provided by the regulatory regime. Beyond the prudential and critical-infrastructure regimes, the International Organization for Standardization’s ISO/IEC 20000 series and ISO/IEC 27000 series operate as the dominant industry-recognised standards through which normative isomorphism propagates organisational practice; they are, in practical effect, the reference frame against which organisational practice is benchmarked, audited, and certified. The combination of SOCI-driven coercive pressure and ISO-driven normative pressure, together with the APRA prudential regime, produces a particularly dense, standards-driven regulatory environment within which Australian financial-services CTI is positioned. The structural pattern the chapter has examined is the predictable outcome of that density.

The cross-jurisdictional evidence extends this institutional account in two respects. The first concerns the regulatory stack to which multinational financial institutions are subject. Ainslie et al. (2026) identified APRA CPS 234 and Basel III as the principal coercive drivers operating on Australian financial institutions. The international focus group surfaced further weight: DORA, NIS2, European Central Bank reporting obligations for material cyber incidents, and the G7 principles for threat-led penetration testing. United States-listed multinational institutions operate under the additional compliance burden of Sarbanes-Oxley, which the FINORG-2 CISO characterised as ‘a more demanding compliance achievement for a financial institution than APRA CPS 234 or Basel III’. The coercive forces shaping CTI positioning operate transnationally, through overlapping rather than competing regimes. An institution operating across multiple jurisdictions is subject to all of them at once, so the structural similarities they produce are reinforced rather than fragmented across borders.

The second extension concerns the role of regulatory architecture in dictating the form, as well as the placement of CTI activity. While APRA CPS 234 (2019) mandates information security capabilities within operational risk frameworks, DORA and NIS2 mandate participation in intelligence-sharing communities such as FS-ISAC and impose regulatory reporting obligations on the dissemination phase of CTI activity. The G7 threat-led penetration testing principles formalise the distinction between the generic threat landscape and the targeting report as structurally distinct CTI products with regulatory significance. These instruments shape not only where CTI sits but what it does at the cell level, with particular load on collection and dissemination.

What varies across jurisdictions is the descriptive content of the cells, not the framework that organises them, which bears on the claim to transferability taken up at Chapter 6, Section 6.7.4.

The implication for the inverted pattern is direct. If CTI is positioned as an operational function rather than as strategic decision-support, and if the pressures producing that positioning are transnational, regulatory, and reinforced by professional infrastructure, then the absence of substantive Leadership engagement is not a deficiency to be corrected by improved CTI practice. It is a structural consequence of where the function sits. The Leadership void that the case studies document, and that the validation engagements confirm, is produced by the institutional forces that determined CTI’s organisational placement. This conclusion has implications for the practical utility of the framework, which Section 7.9 develops, and for whether non-consumption of CTI is properly a CTI problem, which Section 7.6 takes up.

### 7.3.2 The Business-Technology Semantic Boundary

The second structural driver is the semantic boundary between Business and Technology stakeholders, which inhibits the knowledge transfer assumed by intelligence doctrine. Carlile’s (2004) integrative framework for managing knowledge across boundaries distinguishes three forms of boundary that information must traverse to reach productive use. Syntactic boundaries arise where parties speak different technical languages and require a shared lexicon to communicate; the requisite work is translation. Semantic boundaries arise where parties hold different interpretive understandings of the same terms and require contextual common ground to communicate; the requisite work is transformation rather than translation, since the meanings as well as the words must be aligned. Pragmatic boundaries arise where parties hold different interests and require negotiation to reconcile their stakes.

The boundary observed between Business and Technology stakeholders in the case organisations is not principally syntactic. Both groups can be supplied with shared technical glossaries, and both have access to the same threat intelligence platforms and reporting infrastructure. The boundary is semantic in Carlile’s sense: the Business Group reads CTI products through the interpretive frame of business risk, market exposure, and operational continuity; the Technology Group produces CTI through the interpretive frame of threat actor capability, attack vector taxonomy, and technical control efficacy. The same intelligence content carries different meaning and different implications for action when read through these two frames. The Strategy and Research Executive at FINORG-2, in observing that intelligence content must be translated to the cyber risk profile of business divisions before it becomes actionable, captured this dynamic; the formulation, however, understates the work involved. What the Business Group performs at the boundary is transformation in Carlile’s sense, the recasting of CTI content into a business-frame in which the Technology Group did not generate it.

The structural consequence of the semantic boundary is that the Business Group cannot articulate intelligence requirements in the technical terms the Technology Group requires for collection-management, and the Technology Group cannot translate technical intelligence into the strategic-risk terms the Business Group requires for decision-support. Both case organisations document this dynamic: the Business Operations Executive at FINORG-2 noting that the organisation was not very good at articulating intelligence requirements; the parallel FINORG-1 finding that intelligence requirements emerge through ad hoc requests from the Business Group rather than through systematic specification. The Senior CTI Manager’s statement that the function does not know how to ask the right questions captures the inverse face of the boundary: the producer cannot elicit requirements from a consumer who lacks the interpretive frame within which to articulate them. The result is a coordination failure that Direction-phase activity cannot resolve through better practice.

Crossan et al.’s (1999) organisational learning framework provides the further analytical resource. The framework conceptualises organisational learning as four processes, intuiting, interpreting, integrating, and institutionalising, operating across three levels, the individual, the group, and the organisation, and running in two directions: feed-forward, in which individual learning is exploited at the organisational level; and feedback, in which institutionalised learning is explored at the individual level. For organisational learning to take hold, both flows must operate. The semantic boundary between Business and Technology stakeholders disrupts both flows in CTI practice. Feed-forward is disrupted because the individual learning that occurs within the Technology Group regarding threat actor activity, vulnerability landscape, and analytical method does not propagate to organisational-level interpretation and integration; it remains within the producing function. Feedback is disrupted because the institutionalised strategic priorities of the organisation, expressed in board-level risk appetites and strategic objectives, do not propagate downward to individual analyst-level practice; they remain at the Leadership level, mediated only by the CISO’s translational role. The CTI function thereby becomes structurally isolated from the organisational learning system; it produces and consumes intelligence within itself.

The cross-jurisdictional evidence reinforces this analysis rather than qualifying it. Focus Group 2’s articulation of the risk-conversation ceiling, taken up substantively in Section 7.4, can be read as the boundary phenomenon at its most acute: at the boundary of the board, CTI does not survive as CTI but is recast in a different frame altogether. The semantic boundary is not a feature of any one organisation’s practice but a structural property of how CTI relates to organisational decision-making in regulated financial services. The boundary is reproduced in different forms at different organisational levels; between Technology and Business at the operational level, between Business and Leadership at the strategic level, and at the highest reach, between any of these and the board itself. The implication for the inverted pattern is that the bottom-up flow the case studies documented is not merely a Direction-phase problem; it is sustained at every cycle phase by the boundary structure that prevents knowledge from moving in the direction doctrine prescribes.

### 7.3.3 Technology Amplification of the Bottom-Up Pattern

The third structural driver is the role of technology platforms in institutionalising the bottom-up pattern that the first two drivers produce. The proposition that sophisticated technology should bridge the Business-Technology boundary, surface strategic intelligence, and resolve the requirements vacuum is widely held in CTI practice, and substantial organisational investment proceeds on its premise. Both case organisations operate threat intelligence platforms, security information and event management systems, and automated indicator-processing pipelines whose technical sophistication is genuinely impressive. The structural reality the case studies document, and that the validation engagements confirm, is that this technology investment does not bridge the boundary but institutionalises the inversion. Three mechanisms operate.

The first concerns the encoding of analyst assumptions into automated workflows. In the absence of articulated Direction-phase requirements, CTI analysts must determine for themselves what to collect, what to process, and what to disseminate. When these analyst-level determinations are subsequently encoded into the configuration of threat intelligence platforms, the automated collection rules they generate, and the templates that govern dissemination, the determinations acquire the appearance of organisational-level decisions even though they were never made at that level. The platforms operate as designed; the design, however, reflects Technology-Group assumptions about requirements rather than Leadership-Group articulations of strategic priority. The structural effect is to formalise the bottom-up pattern in the organisational infrastructure itself, rendering it harder to recognise and harder to correct. The question of whether the design reflects the right assumptions is foreclosed by the operational success of the platform itself.

The second mechanism concerns what Ainslie et al. (2026) termed the velocity trap. Modern CTI platforms are capable of processing millions of indicators daily, generating multiple tactical reports per analyst per day, and disseminating intelligence at near-real-time velocity. The organisational expectations that follow from this capability are powerful: speed becomes an implicit measure of CTI effectiveness, and the deliberate analytical practice that distinguishes intelligence from information becomes harder to justify against the operational tempo the platforms support. The Strategy and Research Executive at FINORG-2, in observing that the development of situational intelligence from event summaries collected over a six-month period is a deliberate discipline that cannot be automated, captured the trap precisely. The discipline is necessary, but the velocity at which the platforms operate creates organisational pressure against the time it requires. The result is that strategic analysis, which is the form of intelligence the Leadership Group needs most, is the form most readily displaced by the tactical velocity the platforms incentivise.

The third mechanism concerns measurement. The platforms generate quantitative metrics with unprecedented precision: indicators processed, alerts generated, reports produced, threats detected, mean time to detection, mean time to dissemination. These metrics become formalised in management reporting and in the performance assessment of CTI functions. Their structural effect, however, is to measure activity rather than value: a platform processing millions of indicators is measurable as effective whether or not those indicators inform decisions of strategic consequence; a CTI function producing fifteen tactical reports per day is measurable as productive whether or not those reports change Leadership behaviour. The Senior CTI Manager’s observation that nobody actually knows that the function’s intelligence is being used above the level of the Cyber Defence team captures the disconnection between measured activity and substantive consumption. Ainslie et al. (2026) characterised this dynamic as the measurement illusion: a state in which formal metrics show impressive activity whilst the value the activity is intended to produce remains unmeasured and, by virtue of being unmeasured, invisible to the organisation’s governance structures. The capability illusion does not arise from measurement itself, but from the substitution of activity-layer measurement for decision-value assessment.

The interaction between these three mechanisms is mutually reinforcing. Each mechanism alone would institutionalise the bottom-up pattern; in combination, they make it almost impossible to dislodge through operational improvement, since any proposed change must overcome platform configuration, organisational tempo, and quantified performance evidence simultaneously. One Pilot Group participant reserved that the framework, if poorly applied, could produce ‘garbage in, garbage out’ outcomes and a false sense of capability. The reservation identifies a platform-amplified version of a more general problem: the technological infrastructure of CTI does not by itself ensure the intelligence it produces is strategically relevant, and may, if its outputs are taken uncritically, generate the appearance of capability without its substance.

### 7.3.4 The Systematic Absence of Feedback

The fourth structural driver is the systematic absence of feedback mechanisms across the intelligence cycle, which prevents the iterative learning that doctrine prescribes. Military intelligence doctrine, across Australian, United Kingdom, NATO, and United States traditions, treats feedback as fundamental rather than incidental (Australian Army, 2018; UK Ministry of Defence, 2023; U.S. Joint Chiefs of Staff, 2013). The doctrine recognises four forms of feedback. Evaluative feedback flows from consumers to producers regarding the relevance and accuracy of intelligence products. Requirements-refinement feedback occurs when initial intelligence answers generate adjusted questions that redirect collection. Quality feedback enables collectors and analysts to validate sources and methods based on product utility. Peer feedback improves shared understanding through horizontal communication. The historical record shows that this commitment to feedback dates to the earliest formal articulations of the cycle (Glass & Davidson, 1948) and has remained consistent across seven decades of doctrinal evolution. The cycle, properly so called, is iterative; without feedback, what remains is a unidirectional production process that retains the cycle’s name but not its character.

The empirical reality that the case studies document is the unidirectional production process. Chapter 5 reported the systematic absence of feedback mechanisms across all stakeholder interfaces in both case organisations. Leadership receives intelligence products without providing structured feedback on their utility; Business Groups independently re-analyse products rather than requesting improvements from producing functions; the Technology Group operates automated collection without validation feedback on strategic alignment; horizontal feedback between peers occurs informally through industry exchanges but bypasses formal CTI processes. The four feedback failures Chapter 5 documents are not individually pathological. Each, considered alone, might be remedied through programmatic intervention. Their cumulative effect, however, is to transform the intelligence cycle from an iterative learning system into an open loop: products disappear without assessment; assessments do not reach producers; producers cannot adjust their practice; the cycle continues to operate in the form it has settled into, regardless of whether that form serves the organisation’s strategic needs.

The Pilot Group anticipated this finding before the case study fieldwork began. The participant whose observation about the missing dotted line from Dissemination back to Direction has been quoted in Chapter 6, Section 6.2.3 was, in retrospect, identifying the structural omission that the case studies subsequently confirmed. Focus Group 1 returned to feedback repeatedly: the difficulty of validating sources without formalised loops, and the dependence on the cocktail circuit of informal industry exchange for the cross-organisational learning doctrine assigns to formal mechanisms. Across the four engagements, the failure is not specific to either case organisation but is recognised by the wider practitioner community as familiar.

The structural account of why feedback fails draws together the three drivers already discussed. The operational positioning denies CTI direct engagement with the strategic conversations whose evaluation would be the most consequential feedback. The CISO mediates that engagement, but mediation is translation, and translation prevents direct evaluative loops between consumers and producers. The semantic boundary disrupts the lateral feedback consumers might otherwise provide on the relevance of intelligence products to their decision-making. Without a shared interpretive frame, the consumer’s assessment cannot reach the producer in a form the producer can act upon. Technology platforms automate the production process without instrumenting the feedback loops that doctrine specifies; the platforms are designed for unidirectional flow, and the absence of feedback infrastructure is therefore not an oversight but a feature of how the systems were originally specified.

Crossan et al.’s (1999) framework returns with additional force. Where the framework conceptualises organisational learning as a flow that depends upon both feed-forward and feedback to operate, the case organisations exhibit feedback failure at multiple levels simultaneously. Individual-level analyst learning does not feed forward to organisational-level integration; institutionalised strategic priorities do not feed back to individual practice; consumers do not feed back to producers; producers do not feed back to collectors; peers do not feed back to peers within the formal cycle. The consequence is that organisational learning regarding CTI practice does not occur within the formal cycle at all; what learning occurs takes place in the informal networks and shadow systems that Section 7.5 takes up substantively. The formal cycle, denied the iterative correction that doctrine prescribes, persists in its bottom-up form because the structural conditions that produced it are not subject to the kind of organisational scrutiny that would otherwise produce reform.

The four structural drivers examined in this section do not operate in parallel but in mutually reinforcing combination. The operational positioning produces the requirements vacuum that drives bottom-up Direction-setting; the semantic boundary prevents the knowledge transfer that might otherwise close the vacuum; technology amplification institutionalises the resulting pattern in organisational infrastructure; the absence of feedback removes the corrective mechanism through which the pattern might otherwise be revised. Each driver, considered alone, would produce a degraded form of CTI practice. The four in combination produce the inverted intelligence model in the precise structural form the case studies and validation engagements have documented. The pattern is, on this account, not an accident or an isolated case but the predictable outcome of structural conditions that the institutional environment of regulated financial services produces with regularity. The chapter turns, in Section 7.4, to the consequences of this pattern at the highest reach of organisational governance, where the international focus group’s articulation of the risk-conversation ceiling brings the analysis to its sharpest point.

## 7.4 The Risk-Conversation Ceiling

Section 7.3 examined the four structural drivers that produce the inverted model throughout the cycle. The present section examines what happens at the highest reach of the cycle, where Dissemination meets the board and where, on the testimony of the international focus group, CTI as a discipline does not survive the encounter. The proposition that this section advances is that the absence of substantive Leadership engagement with the CTI cycle, documented in both case organisations and confirmed by Focus Group 1 as familiar to Australian financial services more broadly, is most precisely understood not as a deficiency in CTI practice but as a structural property of how CTI relates to board-level governance. The section names this property ‘the risk-conversation ceiling’, develops the empirical and analytical case for treating it as structural rather than remediable, and considers the implications for the framework, for organisational practice, and for the question of CTI operationalisation more broadly.

### 7.4.1 The Empirical Articulation

The risk-conversation ceiling is the formulation this thesis adopts for an observation made by one participant in Focus Group 2 and substantively endorsed by others on the panel. It is advanced as a practitioner-informed analytical proposition, consistent with the case findings and validation evidence, describing the formal board-governance interface rather than the whole of Leadership engagement with CTI. The observation, reported at Chapter 6, Section 6.5.3, is that whilst CTI as a discipline operates productively within the Technology Group and engages meaningfully with the Business Group, it appears not to survive translation to the formal board-governance interface in CTI form. By the time intelligence reaches the board, it has been recast in a different frame: the question put to the board is not whether the organisation possesses good threat intelligence but whether it understands the risk appropriately. The participant who articulated this observation, a CISO of a United States financial institution with twenty years of industry experience, stated the position directly. He had never written a board paper that contained CTI as such; he had translated CTI inputs into risk-based statements about exposure, geopolitical risk, technology risk, or financial risk. The substance of CTI reached the board, but CTI as a discipline did not.

The observation is consequential for two distinct reasons. The first is empirical: it sharpens the inverted intelligence pattern that Sections 7.2 and 7.3 have established by suggesting that the absence of Leadership engagement with the CTI cycle is not specific to the Australian case organisations but is a structural feature of how CTI relates to board-level governance more generally. The second is conceptual: it reframes the question of board-level CTI engagement from one of capability to one of translation. The board is not failing to engage with CTI; it is engaging with the substance of CTI in its translated, risk-framed form. The distinction matters, because the two readings imply different remedial strategies. If the board is failing to engage CTI, the appropriate response is to improve CTI practice until it merits engagement. If the board is engaging the substance of CTI in translated form, the appropriate response is to attend to the translation itself, including the question of what is preserved, what is lost, and what is added when CTI crosses the boundary into risk-framed conversation.

The cross-jurisdictional character of the observation strengthens the structural reading. The participant who articulated the ceiling spoke from United States banking practice; his observation was substantively endorsed, in different forms and from different organisational vantage points, by participants representing the European Union, the United Kingdom, and the joint UK and EU jurisdictions. None of the international panel disputed the proposition that CTI translates out of itself at the boundary of the board. The Australian focus group, by way of corroboration, had earlier confirmed that boards do not formally engage the CTI cycle but ask cybersecurity questions of the CISO that constitute direction-setting in disguise; consume products of dissemination, even if not as identified intelligence products; and approve communications and disclosures arising from CTI activity, particularly where reputational or share-price implications arise. The two focus groups, taken together, document the same structural property in two complementary registers: Focus Group 1 from the practice of the CISO at the boundary, Focus Group 2 from the practice of the executive at the boundary’s far side.

### 7.4.2 The Analytical Reading

The risk-conversation ceiling, on the analytical reading the thesis adopts, is best understood as the most acute manifestation of the semantic boundary that Section 7.3.2 examined in connection with Carlile (2004). The semantic boundary, recall, separates parties who hold different interpretive frames for the same content; it requires transformation rather than translation, since the meanings as well as the words must be aligned. The boundary observed between Business and Technology stakeholders within the case organisations is reproduced, at the highest reach of the organisational hierarchy, between the Business Group taken as a whole and the board. At this final boundary, the interpretive frames diverge most acutely. The Technology Group reads CTI through threat-actor capability and attack-vector taxonomy; the Business Group reads CTI through operational risk and control efficacy; the board reads, when it reads at all, through fiduciary risk, reputational exposure, regulatory exposure, and strategic risk to the enterprise as a whole. The translational work that the CISO performs at the Technology-Business boundary, and the further translational work that intermediating Business-Group functions perform between the CISO and the board, is, in each case, the work of moving content across an interpretive frame whose terms differ from those in which the content was originally generated.

Two further observations follow from this reading. The first is that the ceiling is not a defect of any one organisation’s practice but a structural feature, in the contexts examined, of the relationship between CTI as a discipline and board-level governance as an institutional form. Boards, as governing bodies, operate within frames of fiduciary, regulatory, and strategic risk; these frames are not arbitrary, are not amenable to revision through CTI advocacy, and are themselves the product of decades of corporate-governance evolution and institutional convergence. The board’s engagement with CTI in risk-framed form is not a failure to take CTI seriously; it is a consequence of the institutional form within which the board, as such, exists. Any CTI input that reaches the board must, on this account, reach it in risk-framed form, or it will not reach the board as a coherent governance input at all. The CISO who articulated the ceiling was, on this reading, not describing a personal practice but identifying a structurally likely pattern, one that CISOs of large regulated financial institutions will, in the ordinary course of practice, tend to recognise.

A qualifying observation forestalls a likely misreading. The ceiling operates at the formal boundary of board-level governance: the board paper, the board meeting, the audit and risk committee submission. It does not extend to the entirety of CTI-Leadership interaction. Direct, informal engagement between the CTI function and senior executives is documented in both case organisations and was acknowledged in Focus Group 1 as common practice across the Australian financial services sector. At FINORG-1, the Cybersecurity Operations Manager observed that the weekly threat report is disseminated widely across the organisation and is read even at the level of the Leadership Group, although his account does not extend to whether that material is subsequently acted upon. The ceiling, on the structural reading the thesis adopts, describes the formal-governance interface specifically. It does not assert that no member of the Leadership Group ever engages CTI in CTI form; it asserts that when CTI must cross into the institutional form of board-level governance, the translation is into risk-framed conversation rather than the preservation of CTI as a discipline. The distinction matters: the ceiling argument is not weakened by direct executive engagement of the kind the Cyber Defence Manager described, but is sharpened by it, since the engagement that does occur takes place outside the formal board interface and not within it.

The second observation is that the framework developed across the thesis accommodates the ceiling structurally rather than presenting it as an anomaly. Chapter 6, Section 6.7 documents the framework’s representation of board engagement through the process-management dimension at the Leadership Group level rather than through a discrete cell in the formal CTI activity layer. The framework thereby distinguishes between the formally constituted CTI activities (the activity layer) and the governance-mediated activities through which CTI is actually engaged at the board (the process-management layer); the risk-conversation ceiling sits within the latter. The decision in Chapter 6, Section 6.6.4 to drop the Board categorisation from the role specification, on the grounds that the board is not a single individual but a collective body whose members engage with CTI in differentiated and frequently informal ways, is consistent with this structural reading: the board does not engage CTI in the cell-occupying mode of the other roles, and representing it as such would have misdescribed the practice. The framework’s analytical accommodation of the ceiling thereby serves as one indication that the framework, as validated, is sound.

### 7.4.3 Strength or Concession

A question worth examining directly, since it bears on the framework’s practical utility, is whether the ceiling represents an analytical strength of the framework or a structural concession that limits its utility for advancing CTI engagement at the board level. The question is not rhetorical; thoughtful answers can be given on both sides, and the supervisory and examination context will likely call for the chapter to take a position on it.

The case for treating the ceiling as an analytical strength rests on the framework’s capacity to capture a structural property of the CTI-governance relationship that less analytically careful representations elide. Mainstream CTI literature and practitioner discourse routinely treat board-level CTI engagement as a matter of capability, with the implication that improved CTI practice will, in time, secure the board’s direct engagement with the discipline. The framework’s representation of the board through process-management activities rather than through the formal CTI cycle, in conjunction with the risk-conversation ceiling that the validation engagements articulate, gives organisations using the framework a more honest picture of where the boundaries actually lie. An organisation that recognises the ceiling as structural can attend to the translational work the CISO and intermediating functions perform; an organisation that treats the boundary as remediable will continue to expend effort against an interpretive structure that cannot be dissolved through better practice. The framework’s honesty about the boundary is, on this reading, what makes it useful.

The case for treating the ceiling as a structural concession rests on the proposition that CTI as a discipline ought, in some normatively important sense, to be engaged with at the board level in CTI form, and that a framework that accepts the ceiling as structural forecloses the possibility of the engagement to which the discipline aspires. The argument has force. If CTI is intended to enable proactive, anticipatory, and directed cyber defence, and if the board is the organisational locus at which strategic priorities are set, then the absence of CTI as such at the board level represents a substantive failure of the discipline’s ambition. A framework that names the ceiling and accepts it might be charged with naturalising the failure, with making structural what is in fact remediable, and with thereby relieving organisations of an obligation they ought to bear.

The thesis takes the first position, with one qualification. The structural reading of the ceiling is supported by the cross-jurisdictional empirical evidence, by the analytical resources of the semantic-boundary analysis, and by the institutional account of board governance as an interpretive form. The framework’s honesty about the boundary equips practitioners and organisations to attend to the translational work where it is most consequential, rather than to invest effort against a structure that is unlikely to be resolved by CTI capability improvement alone. The qualification is that the structural reading does not foreclose normative engagement with the question of what board-level CTI engagement ought to look like; it simply locates that question outside the framework’s descriptive scope. Section 7.6 takes up the related question, raised by the Test Group, of whether non-consumption of CTI at board level is a CTI capability problem or a governance problem; that section is the appropriate place for the normative question to be examined, in the form in which the thesis is best positioned to address it.

### 7.4.4 Implications

Three implications follow. The first concerns the practical work of CTI within the Business Group. If the most consequential analytical work CTI undergoes is its transformation from CTI form to risk-framed form, and that transformation occurs in the Business Group rather than the Technology Group, then the Business Group’s role in operationalisation is more analytically substantive than mainstream CTI literature has acknowledged. The Business Group is not, on this reading, simply a consumer of CTI products; it is the site at which the most consequential work of CTI translation occurs, and the quality of that translation determines whether what reaches the board carries the substance of the underlying intelligence or merely the appearance of it. The framework’s recognition of process-management activities at the Business Group level, particularly the translation of intelligence into risk and control implications and the briefing of audit and risk committees identified by Focus Group 1, captures this structural function. Organisations seeking to operationalise CTI more effectively might do well to attend to the analytical resourcing of the Business Group’s translational role, rather than to the technical capability of the Technology Group’s production functions.

The second concerns the role of long-tenured executive relationships in sustaining the analytical depth of CTI translation across the boundary. The case study evidence at FINORG-2 indicated that the CISO and the Senior Strategy Executive had worked together for many years, and that this stability had enabled the development of distinctive intelligence-consumption practices that less-stable executive teams would not readily produce. The Senior Strategy Executive’s use of an external cybersecurity-categories index, particular to that organisation’s practice and not, on the available evidence, employed elsewhere in the Australian financial services sector, was identified by the participant as having been adopted because it produced useful threat-sentiment data that supported the organisation’s appetite to look beyond conventional sources. The observation, taken together with the prevalence of executive turnover in the wider sector, suggests that the analytical quality of CTI translation across the boundary is not solely a function of CTI capability but is materially affected by the relational and tenure conditions of the executive team. Section 7.5 takes this observation up substantively in connection with the broader shadow-culture phenomenon, since the conditions under which informal intelligence channels acquire substantive analytical depth, rather than merely substituting for formal channels, bear directly on the question of how organisations might structure their executive functions to sustain that depth.

The third concerns the implications for examiner-facing assessment of the framework’s claim to analytical contribution. The risk-conversation ceiling, on the structural reading the thesis adopts, is a finding without close precedent in the existing CTI literature. The Ainslie et al. (2026) paper documents the absence of substantive Leadership engagement with the CTI cycle at FINORG-2, and offers a structural account of why that absence emerges from the operational positioning of CTI; the paper does not, however, articulate the boundary-translation phenomenon at the board level in the form the thesis develops here. The articulation of the ceiling is therefore a thesis-distinctive contribution that builds on the published paper’s structural account but advances beyond it. The contribution’s force rests on the cross-jurisdictional empirical foundation that the international focus group provided; without that foundation, the observation could be discounted as a peculiarity of practice in any single jurisdiction or organisation. With it, the observation has the warrant the thesis’s broader empirical base affords.

The chapter turns, in Section 7.5, to the broader shadow-culture phenomenon of which Ainslie et al.’s (2026) shadow intelligence systems are one specific manifestation. The connection to the present section is direct: where the risk-conversation ceiling identifies the structural translation of CTI at the board boundary, shadow culture identifies the wider gap between formally constituted CTI activity and the actual practice through which CTI work is conducted in organisations. The two phenomena are related but distinct, and their separate articulation in this chapter establishes both as conceptual contributions of the research.

## 7.5 Shadow Culture as an Analytical Frame

What remains to be examined is the wider pattern of activity within which the inverted model and the risk-conversation ceiling are situated: the gap between the formally constituted account of CTI activity that organisations present and the actual practice through which CTI work is conducted. The pattern is named here, following the convention adopted in Chapter 6, Section 6.6.2, as the shadow culture of CTI practice. Within that broader pattern, Ainslie et al.’s (2026) shadow intelligence systems sit as one specific manifestation, namely, the parallel informal intelligence channels through which executives obtain strategically consequential intelligence outside the formal CTI program. The thesis position is that shadow intelligence systems are one form of a broader phenomenon that warrants its own treatment because it carries explanatory work the narrower concept does not.

### 7.5.1 From Shadow Intelligence to Shadow Culture

Ainslie et al. (2026) developed shadow intelligence systems from the FINORG-2 case study, where the Leadership Group’s reliance on informal channels (the off-the-record telephone call, the peer-network message, the industry-forum exchange) was identified as a parallel system through which intelligence flows when the formal CTI program fails to deliver strategically relevant content. The shadow intelligence concept does substantial analytic work: it explains why Leadership perceives CTI to be working when, on closer examination, the formal CTI program is not the source of the intelligence reaching Leadership; it identifies a structural impediment to organisational learning, since the success of informal channels prevents the formal channels from being recognised as inadequate; and it surfaces the policy paralysis that follows, where successful informal practices cannot be formalised without acknowledging formal failures.

What the broader shadow culture concept adds is reach. The cross-case and cross-engagement evidence surfaces patterns that fit the shadow logic but are not captured by the narrower notion of parallel informal intelligence channels. Distribution control by senior management, where decisions about who receives what intelligence are made informally by individuals in positions of authority rather than through documented governance processes, is an instance: the activity is informal, contextual, and parallel to the formal program, but it is not an intelligence channel; it is an intelligence-routing intervention. The translational work that the Business Group performs on intelligence as it moves toward the board, which Section 7.4 examined in connection with the risk-conversation ceiling, is another instance: the work is substantive and analytically consequential, but it occurs outside the cell-by-cell activity layer of the framework and is not captured in any organisational policy. The risk-framing that the international focus group articulated as a structural property of how CTI reaches the board is a third instance: the work that takes place at the boundary, transforming CTI into risk-framed conversation, is not an intelligence channel and not a routing intervention; it is an interpretive transformation. Each of these instances exhibits the shadow logic, namely, the gap between formal account and actual practice.

Shadow culture, on the formulation the thesis adopts, designates the encompassing pattern within which all four instances sit. The formulation is not a critique of the published paper, which made no claim to a wider phenomenon; it reflects the broader empirical base of the thesis (the second case organisation, the four validation engagements) and the additional analytical material that base produced. Shadow intelligence systems remain valid as a specific concept, and Ainslie et al. (2026) retains the citation status it has earned. The thesis claim is that the wider pattern, of which shadow intelligence is one form, has analytical reach the narrower concept does not.

### 7.5.2 The Process-Management Dimension as Analytical Container

The framework, as validated in Chapter 6, contains the machinery through which shadow culture can be examined empirically. As Chapter 6, Section 6.7.1 sets out, it distinguishes between the formally constituted CTI activities at each cell of the matrix (the activity layer) and the process-management activities that surround those cells (the process-management dimension). The activity layer represents what an organisation’s policy, procedure, and platform configuration document as occurring in CTI practice; the process-management dimension represents the informal, contextual, and governance-mediated activities that surround and connect the formal activities, and that are required for the formal activities to function but are rarely documented in organisational policy. The distinction is not novel to the thesis (the gap between policy and practice has been a substantive concern in organisational research for decades, going back at least to Argyris and Schön’s (1978) distinction between espoused theory and theory-in-use, and extending into IS specifically through Orlikowski’s (2000) practice-lens work), but the framework’s explicit two-layer construction provides a structured analytical container within which the gap can be examined for CTI specifically.

Three points bear on the analytical role of the process-management dimension. The first is that it is not a residual category for activities that do not fit the formal activity layer. It is, rather, the structural category within which the work that sustains CTI practice in actual organisations is conducted. The case studies and the validation engagements consistently document that CTI as it is actually practised depends on relational, governance, and translational work that is not documented in any organisational policy and that does not appear in any platform’s configuration. That work is the substance of CTI operationalisation in mature regulated financial services; the activity-layer work is the visible surface above which it conducts its business. To represent the activity layer alone, as a great deal of CTI literature does, is to misrepresent the practice, since the visible surface is sustained by the work the literature does not see.

The second point concerns the relationship between the process-management dimension and the four structural drivers Section 7.3 examined. Each driver produces, as a structural consequence, work that falls within the process-management dimension rather than within the activity layer. The operational positioning of CTI produces the CISO’s translational work between the Technology Group and the Business Group; that work is process management. The semantic boundary between Business and Technology produces the transformational work that the Business Group performs between intelligence content and business risk; that work is process management. Technology amplification produces the informal compensatory practices through which analysts and managers determine what is actually consequential against the high-volume output the platforms generate; that work is process management. The systematic absence of feedback produces the informal evaluative work through which consumers determine the reliability of producers and producers determine the relevance of their own outputs; that work is process management. The four structural drivers, in producing the inverted pattern, also produce, as their visible accompaniment, the process-management activity through which the practice is actually sustained. The shadow culture is not an accident or pathology of CTI practice; it is the form in which the work that the structural drivers necessitate is done.

The third point concerns implications for organisational governance. If process-management work is the substance through which CTI practice is sustained in mature regulated financial services, and if the work is not documented in organisational policy or captured in platform configuration, then governance regimes that assess CTI capability through documented activity and platform metrics will systematically under-represent the actual capability of the organisation’s CTI program. The capability assessment will measure what the formal activity layer documents; it will not measure the process-management work that, on the empirical evidence, sustains the activity. The implication is twofold. Organisations seeking honest internal assessment of CTI capability cannot rely on documented activity measures alone; they must develop methods for surfacing and characterising process-management activity. External assessors, including regulators, auditors, and supervisory boards, face the same challenge in different form: the assessments they conduct will tell them what the activity layer documents and will not tell them whether the process-management work is adequate to sustain the activity. The framework’s two-layer construction is intended, in part, to support honest assessment of both layers.

### 7.5.3 Conditions Sustaining Analytical Depth in Shadow Culture

A further question, and one that the case study evidence at FINORG-2 raises in particular form, is the question of what conditions sustain the analytical depth of process-management work where it is conducted well. The shadow culture description developed in the preceding subsections might be read as straightforwardly negative, the documentation of a gap between policy and practice that organisations would do better to close. The case study evidence does not support that reading. In both case organisations, and in the practitioner accounts gathered through the validation engagements, the process-management work that sustains CTI practice is not merely a substitute for inadequate formal activity; in some manifestations, it carries analytical depth that the formal activity does not, and could not, reach.

The FINORG-2 case study provides illustrative material. The Senior Strategy Executive and the CISO at FINORG-2 had worked together for many years, and the stability of that relationship had enabled distinctive intelligence-consumption practices that less-stable executive teams would not readily produce. One such practice, which Section 7.4.4 referenced without naming the specific source for reasons of organisational anonymisation, involved the use of an external cybersecurity-categories index that produced threat-sentiment data of a kind not commonly used in the Australian financial services sector. The use of the index reflected, on the participant’s account, the organisation’s appetite to look beyond conventional sources, and the appetite was sustained by the long-tenured executive relationship that gave the use of an unusual source the institutional warrant it required. In a more turnover-prone executive environment, the use of an unusual source would not survive the changes of leadership through which most large financial institutions cycle; the practice would either be abandoned by an incoming CISO or revised by an incoming Senior Strategy Executive, and the analytical depth that the practice produced would be lost.

The observation generalises. Long-tenured executive relationships, particularly between the CISO and the senior business-strategy leadership, appear to be one of the conditions under which process-management work in CTI acquires substantive analytical depth rather than remaining at the level of compensatory substitution. The reasons are neither mysterious nor specific to CTI. Stable relationships permit a shared interpretive frame to accumulate across the semantic boundary of Section 7.3.2, in the manner the relational-coordination literature documents (Gittell, 2002); they permit the trust on which informal evaluative loops depend; and they permit the joint development of practices drawing on sources unfamiliar in the wider sector, which is what Edmondson’s (1999) account of psychological safety identifies as the precondition for experimental practice. More generally, they permit the shadow culture to become institutional knowledge for the executive team in question, even when it remains undocumented in organisational policy.

The implication for CTI practice is that the analytical depth of an organisation’s shadow culture is not principally a function of CTI capability or technology investment but of the relational and tenure conditions of the executive team. Practitioners across the validation engagements characterised executive turnover at senior cybersecurity and strategy levels as more prevalent in the wider sector than the FINORG-2 example would suggest. The observation is not supported by published workforce data the thesis was in a position to access, and is reported as practitioner testimony rather than as established fact. Its bearing is that the conditions under which analytical depth develops are not within the gift of the CTI function but lie in the human-resources, governance, and executive-development domains. The implication is significant for the question of how organisations might improve CTI operationalisation, and it is taken up substantively in Section 7.9.

A further condition bears on how, absent institutional analytical training, some organisations come to possess the doctrinal capability the case studies suggest is in short supply. The pattern, anecdotal but observable across the practitioner community, is for organisations to recruit ex-government, ex-defence, and ex-law-enforcement personnel into senior CTI roles, with the explicit object of importing the doctrinal training and analytical practice that the civilian organisational context does not, by itself, develop. The Carnegie Mellon Cyber Intelligence Tradecraft study (Ettinger et al., 2019) documents the pattern, observing that high-performing organisations recommend hiring analysts with prior national intelligence agency experience (p. 78), and that retention difficulties centre on the shortage of personnel who understand security, intelligence, forensics, and technology simultaneously (p. 109). Marrin (2011) observes that the tradecraft acquired through extended formal training cannot be readily replicated by on-the-job learning in a civilian setting. The recruitment pattern thereby operates as a partial workaround for the structural absence of institutional training: it imports the analytical discipline rather than developing it. The pattern does not address the structural drivers Section 7.3 examined, but it does materially affect the analytical depth of the process-management work the trained personnel can perform, and would warrant substantive empirical research in its own right.

### 7.5.4 Shadow Culture as a Conceptual Contribution

The articulation of shadow culture as the encompassing frame within which the various forms of process-management work sit is a conceptual contribution of the research. Two questions about it remain.

The first concerns the relationship to existing literature on the gap between policy and practice in organisations. The general phenomenon of formal-informal divergence is not novel to the thesis; it has been the subject of substantial research across organisation studies, management practice, and information systems for several decades, and concepts including workarounds, shadow IT, and informal practice have all been advanced to designate aspects of it. As established in Chapter 6, Section 6.6.2, the conception adopted here extends to organisational CTI practice the information-systems notion of shadow information technology, namely the unsanctioned and informal practices that arise alongside formally instituted systems (Sauerwein et al., 2018), shadow culture is the broader pattern of which Ainslie et al.’s (2026) shadow intelligence systems are one manifestation. The evidentiary basis for the theme, across the two case studies and the four validation engagements, is consolidated in Chapter 6, Table 6.4. The thesis claim is not that the formal-informal divergence is novel but that the specific structural form it takes in CTI practice in mature regulated financial services has not been previously articulated, and that the framework’s two-layer construction provides analytical machinery within which it can be examined more rigorously than the looser predecessor concepts permit. The published case manuscript (Ainslie et al., 2026) developed shadow intelligence systems for the most visible manifestation; the thesis develops the broader frame within which shadow intelligence sits, supported by empirical evidence the published paper did not have at its disposal.

The second concerns the relationship to the practice-praxis distinction developed in the 2023 research agenda paper (Ainslie et al., 2023). The agenda paper, drawing on the strategy-as-practice tradition (Morton et al., 2022; Whittington, 2006), distinguished between practice (the guidance organisations provide to practitioners about activities they should be doing) and praxis (what practitioners actually do), and identified the gap between the two as a substantive area for future research. The shadow culture frames the present chapter; it can be read, in this connection, as one substantive answer to the agenda paper’s call for empirical research on the practice-praxis distinction in CTI. The activity layer of the framework documents practice; the process-management dimension documents praxis; the gap between them is the empirical material on which the shadow-culture claim is built. The contribution of the present chapter is to give that gap an analytical frame and to demonstrate, on cross-case and cross-engagement evidence, that the gap is structurally produced and analytically consequential rather than merely a residual of imperfect implementation.

The chapter turns in Section 7.6 to a question the Test Group raised in the validation engagements: whether the non-consumption of CTI at the board level is properly understood as a CTI capability problem or as an organisational governance problem.

## 7.6 CTI Capability or Governance Problem?

A question raised by one of the Test Group participants during the framework’s pre-deployment validation, recorded in Chapter 6, Section 6.3.3 and reserved at that point for the discussion chapter, has been latent across the analysis the chapter has so far developed. The question is whether the non-consumption of CTI at the board level is properly understood as a CTI capability problem or as an organisational governance problem. The participant’s framing was direct. Where CTI is rejected or not consumed by the board, the cause, on his account, is rarely a deficiency in CTI capability; it is more typically a risk culture problem in which the underlying governance arrangements do not require Leadership and Business stakeholders to attend to threat-derived risk in the form CTI produces it. The observation, taken alone, might be discounted as a single practitioner’s opinion. Taken in conjunction with the international focus group’s articulation of the risk-conversation ceiling, and the cross-case structural analysis the chapter has developed, the observation acquires substantive weight, and the question it raises, bears directly on the framework’s practical utility.

This section takes the question up in three movements. The first restates the question carefully and distinguishes the readings the question admits. The second examines the empirical evidence the chapter has assembled and considers which reading the evidence supports. The third draws out the implications of the answer for the framework, for organisational practice, and for the question of CTI operationalisation more broadly.

### 7.6.1 The Question and Its Readings

The question admits three readings, each corresponding to a different account of what goes wrong when intelligence reaches Leadership in attenuated form or fails to reach it at all. The capability reading holds that the formal CTI program is producing intelligence of insufficient quality, relevance, or strategic framing to merit substantive board engagement, and that the appropriate response is to improve CTI capability through better practice, training, tooling, or organisational integration. The governance reading holds that the formal CTI program produces intelligence of adequate quality, but that the governance arrangements within which the board operates do not require the board to engage with intelligence in CTI form, and that the appropriate response is to consider whether the governance arrangements themselves should be revised. The mixed reading holds that both are true in differing measures, that capability deficits exist and require remediation, but that even adequate capability would not, on the existing governance arrangements, secure substantive board engagement with CTI as such, because the governance arrangements operate to translate CTI out of itself before it reaches the board level.

The three readings imply different remedies, different organisational interlocutors, and different lines of further research. The capability reading directs attention toward the CTI function itself and aligns with the bulk of existing CTI practitioner literature, which is concerned principally with how CTI ought to be conducted. The governance reading directs attention toward boards, audit and risk committees, and the regulatory architecture within which financial institutions operate, and aligns with a much smaller body of literature concerned with cybersecurity governance at the board level. The mixed reading, which the present section will argue is the most defensible position on the evidence, requires both remedies in combination and accepts that one remedy without the other will not produce the desired outcome.

### 7.6.2 The Empirical Evidence

Five observations from the material assembled across Sections 7.2 through 7.5 bear directly on the question.

The first is that the inverted intelligence model is observed in two case organisations whose CTI capability sits at the higher end of the Australian financial services sector, and is recognised as familiar by the eleven independent senior practitioners of the Phase 3 validation panels, drawn from organisations spanning four jurisdictions. The pattern is not produced by capability deficits; the case organisations and the practitioners populating the validation engagements are, by any reasonable measure, capable. The pattern persists in spite of capability rather than because of its absence. This observation tells against any pure-capability reading of the question.

The second is that the structural drivers Section 7.3 examined operate independently of CTI capability. The operational positioning of CTI within the Technology Group, the semantic boundary between Business and Technology, the technology amplification of the bottom-up pattern, and the systematic absence of feedback are produced by features of the institutional environment within which CTI is practised; they would persist even if CTI capability were materially improved. This observation reinforces the first.

The third is that the risk-conversation ceiling, on the structural reading Section 7.4 advanced, is a property of the relationship between CTI as a discipline and the institutional form of board governance, rather than a property of any organisation’s CTI program. The ceiling is structural; CTI capability does not pierce it because the ceiling is not produced by capability conditions. This observation bears directly on the question, since it suggests that capability remediation alone, however thorough, will not secure CTI engagement at the board level in CTI form.

The fourth is that the FINORG-2 case study evidence, examined in Section 7.5.3, indicates that the analytical depth an organisation’s CTI achieves at the boundary of strategic decision-making is not principally a function of CTI capability or technology investment but of the relational and tenure conditions of the executive team. Where the senior cybersecurity and strategy leadership has been stable for an extended period, distinctive intelligence-consumption practices develop that less-stable teams do not produce. This observation, again, does not deny the importance of CTI capability; it does suggest that capability alone is not sufficient, and that the conditions sustaining analytical depth lie outside the CTI function in domains over which the function has limited influence.

The fifth is that the Test Group participant who raised the question framed it as a risk-culture problem, characterising the underlying issue as the absence of governance arrangements that require Leadership and Business stakeholders to attend to threat-derived risk in CTI form. The framing identifies the question as one about how organisational governance is structured, not about how CTI is practised. The point is reinforced by the international focus group’s observation that boards engage CTI through its risk-framed translation rather than directly, which suggests that the governance arrangements in question are not local to any one organisation but are sector-wide and, very probably, transnational.

### 7.6.3 The Thesis Position

The five observations together tell against a pure-capability reading of the question and provide warrant for the mixed reading the section advanced earlier. The thesis position, on the empirical evidence, is that the non-consumption of CTI at the board level is principally a governance problem, with capability conditions operating as a contributory but not determinative factor. The position requires brief development.

On the governance dimension, the chapter has argued that the institutional form of board-level governance in regulated financial services operates within frames of fiduciary, regulatory, and strategic risk that are themselves products of decades of corporate governance evolution. These frames are not arbitrary, are not amenable to revision through CTI advocacy, and are themselves the basis on which boards constitute their fiduciary and regulatory function. CTI, as a discipline, does not translate well to the board because the board’s engagement with information is structured by the frames within which it operates, and CTI is not one of those frames. The risk-conversation ceiling describes the boundary at which translation occurs; the governance arrangements that produce the boundary are not within the gift of any CTI function to revise. A distinction should be drawn, however, that the claim as stated does not carry. What lies outside the function’s gift is the revision of the arrangements themselves, which is a matter for the board, the audit and risk committee, and in some respects the regulator. What lies within it is the initiation of the case for revision. The function holds the evidence that the boundary exists and that it has a cost, and no other party in the organisation is positioned to assemble that evidence, since no other party observes both what is produced and what fails to survive translation. The function cannot originate the correction; it can originate the case for one. The observation is not defeatist. It locates the question correctly: the work of securing more substantive board engagement with the substance of CTI lies in the governance domain, and any remedial effort that does not engage that domain will fail at the boundary, however capable the underlying CTI program.

On the capability dimension, the chapter does not deny that CTI capability matters. The case study evidence at FINORG-1 and FINORG-2 documents capability deficits within the formal program, and the validation engagements identify several specific areas where improved practice would produce better intelligence outputs (source validation, structured analytical methodology, formalised feedback). The question is not whether capability matters but whether capability is the principal determinant of board engagement, and the evidence the chapter has assembled indicates that it is not. The mixed reading therefore accepts that capability remediation is part of what is required but maintains that it cannot, by itself, produce the outcome the capability reading aspires to.

Regarding the mixed reading’s practical implications, organisations seeking to improve CTI operationalisation at the board level must engage in two distinct programs of work. The first is the conventional capability-improvement program, which is the subject of mainstream CTI practitioner literature and which the framework supports as a diagnostic instrument (Chapter 6 §6.7.2; §7.9). The second is a governance-engagement program, which examines the governance arrangements within which the board operates and considers whether those arrangements require revision to make space for CTI in CTI form rather than only in risk-framed translation. The second program lies substantially outside the conventional remit of the CTI function and engages organisational interlocutors (the company secretary, the audit and risk committee, the board itself, and in some respects the regulator) with whom the CTI function does not typically engage. The implication of the mixed reading is that operationalising CTI in mature regulated financial services is, in part, a problem of organisational governance reform rather than one of CTI practice alone, and that frameworks limited to the CTI domain will not, by themselves, address it.

The position is not without consequences for the thesis’s contribution claim. The framework developed and validated across the research is, properly understood, a framework for the operationalisation of CTI within the conventional remit of the CTI function. It supports diagnosis of where formal practice falls short and where process-management work compensates; it supports honest assessment of capability against the two layers; it supports the design of remedial intervention within the CTI domain. It does not, and is not intended to, address the governance dimension of the operationalisation question. The framework’s contribution is thereby honestly bounded: it is a substantive contribution within its domain, but it does not exhaust the operationalisation question, and the thesis acknowledges directly that further work in the governance domain is required to address the question in its entirety. The matter is taken up again in Chapter 8’s recommendations for future research.

## 7.7 Curated Intelligence and the Capability Illusion

A consequence of the analysis the chapter has developed, and one that warrants discrete examination before the chapter turns to its contribution claims, is the production of what Ainslie et al. (2026) termed curated intelligence, namely, analytical products that meet formal requirements and pass through sophisticated technical systems but lack the strategic relevance and analytical rigour that create decision value. The present section examines curated intelligence, considers its relationship to the capability illusion the production of curated intelligence sustains, and identifies the implications for organisations relying on formal CTI capability assessments.

### 7.7.1 The Production of Curated Intelligence

Curated intelligence, on the formulation Ainslie et al. (2026) advanced from the FINORG-2 case study, is the predictable output of a CTI program operating under the four structural drivers Section 7.3 examined. Where direction is bottom-up rather than requirements-driven, the analyst must determine for himself or herself what to produce; where the semantic boundary between Business and Technology prevents the transformation of intelligence content into business-frame, the analyst must produce in the technical frame the producing function uses; where technology amplification rewards velocity over deliberate analysis, the analyst must produce at speed rather than depth; where feedback is absent, the analyst has no corrective mechanism by which to identify whether the resulting product addresses any consumer’s actual decision-making need. The product the analyst produces under these conditions is technically competent, conforms to template and platform requirements, passes through documented review processes, and arrives at consumers in the timeframes the platforms enable. It is not, however, intelligence in the doctrinal sense; it is the product the structural drivers permit the analyst to produce, and the resemblance to intelligence is one of form rather than substance.

The cross-case evidence the thesis brings to bear extends the original observation in two respects. First, the production of curated intelligence is not specific to the published FINORG-2 case but is observed at FINORG-1 in the same structural form. At FINORG-2, the published account documents template-driven dissemination, a volume-prioritised output of between five and fifteen tactical reports per analyst per day, and the candid admission from senior CTI staff that the intelligence the function produces is, in many cases, not in fact consumed by the executives whose decision-making it is intended to support. At FINORG-1, the same structural form is evident in the standardised production of a high-volume weekly threat report and in the consumer-side recognition, voiced by a senior technology consumer, that the intelligence delivered is filtered and curated rather than matched to articulated need. The pattern is not idiosyncratic; it is the predictable output of the structural conditions that obtain in both case organisations. Second, the validation engagements suggest that the pattern extends well beyond the case organisations. Focus Group 1 participants recognised the pattern as familiar; Focus Group 2 participants extended the pattern to international financial services contexts; the Test Group participant who articulated the risk-culture reframing did so in part on the basis of his observation that capability-driven CTI improvement, however thorough, would not redirect the production-and-non-consumption pattern that curated intelligence describes.

### 7.7.2 The Capability Illusion

The most consequential property of curated intelligence, on the chapter’s analysis, is the capability illusion it sustains. The production of intelligence that conforms to template, passes through platform infrastructure, and arrives at consumers in well-managed dissemination cycles is observable in formal capability assessments as evidence of mature CTI practice. The intelligence is documented; the platforms operate as designed; the metrics show high volumes of activity; the dissemination workflows execute on schedule. By any measure that operates on the activity layer of the framework, the CTI function is performing competently. The substance of the production, however, is curated rather than analytical, and the consumption, where it occurs, is supplementary rather than directive of decision-making. The capability assessment thereby measures the visible surface and not the substance, and the organisation’s perception of its CTI capability is calibrated against the surface measurement rather than against the actual contribution the function is making to strategic decision-making.

Three structural consequences follow. The first is that organisations operating under the capability illusion will not recognise the conditions under which their CTI program might be improved, since the metrics they use to assess the program will not surface the inadequacy. The visible surface looks acceptable; there is no apparent problem to solve. The second is that organisations under sophisticated cyber threat will not recognise the limits of the protection their CTI program affords them, since the capability assessment they rely on does not measure what the program is actually contributing to threat-aware decision-making. The risk that follows is the more consequential because it is concealed. The third is that organisations whose adversaries understand the capability illusion are exposed to the risk that those adversaries operate in the gap between the formal capability and the actual capability, with the formal capability drawing attention against the threats it has been built to address whilst the actual capability fails to surface threats that operate outside the curated frame. The third consequence was identified in the published paper as a strategic blindness; the cross-jurisdictional evidence the thesis brings to bear suggests it is not specific to any one organisation but is a structural feature of the inverted pattern operating at scale.

A further consideration that bears on the capability illusion warrants brief examination, since it concerns the conceptual vacuum within which the illusion sustains itself. The 2023 research agenda paper (Ainslie et al., 2023) identified the absence of a single authoritative definition of cyber threat intelligence as a substantive feature of the literature: in the absence of authoritative definition from the National Institute of Standards and Technology, the International Organization for Standardization, or comparable body, vendors have substantial latitude to define CTI in terms that serve their commercial offerings, and the resulting definitional plurality has substantive structural consequences. Where the standard against which capability is measured is itself indeterminate, capability assessments necessarily measure against the conception that the assessing instrument adopts; where the assessing instrument is vendor-supplied or vendor-influenced, the assessment validates the vendor’s conception. Ettinger et al. (2019), in drawing the parallel between cyber intelligence and threat intelligence, observed the further conceptual confusion between these terms and CTI as such, with the consequence that practitioners across organisations may be conducting different work under nominally identical labels. The definitional vacuum thereby contributes to the capability illusion in a particular way: it ensures that the surface measurement and the substance against which the surface ought to be measured cannot be reliably distinguished, since the substance has no authoritative standard against which to be evaluated. Addressing the capability illusion at the level of practice, on the chapter’s analysis, is therefore not solely a matter of better assessment instruments; it is also, in part, a matter of definitional clarification, and the work of definitional clarification lies in the standards-setting domain rather than in the CTI function itself.

### 7.7.3 The Framework as an Honest Assessment

A claim worth making at this point of the chapter, since the analytical machinery to support it has been assembled, is that the framework developed and validated across the research provides, in its two-layer construction, the analytical machinery for honest assessment of CTI capability against both the surface and the substance. The activity layer of the framework supports conventional capability assessment, of the kind that mainstream CTI maturity models address. The process-management dimension supports assessment of the work that sustains the activity, of the kind that mainstream models do not address and that the capability illusion conceals. Honest assessment of an organisation’s CTI capability requires both: it requires examination of what the formal program documents and produces (the activity layer) and examination of what the process-management work surrounding the formal program is actually achieving (the process-management dimension). Either alone will misrepresent the capability.

The implication for organisations seeking to address the capability illusion is that the assessment instruments they use must be able to surface process-management work, since the activity-layer assessment alone will reproduce the surface measurement that produces the illusion. The framework, as Chapter 6, Section 6.7.2 sets out, supports this requirement structurally; whether organisations and the assessors who examine them take up the requirement is a substantive question for future research. The matter is revisited in Section 7.9, in connection with practical implications. The chapter turns next, in Section 7.8, to the contribution claims the analysis the chapter has developed warrants the thesis to make.

## 7.8 Theoretical Contributions

The present section draws together the contribution claims that follow from this analysis. The claims are advanced across four theoretical domains, namely intelligence theory, organisational learning theory, institutional theory, and process theory, and a fifth, integrative claim concerns the empirical answer to the foundational research question that the 2023 research agenda paper (Ainslie et al., 2023) raised. Each contribution builds on the published case manuscript (Ainslie et al., 2026) whilst extending it where the broader empirical and conceptual base of the thesis warrants it.

The contributions of the thesis are of three kinds. The primary contribution is empirical and practical: an account of how cyber threat intelligence is operationalised in mature regulated financial services, expressed in the inverted intelligence model and formalised in the Stakeholder-Activity Process Model presented at Figure 6.1. This body of work is the direct answer to the research question, and it is where the thesis makes its principal contribution to intelligence theory. A second, conceptual, set of contributions extends that account into distinct facets of CTI practice: the shadow-culture theme, the risk-conversation ceiling, and the capability illusion. A third set is theoretical and interpretive, comprising the implications the account carries for organisational learning theory, institutional theory, and process theory, which position the empirical contribution within established scholarly conversations rather than constituting the object of the study.

### 7.8.1 Contribution to Intelligence Theory

The thesis contributes to intelligence theory by demonstrating that the four-phase military intelligence cycle, in the mature regulated financial-services contexts examined, is not realised in the form that intelligence doctrine assumes. The published case manuscript advanced this argument from the FINORG-2 case study; the thesis extends it across two case organisations and four validation engagements, with the cross-jurisdictional evidence the international focus group provided. The contribution has three components.

The first component concerns the requirements vacuum at the head of the cycle. Intelligence doctrine assumes that strategic priorities cascade from senior decision-makers downward to producing functions through a Direction phase that articulates intelligence requirements. The thesis evidence demonstrates that, in mature regulated financial services, the cascade does not occur: requirements are generated within the Technology Group rather than received from Leadership. The contribution lies in the structural account of why the cascade fails: the operational positioning of CTI denies the function direct engagement with the strategic conversations; the semantic boundary between Business and Technology prevents Leadership from articulating requirements in terms the producing function can act upon; the institutional form of board-level governance translates CTI out of itself before it reaches the level at which strategic priorities are formed. The cascade does not fail through inattention or capability deficit; it fails because the structural conditions doctrine assumes do not obtain.

The second component concerns the feedback architecture. Intelligence doctrine treats feedback as constitutive of the cycle, with evaluative, requirements-refinement, quality, and peer feedback connecting the four phases into an iterative learning system. The thesis evidence demonstrates that in civilian organisational contexts these feedback mechanisms fail systematically across all stakeholder interfaces. The contribution lies in the structural explanation of why: where military doctrine enforces feedback through hierarchical command authority, civilian organisations rely on voluntary collaboration; where command authority is absent, the feedback that doctrine prescribes does not develop organically, and the absence is not a process deficiency but a structural property of the institutional form within which CTI is practised.

The third component concerns the boundary at which CTI is translated for board consumption. The risk-conversation ceiling, articulated in Section 7.4, identifies a structural property of how CTI relates to board-level governance that intelligence doctrine does not engage. CTI as a discipline appears not to survive translation to the formal board-governance interface in CTI form; it is recast in risk-framed form. The contribution lies in the recognition that this is not a defect of any organisation’s CTI program but a structural feature of the relationship between CTI and the institutional form of board governance, and in the analytical machinery (the framework’s process-management dimension) within which the boundary translation can be examined.

Taken together, the three components challenge the assumption, implicit in much CTI literature, that intelligence doctrine can be successfully adopted in civilian contexts through technical implementation alone. The thesis demonstrates that the social, governance, and authority structures enabling intelligence practice in military contexts have no straightforward civilian equivalent, and that the translation of doctrine across that boundary is more consequential than the literature has recognised. The contribution is, a cautionary one: the thesis does not propose that civilian organisations can or should reproduce military intelligence practice, but it does propose that civilian CTI practice cannot be assessed against doctrinal expectations without accounting for the structural conditions under which it operates. A fourth contribution stands apart from the three, in that it concerns the doctrine as an instrument of research rather than as a description of practice. The intelligence cycle specifies the phases through which intelligence is produced and leaves unspecified who performs them; the actor is absent from the architecture. That the cycle abstracts away from the actor is not a new observation, having been made by Hulnick (2006) and rehearsed in the intelligence-studies literature for two decades, as Chapter 2, Section 2.3.4 records. What that literature has not supplied is an instrument in which the dimension is specified rather than called for. The thesis supplies one, and the consequence for research is the contribution claimed here: a study that adopts the intelligence cycle to examine intelligence as it is practised must specify the actor dimension before the cycle can carry the enquiry, because without it the doctrine cannot support an account of whether direction is being given, by whom it is given, or to whom. The finding reported above is the demonstration. Had the cycle been used alone, the inversion would have been invisible, since an inversion is a statement about who occupies a phase, and a framework that does not represent occupancy cannot register a change in it.

### 7.8.2 Contribution to Organisational Learning Theory

The thesis contributes to organisational learning theory by demonstrating how the absence of feed-forward and feedback processes prevents the institutionalisation of intelligence practices and produces persistent rather than temporary dysfunction. The published manuscript developed this from the FINORG-2 case using Crossan et al.’s (1999) 4I framework; the thesis extends it in two respects.

The first extension concerns the empirical reach. Where the published paper documented learning failure at FINORG-2, the thesis documents the same failure at FINORG-1 and confirms it across the four validation engagements. The systematic absence of feedback mechanisms is not a feature of one organisation’s practice but a structural feature of CTI practice across the cases and the wider practitioner community. The Crossan et al. framework, applied across the broader empirical base, supports a stronger claim than the published paper was in a position to make: that civilian CTI practice in regulated financial services produces, by virtue of its structural conditions, a learning impediment that operates uniformly across organisations sharing those conditions. The finding has a precedent in the adjacent domain of incident response. Ahmad, Desouza, Maynard, Naseer, and Baskerville (2020) show that whether learning from security incidents, including the compilation of threat intelligence, reaches the security management function depends on how strongly incident response and security management are integrated; where the link is weak or absent, those learning opportunities are lost. The present thesis observes a comparable impediment in CTI and locates it in the stakeholder structure of the intelligence cycle.

The second extension concerns the analytical role of the shadow culture frame the thesis develops in Section 7.5. Where the formal CTI cycle exhibits learning failure across all four processes of the Crossan et al. framework, the process-management dimension within which shadow culture operates exhibits, in some manifestations, learning that the formal cycle does not capture. The long-tenured executive relationships at FINORG-2, the informal evaluative work through which consumers determine the reliability of producers, and the relational mechanisms through which distinctive practices become embedded in particular executive teams all constitute learning of a kind, conducted outside the formal cycle and not propagating to the organisational level where it might inform broader practice. The contribution lies in the recognition that the learning impediment in CTI is not a uniform absence of learning but a structural pattern in which learning occurs in the process-management dimension, invisible to organisational governance, and fails to occur in the formal cycle where governance assumes it does. Organisational learning theory applied to CTI must therefore engage both layers of the framework to characterise the actual learning conditions accurately.

### 7.8.3 Contribution to Institutional Theory

The thesis contributes to institutional theory by extending the institutional-isomorphism account developed in Ainslie et al. (2026) from a national claim about Australian financial services to a transnational one about regulated financial services more broadly. The published paper argued that DiMaggio and Powell’s (1983) three mechanisms (coercive, normative, mimetic) produce structural similarity in CTI configuration across Australian financial institutions; the thesis extends the argument in three respects.

The first concerns the regulatory stack. The thesis evidence demonstrates that coercive isomorphism operates not through any single regulatory regime but through stacked, overlapping regimes (APRA CPS 234, Basel III, Sarbanes-Oxley, DORA, NIS2, ECB reporting, G7) whose effects on CTI positioning reinforce rather than fragment across jurisdictions. The international focus group surfaced these instruments as material drivers of CTI practice in their respective jurisdictions. The contribution to institutional theory lies in the recognition that coercive isomorphism, in the contemporary regulated-financial-services context, operates transnationally rather than within national boundaries, and that the structural configurations the regimes produce are reinforced through their cumulative weight rather than determined by any single regime alone.

Why does the regulatory stack produce this convergence? The regulatory regimes that operate on regulated financial services do not, in the contemporary period, originate within national regulators acting independently. They are produced within a transnational regulatory architecture whose purpose is precisely the production of regulatory convergence. The Financial Stability Board, established by the G20 in 2009, coordinates cross-jurisdictional regulatory dialogue in financial services; the Bank for International Settlements, through the Basel Committee (BIS, 2021), sets the prudential standards that national regulators including APRA implement domestically; the International Monetary Fund’s Financial Sector Assessment Programs monitor compliance across member jurisdictions; and the World Bank and the Committee on Payments and Market Infrastructures supply the implementation architecture for payment-system standards.

The architecture operates horizontally across jurisdictions through formal coordination mechanisms, peer review, and binding consultation processes; this coordination contributes to regulatory similarity across jurisdictions rather than similar national solutions arising independently. The evidence does not isolate the causal effect of any single institution or regime; it supports the interpretation that the structural pattern the chapter has examined is shaped by overlapping coercive, normative, and mimetic pressures operating beyond national boundaries, an interpretation with which the cross-jurisdictional evidence the international focus group supplied is consistent.

The second concerns the analytical role of normative isomorphism. The professional certifications, intelligence-sharing communities, and benchmarking practices that propagate consistent professional norms about CTI configuration are themselves transnational; CISSP and CISM are recognised internationally; FS-ISAC operates across jurisdictions; peer-bank intelligence-sharing arrangements cross borders routinely. Normative isomorphism in CTI is therefore not a national but a transnational mechanism, and the structural similarity it produces operates through professional infrastructures that no single national regulator controls.

The third concerns what may be termed institutional decoupling. The thesis evidence demonstrates that organisations decouple their formal CTI structures from the substantive decision-making the structures ostensibly support. The decoupling is not the ceremonial decoupling of mainstream institutional theory, in which formal structure exists for legitimacy purposes whilst actual practice operates independently of it. The decoupling of the thesis documents is technical: sophisticated technological capability exists, operates as designed, and produces measurable activity, but the activity is disconnected from the strategic decision-making the capability is intended to inform. The capability illusion examined in Section 7.7 is the surface manifestation of this technical decoupling. The contribution to institutional theory lies in the identification of a form of decoupling that the literature has not fully characterised: a decoupling between sophisticated technical capability and the strategic functions the capability ostensibly serves, sustained by the measurement systems the technical capability itself enables.

### 7.8.4 Contribution to Process Theory

The thesis contributes to process theory by demonstrating what rigorous process-theoretic inquiry can reach in a domain variance approaches do not adequately address. The contribution operates on three dimensions.

The first concerns the methodological warrant for process theory in CTI research. The 2023 research agenda paper (Ainslie et al., 2023) called explicitly for process-based rather than variance-based approaches to CTI practice research, on the grounds that practice researchers aim to contribute knowledge related to doing rather than knowing in order to change activities in situ rather than to form concepts in the mind. The recent literature on process theory in IS (Alsubaie, Caldwell, et al., 2025; Niederman, 2021; Pentland et al., 2017) advances the same case for the IS field more generally. The thesis answers the call directly: the inverted intelligence model, the shadow culture, the risk-conversation ceiling, and the capability illusion are dynamic, sequential, contextually embedded patterns that emerge across actors, phases, and time, and that variance theory could not have surfaced. The contribution lies in the demonstration that the methodological commitment process theorists have articulated yields, in the CTI domain, substantive empirical and conceptual results.

The second concerns the populated process model. The 2023 research agenda paper presented a generic template for CTI practice theory in organisations, structured as a two-dimensional artefact comprising stakeholder roles across the horizontal and process phases across the vertical, with cell content describing the activities undertaken by particular stakeholders during particular phases. The framework developed and validated across the thesis populates that template with empirical content drawn from two case organisations and four validation engagements. The contribution lies in the demonstration that the template, when populated empirically, supports the kind of practice-oriented theoretical work the agenda paper proposed: the process model is not merely an analytical artefact but a diagnostic instrument that organisations can use to examine their own CTI practice, identify structural patterns, and design remedial intervention.

The third concerns Radeke’s (2010) three-level architecture for process-theoretic case research. Radeke distinguishes processual sequences, causal conditions, and outcomes as three structural levels at which process-theoretic inquiry operates, and proposes that rigorous process-theoretic case research must address all three. The thesis structure aligns with this architecture: Chapter 5 documents the processual sequences across two case organisations; Chapter 6 establishes the structural integrity of the documentation through cross-engagement validation; Chapter 7 takes up the causal conditions (§7.3) and the outcomes (§§7.4 to 7.7). The contribution lies in the demonstration that the three-level architecture is an analytical scaffolding within which substantive process-theoretic claims can be made. The thesis’s claims about the inverted pattern’s structural drivers, the risk-conversation ceiling, the shadow culture, and the capability illusion all rest on the architecture’s integrity, and the architecture is itself a methodological resource that other process-theoretic research in IS can draw on.

### 7.8.5 Integrative Contribution: An Empirical Answer to the Foundational Research Question

The four theoretical contributions detailed in the preceding subsections are, in combination, an empirical answer to the foundational research question the 2023 research agenda paper raised: how can cyber-threat intelligence be operationalised to support cybersecurity decision-making in organisations? The agenda paper identified the question as the central concern of the practice research agenda it proposed, and noted that very little empirical material existed on which the question might be answered.

The thesis answer, on the analysis the chapter has developed, comprises five findings. First, CTI in mature regulated financial services is operationalised through a structurally inverted intelligence model, in which requirements are generated within the Technology Group and pushed outward and upward to consumers. Second, the inversion is produced by structural conditions (operational positioning, the semantic boundary, technology amplification, and feedback failure) that are not within the gift of the CTI function to revise. Third, the formal CTI cycle is sustained by process-management work conducted in the shadow culture, where the analytical depth of the work depends on the relational and tenure conditions of the executive team rather than on CTI capability or technology investment. Fourth, the production of curated intelligence and the capability illusion it sustains operate to conceal the inadequacy of the formal cycle from the organisations relying on it. Fifth, securing more substantive board engagement with CTI in CTI form would require governance reform that lies outside the conventional remit of the CTI function. The answer is empirical, structural, and bounded; the bounding is itself part of the contribution, in that the thesis declines to make the strong-form contribution claim that mainstream CTI literature would invite.

The thesis claim is that this answer constitutes a substantive contribution to the practice research agenda the 2023 paper proposed. The contribution is not the only possible answer the agenda paper invited; the thirty-three research questions identified in the agenda’s Table 1 mark out a substantial research program of which the thesis addresses one foundational question and provides empirical material bearing on several others. The contribution is, however, the first systematic empirical answer to the foundational question, and it provides the methodological and conceptual resources (the framework, the process-management dimension, the shadow culture frame, the institutional analysis) that subsequent work on the further questions can build on. The implications for future research are taken up in Chapter 8.

## 7.9 Practical Implications

The chapter has developed the analytical and theoretical contributions of the research; it remains to articulate the practical implications. The contributions to practice are addressed across four interlocutors: the CTI function itself, the executive teams within which CTI operates, the governance structures within which executive teams are accountable, and the assessors (internal and external) who examine CTI capability. Each is taken up briefly.

### 7.9.1 For the CTI Function

For the CTI function itself, the framework provides a diagnostic instrument that supports honest assessment of the function’s practice across both the activity layer and the process-management dimension. The function can use the framework to identify, cell by cell, where formal practice falls short and where process-management work compensates, where capability deficits warrant remediation and where the deficits are produced by structural conditions outside the function’s remit, where feedback mechanisms are absent and where informal compensation has institutionalised itself in particular practitioners’ routines. The framework does not prescribe the function’s practice; it surfaces the practice for examination, and the examination is itself the precondition for any subsequent improvement.

Four recommendations follow for the CTI function. The first concerns its engagement with the Business Group. The semantic boundary of Section 7.3.2 is not principally a problem with the Business Group’s capacity to articulate requirements; it is a structural feature of the relationship between two interpretive frames, and addressing it requires sustained translational work rather than improved requirements-elicitation. The function might profitably invest in the relational and translational capabilities of senior practitioners, recognising that the value of those capabilities is not measurable through the activity-layer metrics that platforms generate. The second concerns source validation. The Processing phase as Section 7.3.4 documented carries, in the case organisations, no formal source-validation function; the Focus Group 1 recommendation that the framework be extended to recognise this as a constituent activity is taken up in the final model presented in Chapter 6, Section 6.7. The function should attend to source-validation as a substantive analytical practice, not as a tooling feature delegated to the platforms. The third concerns external liaison. The Focus Group 1 observation that external liaison occurs at every level of CTI seniority should be reflected in the function’s structure: external relationships are not the senior practitioner’s sole preserve, and the function’s analytical depth depends on the cultivation of external relationships across all four roles within the Technology Group. The fourth concerns the governance boundary, and follows from the position stated at Section 7.6.3. The function cannot revise the arrangements that produce the risk-conversation ceiling, and the practical consequence is twofold. It should cease treating board non-consumption of CTI in CTI form as a deficiency in its own products, remediable through better presentation, since the evidence of this thesis is that it is not; effort expended there is effort expended against a structural condition and will not succeed. It should, in place of that effort, document the boundary and its consequences in terms the audit and risk committee is constituted to act upon, which is to say in terms of the decisions the organisation is making without the intelligence it holds. The recommendation is not that the function undertake governance reform, which is beyond its remit and its authority. It is that the function stop absorbing, as a failure of its own practice, a condition it did not create and cannot itself remedy, and instead place that condition before the parties who can.

### 7.9.2 For Executive Teams

For executive teams within which CTI operates, the practical implications are more substantial than the conventional CTI literature recognises. The case study evidence at FINORG-2 indicates that the analytical depth of CTI within an organisation is materially affected by the relational and tenure conditions of the executive team, and the implication is that executive-team stability, particularly between the CISO and senior business-strategy leadership, is a substantive condition of CTI operationalisation. The implication runs counter to the conventional assumption that CTI capability is principally a function of investment, technology, and headcount. It suggests that organisations seeking to improve CTI operationalisation at the strategic level might profitably attend to the human-resources, succession-planning, and executive-development conditions of the senior cybersecurity and strategy functions, with particular attention to the conditions under which long-tenured working relationships can develop and be sustained.

A second implication follows from the discussion of curated intelligence in Section 7.7. Executive teams should be cautious about relying on activity-layer assessments of CTI capability, since such assessments measure the visible surface and not the substance of the function’s contribution to decision-making. Periodic substantive review of what the CTI function is actually contributing to strategic decisions, conducted outside the activity-layer measurement regime, is more analytically informative than the metrics the platforms generate. The framework provides the analytical machinery for such review.

A third implication concerns the understanding that consumers bring to the cycle. The FINORG-2 evidence describes a circular condition in which consumers cannot articulate requirements because they do not understand the intelligence apparatus well enough to formulate questions of it (§5.3.4.3), and at FINORG-1 the weekly threat report already functions informally as a form of education for its readership (§5.2.7.3). Education on the purpose and mechanics of the intelligence cycle, directed at middle and senior managers in the Business Group and at the executives who constitute the Leadership Group, offers one means of building the shared interpretive frame on which the Direction phase depends. Case-based learning is a promising vehicle: a systematic review of cybersecurity leadership education finds that it has potential to develop the attitudes and metacognitive abilities on which leadership competence depends (Anderson, Ahmad, & Chang, 2024). Such education complements rather than replaces the translational work of Section 7.9.1, and it does not of itself alter the structural conditions examined in Section 7.3; its contribution lies in reducing the interpretive distance across which that work must be done.

### 7.9.3 For Governance Structures

For the governance structures within which executive teams are accountable, the implications are the most consequential and the most uncomfortable. The thesis position in Section 7.6 was that securing more substantive board engagement with CTI in CTI form would require governance reform that lies outside the conventional remit of the CTI function. The practical implication is that boards, audit and risk committees, and the regulatory architecture within which financial institutions operate should consider whether the governance arrangements through which they engage with cybersecurity adequately support the kind of CTI engagement the discipline aspires to. The risk-conversation ceiling examined in Section 7.4 is not a defect to be corrected through CTI advocacy; it is a structural property of how board governance is constituted, and addressing it requires consideration of how the institutional form of board governance might be revised to make space for CTI in CTI form rather than only in risk-framed translation.

The thesis does not propose specific governance reforms, since the governance domain is outside its empirical remit and any proposal would lack the empirical warrant the thesis’s claims within the CTI domain enjoy. The thesis does propose, however, that the governance question is a substantive question for further research and that the framework’s identification of the boundary at which CTI is translated provides analytical resources on which governance-domain work can build.

### 7.9.4 For Assessors

For assessors of CTI capability, including internal audit functions, external regulators, supervisory boards, and the consultants and auditors organisations engage to examine their CTI programs, the practical implications follow from the capability illusion examined in Section 7.7. Assessment instruments that operate on the activity layer alone will reproduce the surface measurement that produces the illusion; honest assessment requires methods capable of surfacing the process-management work that sustains the activity. The framework supports this requirement structurally, and assessors might consider how their assessment instruments could be revised to engage both layers.

Three specific implications follow. First, assessors should attend to the conditions under which the formal CTI cycle is sustained, including the relational and translational work conducted by the CISO and the Business Group, the informal evaluative practices through which the function calibrates its outputs, and the external liaison through which intelligence flows that the formal program does not capture. Second, assessors should be cautious about volume-based metrics (indicators processed, alerts generated, reports produced) as evidence of CTI capability; such metrics measure activity rather than value, and high values can coexist with low actual contribution to decision-making. Third, assessors should consider whether their assessment regimes themselves contribute to the capability illusion by rewarding the activity-layer documentation that the illusion sustains. The proposition is not advanced as a critique of any specific assessor or assessment regime; it is advanced as a substantive question that assessors might profitably consider in light of the evidence the thesis has assembled.

## 7.10 Forward to Chapter 8

The discussion this chapter has developed sets up the conclusion in Chapter 8 in three respects. First, the contribution claims advanced in Section 7.8 require formal restatement against the research question and the research objectives, with attention to the relationship between the published case manuscript (Ainslie et al., 2026) and the thesis as a whole. The conclusion is the appropriate place for that restatement. Second, the bounded-contribution position the chapter has taken (that operationalising CTI fully requires governance-domain work the framework does not address) implies a substantive future-research agenda that includes the governance dimension, the international and cross-sectoral extension of the framework, the further development of the shadow-culture frame, and the practice-praxis questions raised in the 2023 research agenda paper that the thesis has not addressed. The conclusion is the appropriate place for that agenda. Third, the limitations of the research require acknowledgement: the empirical base is bounded to mature regulated financial services and to the practitioner population the validation engagements engaged; the analytical claims are bounded by the validation criteria the research applied; the bounding is honest, but it is bounding, and the conclusion should articulate it.

Beyond these three matters, the conclusion has a closing role: to restate, briefly, the research journey from the 2023 agenda paper through the published case manuscript to the thesis as a whole, and to identify the substantive contribution the work has made to CTI as a discipline, to the IS field within which the work has been conducted, and to the practitioner community whose practice the work has examined. That closing role is the proper subject of Chapter 8.

# Chapter 8
# Conclusion

## 8.1 Introduction

This section summarises the research as a whole, and is intended to be read as a self-contained account of the problem, the question, the approach, the findings, and the contributions, without recourse to the substantive chapters.

### 8.1.1 The Research Problem

The research addresses a problem of integration. Organisations have adopted cyber threat intelligence in considerable measure, yet the scholarship that surrounds the practice describes what it is composed of, namely its technologies, its governance arrangements, and its organisational practices, far more completely than it explains how those elements are brought together and made to work (Chapter 1). The systematic literature review reported in Chapter 2 established the gap with precision. It identified three deficiencies in the existing body of work: the absence of a multi-stakeholder perspective, the field having examined CTI predominantly from within the technical function rather than across the organisation as a whole; an operationalisation deficit, the field having described the components of the practice more completely than the organisational work through which they are enacted; and the absence of a full integration of the intelligence cycle, the integrative architecture the field inherited from intelligence studies sitting underused in the very literature that most requires it.

The cumulative finding of the review was that no prior research combined all three dimensions. The technological, governance, and socio-technical perspectives that Chapter 2 distinguished each addressed part of the operationalisation question in isolation; none examined how stakeholders across the organisation enact the phases of the intelligence cycle together. It is this gap, as consequential for those who practise CTI as for those who study it, that the thesis takes up.

### 8.1.2 The Research Question

The thesis is guided by a single principal question: how do organisations operationalise CTI? Beneath it, five subsidiary questions structure the inquiry, concerning the constituent activities of operationalisation, the stakeholders who enact them, the manner in which the intelligence cycle is realised or inverted in practice, the structural conditions that explain the observed patterns, and the extent to which the account resonates beyond the case organisations (§1.3). The question is posed in process-theoretic terms. It asks not what CTI is, nor what variables predict its success, but how the practice unfolds across actors, phases, and time, and the thesis has maintained that process-theoretic posture throughout.

### 8.1.3 The Research Approach

The study is interpretive and constructivist in orientation, concerned with how the operationalisation of CTI is understood and enacted by those who practise it rather than with the measurement of variables abstracted from that practice. It takes the four-phase intelligence cycle, namely Direction, Collection, Processing, and Dissemination, as its kernel theory. The term is used in the design-science sense of Walls et al. (1992): the intelligence cycle is not advanced as an explanatory theory but as the established body of thought from which the framework draws its structure, the reference point from which its constructs are derived and against which its emergent findings are interpreted (Chapter 3; Chapter 4). The framework crosses the cycle with the organisational stakeholders who enact its phases, and it is this crossing that the empirical work populates and tests.

The inquiry proceeds in three sequential phases. Phase 1 developed the conceptual framework through consultation with experienced practitioners, engaging the Pilot Group and the Test Group. Phase 2 investigated the operationalisation of CTI empirically through two in-depth case studies of mature programs at large regulated Australian financial institutions, anonymised as FINORG-1 and FINORG-2. Phase 3 submitted the refined framework, and the case findings derived through its application, to validation by two panels of practitioners, an Australian panel of seven and an international panel of four spanning European, United Kingdom, and United States financial services. Thirty-one practitioners contributed across the empirical phases, seventeen senior practitioners through the four validation engagements and fourteen participants through the case study fieldwork. Because the study is interpretive, its quality is to be judged by the trustworthiness criteria of credibility, transferability, dependability, and confirmability rather than by the criteria proper to experimental work (Chapter 3). The term validation is used throughout in the interpretive sense established in Chapters 3 and 6, denoting the assessment of resonance, plausibility, utility, and preliminary transferability with practitioners beyond the case organisations, rather than statistical or predictive verification.

### 8.1.4 The Principal Empirical Findings

The principal empirical finding is an inverted intelligence model. Contrary to the doctrinal expectation that intelligence requirements descend from senior decision-makers through the cycle, in the case organisations examined, and in the practitioner accounts gathered through validation, Direction was observed to originate primarily within the Technology Group, travelling outward and upward to consumers who did not request it. The four phases of the cycle are concentrated within the Technology Group, with the Leadership and Business Groups engaging only at its endpoints and not at all in its analytical core, so that the cycle operates as a unidirectional production process rather than as the iterative learning system doctrine intends. The pattern was observed in FINORG-1 and replicated in FINORG-2, anticipated by the Phase 1 consultations, and recognised across the Phase 3 validation engagements as faithful to the participants' own experience. Its consistency across cases, phases, and validation engagements is the ground on which it is advanced as a structural feature of the settings examined rather than a local dysfunction of either organisation.

The inversion is produced by four mutually reinforcing structural drivers, developed in Chapter 7. The operational positioning of CTI within the Technology Group denies the function direct engagement with the strategic conversations it ought to serve. The semantic boundary between Business and Technology stakeholders inhibits the knowledge transfer that doctrine assumes. Technology platforms amplify and institutionalise the bottom-up pattern by encoding analyst assumptions, rewarding velocity over deliberate analysis, and measuring activity rather than value. And the systematic absence of feedback across the cycle removes the corrective mechanism through which the pattern might otherwise be revised. Each driver alone would degrade the practice; the four in combination produce the inverted model in the precise form the case studies and validation engagements documented. No single intervention within the gift of the CTI function disturbs the system, which is the reason the thesis locates the conditions for change beyond that function.

Three further findings extend the account. The risk-conversation ceiling, articulated by the international focus group, names the structural translation of CTI at the board boundary: intelligence does not survive translation to the formal board-governance interface in its own form but is recast there as a risk-framed conversation. The shadow culture frame designates the encompassing pattern of informal, contextual, and governance-mediated work through which the practice is actually sustained, within which the shadow intelligence systems of Ainslie et al. (2026) are one specific manifestation. And the capability illusion describes the state in which curated intelligence, technically competent products that meet formal requirements but lack strategic relevance, is mistaken for capability, because activity-layer measurement is permitted to substitute for the assessment of decision value.

These findings together support a bounded answer to the question, raised in validation, of whether the non-consumption of CTI at the board level is a capability problem or a governance problem. The thesis answers that it is principally a governance problem, with capability conditions contributory but not determinative. Securing more substantive board engagement with CTI in its own form would require reform of the governance arrangements within which boards operate, and that reform lies beyond the conventional remit of the CTI function. These findings, and the contributions drawn from them in the sections that follow, are advanced as analytically transferable propositions concerning comparable mature regulated financial-services settings, and not as statistically generalisable claims about organisations at large.

### 8.1.5 The Objectives and the Questions Answered

The aim of the thesis was to develop, apply, and assess a process model that explains how organisations operationalise CTI, organised through the intelligence cycle and the organisational stakeholders who enact its phases. In pursuit of that aim the study set itself five objectives, each of which has been discharged. The first, to synthesise the existing literature so as to establish, with precision, the gap the study addresses, was met in the systematic review of Chapter 2. The second, to develop a conceptual framework through consultation with experienced practitioners, was met in the Phase 1 expert consultation reported in Chapter 4, through which the Stakeholder-Activity Process Model was constructed and iteratively refined. The third, to investigate the operationalisation of CTI empirically through case studies of organisations in which the practice is established, was met in the Phase 2 fieldwork reported in Chapter 5. The fourth, to explain the structural conditions that shape the observed patterns of operationalisation, was met in the discussion of Chapter 7, which identified the four structural drivers of the inverted pattern. The fifth, to assess the resulting framework with practitioners drawn from the field, was met in the Phase 3 validation reported in Chapter 6.

In answer to the principal research question, organisations in the mature regulated financial-services contexts examined operationalise CTI through a stakeholder-activity process in which the formal intelligence cycle is enacted unevenly across the Leadership, Business, and Technology Groups, in which Direction is generated primarily within Technology rather than descending from Leadership or Business, and in which the organisational value of intelligence depends upon process-management work that translates, filters, and sustains it outside the formal cycle. The five subsidiary questions are answered in summary at Table 8.1, and at length across Chapters 5, 6, and 7.

**Table 8.1 - Answers to the Research Questions**

| Research question | Concise answer |
| --- | --- |
| 1. Principal: How do organisations operationalise cyber threat intelligence? | Through a stakeholder-activity process in which the formal intelligence cycle is enacted unevenly across Leadership, Business, and Technology, with much of the substantive work sustained through informal process-management activity. |
| 2. What components, phases, and stakeholder activities constitute operationalisation? | The four phases of Direction, Collection, Processing, and Dissemination, enacted through a formal activity layer and an informal process-management layer. |
| 3. Which stakeholders enact those activities, and with what division of responsibility? | The Leadership, Business, and Technology Groups, with Technology carrying the analytical core, and Leadership and Business engaging principally at the endpoints of the cycle and through translation. |
| 4. How is the intelligence cycle realised, inverted, or left unrealised? | It is realised formally but inverted in practice, Direction emerging primarily from Technology rather than cascading from Leadership, and the feedback that would close the cycle is largely absent. |
| 5. What structural conditions explain the observed patterns? | Four mutually reinforcing drivers: operational positioning, the semantic boundary between Business and Technology, technology amplification, and the absence of feedback. |
| 6. To what extent does the account transfer beyond the case organisations? | Analytically, to comparable mature regulated financial-services settings, subject to the reader's judgement and to further empirical work; not statistically, to organisations at large. |

### 8.1.6 The Theoretical and Practical Contributions

The thesis makes contributions across four domains of theory. To intelligence theory, it demonstrates that, in the mature regulated financial-services contexts examined, the intelligence cycle is not realised in the form doctrine assumes, for want of the social, governance, and authority structures that sustain intelligence practice in military settings. To organisational learning theory, it demonstrates that the feed-forward and feedback flows on which learning depends are systematically absent from the formal cycle, and that such learning as occurs is displaced into the shadow culture, where organisational governance cannot see it. To institutional theory, it sharpens the isomorphism account of CTI configuration from a national to a transnational claim, and identifies a technical decoupling distinct from the ceremonial decoupling the literature describes. To process theory, it contributes a populated stakeholder-activity process model and demonstrates what rigorous process-theoretic inquiry can reach in a domain that variance approaches do not adequately address.

The practical contribution is the Stakeholder-Activity Process Model itself, offered as a diagnostic and developmental instrument. Its practical value lies in making visible whether CTI activity is merely present, or whether it is connected to the stakeholder direction, feedback, and decision processes that give intelligence its organisational value. The contribution extends to the implications the findings carry for the CTI function, for the executive teams within which it operates, for the governance structures to which those teams are accountable, and for the assessors who examine CTI capability. The single implication that unifies these is that operationalising CTI effectively in mature regulated financial services is, in substantial part, a matter of organisational governance and executive-team condition rather than of CTI practice alone.

## 8.2 Contributions to Knowledge

The contributions to knowledge are restated here in consolidated and assertive form. Each is developed at length in Chapter 7, Section 7.8; the purpose of the present section is to state the thesis's final claim to contribution across the four theoretical domains it engages. The three contributions foreshadowed in Chapter 1, Section 1.8, namely the conceptual, the empirical, and the methodological, are specified here across the four theoretical domains in which they land: the conceptual and empirical contributions are given their theoretical expression in the four subsections that follow, the methodological contribution is stated separately at Section 8.2.5, and the contributions to practice are restated separately at Section 8.3. The arrangement follows the structure of engaged scholarship set out by Mathiassen (2017) and adopted in the research design: a study returns to the problem it addressed, to the area of concern from which it drew, to the framing it worked within, and to the method by which it proceeded. The four theoretical subsections carry the return to the area of concern; Section 8.2.1 carries the return to the framing; Section 8.2.5 carries the return to the method; and Section 8.3 carries the return to the problem.

### 8.2.1 Intelligence Theory

The thesis contributes to intelligence theory a structural account of the intelligence cycle as it is enacted in civilian regulated financial services. The cycle, formalised in military doctrine and treated in the CTI literature as directly transferable, was found, in the contexts examined, not to be realised in the form doctrine assumes, and to depart from it in three specific respects: the requirements cascade at the head of the cycle does not occur, but is replaced by a bottom-up flow doctrine cannot anticipate; the feedback architecture that doctrine treats as constitutive of the cycle fails systematically across every stakeholder interface; and, at the board boundary, CTI is translated out of itself. The departure is not attributable to capability deficit but to the absence, in the civilian contexts examined, of the command authority and hierarchical structures that enforce direction and feedback in military practice. The contribution is that civilian CTI cannot be assessed against doctrinal expectations without accounting for the structural conditions under which it operates, a caution the literature has not previously registered. The relation between this contribution and the epistemological position declared at Section 4.2.1, where the cycle was adopted as scaffolding rather than as a proposition to be tested, warrants a sentence, because an examiner may reasonably ask whether the two are consistent. They are. What was tested was not the cycle but the practice: an instrument constructed upon the cycle was deployed to document what organisations do, and the divergence reported here is a divergence of practice from doctrinal expectation rather than a defect in the cycle as a construct. The cycle served as a serviceable scaffold, which is what a kernel theory is required to be. It was in the course of building upon it that the scaffold was found to want a dimension. That dimension is the actor: doctrine specifies the phases through which intelligence is produced and leaves unspecified who performs them. Supplying it is a contribution to intelligence theory in its own right, and it is stated as such at Chapter 7, Section 7.8.1.

### 8.2.2 Organisational Learning Theory

The thesis contributes to organisational learning theory a demonstration, on cross-case evidence, that the flow of learning that Crossan et al. (1999) describe is systematically absent from formal CTI practice. Feed-forward is disrupted, the individual learning of the analyst failing to propagate to organisational interpretation and integration; feedback is disrupted, institutionalised strategic priority failing to propagate to individual practice. The consequence, and the substance of the contribution, is that learning does not disappear but is displaced into the shadow culture, where it is conducted in the relational and tenure conditions of particular executive teams and remains invisible to the organisational governance that assumes it occurs within the formal cycle. Organisational learning theory, applied to CTI, must therefore engage both layers of the framework if it is to characterise the actual learning conditions accurately.

### 8.2.3 Institutional Theory

The thesis contributes to institutional theory a sharpening of the isomorphism account of CTI configuration from a national-jurisdictional claim to a transnational one. Following DiMaggio and Powell (1983), the coercive, normative, and mimetic pressures that produce structural similarity in CTI configuration are shown to operate not within national boundaries but transnationally, through stacked and overlapping regulatory regimes and transnational professional infrastructures. The convergence they produce is consistent with the operation of a transnational regulatory architecture, including institutions such as the FSB, BIS, IMF, and World Bank, whose work contributes to regulatory similarity across jurisdictions. The thesis does not isolate the causal effect of each institution or regime, but treats the evidence as supporting an institutional reading in which CTI configuration is shaped by overlapping regulatory and professional pressures. The thesis further identifies a technical decoupling, distinct from the ceremonial decoupling of mainstream institutional theory. Technical decoupling refers here to a condition in which CTI systems and platforms operate effectively at the technical level, producing measurable activity, whilst remaining disconnected from the strategic decision-making they are intended to inform. Where ceremonial decoupling separates a formal structure maintained for legitimacy from the practice that proceeds independently of it, technical decoupling separates a capability that functions exactly as designed from the strategic purpose it ostensibly serves, and it is sustained by the very measurement systems that capability enables.

### 8.2.4 Process Theory

The thesis contributes to process theory a substantive, populated stakeholder-activity process model, and a demonstration of what rigorous process-theoretic inquiry can reach in a domain that variance approaches do not adequately address. The model populates, with empirical content from two case organisations and four validation engagements, the generic template that the 2023 research agenda proposed, with its inquiry structured across Chapters 5, 6, and 7 according to Radeke's (2010) three-level architecture(2010). The thesis thereby stands as one substantive answer to the calls for renewed process-theoretic work in information systems advanced by Pentland et al. (2017), Niederman (2021), and Alsubaie et al. (2025), and demonstrates that the methodological commitment those authors articulate yields, in the CTI domain, substantive empirical and conceptual results.

These four theoretical contributions are not separate. They integrate into the unified account that Chapter 7, Section 7.8.5 articulated: CTI in mature regulated financial services is operationalised through a structurally inverted model, produced by conditions the function cannot itself revise, sustained by process-management work in the shadow culture, and concealed from the organisations that rely on it by the capability illusion. In providing that account, the thesis answers the foundational research question that Ainslie et al. (2023) raised, and thereby contributes to the research program the 2023 paper opened. The relationship between the thesis and its two associated publications is stated for the record: the 2023 paper proposed the model form and called for its development; the 2026 paper reported the FINORG-2 case; the thesis operationalises the proposed form across two cases and four validation engagements and adds the risk-conversation ceiling and the shadow culture frame that neither paper contained. Consistent with the University of Melbourne requirements governing published material (clause 3.11(b)), both publications are treated as independent works, cited but not incorporated into the coded corpus.

### 8.2.5 Method

The thesis contributes to method a procedure for evidencing a claim about the state of a field. The difficulty the procedure addresses is general: a thesis that rests upon a gap must show that the gap exists, and the conventional narrative review shows only that the works its author selected do not fill it. The procedure adopted in Chapter 2 constructs a corpus of 413 records and codes each on three dimensions, namely the perspective from which it engages CTI, the depth to which it travels into the operationalisation question, and the extent of its engagement with the intelligence cycle as an analytical architecture. The gap is then read off the distribution: broad and shallow engagement with operationalisation, and an unoccupied conjunction of depth and cycle engagement at the point where the thesis situates itself. The decision rules governing boundary cases are stated with worked examples and reproduced at Appendix 1, so that the coding is open to audit by a reader who wishes to test its consistency rather than take it on trust. The contribution is not the corpus, which is particular to CTI, but the procedure, which is not: any field whose literature is voluble but inattentive to a specific question presents the same difficulty, and admits the same solution.

## 8.3 Contributions to Practice

The practical contributions are restated here in consolidated form; they are developed in Chapter 7, Section 7.9.

### 8.3.1 The Framework as Diagnostic Instrument

The first practical contribution is the framework itself, offered to organisations as a diagnostic and developmental instrument. Its two-layer construction supports honest assessment of CTI capability against both the activity layer, what an organisation's policy, procedure, and platform configuration document, and the process-management dimension, the informal and governance-mediated work that sustains the practice but is documented nowhere. An organisation that assesses its capability against the activity layer alone will reproduce the capability illusion; honest assessment requires both layers, and the framework provides the structure within which both can be examined. The instrument is descriptive and diagnostic rather than normative: it surfaces the practice for examination, and the examination is the precondition for any improvement. Because the instrument is offered for use and not only for reading, the procedure by which an organisation would apply it is stated here. Three steps are involved. The first is to populate the twelve cells from evidence of what is done rather than from the documents recording what should be done, since the divergence between the two is the object of the exercise and a cell populated from policy will return the policy. The second is to mark each populated cell as documented, informal, or absent, which holds the activity layer apart from the process-management dimension and prevents the first from standing for both. The third is to attend to the cells that remain empty, which in both case organisations proved more informative than those that filled. A single question will carry much of the diagnostic weight for an organisation unwilling to undertake the full exercise: for each intelligence product the function issues, who asked for it, and what did the asker do with the answer? A function that cannot answer the first part is producing intelligence without direction; one that cannot answer the second is producing it without demonstrated value; and the two together are the inverted pattern in its operative form. For an assurance function, the same question yields the audit test, since it can be put to a sample of products and answered from records the organisation already holds.

### 8.3.2 Boundary Engagement Beyond the Cyber Threat Intelligence Domain

The second practical contribution concerns the boundaries at which CTI engages the wider organisation. Organisations seeking substantive board-level engagement should attend not to the technical capability of the production function but to the analytical resourcing of the Business Group's translational role. The case evidence further indicates that the analytical depth of that translation depends materially on the relational and tenure conditions of the executive team, and in particular on the stability of the relationship between the CISO and senior business-strategy leadership. Organisations seeking to improve CTI operationalisation at the strategic level might therefore attend to the human-resources, succession, and executive-development conditions of their senior functions, which lie outside the conventional remit of the CTI function itself.

### 8.3.3 Implications for Regulators and Sector-Level Practice

The third practical contribution concerns regulators and sector-level practice. The finding that coercive isomorphism operates transnationally, through a coordinated regulatory architecture, suggests that the structural conditions producing the inverted pattern are reinforced rather than relieved by the accumulation of regulatory regimes, and that regulatory engagement with CTI positioning would need to be transnational to be effective, a cautious observation the thesis advances without proposing specific reform. The research further recognises the sector-level intelligence-sharing communities, the industry information-sharing and analysis centres and the peer-bank arrangements the participants described, as substantive process-management infrastructure rather than as peripheral collection sources, and their role in sustaining the practice warrants recognition in any assessment of an organisation's CTI capability.

These implications are informed by the practitioner experience that has accompanied the inquiry, set out in Chapter 1, Section 1.6; the substantive findings on which they rest, however, stand on the empirical warrant of the case studies and the validation engagements.

## 8.4 Limitations

The contribution the thesis advances is bounded, and the boundaries are acknowledged here without apology. Each is a condition that defines the contribution rather than a failure that diminishes it.

### 8.4.1 The Empirical Scope

The empirical work rests on two case organisations rather than the three the design had anticipated. A third organisation was approached and initially receptive, but a change in its management removed the sponsorship the engagement required, and the conditions its legal function subsequently imposed were incompatible with the ethics and research-integrity obligations under which the study was conducted. On supervisory advice the study proceeded with two cases and sought complementary corroboration through the validation engagements. The boundary is acknowledged; two-case work of the depth the thesis reports supports analytical rather than statistical generalisation, and the replication of the core pattern across two independent organisations, reinforced by eleven independent practitioners across the two Phase 3 validation engagements, is the basis on which the analytical claim rests. The choice between breadth and depth is, in interpretive case research, a real one, and the thesis has chosen the depth that allowed the process-management dimension and the shadow culture to be seen at all; a study of three or more organisations conducted at shallower depth would very likely not have surfaced them.

### 8.4.2 Representation Within the Cases

The representation of stakeholder groups within the cases was not uniform. The Leadership and Business Group representation at FINORG-1 was thinner than at FINORG-2, with the consequence that the within-case findings concerning those groups at FINORG-1 rest on a narrower evidentiary base than the corresponding findings at FINORG-2. The cross-case replication of the inverted pattern, and its recognition across the validation engagements, mitigates this unevenness at the level of the principal finding; it remains a limitation on the weight the FINORG-1 Leadership and Business findings can bear in isolation. The asymmetry is visible in the quote registers. The FINORG-2 Business Group column is evidenced by nineteen quotations drawn from four business-side participants; the FINORG-1 Business Group column rests on four quotations, one for each phase of the intelligence cycle, from a single participant holding a security-function title. The FINORG-1 finding that the Business Group issues ad hoc requests rather than articulating intelligence requirements is therefore evidenced, at that site, from within the security function rather than from the business it describes. FINORG-2’s participant set carries the same finding without that qualification, and the cross-case position is secure; the FINORG-1 finding, taken alone, is not. Two roles carried by the framework were not represented in the participant set at either organisation. No CTI analyst was interviewed, analysts being, throughout the fieldwork window, either unavailable or committed to operational work; the consequence is that the analytical labour at the centre of the Technology Group’s contribution is reported through the accounts of the managers and leads who direct it rather than through the accounts of those who perform it. No board member was interviewed, and the Board is accordingly present in the case material only as described by others, a matter distinct from the reason for which the role was subsequently withdrawn from the role specification, namely that it denotes a collective body rather than an individual (§6.6). Neither absence bears upon the inverted pattern, which concerns the origin of Direction rather than the conduct of analysis. Both bound what the thesis may claim about the analyst’s own experience of CTI practice, and about the board’s.

### 8.4.3 The Sectoral Focus

The empirical work is bounded to Australian financial services. The Phase 3 international focus group provided a preliminary test of cross-jurisdictional resonance, and the Australian focus group included participants from the mining and academic sectors as a preliminary test of sectoral breadth; neither converts the finding into a general claim about all sectors. The sectoral focus is, however, the basis on which the empirical work earned its analytical depth, financial services being the setting in which CTI is most mature and its regulatory context most exacting, and therefore the setting most instructive for the study of operationalisation where the practice is most developed.

### 8.4.4 The Stakeholder Scope

The framework excludes external stakeholders, namely the industry information-sharing organisations, regulators, vendors, and peer institutions through which intelligence materially flows. The exclusion was a scope decision taken at the framework-development stage, documented in Chapter 4, Section 4.3.3, and the international focus group subsequently confirmed the external ecosystem as material to practice. The influence of external stakeholders is represented within the model through the collection, dissemination, and process-management activity that engages them, but they are not modelled as a stakeholder group in their own right; their fuller treatment is identified as a direction for future research.

### 8.4.5 The Documentary-Evidence Question

The research design identified organisational documents as a secondary data source contributing to triangulation. In the event, the analysis presented in the substantive chapters rests on interview material as its primary evidentiary base, and documentary evidence does not feature in the findings as an independent source. The reason reflects a condition of the field rather than an oversight of the design. The documents that would have contributed most directly, namely the operating procedures, platform configurations, and threat-assessment products that describe how an organisation identifies and prioritises its threat vectors, are precisely those an organisation is least willing to release. They are constrained by personally identifiable information, by intellectual-property sensitivities, and by the legitimate concern that a document setting out how an organisation detects and characterises threats would, in the wrong hands, serve as a map for evading those defences; adversaries are known to exploit publicly available regulatory and compliance material as reconnaissance. The triangulation the design anticipated was therefore achieved across the interview accounts of multiple participants, across the two case organisations, and across the four validation engagements, rather than across documentary and interview sources as originally framed. The constraint is itself a small observation about the practice the thesis examines: the sensitivity that limits external documentary access is a feature of CTI operationalisation, not merely an obstacle to its study.

### 8.4.6 The Evidentiary Mode and Temporal Frame

The evidence is retrospective and cross-sectional. It rests on the accounts participants gave of their practice, rather than on the direct observation of that practice, and it captures the operationalisation of CTI at a point in time rather than tracing its development across time. The interpretive paradigm within which the study was conducted treats participants' accounts as the appropriate evidentiary base for understanding how practice is enacted and understood by those who conduct it; the cross-sectional frame nonetheless bounds what the research can claim about how operationalisation develops, and the longitudinal question is identified as a direction for future research.

### 8.4.7 The Researcher's Position

The study is the work of a single researcher of long standing in the field it examines, and the framework was, in its initial construction, derived in part from that professional experience. That standing is at once an asset and a matter the study must manage: it afforded the access and fluency on which the empirical work depended, and it carried predispositions an interpretive study must hold in view rather than presume to have escaped. The researcher's position is set out at Chapter 1, Section 1.6, and the reflexive measures adopted, together with the expert consultation and independent practitioner validation through which the researcher's initial conceptions were subjected to external test, at Chapter 3, Section 3.9. The position is a condition of the research the reader should weigh, acknowledged here rather than resolved.

Taken together, these limitations mark the boundaries within which the thesis advances its claims. They are not defects to be excused but the conditions that give the contribution its shape: the analytical depth of the account is the depth that a bounded, two-case, single-sector, interpretive study can reach, and the claims the thesis advances are calibrated to that depth. The boundaries define the contribution; they do not diminish it.

## 8.5 Directions for Future Research

The bounded character of the contribution opens a substantive agenda for subsequent research. Eight directions are identified, several signposted in the discussion of Chapter 7 and several arising from the practitioner experience that has accompanied the inquiry. They are not of equal consequence. The five that follow immediately are advanced as the primary directions, in that each bears directly upon the structural conditions the thesis has identified; the three thereafter are advanced as secondary extensions, valuable in their own right but consequent upon the primary work. A ninth direction lies outside this ordering because it lies outside the CTI domain altogether. The actor dimension the thesis restores to the intelligence cycle is not specific to cyber threat intelligence, and whether an instrument of this construction would prove serviceable in other domains of intelligence practice is a question the present evidence cannot answer and does not attempt to. It is noted here because the thesis is the occasion of the question, not because it is equipped to resolve it.

### 8.5.1 The Governance Domain

The first and most consequential direction follows from Chapter 7, Section 7.6, which established that the full operationalisation of CTI requires governance-domain work the framework does not address. Future research might examine how the governance arrangements within which boards operate would need to be revised to make space for CTI in its own form at the board level, rather than only in risk-framed translation. Such work would engage the company secretary, the audit and risk committee, the board, and in some respects the regulator, interlocutors with whom the CTI function does not conventionally engage, and would complement the domain-bounded contribution of the present research. The governance-domain question is, on the evidence of this thesis, the single most consequential direction the research opens, since it is the domain in which the conditions that produce the inverted pattern actually reside; a framework confined to the CTI domain, the present one included, can diagnose the pattern but cannot, of itself, prescribe its remedy.

### 8.5.2 The External Stakeholder Dimension

A second primary direction concerns the external stakeholder ecosystem that the framework deferred on scope grounds and that the international focus group confirmed as material. The identification of external parties, the regulator, the auditor, the intelligence-sharing community, and the vendor ecosystem, as substantive influences on CTI practice, raised by the Pilot Group and developed by the Test Group (§§6.2.4 and 6.3.2), is the empirical anchor for the recommendation. Future research might extend the framework with an external stakeholder dimension, examining how these parties shape the operationalisation of CTI within the focal organisation. Such an extension would carry methodological demands of its own, since external parties, and regulators in particular, are less readily accessed than the internal stakeholder groups on which the present research drew, and would repay a research design that engaged the sector-level intelligence-sharing communities as a route to that access.

### 8.5.3 Sectoral Extension and Less-Mature Programs

The framework was developed and validated in mature programs in regulated financial services. Two related extensions follow. The first is the application of the framework in non-financial sectors, particularly those less heavily regulated, served by different professional infrastructures, or possessed of shorter CTI histories, in which the structural drivers may operate differently. The second is the application of the framework to CTI programs at earlier stages of maturity, which would test its claim to diagnostic value across the program-maturity spectrum rather than only at the mature end at which it was developed. Both extensions would test whether the structural drivers are properties of regulated financial services specifically or of organisational CTI practice more generally, and the comparison across sectors and maturity levels would sharpen the framework's diagnostic value by establishing the range across which its cell-by-cell descriptive content holds.

### 8.5.4 Longitudinal Investigation

The cross-sectional character of the present research invites longitudinal investigation of how the operationalisation of CTI develops over time, particularly through transitions in executive leadership, regulatory regime, and technology platform. The FINORG-2 evidence, that distinctive intelligence-consumption practices developed under a long-tenured executive relationship, is one empirical anchor for the recommendation; the wider practitioner observation, that analyst roles are frequently filled at junior levels with limited career structure, and that the resulting turnover erodes the accumulation of institutional knowledge, is another. Whether the inverted pattern is stable, self-reinforcing, or susceptible to revision under changing conditions is a question only longitudinal work can answer. Such work would also permit examination of the personnel conditions the present research could observe only at a single moment, the recruitment, development, retention, and turnover of analytical staff, which the wider practitioner experience suggests are as consequential to the sustainment of analytical depth as any structural feature of the cycle itself.

Stakeholder salience theory (Mitchell, Agle, & Wood, 1997) offers one lens through which such work might proceed. The theory holds that the salience of a stakeholder’s claim rests upon the attributes of power, legitimacy, and urgency, and that these attributes are variable rather than steady-state, socially constructed, and dependent upon managerial perception. That premise accords with two features of the present research: the removal from the framework of labels tying stakeholder groups to fixed operational levels (§4.3.4.3), and the FINORG-2 observation that the analytical depth of intelligence consumption developed under a long-tenured executive relationship (§7.5.3). Whether the salience of intelligence claims, and with it the participation of each stakeholder group in the cycle, shifts with the operational state of the organisation and with the continuity of executive relationships is a question with which the present evidence is consistent but which it was not designed to test. A related question, suited to longitudinal or action-research study (§3.9.7), is whether education in the intelligence cycle for middle and senior managers and executives, of the kind proposed in Section 7.9.2, alters the participation of the Leadership and Business Groups in the Direction phase.

### 8.5.5 The Artificial Intelligence Dimension

The international focus group raised, and the thesis did not address, the impact of artificial intelligence on CTI practice. The consideration has become more pressing across the period of the research, as artificial intelligence has moved from a peripheral curiosity to a principal concern for a practice in which a substantial portion of the analytical work is susceptible to automation, and as the same tools have become available to the criminal and state-based actors the practice exists to counter. Future research might examine how artificial-intelligence-assisted analysis affects the structural pattern the thesis has documented, and in particular the risk that such tooling will further amplify the bottom-up pattern by encoding analyst assumptions at greater scale and velocity than the platforms the thesis examined already do. The consideration is substantial enough to constitute an investigative pathway in its own right, rather than an extension of the present framework, and it is identified here as such.

The three directions that follow are secondary extensions. Each would refine or corroborate the account the thesis provides, rather than address the structural conditions that produce the pattern it documents.

### 8.5.6 The Cyber Threat Intelligence and Incident-Response Boundary

The boundary between CTI and incident response, treated in the framework as adjacent but distinct (§6.7.3) and raised in validation as indistinct in practice, warrants dedicated investigation. Incident response both consumes CTI products and triggers CTI tasking, and the manner in which the two processes interact at the dissemination boundary bears on the operationalisation question in ways the present framework represents only at its edge. A dedicated study of the boundary would clarify whether incident response is best understood as a consumer of CTI, a co-producer of it, or a distinct process that merely shares infrastructure with it, a distinction that bears directly on how the operationalisation of CTI should be scoped in future work.

### 8.5.7 Quantitative Validation at Scale

The inverted intelligence pattern is advanced here as an analytically generalisable proposition established through interpretive case research. Its quantitative validation at scale, through survey or structured instrument across a larger population of organisations, would test the prevalence of the pattern and its structural drivers beyond the analytical generalisation the present research supports, and would complement, rather than supersede, the process-theoretic account the thesis provides. The two approaches answer different questions: the present research establishes that the pattern exists and explains why it does, whilst a quantitative study would establish how widely it holds, and the pairing of the two would furnish the field with both the mechanism and its prevalence.

### 8.5.8 The Outstanding Questions of the 2023 Research Agenda

The thesis addresses one foundational question of the research agenda that Ainslie et al. (2023) proposed, and provides material bearing on several others, but it does not exhaust the agenda. A substantial body of questions remains, including those concerning the micro-level practices through which CTI is conducted, the artefacts and spaces in which it is produced, and the conduct of intelligence-sharing in practice. The thesis advances the research program the agenda opened; the framework, the process-management dimension, the shadow culture frame, and the institutional analysis it develops are offered as resources on which work on the remaining questions can build. The agenda's questions concerning the artefacts and spaces of CTI practice are of particular interest, since the process-management dimension the thesis develops is, in effect, a first empirical purchase on the informal spaces in which much of that practice is conducted, and a dedicated study of those artefacts and spaces would develop the dimension further.

Taken together, these directions constitute the research program the thesis opens. The account it provides is a foundation on which subsequent doctoral and post-doctoral work can build without requiring its re-establishment, and the questions it has surfaced but not settled are, in that sense, part of its contribution.

Two further scholarly outputs are planned. The first is a two-case comparative analysis that follows logically from the single-case study published as Ainslie et al. (2026), setting the FINORG-1 and FINORG-2 findings side by side to develop the cross-case account the published paper could not advance. The second would explore and expand the theoretical and interpretive work of Chapter 7, developing the structural drivers, the risk-conversation ceiling, and the shadow culture frame at a length the doctoral form does not permit.

## 8.6 Reflection on the Research Journey

A doctoral thesis is, in part, a personal undertaking, and a brief reflection on the research journey is offered here in the first person, in the register of Chapter 1, Section 1.6, and distinct from the impersonal account the substantive chapters require.

### 8.6.1 From Defence to Doctorate

The trajectory that brought me to this inquiry is set out in Chapter 1, Section 1.6, and I do not rehearse it here. Its bearing on the research is worth stating plainly. However. The intelligence cycle that furnishes the thesis its kernel theory came from defence practice, where I first learned it; the operationalisation question that the thesis pursues came from three decades of observing, from within the commercial world, the gap between what the doctrine prescribes and what organisations actually do. The inquiry is, in that sense, the product of a practitioner's long observation. That observation afforded the access and the fluency on which the empirical work depended; it did not, I have been at pains to ensure, substitute for the analytical independence that doctoral work requires, and the design of the study, with its iterative consultation and its independent practitioner validation, was intended throughout to subject my prior convictions to test rather than to confirm them.

### 8.6.2 What the Research Has Made Visible

The doctoral process has made visible a good deal that practitioner observation alone had only prefigured. I had long suspected that the difficulties I observed were structural rather than particular to any one organisation; the research substantiated that suspicion, and showed the four structural drivers to be not a list of separate problems but a mutually reinforcing system, each sustaining the others. I had seen boards engage cybersecurity through the language of risk; the research showed the risk-conversation ceiling to be a property of the institutional form of governance rather than a defect of any organisation's practice, and therefore not a thing that better CTI could dissolve. I had watched the real work of intelligence proceed through informal channels; the research showed the shadow culture to be substance rather than residue, the very medium through which the practice is sustained. And I had expected, at the outset, to conclude with a stronger and more general claim than the evidence in the end supported; the research taught me that the bounded claim is the right claim, and that its boundaries are a mark of its honesty rather than of its modesty. There is a particular satisfaction, for a practitioner, in seeing a long-held intuition subjected to systematic test and found, in its essentials, to hold; and a particular discipline in accepting that the same test bounds the intuition more tightly than practice had led one to assume. The doctoral process has required both, and the account is the better for it.

### 8.6.3 What the Research Has Not Settled

There is much the inquiry has not been in a position to settle, and candour requires that I name it. I had hoped for a third case study, and the circumstances that prevented it are recorded, without rancour, among the limitations. I had hoped to observe the operationalisation of CTI across time rather than at a single moment, and the longitudinal study that would require, particularly of the personnel conditions, the junior grading, the thin career structure, and the burnout that drive the turnover I have watched erode institutional knowledge, remains to be done; it is, as I have noted, not beyond my capacity but perhaps beyond my present reach. I chose, deliberately, to leave the wider field of business and competitive intelligence unexplored, judging it a warren from which I could not return with data I was able to defend, and I have kept to that discipline. I am conscious, too, that across my career the field's tools and technologies have advanced far faster than its management of the people who must wield them, and that the resulting dearth of capable analysts and leaders is a condition the thesis touches but does not resolve. And the largest omission is the one the field itself has only lately been forced to confront: the impact of artificial intelligence, which in the span of this candidature has moved from curiosity to central concern, and which I have been able to note as a direction for others rather than to examine as a finding of my own. These are not failings of the work so much as the edges of it, and I have tried to mark them clearly, so that those who come after may know where the ground I have covered ends and the ground that remains begins.

## 8.7 Closing Statement

This thesis has established that CTI, in mature regulated financial services, is operationalised through a structurally inverted intelligence model: that Direction originates primarily within the Technology Group rather than descending from Leadership; that the inversion is produced by structural conditions that are not within the gift of the CTI function to revise; that the formal cycle is sustained by process-management work conducted in the shadow culture; and that securing more substantive engagement with CTI at the board level would require governance reform beyond the CTI domain. These findings rest on two case organisations and four validation engagements, and they are advanced as analytically transferable propositions concerning comparable settings rather than as statistically generalisable claims.

CTI is a mature practice but a young field of scholarship, and the account this thesis offers is intended as a foundation rather than a conclusion. It answers the foundational question that the 2023 research agenda posed, and in doing so opens the research program that agenda anticipated; its contribution architecture, empirical, conceptual, and theoretical, is offered as ground on which subsequent scholarship can build without needing to establish it afresh. The thesis took as its epigraph Hulnick's observation that the guidance comes from within the system. That the guidance does indeed come from within the system, rather than descending upon it, has proved to be the central finding of the work, and the beginning, I hope, of a conversation that others will carry forward.

# Appendices

## Appendix 1

### Literature Coding Scheme for Boundary Cases

#### Rule 1: the subject test

A work is coded by what it is principally about, not by what it incidentally mentions. A work that discusses cyber threat intelligence at length, but whose principal subject is something else, is coded F (and subtyped according to its actual subject) rather than T, G, or S. The subject test directs the coder's attention away from the presence of cyber threat intelligence terminology and toward the work's analytical centre of gravity. Worked example: (Crossan et al., 1999), *An Organizational Learning Framework: From Intuition to Institution* (RN 282), is widely referenced in the cyber threat intelligence literature for its 4I model of organisational learning and is cited at several points in the present thesis. Its principal subject, however, is organisational learning theory. The work would be coded the same way in a literature review of knowledge management, organisational change, or strategic renewal. It is coded F-TH.

#### Rule 2: the displacement test

A work is coded F if it would remain coherent within its field with its cyber threat intelligence content removed; it is coded T, G, or S if the removal of that content would render the work unintelligible. The displacement test complements the subject test in cases where the subject is genuinely difficult to determine, by asking the operational question of how essential the cyber threat intelligence content is to the work's contribution. Worked example: DiMaggio and Powell (1983), *The Iron Cage Revisited: Institutional Isomorphism and Collective Rationality in Organizational Fields* (RN 421), is foundational organisational theory used in the present thesis to inform claims about isomorphic adoption of cyber threat intelligence practices across the financial-services sector. The work itself predates the field and contains no cyber threat intelligence content; removing the cyber threat intelligence applications that subsequent authors have made of it leaves the original argument entirely intact. It is coded F-TH.

#### Rule 3: the venue tiebreaker

Where the first two tests leave a work genuinely ambiguous, the publication venue resolves the ambiguity. Works published in intelligence-studies journals and military or government doctrine venues are coded F-ID. Works published in information systems, cybersecurity, or cyber threat intelligence venues are coded T, G, or S according to their substantive emphasis. The venue tiebreaker is used sparingly and is recorded explicitly where applied. Worked example: Robson-Morrow (2022)*, Private Sector Intelligence: On the Long Path of Professionalization* (RN 209), examines the development of private-sector intelligence practice, including cyber threat intelligence, and would on subject grounds sit close to the Socio-technical category. It is, however, published in Intelligence and National Security, the principal journal of the intelligence-studies discipline, and is written in that field's analytical idiom. It is coded F-ID, as a contribution to the intelligence tradition's reading of an emerging applied area, rather than as a contribution to the cyber threat intelligence literature proper.

#### Rule 4: the theory-versus-methodology discriminator

A Foundational work is coded F-TH if its contribution is one the present thesis engages in Chapter 4 (conceptual framework) and F-MT if its contribution is one engaged in Chapter 3 (research methodology). This rule keeps the foundational layer aligned with the thesis's structure and prevents over-population of either subtype. Worked example: Mathiassen (2017), *Designing Engaged Scholarship: From Real-World Problems to Research Publications* (RN 326), and Gregor (2006), *The Nature of Theory in Information Systems* (RN 448), both contribute to the intellectual foundations of this thesis. Mathiassen's account of engaged scholarship informs the research design in Chapter 3 and is coded F-MT. Gregor's taxonomy of theory types informs the conceptual framework in Chapter 4 and is coded F-TH. The two works are equally foundational; the rule distinguishes them by the thesis chapter in which each does its work.

### Rule 5: the argument-versus-report discriminator between G and F-CX

Many policy documents, regulatory frameworks, and information-sharing instruments describe arrangements without analysing them. The Governance category is reserved for works that argue, propose, or analyse governance of cyber threat intelligence as a practice; works that report, describe, or guide are coded F-CX. This rule disciplines the Governance category, which would otherwise expand to capture every published framework and regulation that touches the field. Worked example: Peretti (2014), *Cyber Threat Intelligence: To Share or Not to Share — What Are the Real Concerns?* (RN 25), is coded G. The title signals the analytical move: the work argues a position on the dilemmas of cyber threat intelligence sharing, examines the legal, commercial, and reputational concerns that condition the willingness of organisations to share, and proposes a way through them. By contrast, NIST Special Publication 800-150, Johnson, Badger, Waltermire, Snyder & Skorupka, (2016), Guide to Cyber Threat Information Sharing (RN 4), is coded F-CX. The document is, as its title states, a guide; it describes mechanisms and provides implementation advice, but it does not argue for or against any particular governance arrangement. The argument-versus-report distinction sorts the two cleanly.

### Rule 6: the cyber threat intelligence-specificity second filter

Even where a work is analytical rather than descriptive, it is coded F-CX rather than G if its analytical contribution is to broader cybersecurity, risk, or strategy rather than to cyber threat intelligence specifically. This rule protects the Governance category from absorbing the considerable body of cybersecurity governance literature that does not engage cyber threat intelligence as its specific concern. Worked example: NIST Interagency Report 8286A, Quinn et al. (2021), *Identifying and Estimating Cybersecurity Risk for Enterprise Risk Management* (RN 357), is a genuinely analytical work that develops a method for representing cybersecurity risk within the broader enterprise risk-management apparatus. Its argument is consequential and well-developed. However, its analytical contribution is to cybersecurity risk governance, not to cyber threat intelligence governance specifically; cyber threat intelligence appears in the report only as one input among many to the risk-identification process. It is therefore coded F-CX rather than G. The second filter applies after the argument-versus-report distinction has been made, and prevents the Governance category from inflating to absorb work that is analytical but not cyber threat intelligence-specific.

# Appendix 2

## Research Instruments and Procedural Protocols

This appendix reproduces the procedural reference material governing participant selection, data collection, and records handling across the three research phases, together with the ethics-approved research instruments. The methodological reasoning that these procedures served is set out in Chapter 3.

### A2.1 Phase 1 expert consultation: participant selection criteria

Participants for the Pilot and Test Groups were recruited by purposive sampling against the following criteria.

- A minimum of ten years' professional experience in cybersecurity, with at least five years specifically in CTI.
- Demonstrable experience in the Australian financial services sector in a cybersecurity or CTI role.
- No current employment relationship with any of the organisations proposed as Phase 2 case study sites.
- Possession of tertiary qualifications or recognised industry credentials in cybersecurity or related technical domains (including Microsoft, Cisco, SANS, ISACA, or an equivalent).
- Preferably located in Melbourne or willing to travel, to facilitate in-person engagement where required.
- No conflicts of interest with any member of the research team.
- Agreement to the conditions stated in the Plain Language Statement, and submission of a completed Consent Form prior to participation.

Initial contact was made by email or telephone with an invitation to participate, accompanied by a formal Plain Language Statement and Consent Form. Participation commenced only upon receipt of a signed Consent Form.

### A2.2 Phase 2 case studies: case selection criteria

The following criteria governed the eligibility of candidate case organisations.

- Australian-based financial institution of sufficient scale to sustain a dedicated CTI program.
- A CTI practice that had been operational for a minimum of one year and had reached a stable, mature state, rather than being in the early stages of program establishment.
- A minimum of ten staff members engaged in CTI-related activities, across stakeholder groups, to ensure sufficient breadth of participation.
- Demonstrable threat exposure, as a target of sophisticated threat actors, providing genuine operational motivation for CTI investment.
- Organisational willingness to provide access to participants across all three stakeholder groups: Leadership, Business, and Technology.

### A2.3 Interview questions

Semi-structured interviews explored the participant’s understanding of the purpose and value of CTI within the organisation; specific activities within the CTI program relevant to the participant’s role; interactions with other stakeholder groups across intelligence cycle phases; challenges and workarounds encountered in practice; examples of intelligence processes applied to decision-making; and perspectives on CTI effectiveness and opportunities for improvement.

*The final interview instrument is reproduced below as administered. The instrument was written and delivered in United States spelling; it is reproduced here without alteration to preserve fidelity to the artefact used in the field. Bracketed roles denote the interviewer and second interviewer present at each session.*

### A2.3.1 Interview Protocol – CTI

Hello, I’m [*interviewer*], and this is my colleague [*2nd interviewer*]. This project is about the practice of CTI in organisations. We define CTI as the knowledge and understanding of actual or potential threats that, produced in answer to the requirements of those who must decide, informs an organisation’s security decision-making. It encompasses a threat actor’s goals, intentions, capabilities, and limitations, and is applied in planning, analysis, situational awareness, and the anticipation of future events.

***Interviewee Profile (5 minutes)***

- Please state your name and role at this institution
- How many years of experience do you have in CTI?
- How many of those years have you been at this institution?
- Can you describe your role/responsibilities/who do you report to?

***Generalised CTI Process in the Organisation***

- Can you briefly describe the cyber-threat landscape within which your organisation operates (with specific reference to unique threats to your organisation)
- Can you identify a few types of strategic-level security decisions that require CTI?
- Anchor Question: Thinking about a critical security decision that required engagement of stakeholders across the enterprise, can you describe CTI activities from the time CTI was required to the time it was reported – please take us through step by step? [20 minutes]
- Anchor – Discovery: Can you please describe the CTI activities once more, this time referencing organisational structure, coordination, reporting lines, stakeholders involved, tools and techniques specific to CTI. [20 minutes]

***The interviewee’s role in the CTI process they described***

- What is your role in this CTI process?
- How much of what you have described in the CTI process is based on first-hand experience?

***Stakeholder-centric follow-up***

- Now thinking about three key stakeholder groups in the organisation- leadership, business operations, technology operations, (are there any other stakeholder groups e.g., lawyers) what role and activities do they engage in when:
- Direction: setting the requirements for what CTI needs to be collected
- Collection: gathering raw cyber-threat related info
- Processing: synthesising raw information into intel product
- Disseminating: preparing and dispatching the intel product to consumers?
- How do these groups interact? What tools do they use? What process do they follow?

***Technology-centric follow-up***

- What role does technology play in the CTI process?
- Direction: How is technology used in setting requirements?

- Collection: How is technology used to gather raw information?
- Processing: How is technology used in synthesising raw information into an intel product?
- Disseminating: How is technology used in preparing and dispatching the intel product to consumers?
- What technologies are we talking about? Hardware/software/applications, etc.?

### *Process-centric follow-up*

- What role does process play in CTI?
- Direction: How much of the direction-setting activities comes from guidance provided by the organisation on setting requirements? Where is this guidance found? How much of this activity comes from the initiative of the actors?
- Collection: Ditto for collection
- Processing: Ditto for processing
- Disseminating: Ditto for disseminating

### *Quality follow-up*

- How do you measure quality of the CTI outcome? What attributes do you use to measure quality?
- What processes are in place to ensure the CTI outcome meets these quality attributes? How are these processes monitored and measured?
- What technologies and tools are used to support the cyber-threat intelligence process, and how are these technologies and tools integrated into the organisation’s overall cybersecurity infrastructure?
- How does the organisation ensure that its employees have the necessary skills and knowledge to effectively collect, analyse, and disseminate cyber-threat intelligence?
- How does the organisation prioritise its cyber-threat intelligence collection and analysis efforts, and what factors are considered when establishing priorities?
- What policies and procedures are in place to ensure that cyber-threat intelligence is shared and disseminated effectively within the organisation, and what steps are taken to protect sensitive information?
- How does the organisation collaborate with external partners and stakeholders to improve the quality of its cyber-threat intelligence, and what types of information are shared?
- What training and education programs are in place to ensure that employees have the skills and knowledge needed to produce high-quality cyber-threat intelligence?
- What challenges has the organisation faced in producing high-quality cyber-threat intelligence, and how has it addressed these challenges over time?
- How does the organisation ensure that its cyber-threat intelligence processes are aligned with industry best practices and evolving cyber-threat landscapes, and what steps are taken to stay current with emerging threats and trends?

### *Background Notes*

Areas to address:

- Threat management:
  - How do you categorise threats to the organisation?
  - What types of threats are most common?

- Technology:
  - What technology (hardware and software) tools do you use in your role?
  - Do you use a commercial CTI TIP? If so, what and how is it used?
- Team Structure and Organisation:
  - Interaction with other groups (internally to the organisation)
  - How large is the group that you work with on CTI in your organisation?
  - What is your level of activity with other groups?
  - What is your role when engaging with other internal groups?
  - What technology do you have to support your team?

## A2.4 Phase 3: focus group session protocol

The session protocol comprised three phases: introductions and context-setting, wherein participants introduced themselves and their CTI experience; framework presentation, wherein the stakeholder-activity process model was presented alongside selected findings from Phase 2; and structured discussion, wherein participants were invited to assess the framework's applicability to their own organisational contexts and to critique or refine the findings presented. Specific validation questions addressed whether the three stakeholder groups accurately reflected participants' organisational reality; whether the intelligence cycle phases captured the breadth of CTI activities in their contexts; and whether the framework as a whole would serve as a useful diagnostic or developmental tool for organisations.

The protocol and the validation questions were identical for the Australian and international panels.

## A2.5 Data management, anonymisation, and records handling

All session recordings were transcribed and stored as Word documents, tagged with session metadata (date, time, participant count) and categorised according to the Traffic Light Protocol to manage sensitivity levels. All transcripts were fully anonymised, with metadata and personally identifiable information removed in accordance with the de-identification procedures applied consistently across all three phases. Participants were provided with full contact information for both the research team and the University of Melbourne Office of Research Ethics and Integrity, ensuring avenues for follow-up queries or concerns remained available post-session.

Recordings across all three phases were transcribed and stored as Word documents with standardised metadata tagging recording participant identifier, date, time, stakeholder group, and phase. All research data was stored in University-approved secure storage, protected by access controls, encryption, and password authentication, and accessible only to authorised members of the research team. Retained research data was held within the University-approved Australian data environment, managed in accordance with the data governance framework of the University, and retained in line with its records retention schedules for research data.

## A2.6 Coding workbook structure

Each row of the coding workbook represents a single coded extract. The columns are as follows.

| Column | Content recorded |
| --- | --- |
| Provenance | Participant identifier, transcript reference, and location within the transcript. |
| Stakeholder group | Assignment to the Leadership, Business, or Technology group. |
| Intelligence cycle phase | Assignment to Direction, Collection, Processing, or Dissemination. |

| Column | Content recorded |
| --- | --- |
| Sub-code | The within-cell sub-code applied to the extract. |
| Extract | The verbatim extract text. |
| Memorandum | An interpretive memorandum, where one was recorded. |
| Corroboration | A cross-reference to any corroborating documentary material. |

## A2.7 Participant consent and information documents

Approval was granted by the University of Melbourne Office of Research Ethics and Integrity under Ethics ID 23890, reference 2022-23890-28266-3, for the project ‘Application of Cyber Threat Intelligence within an Organisational Context’, following consideration by the LNR 2B committee on 4 May 2022. The approval was subsequently amended on 20 February 2025 under reference 2025-23890-63145-4, which records an approval date of 11 May 2022 and an expiry date of 11 May 2026. The approval letters are held on the University’s ethics record and are not reproduced in this thesis.

*Approval for this research was granted by the University of Melbourne Office of Research Ethics and Integrity (Ethics ID 23890). The instruments reproduced below are the participant-facing consent forms and plain language statements for the interview and focus group phases. Version numbers have been omitted; the documents shown are the final approved versions.*

### A2.7.1 Interview phase - Consent Form

**Consent Form**

School of Computing and Information Systems

Melbourne School of Engineering

**Project: How is Cyber Threat Intelligence Used in Organisations?**

Atif Ahmad (Responsible Researcher)

Sean Maynard (Supervisor)

Scott Ainslie (Student Researcher)

**Name of Participant:** ___________________________

- I consent to participate in this project, the details have been explained to me, and I have been provided with a written plain language statement to retain.
- I understand that the purpose of this research is to investigate how Cyber Threat Intelligence (CTI) is being used in organisations.
- I understand that my participation in this project is for research purposes only.
- I acknowledge that the possible effects of participating in this research project have been explained to my satisfaction.
- In this project, I will be required to participate in an interview.
- I understand that my interviews may be audio and/or digitally recorded for transcribing purposes.
- I understand that my participation is voluntary. I am free to withdraw from this project at any time without explanation or prejudice and to withdraw any unprocessed data that I have provided.
- I understand that the data from this research will be stored securely at the University of Melbourne for a minimum of 5 years after the last publication.

- I have been informed that the confidentiality of my information will be safeguarded subject to any legal requirements; my data will be password protected and accessible only by the named researchers.

- Given the small number of participants involved in the research, I understand that it may be possible for my identity to be derived as one of the participants in this project. All information provided to the researchers will be anonymised and adhere to respective privacy laws.

- I understand that after I sign and return this consent form, it will be retained by the researcher.

Participant Signature: ___________________________ Date: _________________

### A2.7.2 Interview phase - Plain Language Statement

**Plain Language Statement**

School of Computing and Information Systems

Melbourne School of Engineering

**Project: How is Cyber Threat Intelligence Used in Organisations?**

Atif Ahmad (Responsible Researcher)

Sean Maynard (Supervisor)

Scott Ainslie (Student Researcher)

**Introduction**

I appreciate your interest in participating in this research project. The following pages provide you with further information about the project to assist your decision on participating in this research. Please take the time to read this information carefully. You may ask questions about anything you do not understand or aspects that you would like clarified. Your participation is voluntary. If you do not wish to participate, you do not have to. If you begin participating in this research project, you can withdraw at any time.

**What is this research about?**

It is widely recognised that the threat level posed by adversaries has grown in capability and frequency. The recognition of threat elements and the best pathway to defeat or mitigate these attacks is through a combination of technology and human analysis to produce intelligence about the adversary, commonly referred to as Cyber Threat Intelligence (CTI). Literature research revealed that the discourse is dominated by the technology perspective driven by computing researchers and product vendors, with minimal research on the organisational perspective suited to organisational stakeholders. This research aims to investigate how CTI is used within organisations and determine what roles three key stakeholder groups, executive management, business operations, and IT operations, have in an organisation that uses CTI.

**What will I be asked to do?**

Should you agree to participate, you will be asked to participate in a one-hour interview undertaken for a thesis-based research project. During the interview, you will be asked questions related to Cyber Threat Intelligence (CTI) and its use within your organisation. The interview will be recorded for transcribing purposes. Your participation is voluntary, and you may discontinue your involvement at any time and withdraw any unprocessed data provided previously.

**What are the possible benefits?**

Whilst you may not receive any direct benefit, your participation and opinions are valuable. It will greatly assist in validating and refining the model built for this research project, which aims to enrich the conceptualisation of CTI and help organisations better utilise CTI to improve the defence of an organisation’s environment against a cyber-attack.

**What are the possible risks?**

Whilst no research project is risk-free, the risks to the participant group are minimal, extending primarily to the interview process itself and the environment in which interviews are performed. Questions focus on how CTI is currently used and how it could improve organisational processes; they are phrased around a hypothetical scenario, delivered neutrally, and are not designed to pressure the participant into divulging information that would make them or the company uncomfortable. All efforts will be undertaken to protect participants’ confidentiality and anonymity; data will be kept secure, anonymised, and de-identified as soon as practically possible to remove references to Personally Identifiable Information, organisational data or structure, or tools the organisation may use.

**Do I have to take part?**

Participation is entirely voluntary, and you can withdraw at any time. If you decide to withdraw after participating, your comments will be removed from the research record.

**Will I hear about the results of this project?**

The results of this research will be presented in the PhD thesis of Scott Ainslie, and are targeted for publication in an academic conference or journal. On request, we will advise all participants by email when the research has been published.

**What will happen to information about me?**

All data and documents will be managed according to the University of Melbourne Data Management Policy. No attributable quotes will be generated. Your participation will be disguised by anonymisation, and you will be referred to by a pseudonym. Any references to personal information that might allow someone to guess your identity will be removed; however, due to the small sample of participants, there remains a slight possibility that someone may be able to identify you. The data will be kept securely for five years after the last publication before being destroyed.

**Who can I contact if I have any concerns about the project?**

This research project is subject to the Human Research Ethics Committee of the University of Melbourne (ethics ID 23890). Should you have any concerns or complaints about the conduct of this research project which you do not wish to discuss with the research team, you should contact the Manager, Human Research Ethics, Research Ethics and Integrity, University of Melbourne. All complaints will be treated confidentially.

### A2.7.3 Focus group phase - Consent Form

**Consent Form**

School of Computing and Information Systems

Melbourne School of Engineering

**Project: How is Cyber Threat Intelligence Used in Organisations?**

Atif Ahmad (Responsible Researcher)

Sean Maynard (Supervisor)

Scott Ainslie (Student Researcher)

**Name of Participant: ___________________________**

- I consent to participate in this project, the details have been explained to me, and I have been provided with a written plain language statement to retain.
- I understand that this research aims to investigate how Cyber Threat Intelligence (CTI) is being used in organisations.
- I understand that my participation in this project is for research purposes only.
- I acknowledge that the possible effects of participating in this research project have been explained to my satisfaction.
- I will be required to participate in a focus group session as part of this project.
- I understand that my focus group may be audio and/or digitally recorded for transcribing purposes.
- I understand that my participation is voluntary and that I may drop out at any time without explanation or prejudice, and withdraw any unprocessed data that I have provided.
- I understand that the data from this research will be stored securely at the University of Melbourne for a minimum of 5 years after the last publication.
- I have been informed that the confidentiality of my information will be safeguarded subject to any legal requirements; my data will be password protected and accessible only by the named researchers.
- Given the small number of participants involved in the study and focus group, I understand that I may know other participants in the focus group session. I understand the aspects described in paragraphs relating to my participation and privacy laws.
- I understand that after I sign and return this consent form, it will be retained by the researcher.

Participant Signature: ___________________________ Date: _________________

### A2.7.4 Focus group phase - Plain Language Statement

**Plain Language Statement**

School of Computing and Information Systems

Melbourne School of Engineering

**Project: How is Cyber Threat Intelligence Used in Organisations?**

Atif Ahmad (Responsible Researcher)

Sean Maynard (Supervisor)

Scott Ainslie (Student Researcher)

**Introduction**

Thank you for your interest in participating in this research project. The following pages are designed to provide you with further information about the project to inform your decision on participation. Please take the time to read this information carefully. Your participation is voluntary; if you do not wish to participate, you may decline, and if you begin participating you may withdraw at any time.

**What is this research about?**

It is widely recognised that the threat level posed by adversaries has grown in capability and frequency. The best pathway to defeat or mitigate these attacks is through a combination of technology and human analysis to produce intelligence about the adversary, commonly referred to as Cyber Threat Intelligence (CTI). This research aims to investigate how CTI is used within organisations and determine what roles three key stakeholder groups, executive management, business operations, and IT operations, have in an organisation that uses CTI.

**What will I be asked to do?**

Should you agree to participate, you will be asked to participate in a one-hour focus group session undertaken for a thesis-based research project. During the focus group, you will be asked questions related to CTI and the model proposed by the researcher. The session will be recorded for transcribing purposes. Your participation is voluntary, and you may discontinue your involvement at any time and withdraw any unprocessed data provided previously.

**What are the possible benefits?**

Whilst you may not receive any direct benefit, your participation and opinions are valuable. It will greatly assist in validating and refining the model built for this research project, which aims to enrich the conceptualisation of CTI and help organisations better utilise CTI to improve the defence of an organisation’s environment against a cyber-attack.

**What are the possible risks?**

Whilst no research project is risk-free, the risks to the participant group are minimal. Questions focus on how CTI is currently used and how the proposed model could improve organisational processes; they are phrased around a hypothetical scenario, delivered neutrally, and are not designed to pressure participants. Given the small nature of the expert CTI community, participants may know others in the focus group; all participants will be reminded that their participation is voluntary, that they may disengage at any time, and that all information provided will be anonymised and protected under the respective privacy laws.

**Do I have to take part?**

Participation is entirely voluntary, and you can withdraw at any time. If you decide to withdraw after participating, your comments will be removed from the research record.

**Will I hear about the results of this project?**

The results of this research will be presented in the PhD thesis of Scott Ainslie, and are targeted for publication in an academic conference or journal. On request, we will advise all participants by email when the research has been published.

**What will happen to information about me?**

All data and documents will be managed according to the University of Melbourne Data Management Policy. No attributable quotes will be generated. Your participation will be disguised by anonymisation, and you will be referred to by a pseudonym. Any references to personal information that might allow someone to guess your identity will be removed; however, due to the small sample of participants, there remains a slight possibility that someone may be able to identify you. The data will be kept securely for five years after the last publication before being destroyed.

**Who can I contact if I have any concerns about the project?**

This project has human research ethics approval from the University of Melbourne (Project ID 23890). If you have any concerns or complaints about the conduct of this research project which you do not wish to discuss with the research team, you should contact the Research Integrity Administrator, Office of Research Ethics and Integrity, University of Melbourne, VIC 3010. All complaints will be treated confidentially.

# Appendix 3

## FINORG-1 - Stakeholder Quote Register

Source: Semi-structured interview transcripts, FINORG-1 (n=7 stakeholders, 41 quotes). Phases: Direction, Collection, Processing, Dissemination. Quote attribution and stakeholder group shown for each entry. Phase allocation reflects the primary analytical reading of each quotation; some entries are polysemous and sustain a reading under more than one phase. See Section 5.1.

| # | Quote | Stakeholder | Group |
|---|---|---|---|
| Direction | | | |
| 1 | “I don't go and say, 'can you go and look at threat actor X and see if they're doing Y and do we need to do Z to stop them?' That's not the way I work. I consume, the team does that sort of work, and then would share with me.” | CISO | Leadership Group |
| 2 | “Threat intelligence probably is at the start of a lot of things rather than being driven by demand from other parts of the organisation.” | CISO | |
| 3 | “We certainly do focus in on those that are relevant to our sector and our industry. For us, it is really about continuously mapping and understanding the tactics and the techniques of those particular threat actors — not just the style and approach of how they look to execute on their attacks, but also in terms of the motivation.” | Cyber Security Executive | Business Group |
| 4 | “No direct interaction with this threat intelligence, but almost the output of that intelligence comes to me. I'd say probably for the last seven to eight years, I've been a bit of an endpoint of threat intelligence, but no direct input to it, if that makes sense.” | Cyber Defence Manager | Technology Group |
| 5 | “There are probably two main triggers. The first one is so that team should really be monitoring for activity that threat actors are doing within the industry, within the globe. The second trigger I would call out is one where the SOC might be seeing something. Those are the two main triggers, self-triggers and triggers from the SOC.” | Cybersecurity Operations Manager | |
| 6 | “It's a two-way street, really, in that scenario. We may be dealing with a particular investigation where we go, threat intelligence may be beneficial here to see if other organisations have dealt with something similar or not. Or threat intelligence may come to us because they've been monitoring some particular campaign.” | SOC Manager | |
| 7 | “If you don't have an intel lead that really understands where to direct the team, they're all going to be running off in their own directions, thinking that they found the most important thing they'd be working on. So vision from the top is very important.” | CTI Manager | |
| 8 | “Our executives speak about intelligence-led everything all the time, but what does that actually mean? And sometimes too much of a focus is a bad thing because then people don't actually understand where the lines are.” | CTI Manager | |
| 9 | “It's very informal. Sometimes there's the big things that are more formalised. So when Optus happened, because there was just so much going on about it, they were like, 'we need a formal write up, an assessment.' But not as often. It's quite infrequent, it's very casual.” | CTI Team Lead | |
| 10 | “This is a piece of work that I'm building in the bank - how we're touching on all the different areas, our chief risk officers. If we're rolling out to a new | CTI Team Lead | |

| # | Quote | Stakeholder | Group |
|---|---|---|---|
| | location, if we're rolling out a new piece of technology, how do we create that pathway into threat intel? So it's not existing yet, but it's in the works.” | | |
| Collection | | | |
| 11 | “We have lots of different sources of information, including what we see and know from operating our own network, as well as working with a range of different partners to get a good view of what's happening.” | CISO | Leadership Group |
| 12 | “We not only have the longer-term, more strategic analysis of what's happening, but also that we can see if something's changing day to day or hour to hour.” | CISO | |
| 13 | “Continuously mapping and monitoring is an important part of what we do. To then look at how that might influence or drive activity within our organisation, whether it's around providing greater reporting up to different levels within our organisation.” | Cyber Security Executive | Business Group |
| 14 | “Right now we get a weekly threat intelligence notification which shares information. The completeness of that would be unknown to me because it's delivered to me rather than understanding where it's come from.” | Cyber Defence Manager | Technology Group |
| 15 | “What we're essentially doing by buying these tools, which really are subscriptions in many ways, is we're paying for accessing the reporting that someone else has produced because they've gone and collected the data on our behalf.” | Cybersecurity Operations Manager | |
| 16 | “If someone sees something and they've given us the heads up or vice versa, we're essentially using each other as early warning systems for certain campaigns occurring.” | SOC Manager | |
| 17 | “Looking through Splunk, looking through email logs, looking through all the telemetry we have access to, are we able to attribute things that we can say, this is definitely an attempted compromise and we can actually attribute it to X and Y, at that point, package it together and share it.” | CTI Manager | |
| 18 | “We've got security cleared analysts, we spend a lot of time combing through OSINT or open-source intelligence to look for things. We've got tools like Recorded Future that have mass scraping capability. So we're always looking for intelligence. And the trick is to find relevant intelligence that's of high value to us.” | CTI Manager | |
| 19 | “Our threat intel vendors are Flashpoint, Recorded Future, and Mandiant, and all three of them provide quite a different lens, which is why we have all three. It very much depends on what we're doing to where we go for information.” | CTI Team Lead | |
| 20 | “We use it [technology] for most of our collection, pretty much 99% of it, aside from face-to-face intel exchange events.” | CTI Team Lead | |
| Processing | | | |
| 21 | “We have a very formalised risk management process where we take the different threats and scenarios that might occur and map them to what we currently have in terms of security services or controls and then what's changing and what do we need to do.” | CISO | Leadership Group |

| # | Quote | Stakeholder | Group |
|---|---|---|---|
| 22 | “Just having a threat intelligence feed doesn't really mean you're receiving real threat intelligence. You need to have the capability to understand what it means to your organisation and to be able to actually then use it to inform decision making.” | Cyber Security Executive | Business Group |
| 23 | “It's probably more thematic rather than threat actor specific. So if I see a number of ransomwares happening within that or within the environment — is that thematic? That's a real threat to organisations. Now, what are we doing to potentially make our organisation more aware and more fit for responding to those things?” | Cyber Defence Manager | Technology Group |
| 24 | “Ideally, we'd get to a point where that model is developing over time so that you can then start to go, well, I think it could be these threat actors. And so therefore, I think we need to concentrate on looking for X-Y-Z or improving X-Y-Z.” | Cybersecurity Operations Manager | |
| 25 | “If this particular phishing campaign all relates to... this is all part of a single campaign, that would give a much better view to the organisation around where is the control failing here, that it's allowing it to get to this point.” | SOC Manager | |
| 26 | “Easy things you can do that don't actually offer much value [referring to indiscriminate IOC ingestion as a substitute for genuine analytical work]. And then there's really hard things that you can attempt that could offer value if you get it right.” | CTI Manager | |
| 27 | “That's where the magic happens in my opinion. That's where an analyst becomes a great analyst - when they understand that - that's very difficult to put on paper.” | CTI Manager | |
| 28 | “We are very collaborative and we bounce off one another all day, every day on what should we do with this, who should look into it, is it worth looking into all that sort of thing.” | CTI Team Lead | |
| 29 | “The analysis component is probably like 80% in the analyst's mind, I would say.” | CTI Team Lead | |
| Dissemination | | | |
| 30 | “I might read something and then use that when I'm talking to someone like you or when I'm talking to customers or when I'm talking to our board.” | CISO | Leadership Group |
| 31 | “It can actually be a force multiplier, it can be an efficiency driver, it can put you one step ahead of your competitors.” | CISO | |
| 32 | “Everyone loves a good story... The papers that people probably read, most of ours are not budget papers, and the boring control stories, it's the exciting stuff about what threat actors are doing, particularly if they're not doing it to us. It's a good story to tell.” | CISO | |
| 33 | “My team certainly far more operational... we are far more operational and certainly involved in sort of the two-way flow of data. The information we continue to receive and assess and map does drive a level of activity, whether it might be investment or prioritisation or uplift.” | Cyber Security Executive | Business Group |

| # | Quote | Stakeholder | Group |
|---|---|---|---|
| 34 | “I get what they give me, which is cut, it's filtered, it then becomes maybe here's the top five stories that might interest you. But there could be 50 stories there that might also interest me. Having that more granular, more visibility of their outputs and the intelligence that they're gathering would be very useful for someone in my position.” | Cyber Defence Manager | Technology Group |
| 35 | “They produce a weekly threat report, which is a high-level report around what's going on in the world from a cyber threat perspective, and they disseminate that to thousands of people each week. It's a bit of an education in terms of this is really the magnitude of the risk that we're facing all the time.” | Cybersecurity Operations Manager | |
| 36 | “Where there's still a gap is that operational, actionable side of it.” | Cybersecurity Operations Manager | |
| 37 | “The CTI team do participate in that [morning operations call]. So they provide, I guess, a summary of the last 24 hours of threat activity across major threat activity. In a morning meeting, they may talk about this particular financial institution was compromised through ransomware. Here are some IOCs that are good to be aware of.” | SOC Manager | |
| 38 | “We publish a weekly threat report that goes out to over 10,000 employees. These are employees that have actually subscribed themselves to this because they find it useful. And we cover things like what are the major cyber events in the news going on at the moment that they might be seeing, and then we explain the relevance of what, if any, this means to [FINORG-1].” | CTI Manager | |
| 39 | “We give clear, simple intelligence rather than convoluted here's a whole bunch of data that you don't really need. Too much context is always a bad thing.” | CTI Manager | |
| 40 | “As far as dissemination goes, there'd be like a 20% component that would be more from human interaction in meetings, sharing observations or whatever it will be.” | CTI Team Lead | |
| 41 | “Sometimes that can be like consecutive weeks and then other times we may not send one [flash report] for a whole quarter. It very much depends on what's happening.” | CTI Team Lead | |

# Appendix 4

## FINORG-2 - Stakeholder Quote Register

**Source**: Semi-structured interview transcripts, FINORG-2 (n=7 stakeholders, 55 quotes). Phases: Direction · Collection · Processing · Dissemination. Quote attribution and stakeholder group are shown for each entry. Phase allocation reflects the primary analytical reading of each quotation; some entries are polysemous and sustain a reading under more than one phase. See Section 5.1.

**Note**: Initially, over 100 quotations were extracted from the transcripts. The large number was considered excessive and was reduced through a process that reflected its accuracy and relevance to each phase of the Intelligence Cycle.

| # | Quote | Stakeholder | Group |
|---|---|---|---|
| Direction | | | |
| 1 | "When we went hard at setting up a structured CTI program about five years ago, we did start off by trying to go and elicit requirements, but we found that the organisation wasn't very good at articulating what their intel requirements were. Some of that is culture shock." | Business Operations Executive | Business Group |
| 2 | "So, I'm responsible for the security strategy for the organisation. "We run a threat intel-informed investment strategy. So, every quarter my team refreshes our strategy… with the Cyber Threat Intelligence team and understanding their updated assessment of the current threat environment." | Senior Strategy Executive | |
| 3 | "They [the CTI Team] are primarily focused on the threat angle and specifically threat actors. So even in the context of the threat model, that doesn't cover all of the threat scenarios." | Strategy & Research Executive | |
| 4 | “So when I said this is the group view of the key threat scenarios we care about, we have a team of business information security advisors who will work with those respective business units... they need to effectively have a translation of that to understand basically the cyber risk profile for their division. And so they'll use that as input/output. And then certainly if there's any feedback, I would expect to hear that from our Business Information Security Advisors.” | Strategy & Research Executive | |
| 5 | "If we've identified what we think might be a new threat scenario, I might share that with them [the CTI team] and say, actually, can we keep an eye out on this particular topic and see if there's any signs of escalation." | Strategy & Research Executive | |
| 6 | “CTI are not necessarily in those [strategic] decision forums. If it's about security tools, however, they provide the input for it.". | Strategy & Research Executive | |
| 7 | "Yeah, we don't get the direction." | Senior CTI Manager | Technology Group |
| 8 | "...our requirements at the moment are purely just derived from, I think, me and the rest of the team are thinking about what sort of information we actually have and what sort of information people should be caring about" | Senior CTI Manager | |
| 9 | “So, from the requirements part, it's actually understanding what our customers want. But the hard thing is that I think the challenge that we have is that we don't know how to actually ask the right questions to tell them what they want as well, because we know that the customer never knows what they want." | Senior CTI Manager | |
| 10 | “We [the CTI team] had no understanding [of intelligence requirements], and so I had to make it up based on my experience… So that's going to be one of our requirements then in terms of actually having that experience and talking to people about gathering requirements. We haven't done that yet." | Senior CTI Manager | |

| # | Quote | Stakeholder | Group |
| --- | --- | --- | --- |
| 11 | “We review with [the Senior Strategy Executive] what are those requirements from a business level perspective at the very top? So they're fairly infrequent. They often, they don't change, to be honest with you. The tasking requirements in terms of then as it flows down to the collection requirements, there's not a ticket generated for them. They have a mission to execute against, which is to collect information that is relevant to the strategy piece. And then they have on a day-to-day basis automated workflows to gather intelligence, bring that in.” | Cyber Defence Manager | |
| Collection | | | |
| 12 | “We might hear something or be told something, or I might get a phone call that say, off the record, I just want to give you a heads up” | CISO | Leadership Group |
| 13 | "Board members usually are on several boards at any one time; they'd seen it [threat information] discussed in other companies. And so, they were demanding to know, why weren't we doing more here [to counter that threat to us]?" | CISO | |
| 14 | “We've got friends and colleagues monitoring and seeing Twitter feeds and we'll get a Signal chat which we're all on and we'll go, hey, just seen this..” | CISO | |
| 15 | “I'll quickly get asked.. do we know who it is? Do we know who did it? What's their MO? Do we understand their capability and how might that impact us? That's a very quick and rapid set of discussions that will happen anytime something's been disclosed in the media and we'll work pretty hard to figure out who is it, what do we know and therefore, what can we ascribe about their capabilities and likely intent and what's likely to happen next.” | CISO | |
| 16 | “They [the CTI team] work with peer network groups like CISOlens and the Interbank Community, the I-RAP Threat Intel community to share operational intelligence, attack intelligence details about the latest techniques from different groups and operators and then they ascribe labels and names and definitions to what those groups are.” | CISO | |
| 17 | “they [the CTI team] have a set of information sources that's everything from private information sharing communities of various kinds, both kind of email based as well as increasingly TIP to TIP links through STIX and TAXII. Plus, obviously, lots of open-source information, lots of open-source reporting about what's going on in cyber.” | Senior Strategy Executive | Business Group |
| 18 | “In the modern world, everybody's already drowning in data and information, and there's a real question of not just every time you bring in a bunch more signal, it comes with ten x noise as well. And so there's this natural tension between how do we get connected up to every possible source of information set against the fact that we can't possibly consume an infinite amount of information. So there's a natural tension there that CTI teams kind of need to manage and really build a really deliberate practice of curating on an ongoing basis.” | Senior Strategy Executive | |
| 19 | “Then you'll have stuff that sort of comes in. I like to think of it as sideways. And that's more of your collaboration pieces, where it might be participation in your trusted circles or it might be your quarterly InterBank or what have you, where you're effectively getting information from other peers who are calling out trends or threats or interesting things and you start doing some of your own digging”. | Business Operations Executive | |
| 20 | “We do also get a lot of top down stuff where our CISO, has seen a thing, or one of the group executives or the CEO has read an article or has had a question about a thing and they pop a request [to] facilitate a response” | Business Operations Executive | |

| # | Quote | Stakeholder | Group |
| --- | --- | --- | --- |
| 21 | “You've got your bottom up. I like to think about it as where the threat intel analysts are doing their own discovery work and each intel analyst has people have preferences. They'll have their own sources, their own sites. They like to follow everything from a bunch of Twitter feeds through to articles published by threat intel providers, that sort of thing. But I think of that as bottom up because that's really the intel team gathering activity themselves.” | Business Operations Executive | |
| 22 | "So, we receive the threat intelligence updates from the CTI team. We're on their distribution list, so they do about eight a day, four to ten a day, and they've got a daily summary, and then they have a quarterly view as well." | Strategy & Research Executive | |
| 23 | "CTI has a very informal process of going out there, collecting whatever they think is important, input-wise, and then sending it off to the people that they think need to know." | Strategy & Research Executive | |
| 24 | “We've got a number of different collection sources. So we've got a lot of paid collection sources. So we've got things like Mandiant, BAE, Flashpoint, and the like... but for each one of those, we've actually requested an additional service, which has somebody within their organisation doing prioritised collection based on our requirements." | Cyber Defence Manager | |
| 25 | "At the moment, we've got a standard suite of forums that we go and collect information from, both on the open Internet and also, then some dark web forums". | Cyber Defence Manager | |
| 26 | "So they've gone through an Intelligence platform, they've got a bunch of processes that they run... The second big kind of big block of tech is [name removed], which is a threat intelligence platform." | Senior Strategy Executive | |
| Processing | | | |
| 27 | “One of the key outputs from our CTI team is their strategic quality threat assessment... primarily, I use that as an input into the strategy to determine changes in trend direction for the set of threat scenarios we have, as well as identification of whether there are new threat scenarios that we might need to consider”. | Strategy & Research Executive | Business Group |
| 28 | “So by exception for things like major events, [such as] Ukraine, Russia, [and] Log4J, they [the CTI team] will generally produce an operational update that will factor into [the] threat model. Similarly, it [is] also factored into the strategic output. So just to your earlier comment around specific IOCs or TTPs or attributing those to threat actors, that gets, I'm going to say grouped up, synthesised and bundled into the quarterly threat assessment is how I see it." | Strategy & Research Executive | |
| 29 | "We have a team of Business Information Security Advisors who will work with those respective business units... they need to effectively have a translation of that [CTI information] to understand basically the cyber risk profile for their division." | Strategy & Research Executive | |
| 30 | "It's really quite difficult. It's a deliberate discipline to take a whole series of those event summaries over, say, a six-month period, and turn it into a view of situational intelligence. Where are we in aggregate? How is the universe moving? And how do we need to adapt to that set of shifts?" | Senior Strategy Executive | |
| 31 | "So when we talk about CTI and threat intelligence, this is largely what's happening in the outside world. That threat environment, how we translate that to our internal organization is the use of that threat model and that's connecting it back to cyber risk as a risk class." | Strategy & Research Executive | |

| # | Quote | Stakeholder | Group |
|---|---|---|---|
| 32 | "From the TIP perspective... The first thing is [its] repository to store indicators of compromise and hopefully have that talking to the other machines that need to use it... The second thing that we want to use it for is the raw database of things that we just know about that's happening. Things that don't meet the actual report threshold... and then the last thing is [as] the playbooks tool for the intel team as well." | Senior CTI Manager | Technology Group |
| 33 | "the actual intel itself... it's not just a report of someone saying something. It's actually, like it does go through that process of someone thinking about it, looking at the trends, and then pulling it all together" | Senior CTI Manager | |
| 34 | "So in terms of the source that we actually get this from, we go through the summary... So this one's ‘A’, which was reliability, ’A-1’... So, it's come from Mandiant. So, we do rank our sources accordingly." | Cyber Defence Manager | |
| 35 | “...how do we train more intel analysts to be doing actual critical thinking and structured analysis techniques, types of intel analysis, and not oh, here's an indicator of compromise that's within oh, here's a TTP. How do we train them to be thinkers and not data monkeys?” | Senior CTI Manager | |
| 36 | “the most basic thing that I ask people to provide nowadays is when you're writing your tactical report, go through and highlight what you think needs to be included from that original source and tell me how you've planned it and no one gives that to me at all” and “the hard thing is when you're resource tight as well and when people are just trying to just get it done, for example, then people will forget to use it or not want to use it" | Senior CTI Manager | |
| Dissemination | | | |
| 37 | “I present to the board every quarter through the Board Risk Committee a cybersecurity update... I'll talk about the latest threats. So I'll describe the recent breaches that we've been seeing on other organisations, recent breaches on file transfer appliances. We ascribe them to a threat actor in the report, for example, where we tell them that it was the Klopp Ransomware Group or FIN11". | CISO | Leadership Group |
| 38 | "But you can see how we use the kind of CTI or what's happening in the threat space to permeate the way we update the board. But obviously, other than naming the initiatives, we then translate it into plain English for them. So my team helped produce all of those updates, but then I kind of tell the story, if you like, in plain vernacular, for the Board" | CISO | |
| 39 | I absolutely do think it's institutionalised [CTI placement in the SOC]. Whilst they have been in place for years, they are relatively new to the security function. At a tactical level, at an operational level, that can be the part where it's a little bit more ad hoc, where they might get asked for something but then back again at a strategic level that again is fairly industrialised.” | Strategy & Research Executive | Business Group |
| 40 | "Because a lot of the stuff that I find comes from CTI is not directly relevant for FINORG". | Senior Risk Manager | |
| 41 | "The executive summary of that (Quarterly Threat Assessment) section is taken out of the threat assessment and included in board papers." | Strategy & Research Executive | |
| 42 | “Here's the decision you're making. Here's the best information we have to support that decision." | Strategy & Research Executive | |
| 43 | "I don't think we're at the level of maturity where the broad business really makes use of CTI. To be fair, I think the cybersecurity message more broadly for most of the organisation is really around cyber resilient practices... It's really around those tactical behaviours" | Business Operations Executive | |

| # | Quote | Stakeholder | Group |
|---|---|---|---|
| 44 | “They use software for workflow. So all of the kind of the management process around... producing a document, a message, an instruction, an alert and advisory, all of that is coordinated through software as a workflow system. And the cyber threat intelligence product is numbered according to the [software] ticket, which creates really useful traceability for us". | Senior Strategy Executive | |
| 45 | “the second big kind of big block of tech is [name removed], which is a threat intelligence platform... It replaces some reasonably agricultural implementations of MISP with a sustainable industrial, well-run tool." | Senior Strategy Executive | |
| 46 | “We have a standard template to use for all of our main reports. But all of them it's just basically like you just need the title, you need the summary and then you need the body of the information kind of thing. And the references at the end" | Senior CTI Manager | Technology Group |
| 47 | “the tactical reports, they go out via email and we will do each tactical analyst should be aiming for like three to five each day. And that's because there's a lot of cyber attacks that we become aware of". | Senior CTI Manager | |
| 48 | "And then we keep them all archived within [name removed] and some other systems as well". | Cyber Defence Manager | |
| 49 | "So that's more the tactical ‘inform the war fighter’ level. So tactical is quite frequent. We'll have anywhere between five to 15 a day of those coming through from the team". | Cyber Defence Manager | |
| 50 | "So, actually, at a tactical level, we use a TIP. It's relatively new for us... in terms of IOCs, those types of things, we received all of those things. We deduplicate them all, and then we disseminate them into [name removed] as well for review. And that's also pushed into enrichment of alerting [on] those types of things." | Cyber Defence Manager | |
| 51 | “On a weekly level, we provide a threat intelligence summary that goes to the CEO. So the CISO provides a quick email to the CEO every week, and that includes a summary of the most relevant and pertinent bits of information that the CEO would like to read." | Cyber Defence Manager | |
| 52 | "And then we start to step up into the monthly and then quarterly reports. These are going to be threat actor reports. Once again, kind of a larger version of the body of events, a summary of the body of events.” | Cyber Defence Manager | |
| 53 | "not really for any particular action, it's just to go through and inform". | Cyber Defence Manage | |
| 54 | "The CISO does read our reports and does try to, I think, use our data and interpret our data". | Senior CTI Manager | |
| 55 | "But I think the challenge that we have at the moment with them [the Executive and Leadership Group] is that it's like they're trying to ‘reanalyse’ our data in a way that kind of fits what they think they're looking for rather than trying to, I suppose, purely use our data... And so at a high level, they're saying to use threat intel, but nobody actually knows that we're using it." | Senior CTI Manager | |

# Appendix 5

## FINORG-1 - Stakeholder-Activity Evidence Allocation

This appendix lists the activity lines of the FINORG-1 stakeholder-activity process model (Tables 5.2–5.5) that are not bound to an indexed register quotation, together with the evidential basis on which each rests. All remaining activity lines carry their quote numbers within those tables. Four bases are distinguished: contextual matter set out in the organisational profile; descriptions of established analytical capability; summary findings stated in the phase narrative; and items of the dissemination portfolio, each shown with its section reference.

| Stakeholder Group | Activity | Evidential basis |
| --- | --- | --- |
| Collection | | |
| Technology Group | Accesses government feeds (ACSC) and classified sharing communities, including CTIS | Contextual (§5.2.1) |
| Processing | | |
| Technology Group | Performs threat actor mapping and TTP analysis using the threat intelligence platform | Capability (§5.2.6.3) |
| Technology Group | Conducts malware reverse engineering and behavioural analysis | Capability (§5.2.6.3) |
| Technology Group | Evaluates source provenance and assesses feed quality for trustworthiness (informally, not via Admiralty Grading) | Summary finding (§5.2.6) |
| Technology Group | Generates proactive detection rules from processed TTP analysis | Capability (§5.2.6.3) |
| Technology Group | Tests TTP-based hypotheses empirically against the live environment using the attack simulation platform | Capability (§5.2.6.3) |
| Dissemination | | |
| Technology Group | Quarterly board papers and executive committee threat papers tailored to senior decision-makers | Portfolio (§5.2.7.3) |
| Technology Group | Geopolitical and regional reports co-developed with risk teams | Portfolio (§5.2.7.3) |
| Technology Group | SOC incident tickets (SIR) raised to escalate threat indicators and potential compromises | Portfolio (§5.2.7.3) |
| Technology Group | Vulnerability Governance notifications to the patching and vulnerability management team | Portfolio (§5.2.7.3) |
| Technology Group | Monthly Cyber Specialist briefings: threat landscape updates to the bank-wide security awareness network | Portfolio (§5.2.7.3) |
| Technology Group | Quarterly second-line risk team briefings | Portfolio (§5.2.7.3) |
| Technology Group | External dissemination to ACSC, CTIS, and peer banking organisations | Portfolio (§5.2.7.3) |
| Technology Group | Weekly internal analyst workshops | Portfolio (§5.2.7.3) |

**Note.** All fourteen unbounded lines at FINORG-1 fall within the Technology Group, distributed across Collection (one), Processing (five), and Dissemination (eight). The Direction phase contains no unbounded lines, every Direction activity being bound to a register quotation in Table 5.2.

# Appendix 6

## FINORG-2 - Stakeholder-Activity Evidence Allocation

This appendix lists the activity lines of the FINORG-2 stakeholder-activity process model (Tables 5.7–5.10) that are not bound to an indexed register quotation, together with the evidential basis on which each rests. All remaining activity lines carry their quote numbers within those tables. The bases shown are summary findings stated in the phase narrative, including the Leadership Group’s documented non-participation in primary Processing, and descriptions of capability evidenced in the Dissemination narrative, each with its section reference.

| Stakeholder Group | Activity | Evidential basis |
| --- | --- | --- |
| Collection | | |
| Business Group | Collects information from multiple sources, including personal, open-source, and commercial services | Summary finding (§5.3.5.2) |
| Business Group | Subscribes to commercial intelligence services in parallel with the Technology Group | Summary finding (§5.3.5) |
| Processing | | |
| Leadership Group | Does not directly participate in the analytical production of intelligence | Summary finding (§5.3.6.1) |
| Leadership Group | Receives processed intelligence via the CISO’s translation into plain-language summaries for the board | Summary finding (§5.3.6.1) |
| Leadership Group | Engages with intelligence at the executive consumption level rather than at any phase of the production cycle | Summary finding (§5.3.6.1) |
| Technology Group | Collates information using the threat intelligence platform as a structured repository | Capability (§5.3.7.3) |
| Technology Group | Processes intelligence through automated workflows and standardised templates | Capability (§5.3.7.3) |

**Note**. The seven unbounded lines at FINORG-2 are distributed across Collection (two, Business Group) and Processing (five: three Leadership Group, two Technology Group). The three Leadership Processing lines record the Leadership Group’s documented non-participation in primary Processing (§5.3.6.1); the two Technology Processing lines describe collation and workflow capabilities whose supporting quotations are registered under Dissemination at Section 5.3.7.3. Should those two be given cross-section citations within Table 5.9, they would become bound and would drop from this appendix.